\documentclass[11pt]{article}
\pdfoutput=1

\usepackage{jheppub}

\usepackage{amsmath,amssymb,epsfig,amsfonts}
\usepackage{graphicx}
\usepackage{epsf}
\usepackage{makeidx}
\usepackage{multirow}
\usepackage[all]{xy}
\usepackage{xr-hyper}   
\usepackage{hyperref}
\usepackage{verbatim} 
\usepackage{rotating}
\usepackage[dvipsnames]{xcolor}
\usepackage{bm}
\usepackage{cleveref}
\usepackage{slashed}
\usepackage[normalem]{ulem}

\DeclareUnicodeCharacter{211D}{\ensuremath{\mathbb{R}}}

\usepackage{latexsym,amsmath,amsfonts,amssymb}
\usepackage{mathrsfs}
\usepackage{bbm}
\usepackage{paralist}

\usepackage{silence}
\usepackage{youngtab}
\usepackage{amscd,xspace,mathtools,amsthm}
\usepackage[utf8]{inputenc}
\usepackage{wasysym}
\usepackage{stmaryrd}
\usepackage[shortlabels]{enumitem}
\usepackage{array}
\usepackage{tensor}
\usepackage{caption}
\usepackage{subcaption}   
\usepackage{booktabs, hhline}   
\usepackage{longtable}
\usepackage{lscape}
\usepackage{comment}
\usepackage{placeins}
\usepackage{lipsum}
\usepackage{svg}

\usepackage[textsize=tiny]{todonotes}
\usepackage{lineno}

\usepackage{tikz}
\usepackage{tikz-cd}
\usepackage{pgfplots}
\pgfplotsset{compat=1.18}

\definecolor{fpA}{HTML}{257DE0}\definecolor{fpB}{HTML}{F47230}\definecolor{fpC}{HTML}{00B894}\definecolor{fpD}{HTML}{D28E05}
\pgfplotsset{
  fp axis/.style={width=0.93\linewidth, height=0.56\linewidth, scale only axis=false,
    unbounded coords=jump, filter discard warning=false,
    tick label style={font=\scriptsize}, label style={font=\small},
    every axis plot/.append style={line join=round},
    axis lines*=left, axis line style={black!60}, tick style={black!60},
    grid=major, grid style={black!8},
    legend style={font=\scriptsize, draw=none, fill=white, fill opacity=0.85, text opacity=1, inner sep=1pt, row sep=-1pt},
    legend cell align=left},
  fp lineA/.style={fpA, line width=1.1pt, no markers}, fp lineB/.style={fpB, line width=1.1pt, no markers}, fp lineC/.style={fpC, line width=1.1pt, no markers}, fp lineD/.style={fpD, line width=1.1pt, no markers},
  fp markA/.style={fpA, only marks, mark=o, mark size=1.5pt, line width=0.6pt},
  fp markB/.style={fpB, only marks, mark=square, mark size=1.3pt, line width=0.6pt},
  fp markC/.style={fpC, only marks, mark=triangle, mark size=1.7pt, line width=0.6pt},
  fp markD/.style={fpD, only marks, mark=diamond, mark size=1.8pt, line width=0.6pt},
  fp fit/.style={densely dotted, line width=0.8pt, no markers, forget plot},
}
\usepackage{diagbox}
\usetikzlibrary{positioning}
\usetikzlibrary{calc}
\usetikzlibrary{decorations.pathreplacing,calligraphy}

\usepackage{xstring}
\usetikzlibrary{decorations.pathmorphing}
\usetikzlibrary{decorations.markings}
\usetikzlibrary{arrows}
\usetikzlibrary{shapes}
\usetikzlibrary{matrix}
\usetikzlibrary{positioning}
\usetikzlibrary{fit,backgrounds}
\tikzset{
  toric/diagram/.style={
    scale=1.1,font=\small,line cap=round,line join=round},
  toric/outline/.style={draw=black,line width=.8pt},
  toric/cut/.style={draw=black,dashed,line width=.7pt},
  toric/seam/.style={draw=black,densely dotted,line width=.45pt},
  toric/boundary/.style={fill=white,inner sep=3pt},
  toric/flux/.style={fill=white,inner sep=1pt},
  toric/vertex/.style={
    circle,minimum size=3.8mm,inner sep=0pt,outer sep=0pt,
    text=white,font=\scriptsize},
  toric/plus/.style={toric/vertex,fill=blue!70!black},
  toric/minus/.style={toric/vertex,fill=red!70!black},
  toric/positive cap/.style={fill=blue!6},
  toric/negative cap/.style={fill=red!5},
  toric/first system/.style={fill=blue!6},
  toric/second system/.style={fill=orange!8},
  toric/weights/.style={font=\footnotesize,align=center}
}

\usepackage[english]{babel}
\usepackage[autostyle]{csquotes}

\tikzset{->-/.style={decoration={
  markings,
  mark=at position #1 with {\arrow{>}}},postaction={decorate}}}
\tikzstyle{ligne}=[draw, thick]
\tikzset{doublearrow/.style={ draw=black!75, color=black!75, thick, double distance=3pt, }}

\numberwithin{equation}{section}  
\numberwithin{table}{section}

\graphicspath{ {figs/} }

\theoremstyle{definition}

\newtheorem{conjecture}{Conjecture}

\newcommand{\be}{\begin{equation}}
\newcommand{\ee}{\end{equation}}
\newcommand{\bes}{\begin{equation*}}
\newcommand{\ees}{\end{equation*}}
\newcommand{\ba}{\begin{aligned}}
\newcommand{\ea}{\end{aligned}}

\DeclarePairedDelimiter{\bra}{\langle}{\rvert}%
\DeclarePairedDelimiter{\ket}{\lvert}{\rangle}%
\DeclarePairedDelimiterX\braket[2]{\langle}{\rangle}{#1\delimsize\vert\mathopen{}#2}%

\def\half{{\frac{1}{2}}}

\def\p{\partial}

\def\unit{{1\kern-.65ex {\rm l}}}
\def\1{{1\kern-.65ex {\rm l}}}

\def\CA{{\cal A}}
\def\CB{{\cal B}}
\def\CC{{\cal C}}
\def\CD{{\cal D}}

\def\CF{{\cal F}}

\def\CK{{\cal K}}
\def\CL{{\cal L}}
\def\CM{{\cal M}}
\def\CN{{\cal N}}
\def\CO{{\cal O}}

\def\CQ{{\cal Q}}

\def\CS{{\cal S}}

\def\CU{{\cal U}}
\def\CV{{\cal V}}

\def\CX{{\cal X}}

\newcount\hour \newcount\minute
\hour=\time \divide \hour by 60
\minute=\time
\def\now{%
\ifnum \hour<13
  \ifnum \hour=0 \advance \hour by 12 \number\hour:\else \number\hour:\fi%
     \ifnum \minute<10 0\fi%
     \number\minute%
\ A.M.%
\else \advance \hour by -12 \number\hour:%
  \ifnum \minute<10 0\fi%
  \number\minute%
  \ P.M.%
\fi%
}

\makeatother

\newcommand{\mat}[1]{\begin{pmatrix} #1 \end{pmatrix}}

\newcommand{\bea}{\begin{equation} \begin{aligned}}
 \newcommand{\eea}{\end{aligned} \end{equation}}
\newcommand{\bit}{\begin{itemize}}
\newcommand{\eit}{\end{itemize}}

\newcommand{\Z}{\mathbb{Z}}
\newcommand{\C}{\mathbb{C}}
\newcommand{\R}{\mathbb{R}}
\newcommand{\Q}{\mathbb{Q}}

\renewcommand{\t}{\widetilde }
\newcommand{\wh}{\widehat }

\renewcommand{\l}{\mathsf{l}}

\renewcommand{\b}{\overline }

\newcommand{\oneloop}{\text{1-loop}}

\newcommand{\ov}{\over}

\newcommand{\h}{\hat}

\newcommand{\out}{\rm{Out}}

\newcommand{\IW}{\textbf{I}_{W}}

\newcommand{\q}{\mathfrak{q}} 

\catcode`,\active

\catcode`\,12

\begin{document}

\baselineskip=18pt  
\numberwithin{equation}{section}  
\allowdisplaybreaks  


%
%


\thispagestyle{empty}

\begin{center}
 \vspace*{0.2cm}
{{\Huge   Four-manifolds and 2d CFTs, part I: \\
\medskip\medskip
towards a functorial AGT correspondence
}
}

 \vspace*{0.9cm}
  Cyril Closset,$^{a}$ Fabrizio del Monte,$^{a}$ Lorenzo Ruggeri$^{b,c}$ \\

 \vspace*{.5cm}
 
{\it $^a$ School of Mathematics, University of Birmingham, \\
Watson Building, Edgbaston, Birmingham B15 2TT, UK}\\
\smallskip
{\it $^b$ Dipartimento di Matematica ``Giuseppe Peano'', Università di Torino, Via Carlo Alberto 10, 10123 Torino, Italy}\\
\smallskip
{\it $^c$ INFN, Sezione di Torino, Via Pietro Giuria 1, 10125 Torino, Italy}

\vspace*{0.4cm}
{\tt  c.closset@bham.ac.uk, f.delmonte@bham.ac.uk, \\
 lorenzo.ruggeri@unito.it}

\vspace*{0.cm}
\end{center}
\vspace*{.5cm}

\noindent
We extend the Alday--Gaiotto--Tachikawa (AGT) correspondence between Liouville correlation functions and class-$\mathcal{S}$ partition functions on $S^4$ by replacing the four-sphere with any $T^2$-fibred four-manifold $\mathcal{M}_4$ admitting Pestun-type 4d $\mathcal{N}=2$ supersymmetry, thus replacing Liouville with a Liouville-like 2d field theory, CFT$[\mathcal{M}_4]$. We focus on ``doubled'' four-manifolds $\mathcal{M}_4$, obtained by gluing two copies of a four-manifold $\mathcal{N}_4$ with negative-definite intersection pairing along a common supersymmetric lens-space boundary $\mathcal{N}_3=L(p,q)$. The resulting CFT$[\mathcal{M}_4]$ is described by a 3d topological quantum field theory, TQFT$[\mathcal{N}_3]$, whose boundary conditions determine a chiral algebra VOA$[\mathcal{N}_4]$ which is an extension of a tensor product of Virasoro algebras, one for each fixed point of the $T^2$-action on $\mathcal{N}_4$. The resulting CFT$[\mathcal{M}_4]$ is a diagonal, generally non-unitary theory with a continuous spectrum, and we provide direct analytical and numerical evidence for its consistency, including crossing symmetry and modular covariance. The Hirzebruch surfaces $\mathbb{F}_p$ provide key examples --- CFT$[\mathbb{F}_1]$ is Liouville tensored with a Urod CFT, and CFT$[\mathbb{F}_2]$ is $\mathcal{N}=1$ super-Liouville tensored with a free fermion, while for $p\geq 3$ we obtain apparently new CFTs. Since the 6d $\mathcal{N}=(2,0)$ theory underlying the correspondence is relative, CFT$[\mathcal{M}_4]$ depends on a choice of polarisation of $\mathcal{M}_4$. By carefully taking this dependence into account, we obtain all possible $S$-duality-covariant partition functions for $A_1$ class-$\mathcal{S}$ theories on $\mathcal{M}_4$.

\newpage

\tableofcontents


\section{Introduction}\label{sec:intro}
The Alday--Gaiotto--Tachikawa (AGT) correspondence~\cite{Alday:2009aq} is the exact relationship between 2d conformal field theories (CFTs) of Toda type~\cite{Wyllard:2009hg} and 4d $\CN=2$ supersymmetric quantum field theories (SQFTs) of class $\CS$, denoted by $T[\CC]$, which are defined through a choice of punctured Riemann surface $\CC=\CC_{g,n}$~\cite{Gaiotto:2009we, Gaiotto:2009hg}. The correspondence stems from wrapping M5-branes --- more precisely, a 6d $\CN=(2,0)$ superconformal field theory (SCFT)~\cite{Witten:1995zh} --- on the product manifold $\CM_4\times \CC$~\cite{Witten:1997sc, Gaiotto:2009we}. In this paper, we focus on the 6d SCFT of type $A_1$ --- that is, two M5-branes modulo the overall abelian factor. The original AGT correspondence~\cite{Alday:2009aq} considered $\CM_4= S^4_b$, the Pestun four-sphere~\cite{Pestun:2007rz} with a squashing parameter $b$~\cite{Hama:2012bg}. While the 6d theory on $\CC$ gives us the 4d $\CN=2$ SQFT $T[\CC]$ on $S^4_b$, compactifying the 6d theory on $S^4_b$ first gives us the Liouville CFT on $\CC$~\cite{Cordova:2016cmu}:
\be\label{CFT S4 intro}
\text{CFT}[S^4_b] = \text{Liouville with central charge}\; c= 1+ 6(b+b^{-1})^2~,
\ee
where we assumed that $b$ is real and positive. We then expect an equality of observables between the 4d $\CN=2$ SQFT and the 2d CFT.

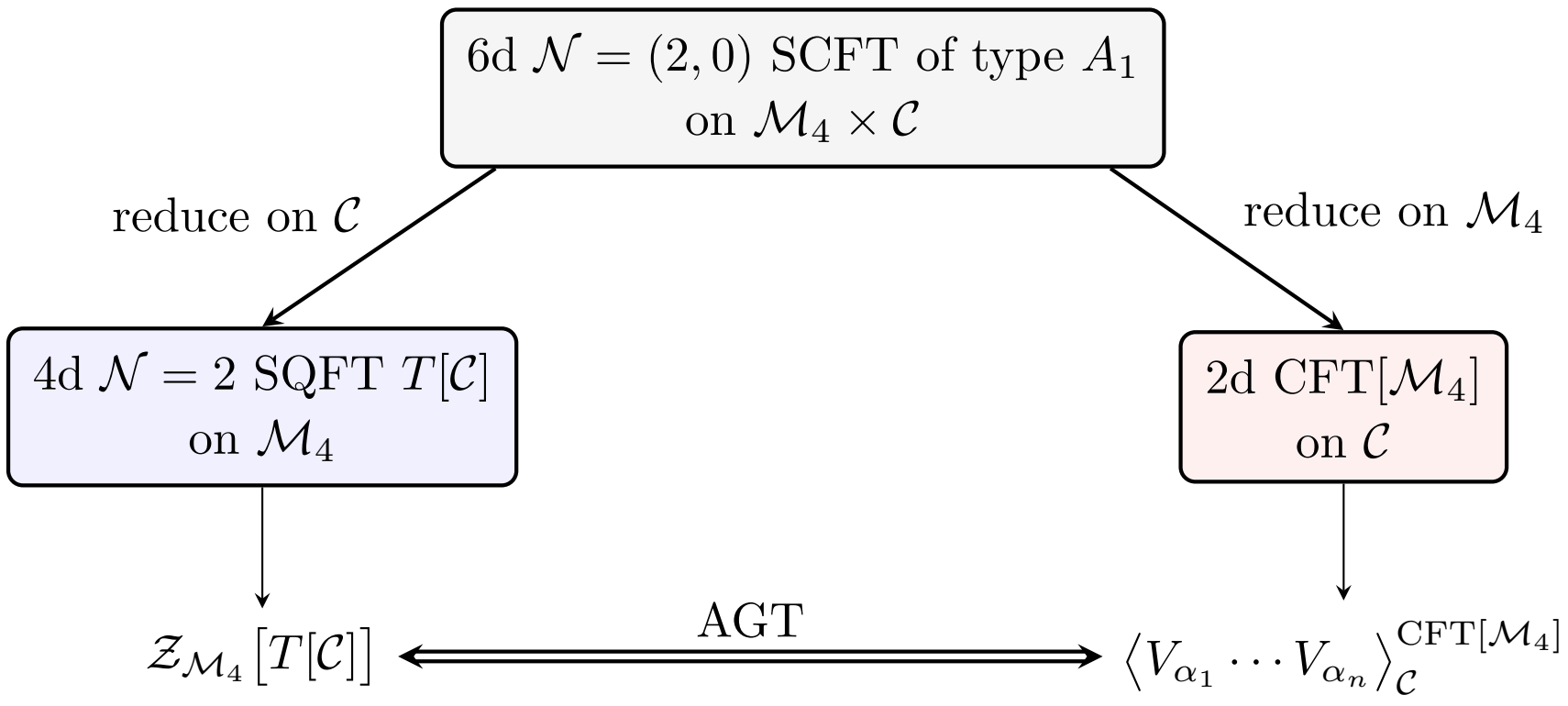
\begin{figure}[t]
\centering
\begin{tikzpicture}[
    box/.style={draw, rounded corners=3pt, thick, align=center, inner sep=5pt, font=\small},
    red6/.style={->, >=stealth, thick},
    every node/.style={font=\small}]
  \node[box, fill=gray!8] (6d) at (0,0)
     {6d $\CN=(2,0)$ SCFT of type $A_1$\\ on $\CM_4\times\CC$};
  \node[box, fill=blue!6] (4d) at (-3.9,-2.3)
     {4d $\CN=2$ SQFT $T[\CC]$\\ on $\CM_4$};
  \node[box, fill=red!6] (2d) at (3.9,-2.3)
     {2d ${\rm CFT}[\CM_4]$\\ on $\CC$};
  \node (Z4) at (-3.9,-4.1) {$\mathcal{Z}_{\CM_4}\big[T[\CC]\big]$};
  \node (Z2) at (3.9,-4.1) {$\big\langle V_{\alpha_1}\cdots V_{\alpha_n}\big\rangle^{{\rm CFT}[\CM_4]}_{\CC}$};
  \draw[red6] (6d.south west) ++(0.4,0) -- (4d.north) node[midway, above left=-1pt] {reduce on $\CC$};
  \draw[red6] (6d.south east) ++(-0.4,0) -- (2d.north) node[midway, above right=-1pt] {reduce on $\CM_4$};
  \draw[->, >=stealth] (4d) -- (Z4);
  \draw[->, >=stealth] (2d) -- (Z2);
  \draw[<->, >=stealth, thick, double, double distance=1.2pt] (Z4) -- (Z2) node[midway, above] {AGT};
\end{tikzpicture}
\caption{The (generalised) AGT correspondence from six dimensions. Reducing the 6d theory on $\CC$ first gives us the class-$\CS$ theory $T[\CC]$ on $\CM_4$, and reducing it on $\CM_4$ first gives us a 2d CFT on $\CC$. The 6d partition function is then expressed as either a 4d supersymmetric partition function or as a 2d CFT correlation function. The original AGT relations are for $\CM_4=S^4_b$, in which case CFT$[S^4_b]$ is the Liouville CFT.}
\label{fig:6d reductions}
\end{figure}

The goal of this paper is to generalise the AGT correspondence by replacing $S^4_b$ with more general four-manifolds $\CM_4$, the `Pestunised' four-manifolds of~\cite{Festuccia:2018rew, Festuccia:2019akm}, as summarised in figure~\ref{fig:6d reductions}. We wish to identify precisely the 2d CFTs that the 6d SCFT associates to $\CM_4$, generalising~\eqref{CFT S4 intro}. In particular, we develop a CFT interpretation of recently obtained supersymmetric localisation formulas for 4d $\CN=2$ SQFTs on Pestunised four-manifolds~\cite{Festuccia:2016gul, Festuccia:2018rew, Festuccia:2019akm, Bonelli:2020xps, Festuccia:2020yff, Mauch:2021wrl}. On these supersymmetric backgrounds with a $T^2$-action, the 4d $\CN=2$ path integral localises to instantons or anti-instantons at the fixed points of the $T^2$-action. Each fixed point is the centre of a $\C^2$ patch with a local $\Omega$-background, and the AGT correspondence between Nekrasov partition functions~\cite{Nekrasov:2002qd, Nekrasov:2003rj} and Virasoro conformal blocks then holds locally~\cite{Alday:2009aq}. Gluing these patches together into $\CM_4$ should then give us a 2d CFT-like object, ${\rm CFT}[\CM_4]$. This paper makes this simple idea precise for a large class of four-manifolds.
 
\subsection{Review of AGT via gluing and 3d TQFT}
 Our approach will rely heavily on the locality properties of quantum fields, which allow us to cut-and-paste four-manifolds in very useful ways, while also preserving supersymmetry~\cite{Gava:2016oep, Dedushenko:2018aox, Dedushenko:2018tgx}.  
For instance, $S^4$ can be obtained by gluing two 4-balls $B^4$ --- the hemispheres --- along their squashed three-sphere~\cite{Hama:2011ea} boundary:
\be\label{S4 pestun intro}
    S^4_b \cong B^4 \cup_{S^3_b} \overline{B^4}~,
\ee
where each ball $B^4$ is equivalent to an equivariant $\C^2$ patch with its $\Omega$-background~\cite{Nekrasov:2002qd, Nekrasov:2003rj}. The equivariant parameters $\epsilon_1, \epsilon_2$ determine the squashing as $b^2={\epsilon_1/\epsilon_2}$. The key observation of the AGT correspondence is that the classical and instanton factors of $T[\CC]$ on the $\Omega$-background $\C^2_{\epsilon_1,\epsilon_2}$, with the normalisation of~\eqref{eq.defK}, give Virasoro conformal blocks on $\CC$ at the central charge $c=c(b)$ given in~\eqref{CFT S4 intro}~\cite{Alday:2009aq}. This should be understood as the 6d $\CN=(2,0)$ SCFT on the $\Omega$-background $\C^2_{\epsilon_1, \epsilon_2}\cong B^4_b$ giving us the Virasoro chiral algebra, or vertex operator algebra (VOA):
\be
{\rm VOA}[B^4_b] = {\rm Vir}_b~.
\ee
The Liouville CFT is then understood as the `modulus squared' of the VOA. The anti-holomorphic blocks come from the mirror half $\overline{B^4}$, which has the opposite orientation, and gluing the two halves along $S^3_b$ amounts to integrating over the boundary value $a=i\hbar\sigma$ of the Coulomb-branch scalar, which is fixed by Dirichlet boundary conditions for the vector multiplet on each half~\cite{Dedushenko:2018tgx}. Here we defined the scale $\hbar\equiv \sqrt{\epsilon_1\epsilon_2}$, so that $\sigma$ is dimensionless. For a single gauge group, schematically, we have:
\be\label{S4 gluing intro}
    \mathcal{Z}_{S^4_b}\big[T[\CC]\big]=\int_0^\infty d\sigma\;\mu_{S^3_b}(a)\;\Psi_{B^4}(a;\q)\,\t\Psi_{B^4}(a;\b\q)~,
\ee
where the Dirichlet wavefunction $\Psi_{B^4}$ is the product of the hemisphere one-loop determinant and of the Virasoro conformal block. We denote the wavefunction of the oppositely oriented ball by $\t\Psi_{B^4}$. The instanton-counting parameter  $\q$ is a complex modulus of $\CC$. The measure
\be\label{gluing measure S3b intro}
\mu_{S^3_b}(a)=4\sinh(2\pi b\sigma)\sinh(2\pi b^{-1}\sigma)
\ee
is the one-loop determinant of the 3d $\CN=2$ vector multiplet on $S^3_b$~\cite{Hama:2011ea, Dedushenko:2018tgx}, and equals the Plancherel measure of Liouville. The Liouville correlator~\eqref{S4 gluing intro} is here written in a fixed channel, which corresponds to a fixed gauge-theory presentation of the class-$\CS$ theory $T[\CC]$ --- a pants decomposition --- and crossing symmetry is then $S$-duality~\cite{Alday:2009aq}. 
In this way, one constructs the Liouville CFT as the diagonal non-chiral theory with chiral algebra ${\rm Vir}_b\otimes\overline{{\rm Vir}_b}$, a continuous spectrum of momenta $\sigma>0$, and the spectral density~\eqref{gluing measure S3b intro}.

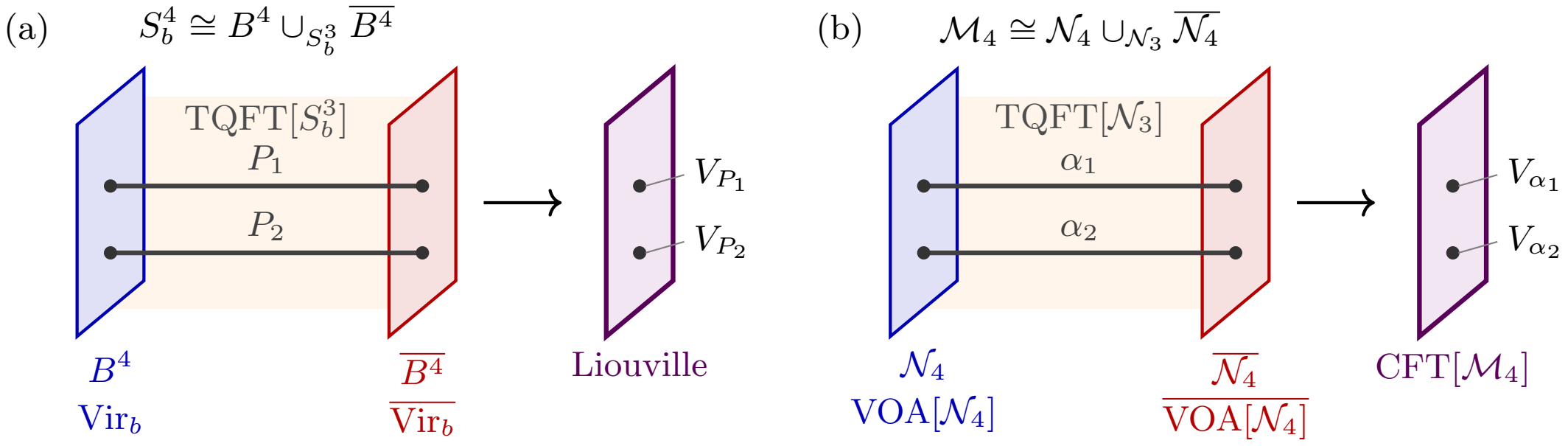
\begin{figure}[t]
\centering
\colorlet{plusc}{blue!70!black}
\colorlet{minusc}{red!70!black}
\tikzset{
  sheetp/.style={fill=plusc!12, draw=plusc, thick},
  sheetm/.style={fill=minusc!12, draw=minusc, thick},
  sheetb/.style={fill=violet!10, draw=violet!70!black, very thick},
  slab/.style={fill=orange!8},
  tline/.style={very thick, black!75},
  endpt/.style={circle, fill=black!80, inner sep=1.2pt},
  pics/sheet/.style={code={\path[#1] (0,0) -- (0.6,0.5) -- (0.6,2.4) -- (0,1.9) -- cycle;}},
}
\begin{tikzpicture}[every node/.style={font=\footnotesize}]
  \foreach \X/\lab/\T/\L/\R/\Lc/\Rc/\out/\top/\la/\lb/\Va/\Vb in {
     0/(a)/{${\rm TQFT}[S^3_b]$}/{$B^4$}/{$\overline{B^4}$}/{${\rm Vir}_b$}/{$\overline{{\rm Vir}_b}$}/{Liouville}/{$S^4_b\cong B^4\cup_{S^3_b}\overline{B^4}$}/{$P_1$}/{$P_2$}/{$V_{P_1}$}/{$V_{P_2}$},
     7.3/(b)/{${\rm TQFT}[\CN_3]$}/{$\CN_4$}/{$\overline{\CN_4}$}/{${\rm VOA}[\CN_4]$}/{$\overline{{\rm VOA}[\CN_4]}$}/{${\rm CFT}[\CM_4]$}/{$\CM_4\cong\CN_4\cup_{\CN_3}\overline{\CN_4}$}/{$\alpha_1$}/{$\alpha_2$}/{$V_{\alpha_1}$}/{$V_{\alpha_2}$}}{
  \begin{scope}[xshift=\X cm]
    \fill[slab] (0.3,0.25) rectangle (3.1,2.15);
    \node[align=center, black!70] at (1.7,1.95) {\T};
    \pic {sheet=sheetp};
    \pic at (2.8,0) {sheet=sheetm};
    \draw[tline] (0.3,1.35) -- (3.1,1.35) node[midway, above=-1pt] {\la};
    \draw[tline] (0.3,0.75) -- (3.1,0.75) node[midway, above=-1pt] {\lb};
    \foreach \y in {1.35,0.75}{ \node[endpt] at (0.3,\y) {}; \node[endpt] at (3.1,\y) {}; }
    \node[plusc, below, align=center] at (0.3,0) {\L\\ \Lc};
    \node[minusc, below, align=center] at (3.1,0) {\R\\ \Rc};
    \node at (1.7,2.75) {\top};
    \node at (-0.45,2.75) {\lab};
    \draw[->, thick] (3.65,1.2) -- (4.35,1.2);
    \pic at (4.75,0) {sheet=sheetb};
    \node[endpt] at (5.05,1.35) {}; \node[endpt] at (5.05,0.75) {};
    \node[right] at (5.4,1.45) {\Va}; \node[right] at (5.4,0.85) {\Vb};
    \draw[gray, thin] (5.1,1.35) -- (5.45,1.45); \draw[gray, thin] (5.1,0.75) -- (5.45,0.85);
    \node[violet!70!black, below] at (5.05,0) {\out};
  \end{scope}}
\end{tikzpicture}
\caption{\label{fig:intro slab} The 2d CFT as a slab, with each sheet a copy of $\CC$. (a)~Cutting $S^4_b$ along $S^3_b$ gives the Virasoro TQFT on $\CC\times I$, between the chiral boundary condition of $B^4$, with boundary algebra ${\rm Vir}_b$, and the anti-chiral one of $\overline{B^4}$. A puncture of $\CC$ with momentum $P$ is a line of the 3d theory stretched across the slab, which ends on the module $\CV_P$ on one side and on $\overline{\CV_P}$ on the other. Squeezing the interval gives Liouville theory, in which each line becomes a primary field $V_P$. (b)~The same construction for $\CM_4\cong\CN_4\cup_{\CN_3}\overline{\CN_4}$: the lines of ${\rm TQFT}[\CN_3]$ end on the modules $\CM_{a,\rho}$ of ${\rm VOA}[\CN_4]$, and a choice of one flux lift on each side in $\rho$ specifies a field $V_\alpha$ of ${\rm CFT}[\CM_4]$.}
\end{figure}

 A fruitful reframing of this construction uses the 3d/3d correspondence~\cite{Dimofte:2011ju, Terashima:2011qi, Yagi:2013fda, Lee:2013ida, Cordova:2013cea}. Compactifying the 6d theory on the 3d $\CN=2$ supersymmetric three-manifold $S^3_b$ gives us a 3d topological quantum field theory (TQFT),
 \be
 {\rm TQFT}[S^3_b] = \text{Virasoro TQFT,}
\ee
on $\CC\times\R$. This is the Virasoro TQFT~\cite{Mikhaylov:2017ngi, Collier:2023fwi} whose Hilbert space on $\CC$ corresponds to the space of Virasoro conformal blocks (see also \cite{Verlinde:1989ua,teschner2007analog,Andersen2014,Terashima:2011qi} for previous work). In particular, the topological lines of ${\rm TQFT}[S^3_b]$ correspond to the modules of Vir$_b$. 
In this picture, the hemisphere $B^4$ defines a chiral boundary condition of the 3d TQFT, which supports the chiral algebra ${\rm Vir}_b$, and $\overline{B^4}$ defines an anti-chiral boundary condition, which supports $\overline{{\rm Vir}_b}$.
The Liouville correlators are then partition functions of the Virasoro TQFT on $\CC\times I$, squeezed between these two boundary conditions, with a bulk line stretched across the interval at each puncture of $\CC$~\cite{Collier:2023fwi}. Since the bulk theory is topological along the interval, we can squeeze it at no cost, which gives us the non-chiral CFT on $\CC$ as depicted in figure~\ref{fig:intro slab}(a). Each line, together with its two endpoints --- a primary field of ${\rm Vir}_b$ on one boundary and its conjugate on the other --- then becomes a vertex operator insertion $V_P$ of the CFT at the corresponding puncture.  
This is the non-compact CFT analogue of the construction of rational CFTs from a 3d TQFT on a slab~\cite{Witten:1988hf, Elitzur:1989nr, Moore:1989yh, Felder:1999mq, Fuchs:2002cm, Kong:2008ci}; for Liouville theory and the Virasoro (a.k.a. Teichmüller) TQFT, see {\it e.g.}~\cite{Verlinde:1989ua, Teschner:2003em, Collier:2023fwi}. In particular, in the 3d TQFT picture, the measure~\eqref{gluing measure S3b intro} defines the inner product on the Hilbert space of the Virasoro TQFT on $\CC$, and it is proportional to the vacuum row of the modular ${\mathsf S}$-matrix~\cite{Collier:2023fwi}.

\subsection{Generalised AGT for doubled four-manifolds}

In this paper, we generalise the above picture as shown in figure~\ref{fig:intro slab}(b), by replacing $S^3_b$ with other supersymmetric three-manifolds $\CN_3$. We consider {\it doubled} closed four-manifolds:
\be\label{M4 split def}
    \CM_4\cong\CN_4\cup_{\CN_3}\overline{\CN_4}~,
\ee
which are obtained by gluing a four-manifold  $\CN_4$ with boundary $\partial\CN_4=\CN_3$ to its mirror image $\overline{\CN_4}$. The 6d theory on a supersymmetric $\CN_3$ gives us a 3d topological field theory ${\rm TQFT}[\CN_3]$ on $\CC\times\R$. In favourable circumstances, the four-dimensional half $\CN_4$ defines a chiral boundary condition $B[\CN_4]$ of ${\rm TQFT}[\CN_3]$, with a boundary chiral algebra ${\rm VOA}[\CN_4]$~\cite{Gadde:2013sca, Feigin:2018bkf, Dedushenko:2017tdw}. The partition function of $T[\CC]$ on $\CM_4$ is then a pairing of states in the 3d TQFT:
\be\label{slab intro}
    \mathcal{Z}_{\CM_4}\big[T[\CC]\big]=\big\langle\,\overline{B[\CN_4]}\,\big|\,B[\CN_4]\,\big\rangle_{{\rm TQFT}[\CN_3]\text{ on }\CC}~.
\ee
As for $S^4_b$, squeezing the slab defines a non-chiral two-dimensional theory ${\rm CFT}[\CM_4]$ on $\CC$ with a symmetry algebra ${\rm VOA}[\CN_4]\otimes\overline{{\rm VOA}[\CN_4]}$. The modules of ${\rm VOA}[\CN_4]$ are the endpoints of the lines of ${\rm TQFT}[\CN_3]$ at the chiral boundary, and the spectrum of ${\rm CFT}[\CM_4]$ is the continuum of normalisable lines stretched across the slab, together with their endpoints on the two boundaries. Let us note that the full ${\rm TQFT}[\CN_3]$ is not known in general, and we leave its explicit construction as a challenge for future work. The 3d perspective nonetheless serves as a crucial conceptual bridge between 4d SQFTs and 2d CFTs. Given the closed four-manifold~\eqref{M4 split def}, we will proceed in two steps, in keeping with figure~\ref{fig:intro slab}(b):
\begin{enumerate}
    \item Construct the chiral algebra ${\rm VOA}[\CN_4]$, in the spirit of the 2d/4d correspondence~\cite{Gadde:2013sca, Feigin:2018bkf}. It depends on a squashing parameter $b$ of $\CN_3$, and its modules are (partially) labelled by the supersymmetric boundary conditions on $\CN_3$. In particular, we will find that the VOA central charge is determined by the topology of the bulk and by boundary data:
    \be\label{cN4 intro}
    c(\CN_4)= 13\,\chi(\CN_4)+18\,\sigma(\CN_4)+ c_{\CN_3}(b)~,
 \ee
 which generalises previous computations on closed four-manifolds with a topological twist~\cite{Feigin:2018bkf} by determining the boundary contribution $c_{\CN_3}(b)$. 
     \item Construct the non-chiral two-dimensional theory ${\rm CFT}[\CM_4]$ with central charge 
     \be
     c=\bar{c}=   c(\CN_4)~,
     \ee
     as per the slab picture. The spectrum and structure constants of the CFT are another layer of data compared to the chiral algebra VOA$[\CN_4]$. We will argue that they are fully determined by the gluing along $\CN_3$.
\end{enumerate}
\noindent
We will carry out this construction to uncover new AGT correspondences in the case of $\CN_4$ a simply-connected four-manifold with boundary the three-dimensional squashed lens space
\be\label{N3 Lens intro}
\partial \CN_4= \CN_3= L(p,q)_b~.
\ee
Beyond doubled four-manifolds, we expect such lens spaces, including $S^3=L(1,1)$ and $S^2\times S^1=L(0,1)$, to be the most general gluing 3-manifolds for $\CM_4$ a Pestunised four-manifold with a $T^2$-action --- this is clear from the known classification of 3d $\CN=2$ supersymmetric backgrounds~\cite{Closset:2012ru, Closset:2018ghr}. 
In this paper, we will also assume that the intersection form $Q$ on $H_2(\CN_4,\Z)$ is negative definite. This means that $\CN_4$ is a resolution of an isolated surface singularity: for $p>1$, the Hirzebruch--Jung resolution $\tilde{X}_{q,p}$ of the cyclic quotient singularity $X_{q,p}= \C^2/\Z_p$ whose link is the lens space $\CN_3=L(p,q)$~\cite{reid2012surface}, possibly with additional blow-ups, and for $p=1$ a blow-up of smooth $\C^2$. Physically, this guarantees that the sums over the gauge fluxes through the compact two-cycles of $\CN_4$ converge as $\q$-series, so that ${\rm VOA}[\CN_4]$ has conformal weights bounded from below.  We will explore the physics of some fillings that are not negative-definite, such as the cap $\CN_4=S^2\times D^2$ for $\CM_4= S^2\times S^2$, in a follow-up paper~\cite{Closset:2026partII}.

Let us also note that, while the doubled four-manifolds~\eqref{M4 split def} provide us with the most straightforward generalisations of the AGT correspondence, they only correspond to some of the simplest `Pestunised' four-dimensional manifolds, those for which supersymmetric localisation predicts contributions of localised instantons on $\CN_4$ and of anti-instantons on $\overline{\CN_4}$. More general Pestunised $\CM_4$ are allowed --- including on the same underlying manifold $\CM_4$. We expect that the most general case of a 4d/2d correspondence from the 6d SCFT on $\CM_4\times \CC$ can be tackled using a supersymmetric version of Kirby calculus on $\CM_4$, as we will sketch below. In this approach, the AGT correspondence becomes a functor
\be\label{functor intro}
\text{\bf TQFT}\, : \; \text{\bf Bord}_4 \rightarrow \text{\bf TQFT}_3\; : \; \CN_3 \mapsto {\rm TQFT}[\CN_3]~,
\ee
 between a category of Pestunised four-dimensional cobordisms and a category of Virasoro-like TQFTs. This paper can be understood as the first step towards establishing such a functorial AGT correspondence.%
 \footnote{More precisely, both sides of~\protect\eqref{functor intro} carry a higher-categorical structure, so that~\protect\eqref{functor intro}  should be at least a 2-functor. On the target side, a four-dimensional cobordism maps to an interface between 3d TQFTs, and compositions of interfaces are 1-morphisms while lines between interfaces are 2-morphisms in a higher category of 3d TQFTs~\protect\cite{Kapustin:2010ta}. On the source side, the Kirby moves are relations among handle attachments, which can be promoted to 2-morphisms in a presentation of the bordism category by generators and relations --- see {\it e.g.}~\cite{Juhasz:2014ova}. Moreover, since the 6d theory is relative, the functor is itself twisted by the 7d TQFT~\protect\cite{Freed:2012bs}. We will encounter some of these points below, but we will refrain from developing the abstract categorical framework further in this paper.}
  We hope to come back to this larger ambition in future work.

\subsection{Main results and reading guide} 

Let us give a detailed summary and reading guide for this long paper. In section~\ref{sec.2}, we set up the general framework --- the 6d theory and its reductions, the supersymmetric Kirby calculus of Pestunised four-manifolds with a $T^2$-action, and the (conjectural) functorial approach~\eqref{functor intro}. 
This allows us to explain how the partition function of $T[\CC]$ on $\CM_4$ becomes a composition of interfaces between the 3d theories ${\rm TQFT}[\CN_3]$ of 3d slices, and establishes the doubled four-manifolds~\eqref{M4 split def} as the simplest class to study. The rest of the paper tackles the CFTs associated to doubled four-manifolds, starting with the detailed description of the Pestunised geometry in  section~\ref{subsec:N4 geometry}.

By taking advantage of its $T^2$-fibration, the four-manifold with boundary $\CN_4$ can be readily understood in terms of a linear chain of $k$ two-spheres $D_1,\cdots,D_k$, each meeting the next one at a point, with negative-definite intersection form $Q_{jl}=D_j\cdot D_l$ and with the lens space~\eqref{N3 Lens intro} as its boundary --- in particular we have
\be
 p=|\det Q|~, \qquad\quad  k = {\rm rank}(Q) = b_2(\CN_4)~.
\ee
 The $T^2$-action has $k+1$ fixed points: the $k-1$ intersection points of consecutive spheres, and one point on each of $D_1$ and $D_k$ where it meets the non-compact disc $D_0$ or $D_{k+1}$. Each of them is the centre of an $\Omega$-background $\C^2_{(i)}$ with its own  equivariant parameters $\epsilon_{1,2}^{(i)}$, hence its own squashing parameter $b_i^2=\epsilon_1^{(i)}/\epsilon_2^{(i)}$. The simplest family of examples is given by the disc bundle $D(\CO(-p))$ over a single sphere with self-intersection $-p$, corresponding to the case $k=1$; its double is a Pestunisation of the Hirzebruch surface $\mathbb F_p$, that will constitute our class of examples in this work.%
\footnote{We use the notation $D(\CO(-p))$ for a disc bundle, which gives a compact space with boundary $\CN_3= L(p,1)$, as opposed to $\CO(-p)$ the non-compact total space of a line bundle.} 
 In particular, $p=1$ is the blow-up of $\C^2$ at a smooth point, and $p=2$ is the crepant resolution of the canonical singularity $\C^2/\Z_2$. Importantly for what follows, $\CN_4$ is a complex manifold ---  it is a resolution of a $\C^2/\Z_p$ orbifold, as already mentioned, possibly with additional blow-ups of smooth points.

\medskip
\noindent
{\it Fluxes and flux sectors.} When considering the supersymmetric localisation of the 4d $\CN=2$ gauge theory $T[\CC]$, the gauge bundle conjecturally reduces to the maximal torus.%
\footnote{While abelianisation is well understood in 2d gauge theory~\protect\cite{Blau:1994rk}, we are not aware of similar results in 4d, and indeed we expect that abelianisation may fail in general. In the present context, abelianisation should be treated as a heuristic approach, like in most of the literature on the subject. This paper will not have any more to say about 4d $\CN=2$ supersymmetric localisation proper, focussing instead on re-interpreting known results and conjectures in 2d CFT terms.}
 For an $SU(2)$ bundle, this means $E=L\oplus L^{-1}$. We allow $SO(3)$ bundles from the start, for which only the adjoint bundle $\R\oplus L^2$ needs to exist: then $L^2$ is a genuine line bundle, while $L$ itself may not be. The fluxes through the spheres are
\be\label{intro fluxes}
    \mathfrak m\equiv (\mathfrak m_1,\cdots,\mathfrak m_k)~,\qquad\quad \mathfrak m_j=\frac12\int_{D_j}c_1(L^2)\;\in\;\tfrac12\Z~.
\ee
Since $\CN_4$ is simply connected, $H^2(\CN_4,\Z)\cong\Z^k$, and $\mathfrak m=\frac12c_1(L^2)\in\frac12H^2(\CN_4,\Z)$, written here in the basis dual to the spheres $D_j$. 
 For $SU(2)$ bundles, $\mathfrak m=c_1(L)$ is integral, while in general the second Stiefel–Whitney class $w_2=2\mathfrak m$ mod $2\in H^2(\CN_4,\Z_2)$ --- also known as the 't~Hooft flux --- is the obstruction to lifting the bundle to $SU(2)$.  
Tensoring $L$ with a line bundle supported on the compact spheres changes the fluxes by an element of $Q\Z^k$ without changing anything on the boundary, so that the localisation formula sums over these fluxes. 
It will be most convenient to describe the flux by the dual homology class
\be\label{intro lambda hat}
    \hat\lambda\equiv-2Q^{-1}\mathfrak m\;\in\;H_2(\CN_4,\Q)~,\qquad\quad \mathfrak m=-\tfrac12Q\hat\lambda~,
\ee
where $Q:H_2(\CN_4)\to H^2(\CN_4)$ is the intersection form. Shifting $L$ by line bundles is then simply $\hat\lambda\to\hat\lambda+2\Z^k$. The class $\hat\lambda$ is rational in general, with denominators dividing $p$. Its fractional part determines the holonomy $r$ of $L^2$ on $\CN_3=L(p,q)$, as in~\eqref{sector invariants 2}. For an $SU(2)$ bundle the holonomy $\nu$ of $L$ obeys $r=2\nu$ mod $p$. We label the cap wavefunction by the boundary Coulomb parameter $a$ and the {\it flux sector}
\be
    \rho=[\mathfrak m]\cong [\hat\lambda]\;\in\;\tfrac12\Z^k/Q\Z^k\;\cong\;Q^{-1}\Z^k/2\Z^k~,
\ee
here seen as an element of a finite group of order $2^kp$. The sector determines both $r(\rho)\in H^2(\CN_3,\Z)\cong\Z_p$ and the 't~Hooft flux $w_2(\rho)$ through the compact spheres $D_j$. For even $p$ these two invariants need not determine $\rho$, as explained below~\eqref{sectors sequence}.

\medskip
\noindent
{\it The vacuum and the chiral currents.} We expect the identity operator of ${\rm CFT}[\CM_4]$ to correspond to the flux that puts every $T^2$-action fixed point at its local vacuum, in the sense of the AGT correspondence between each patch $\C^2_{(i)}$ and the local chiral algebra ${\rm Vir}_{b_i}$. We will show that this `vacuum flux' is half the canonical class, $\mathfrak m_{\rm vac}=\frac12\CK$, on $\CN_4$ and likewise on its mirror image $\overline{\CN_4}$. At the boundary momentum $a_{\rm vac}=-\epsilon_+/2$, and restricting to the boundary holonomy of the vacuum, we  set  $\hat\lambda=\lambda -Q^{-1}\CK$  and write:
\be\label{intro m lambda}
    \mathfrak m=\tfrac12\big(\CK-Q\lambda\big)~,\qquad \lambda=\sum_j\lambda_jD_j\in H_2(\CN_4,\Z)~.
\ee
For $\lambda_j\geq0$, the local Coulomb parameters stay at degenerate values of the Virasoro modules: the patch $\C^2_{(i)}$ carries the ${\rm Vir}_{b_i}$ Kac label $\langle1+\lambda_{i-1},1+\lambda_i\rangle$, with $\lambda_0=\lambda_{k+1}=0$. In other words, a sphere $D_j$ wrapped $\lambda_j$ times creates a pair of degenerate fields, one at each of its two fixed points. The sector is unchanged precisely when $\lambda\in2\Z^k$. For non-negative even labels the fields are currents of the proposed minimal algebra. More generally
\begin{equation}
    w_2(\rho)-w_2(\rho_{\rm vac})=Q\lambda\pmod 2~.
\end{equation}
A non-zero class of $\lambda$ in $\ker(Q\bmod 2)$ changes the sector while preserving both $w_2$ and the root holonomy.

\medskip
\noindent
Once these geometric structures are properly laid out, we are ready to tackle the two-step approach above, constructing VOA$[\CN_4]$ and CFT$[\CM_4]$. The rest of the paper goes as follows:

\begin{enumerate}
\item \emph{The chiral algebra} (subsections~\ref{subsec:VOA def} and~\ref{subsec:VOA fusion}). We argue that ${\rm VOA}[\CN_4]$ is the extension of the product of the Virasoro algebras of the fixed points by fields with even $\lambda$,
\be\label{intro VOA}
    {\rm VOA}[\CN_4]=\bigoplus_{\lambda\in2\Z^k_{\geq0}}\CX_\lambda~,\qquad
    \CX_\lambda=\bigotimes_{i=1}^{k+1}\CL^{(b_i)}_{\langle1+\lambda_{i-1},\,1+\lambda_i\rangle}~,\qquad \lambda_0=\lambda_{k+1}=0~,
\ee
where $\CL_{\langle n,n'\rangle}$ are the irreducible degenerate Virasoro modules. The conformal weight of $\CX_\lambda$ is $-\frac14Q(\lambda,\lambda)+\frac12\CK\cdot\lambda$, an integer for even $\lambda$, independently of $b$. The central charge is given by~\eqref{cN4 intro}, where
\be
 c_{\CN_3}(b)= c_{L(p,q)_b}=\frac6p\big(b^2+b^{-2}\big)-72\,s(q,p)~,
\ee
and $s(q,p)$ is the Dedekind sum. We obtain~\eqref{intro VOA} in two complementary ways, from either side of the AGT correspondence. 
At the level of conformal blocks, the extension appears as the flux sum of the 4d $\CN=2$ localisation formula~\cite{Nakajima:2003pg, Bonelli:2011jx, Bonelli:2011kv, Belavin:2011pp, Bonelli:2012ny}. On the chiral algebra side, it is obtained by fusing the chiral interfaces of the Kirby decomposition, in the spirit of~\cite{Feigin:2018bkf}. The generic VOA$[\CN_4]$ modules $\CM_{a,\rho}$ collect all the fluxes in a fixed sector, and their characters take a simple form. We set $\q=e^{2\pi i\tau}$ and also write $\chi_{a,\rho}(\q)$ and $\eta(\q)$ for $\chi_{a,\rho}(\tau)$ and $\eta(\tau)$ when using the series variable. We find
\be\label{intro character}
    \chi_{a,\rho}(\tau)=\frac{\q^{\sigma^2/p}}{\eta(\tau)^{k+1}}\sum_{\hat\lambda\in\rho}\q^{-\frac14Q(\hat\lambda,\hat\lambda)}~,
\ee
the character of a non-compact boson times that of the lattice VOA of 
\be
\Gamma\equiv (H_2(\CN_4,\Z),-2Q)~,
\ee
 in the coset $\rho\in\Gamma^*/\Gamma$. The chiral algebra is not free, however --- its correlation functions are those of the $k+1$ Virasoro algebras at different central charges. Neither physics derivation of~\eqref{intro VOA} is a proof that this defines a fully consistent chiral algebra, however. That this is indeed the case will be stated as our `Conjecture~\ref{VOA:conj}'.

\item \emph{The gluing measure $\mu_{\CN_3}$ and unitarity} (section~\ref{subsec:measure} and appendices~\ref{app.oneloop} and~\ref{app.unitarity}). The measure in the gluing along $\CN_3$ is the one-loop determinant of the 3d $\CN=2$ vector multiplet on $L(p,q)_b$. For $\CN_4=D(\CO(-p))$, for instance,
\be\label{intro measure}
    \mu_{L(p,1)_b}(a,\rho)=(-1)^{2\mathfrak m}\,4\sinh\Big[\frac\pi p\big(2b\sigma+2i\mathfrak m\big)\Big]\sinh\Big[\frac\pi p\Big(\frac{2\sigma}b+2i\mathfrak m\Big)\Big]~,
\ee
which reduces to~\eqref{gluing measure S3b intro} for $p=1$ and $\mathfrak m=0$. It is proportional to the vacuum row of the modular ${\mathsf S}$-matrix of ${\rm VOA}[\CN_4]$, exactly like for the Virasoro TQFT itself~\cite{Zamolodchikov:2001ah, Collier:2018exn, Collier:2023fwi}:
\be\label{intro cardy}
    \chi_{{\rm VOA}[\CN_4]}\big(-\tfrac1\tau\big)=\sum_{\rho}\int_\R d\sigma\;\frac{\mu_{\CN_3}(a,\rho)}{\sqrt2\,p\,2^{k/2}}\;\chi_{a,\rho}(\tau)~.
\ee
All $2^kp$ flux sectors appear in the dual channel of the vacuum character, each with its measure, so that the $SO(3)$ sectors cannot be dropped, in general. Unlike the Liouville measure,  $\mu_{\CN_3}$ is not positive in general. It depends on the 't~Hooft flux through its sign, and it can be complex for non-trivial root holonomy. In fact, ${\rm Re}\,\mu_{\CN_3}$ is non-negative in all flux sectors if and only if $\CK=0$. We conjecture that ${\rm CFT}[\CM_4]$ is unitary in those cases, and in those cases only:
\be\label{intro unitarity}
    {\rm CFT}[\CM_4]\ \ \text{unitary}\qquad\Longleftrightarrow\qquad \CK=0\ \ \text{on}\ \CN_4~,
\ee
that is, for $\CN_4$ an $A_{p-1}$ chain of $(-2)$-spheres with boundary $L(p,p-1)_b$, for real $b$. The forward implication follows from the positivity of the gluing measure, by a standard physical argument (appendix~\ref{app.unitarity}). The converse is clear for $p=1,2$ and open for $p\geq3$.%
\footnote{The conjecture~\eqref{intro unitarity} has a natural, if heuristic, physical interpretation. The condition $\CK=0$ means that $\CN_4$ is hyperk\"ahler, so that the six-dimensional theory can be placed on $\CN_4\times\CC$ without a topological twist along $\CN_4$, and similarly on $\overline{\CN_4}$ with the opposite orientation. The closed four-manifold $\CM_4$ is not itself hyperk\"ahler, but each half is, and one may expect the unitarity of the 6d theory to be inherited by ${\rm CFT}[\CM_4]$. For $\CK\neq0$ a twist is necessary, and twisted compactifications are not unitary in general.}

\item \emph{The CFT and the generalised AGT correspondence} (section~\ref{sec.4} and appendix~\ref{TP:sec}). Gluing $\CN_4$ to its mirror image defines ${\rm CFT}[\CM_4]$, a diagonal theory whose spectrum is the continuum of real momenta $\sigma$ in all the flux sectors. A primary field $V_\alpha$ is labelled by $\alpha=(a;\mathfrak m,\mathfrak m')$, with fluxes $\mathfrak m$ on $\CN_4$ and $\mathfrak m'$ on $\overline{\CN_4}$ in the same sector. Its three-point functions are the one-loop determinants of the trifundamental half-hypermultiplet $T[\CC_{0,3}]$ on $\CM_4$, which are products of generalised $\Upsilon$-functions, one for each class of modes on the orbifold $\C^2/\Z_p$. For a single gauge group, generalising~\eqref{S4 gluing intro}, we find
\be\label{intro gluing}
\mathcal{Z}_{\CM_4}\big[T[\CC]\big]
    =\frac12\sum_{\rho}\int_\R d\sigma\;\mu_{\CN_3}(a,\rho)\;\Psi_{\CN_4}(a,\rho;\q)\;\widetilde\Psi_{\CN_4}(a,\rho;\b\q)~,
\ee
with $\widetilde\Psi_{\CN_4}$ the wavefunction of the mirror half, which is not the complex conjugate of $\Psi_{\CN_4}$ (see~\eqref{CFT:bra}),
and the generalised AGT relations:
\be\label{intro AGT}
    \Big\langle\prod_{i=1}^nV_{\alpha_i}\Big\rangle^{{\rm CFT}[\CM_4]}_{\CC}=\mathcal{Z}_{\CM_4}\big[T[\CC]\big]~.
\ee
Here $\Psi_{\CN_4}(a,\rho;\q)=\sum_{\mathfrak m\in\rho}\prod_i\mathcal Z^{\rm D}_{\C^2}\big(a^{(i)}(a,\mathfrak m);\boldsymbol{\epsilon}^{(i)};\q\big)$ is the normalised conformal block of ${\rm VOA}[\CN_4]$, which takes the form of a sum over the fluxes in the sector $\rho$ of products of local Dirichlet factors at the fixed points, with local Coulomb parameters $a^{(i)}$ shifted by the fluxes. The external labels $\alpha_i$ are the masses and flavour fluxes of $T[\CC]$. We give evidence that this defines a consistent CFT, which is our main conjecture (Conjecture~\ref{CFT:conj CFT}).
Numerically, one can check in many examples that the four-point functions are crossing symmetric and that the torus one-point functions are modular covariant.%
\footnote{With the help of Claude Opus and ChatGPT Astra, we checked crossing symmetry and modular covariance --- that is, $S$-duality of the 4d $\CN=2$ partition functions --- numerically, for more than a dozen doubles with boundaries $L(p,q)$ up to $L(8,3)$, to high accuracy, as well as the channel-covariance of many amplitudes at higher points and higher genus.}  
Analytically, crossing with degenerate fields determines the three-point functions as in Teschner's argument for Liouville theory~\cite{Teschner:1995yf}, up to one constant for each triple of 't~Hooft sectors, which further crossing constraints restrict strongly.

\item \emph{Line and surface operators} (subsection~\ref{CFT:subsec lines} and appendix~\ref{TP:subsec modular}). The degenerate modules of ${\rm VOA}[\CN_4]$ are labelled by a Kac table $(r,s)$ for $L(p,q)_b$ and a class $\ell\in H_2(\CN_4,\Z_2)$. As expected from 6d~\cite{Alday:2009fs, Drukker:2009id, Drukker:2010jp}, their Verlinde lines are the half-BPS Wilson loops~\cite{Kapustin:2009kz, Imamura:2012rq} on the two exceptional circles $\gamma_1,\gamma_2$ of $L(p,q)_b$, so that $\mathsf S$-matrix elements compute half-BPS Wilson loop expectation values, 
\be\label{intro lines}
    \frac{\mathsf S_{(r,s;\ell),(a,\rho)}}{\mathsf S_{\mathbf 1,(a,\rho)}}
    =(-1)^{\ell\cdot w_2(\rho)}\,\big\langle W_{\frac{r-1}2}(\gamma_1)\,W_{\frac{s-1}2}(\gamma_2)\big\rangle_{(a,\rho)}~,
\ee
generalising the case $p=1$ on $S^4_b$. The degenerate fields of ${\rm CFT}[\CM_4]$ are surface operators of $T[\CC]$ on the invariant spheres of $\CM_4$ that cross the cut, while surface operators on the compact spheres of $\CN_4$ give us the chiral currents $\CX_\lambda$.

\item \emph{Examples} (section~\ref{sec.5}).  While our formalism is more general, we will discuss more explicitly the case when $\CM_4$ is a Hirzebruch surface $\mathbb F_p$, the double of $\CN_4=D(\CO(-p))$. This gives the simplest set of examples beyond the original AGT correspondence since we have a single compact sphere in $\CN_4$. Here the flux sectors are $\mathfrak m\in\frac12\Z$ mod $p$, and the central charge is
\be\label{intro Fp}
    c\big[\mathbb F_p\big]=2+\frac6p\Big[(b+b^{-1})^2-(p-2)^2\Big]~.
\ee
For $p=1$ and $p=2$, we connect to known results with the non-trivial identifications:%
\footnote{More precisely, section~\ref{sec.5} yields a bosonic version of CFT$[{\mathbb F}_p]$, which for $p=2$ gives a bosonic GSO projection of super-Liouville; the general case and a fuller explanation of~\eqref{F1 F2 CFT intro} are discussed in section~\ref{subsec:F2-global}.}
\bea\label{F1 F2 CFT intro}
&    {\rm CFT}[\mathbb F_1]=\text{Liouville}\otimes\text{Urod CFT}~,\\
  &  {\rm CFT}[\mathbb F_2]=\text{$\CN=1$ super-Liouville}\otimes\text{free Majorana fermion}~.
\eea
The first factor of ${\rm CFT}[\mathbb F_1]$ is Liouville theory, and the second is a rational theory of modules of the Urod algebra~\cite{Bershtein:2013oka}. Indeed, our construction gives the CFT completion of a known VOA construction: since $D(\CO(-1))$ is the blow-up of $\C^2$ at a point, ${\rm VOA}[D(\CO(-1))]$ is the chiral-algebra version of the Nakajima--Yoshioka blow-up formula~\cite{Nakajima:2003pg, Bershtein:2013oka, Bonelli:2012ny}:
\be
{\rm VOA}[D(\CO(-1))] = \text{Virasoro}\otimes \text{Urod algebra}~.
\ee
For $\mathbb F_2$, on the other hand, the conformal blocks, the structure constants and the measure all match those of super-Liouville~\cite{Belavin:2011pp, Bonelli:2011jx, Bonelli:2011kv, Ito:2011mw} times a free-fermion sector. 
For $p\geq3$, ${\rm CFT}[\mathbb F_p]$ gives, as far as we know, a new infinite class of irrational CFTs. Section~\ref{sec.5} can be read largely independently, with pointers back to the general formulas of sections~\ref{sec:VOA corner} and~\ref{sec.4}, so that the hurried reader may use it as a first point of entry into our formalism.

\item \emph{Global structures and the VOA as a corner theory} (section~\ref{sec.global}). The 6d theory is a relative theory, living at the boundary of a 7d abelian Chern--Simons theory ${\rm CS}_7$~\cite{Witten:1998wy}, and this is reflected at every step of our construction. We denote by ${\rm CS}[X]$ the reduction of ${\rm CS}_7$ on a manifold $X$, and we write the relative field theories in bold. Only homology with $\Z_2$ coefficients enters these reductions. Reducing on the cut $\CN_3$ gives a 4d $\Z_2$ gauge theory ${\rm CS}[\CN_3]$, which is invertible for $p$ odd. The 3d theory obtained from the 6d theory on $\CN_3$ is then really a relative field theory $\mathbf{TQFT}[\CN_3]$ at the boundary of ${\rm CS}[\CN_3]$. Reducing on the filling $\CN_4$ gives us a second 3d theory, ${\rm CS}[\CN_4]$, at the same boundary of ${\rm CS}[\CN_3]$. Its genuine lines are the 't~Hooft fluxes through the interior spheres, $\ell\in H_2(\CN_4,\Z_2)\cong\Z_2^k$, with the spins
\be\label{intro Tbulk}
    h(\ell)=-\tfrac14\,Q(\lambda,\lambda)\ \ {\rm mod}\ 1~,\qquad \ell=\lambda\ {\rm mod}\ 2~,
\ee
of the flux terms in~\eqref{intro character}~\cite{Gukov:2025dol}. The chiral algebra  on $\CC$ therefore lives at a {\it corner}, where two 3d topological field theories meet --- $\mathbf{TQFT}[\CN_3]$, which extends along $\CC$ and the direction transverse to the cut in $\CM_4$, and ${\rm CS}[\CN_4]$, which extends along $\CC$ and the seventh direction. A module $\CM_{a,\rho}$ sits at the end of a line $(a,r(\rho))$ of the former, which carries the boundary holonomy, and of a line of the latter, which carries the 7d part of the flux sector $\rho$. A given line of $\mathbf{TQFT}[\CN_3]$ thus ends on $2^k$ modules, which differ by the lines $\ell$ of ${\rm CS}[\CN_4]$ that are invisible from the boundary. 
In practice, this means two things. Every module carries an additional label $\ell$, which the boundary condition on $\CN_3$ alone does not see, and some fields of integer spin are not genuine local operators of the corner --- for instance, the fields $\CX_\lambda$ of~\eqref{intro VOA} with $\lambda$ odd sit at the end of the line $\ell=\lambda$ mod $2$. The currents of the minimal algebra~\eqref{intro VOA}, with $\lambda$ even, end on the trivial line and form an honest chiral algebra. We denote by $\mathbf{VOA}[\CN_4]$ the relative chiral algebra that includes all the fields $\CX_\lambda$, with $\lambda\in\Z^k_{\geq0}$. It is not a chiral algebra in the usual sense, since its fields are not all mutually local, and choosing which of the $\CX_\lambda$ with $\lambda$ odd to keep as chiral currents is a choice of global structure at the corner.%
\footnote{This notion of corner VOA is different from the `vertex algebras at the corner' of Gaiotto and Rap\v{c}\'ak~\cite{Gaiotto:2017euk}, which live at junctions of supersymmetric interfaces. Here, one of the two 3d theories, ${\rm CS}[\CN_4]$, is a finite abelian TQFT that only carries 't~Hooft-flux data. The corner then affects the global structure of the chiral algebra, but not its local operator content.}
Adding some of them to the chiral algebra gives further extensions ${\rm VOA}[\CN_4,\mathsf L]$, labelled by isotropic subgroups $\mathsf L\subset H_2(\CN_4,\Z_2)$, and the minimal algebra~\eqref{intro VOA} is ${\rm VOA}[\CN_4]\equiv{\rm VOA}[\CN_4,0]$. The abelian Chern--Simons theory $U(1)^k_{-2Q}$, whose anyons are all the $2^kp$ flux sectors, combines ${\rm CS}[\CN_4]$ with the boundary holonomy of $\mathbf{TQFT}[\CN_3]$, and it is not itself a reduction of ${\rm CS}_7$. We describe this Chern--Simons slab in subsection~\ref{subsec:CS slab} and the corners in subsections~\ref{subsec:slab-corner} and~\ref{subsec:corner-global} (see also figures~\ref{fig:CS slab} and~\ref{fig:slab corner}).

When we glue $\CN_4$ to its mirror image, the two corners are joined by ${\rm TQFT}[\CN_3]$ as in figure~\ref{fig:intro slab}(b). Collapsing the slab, the two copies of ${\rm CS}[\CN_4]$ and the 4d theory ${\rm CS}[\CN_3]$ between them merge into the 3d theory ${\rm CS}[\CM_4]$ of the closed four-manifold, whose anyons are the 't~Hooft fluxes $w\in H^2(\CM_4,\Z_2)$, with braiding $(-1)^{w\cdot w'}$. The two-dimensional theory $\mathbf{CFT}[\CM_4]$ sits at a boundary of ${\rm CS}[\CM_4]$, and it is a relative theory --- it has a partition vector $Z^{(w)}$ rather than a partition function, which transforms on the torus as~\cite{Vafa:1994tf}:
\be\label{intro VW}
    Z^{(w)}\big(-\tfrac1\tau\big)=2^{-k}\sum_{w'}(-1)^{w\cdot w'}Z^{(w')}(\tau)~,\qquad Z^{(w)}(\tau+1)=e^{-\frac{i\pi}2w\cdot w}\,Z^{(w)}(\tau)~.
\ee
An absolute theory is obtained by the sandwich construction of the symmetry TFT (SymTFT) framework~\cite{Gaiotto:2020iye, Apruzzi:2021nmk, Freed:2022qnc}, with ${\rm CS}[\CM_4]$ as the SymTFT. We place ${\rm CS}[\CM_4]$ on an interval, with $\mathbf{CFT}[\CM_4]$ at one end and a topological boundary condition at the other, and collapse the interval. A topological boundary condition is specified by a Lagrangian subgroup $\mathbb L\subset H^2(\CM_4,\Z_2)$ indexing the anyons that can end on the boundary. Only these can stretch across the interval, so that
\be\label{intro absolute}
    Z_{{\rm CFT}[\CM_4,\mathbb L]}=\sum_{w\in\mathbb L}Z^{(w)}~.
\ee
This is modular invariant if $w\cdot w\in4\Z$ for all $w\in\mathbb L$, and otherwise it is only invariant under $\tau\to\tau+2$, defining a spin CFT. The diagonal theory ${\rm CFT}[\CM_4]\equiv{\rm CFT}[\CM_4,\mathbb L_0]$ discussed above is one such choice, with $\mathbb L_0$ the 't~Hooft fluxes on the two halves and no anyon crossing the $\CN_3$ cut. It exists for every $\CN_4$. Other choices can be built from the extended corners ${\rm VOA}[\CN_4,\mathsf L]$, and both constructions are summarised by the commuting square of figure~\ref{fig:slab collapses}. For $\mathbb F_2$, there are three choices of $\mathbb L$. One of them gives super-Liouville theory times a free fermion as a spin CFT, with its Neveu--Schwarz and Ramond sectors, and the other two, including the diagonal theory, are its two bosonisations.\footnote{In worldsheet language, the two bosonisations are the two GSO projections of $\CN=1$ super-Liouville theory times a free Majorana fermion. Both keep fields of integer spin only, in the NS and R sectors, and they differ by the fermion parity kept in the Ramond sector. The diagonal theory ${\rm CFT}[\mathbb F_2]$ is one of them. See subsection~\protect\ref{subsec:F2-global}.} 
On the four-dimensional side, these absolute theories are related to the global forms of $T[\CC]$, and the $S$-duality of $T[\CC]$ acts on them together with the mapping class group of $\CC$. In particular, for genus $g\geq1$, the partition function of the $SU(2)$ quiver gauge theory on $\CM_4$ would be one component of a partition vector on the 2d CFT side, rather than the correlator of an absolute two-dimensional theory.
\end{enumerate}

\begin{figure}[t]
\centering
\resizebox{\linewidth}{!}{%
\begin{tikzpicture}[
    font=\footnotesize,
    every node/.style={align=center},
    box/.style={draw=#1!75!black, fill=#1!9, rounded corners=2pt, line width=0.6pt,
                text width=4.75cm, minimum height=1.25cm, inner sep=3pt},
    core/.style={line width=1.4pt},
    dep/.style={->, >=stealth, line width=0.7pt, black!65},
    sq/.style={<->, >=stealth, line width=0.9pt, fpB!80!black},
    lab/.style={font=\scriptsize\itshape, black!70, fill=white, inner sep=1pt},
]
\def\xL{0}\def\xM{5.5}\def\xR{11}
\def\dy{2.05}

\node[box=black, text width=15.75cm, minimum height=0.9cm] (S2) at (\xM,0)
  {\textbf{\S\ref{sec.2}\; Framework.} The 6d theory on $\CM_4\times\CC$ and its reductions;
   supersymmetric Kirby calculus of Pestunised four-manifolds; the functorial AGT correspondence~\eqref{functor intro} (conjectural)};

\node[box=fpA, core] (N4) at (\xL,-1*\dy)
  {\textbf{\S\ref{subsec:N4 geometry}--\ref{subsec:wavefunction}\; The cap $\CN_4$}\\
   chains of spheres, fluxes and flux sectors $\rho$~\eqref{sectors}};
\node[box=fpA] (mu) at (\xM,-1*\dy)
  {\textbf{\S\ref{subsec:measure}\; Gluing measure}\\
   3d vector multiplet on $L(p,q)_b$~\eqref{gluing N3}; positivity (app.~\ref{app.unitarity})};
\node[box=fpB] (CS) at (\xR,-1*\dy)
  {\textbf{\S\ref{subsec:CS slab}--\ref{subsec:slab-corner}\; Slab and corners}\\
   ${\rm CS}[\CN_3]$, ${\rm CS}[\CN_4]$, ${\rm CS}[\CM_4]$;\\ the relative theories ${\bf TQFT}[\CN_3]$, ${\bf VOA}[\CN_4]$};

\node[box=fpA, core] (VOA) at (\xL,-2*\dy)
  {\textbf{\S\ref{subsec:VOA def}--\ref{subsec:VOA fusion}\; ${\rm VOA}[\CN_4]$}\\
   extension of $\bigotimes_i{\rm Vir}_{b_i}$~\eqref{VOA min}; modules and characters~\eqref{Mas}};
\node[box=fpB] (corner) at (\xR,-2*\dy)
  {\textbf{\S\ref{subsec:corner-global}\; Collapsing the corner}\\
   ${\rm VOA}[\CN_4,\mathsf L]$ at the boundary of ${\rm TQFT}[\CN_3]_\Lambda$};

\node[box=fpC, core] (slab) at (\xL,-3*\dy)
  {\textbf{\S\ref{CFT:subsec double}--\ref{CFT:subsec gluing}\; The double $\CM_4$}\\
   gluing fluxes; the localisation formula as a CFT slab~\eqref{CFT:slab}};
\node[box=fpB] (pv) at (\xR,-3*\dy)
  {\textbf{\S\ref{CFT:subsec global}\; Collapsing the slab}\\
   partition vector $Z^{(w)}$; absolute ${\rm CFT}[\CM_4,\mathbb L]$~\eqref{CFT:L}, \eqref{CFT:spectrum L}};

\node[box=fpC, core] (data) at (\xL,-4*\dy)
  {\textbf{\S\ref{CFT:subsec data}\; Spectrum and structure constants}\\
   \eqref{CFT:spectrum}, \eqref{CFT:C3}; modular data~\eqref{CFT:S vac} (apps.~\ref{app.oneloop}, \ref{TP:sec})};
\node[box=fpC] (lines) at (\xM,-4*\dy)
  {\textbf{\S\ref{CFT:subsec lines}\; Line operators}\\
   Verlinde lines $=$ Wilson loops on $L(p,q)_b$~\eqref{CFT:verlinde}, \eqref{CFT:WT}};

\node[box=fpC, core] (AGT) at (\xL,-5*\dy)
  {\textbf{\S\ref{CFT:subsec AGT}\; Generalised AGT}\\
   correlators of ${\rm CFT}[\CM_4]$ $=$ $T[\CC]$ on $\CM_4$~\eqref{CFT:AGT}};
\node[box=fpC] (cross) at (\xM,-5*\dy)
  {\textbf{\S\ref{CFT:subsec crossing}\; Crossing and modular covariance}\\
   conjecture~\ref{CFT:conj CFT}; numerical tests (app.~\ref{app.numerics})};
\node[box=fpB] (forms) at (\xR,-5*\dy)
  {\textbf{\S\ref{CFT:subsec forms}\; Global forms of $T[\CC]$}\\
   ${\rm CFT}[\CM_4,\mathbb L]$ $=$ $T[\CC]_{\mathbb L}$~\eqref{CFT:AGT L}; $SU(2)$, $SO(3)_n$ and $S$-duality};

\node[box=fpD, core, text width=10.25cm] (ex) at ({(\xL+\xM)/2},-6*\dy)
  {\textbf{\S\ref{sec.5}\; Examples.} $S^4$: Liouville theory\,;\; $\mathbb F_1$: Liouville $\otimes$ Urod~\eqref{eq.F1.VOA}\,;\\
   $\mathbb F_2$: super-Liouville $\otimes$ Majorana fermion\,;\; $\mathbb F_{p\geq3}$~\eqref{eq.Fp.centralcharge}};
\node[box=fpB] (glex) at (\xR,-6*\dy)
  {\textbf{\S\ref{subsec:corner-examples}\; Examples}\\
   blow-ups of $\C^2$, Hirzebruch surfaces; spin structures and GSO for $\mathbb F_2$};

\draw[dep] (S2.south -| N4.north) -- (N4.north);
\draw[dep] (S2.south -| mu.north) -- (mu.north);
\draw[dep] (S2.south -| CS.north) -- (CS.north);
\draw[dep] (N4) -- (mu);
\draw[dep] (N4) -- (VOA);
\draw[dep] (VOA) -- (slab);
\draw[dep] (mu.south) -- (slab.north east);
\draw[dep] (slab) -- (data);
\draw[dep] (data) -- (AGT);
\draw[dep] (data) -- (lines);
\draw[dep] (AGT) -- (cross);
\draw[dep] (AGT) -- (ex.north -| AGT.south);
\draw[dep] (CS) -- (corner);
\draw[dep] (VOA) -- (corner);
\draw[sq] (corner) -- node[lab, right=2pt]{commuting square} (pv);
\draw[dep] (slab) -- node[lab, above]{collapsing the slab} (pv);
\draw[dep] (pv) -- (forms);
\draw[dep] (cross) -- (forms);
\draw[dep] (pv.east) -- ++(0.3,0) |- (glex.east);
\draw[dep] (ex) -- (glex);
\end{tikzpicture}}
\caption{\label{fig:intro map} A map of the paper, with the main results and the corresponding equations. Arrows indicate logical dependencies. The thick boxes are the main line of the construction, from the cap $\CN_4$ to ${\rm CFT}[\CM_4]$ and its examples, which can be read without section~\ref{sec.2}. Section~\ref{sec.global}, on the right, discusses the global structures. It builds on the flux sectors of section~\ref{sec:VOA corner} and on the slab of section~\ref{sec.4}, and it can be read after them.}
\end{figure}
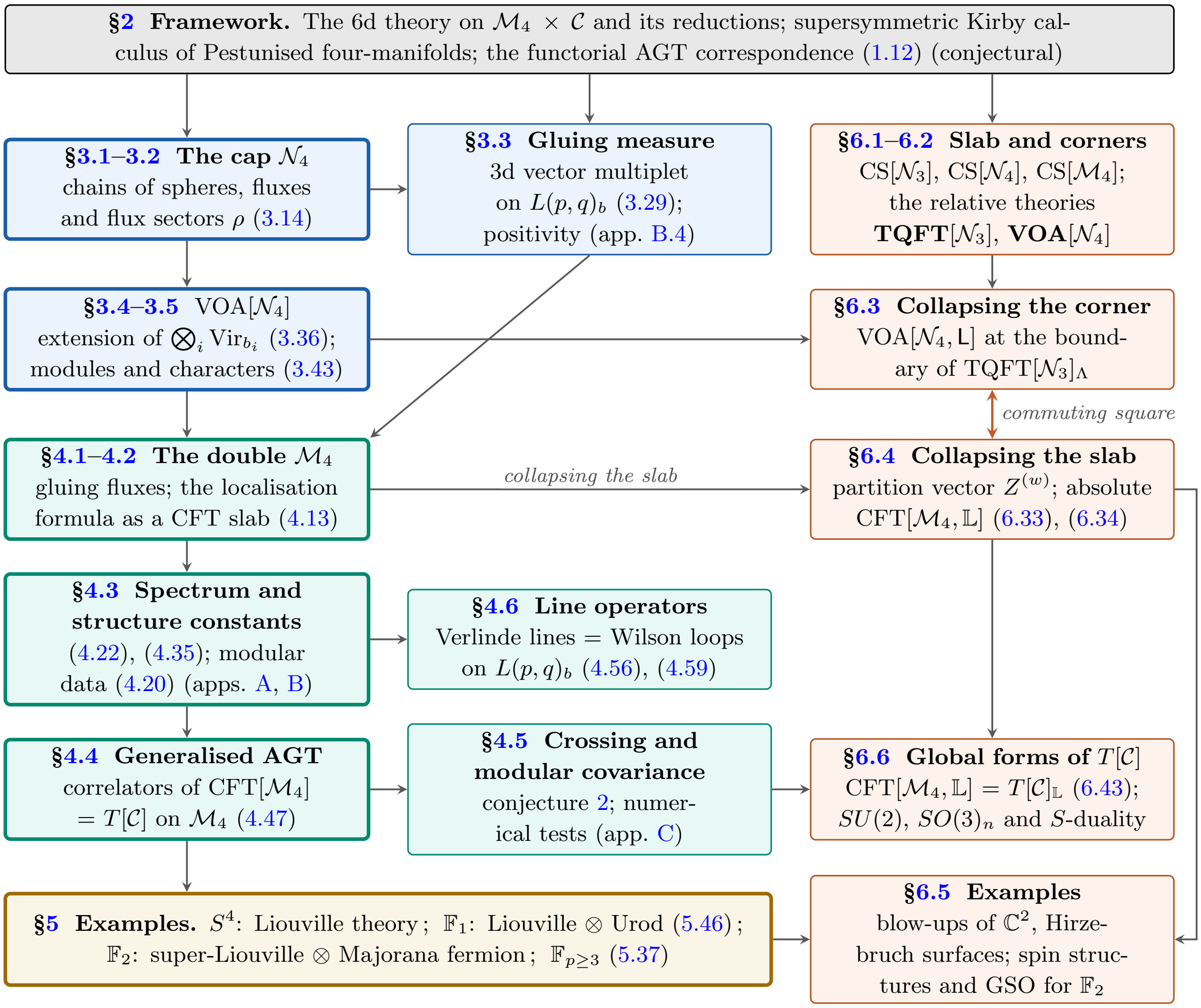

\noindent
We further discuss connections to earlier works and collect some open questions in subsection~\ref{sec:outlook} below. Appendix~\ref{app.special} collects our conventions and the one-loop determinants on $\CN_4$ and $\CM_4$, including the signs and the cocycle factors of the trinion (appendix~\ref{app:subsec signs}). Appendix~\ref{TP:sec} discusses how the three-point functions are determined, the degenerate characters and the modular data, and the positivity properties of the gluing measure (appendix~\ref{app.unitarity}). Appendix~\ref{app.numerics} is a tutorial for the Mathematica and Python codes that we release with this paper, which evaluate the correlators of ${\rm CFT}[\CM_4,\mathbb L]$ on any pants decomposition. 
Figure~\ref{fig:intro map} provides a reading map of the whole paper, with the main results, the corresponding equations, and the dependencies between the sections. 

\subsection{Relation to previous work and outlook}\label{sec:outlook}

The AGT correspondence has led to a huge literature across several distinct subfields. The work for this paper started with the simple question of whether the `Pestunised' 4d $\CN=2$ supersymmetric four-manifolds~\cite{Festuccia:2018rew} could have a 2d CFT interpretation similarly to how the Pestun four-sphere underlies AGT~\cite{Alday:2009aq}. Many of the ingredients for our final answers are scattered in the literature, and this long paper is our best attempt at putting them together in a single coherent framework. 

\medskip
\noindent
In an attempt to give full credit to the papers that inspired us most, we emphasise them and their relationship to our construction in the following. We then end this long introduction --- itself an accurate mirror of the full paper, at least in its very length --- with some open questions and directions for future work.

\medskip\noindent
{\bf Relation to previous work.} Exact results for 4d $\CN=2$ gauge theories on compact four-manifolds with a torus action go back to Nekrasov's proposal for the equivariant Donaldson--Witten partition function on toric four-manifolds~\cite{Nekrasov:2003vi}. These partition functions on compact toric surfaces were studied in detail in~\cite{Bawane:2014uka,Bershtein:2015xfa, Bershtein:2016mxz, Bonelli:2020xps}, where they were also expressed in terms of Virasoro conformal blocks associated to $T^2$-action fixed points~\cite{Bershtein:2016mxz}. Pestun's partition function on $S^4$~\cite{Pestun:2007rz, Hama:2012bg} does not fit into this framework, since it receives contributions from instantons at one pole and from anti-instantons at the other. Festuccia, Qiu, Winding and Zabzine showed that both are special cases of a larger class of supersymmetric backgrounds, in which the twist is `flipped' at some of the fixed points~\cite{Festuccia:2016gul, Festuccia:2018rew, Festuccia:2019akm} --- the Pestunised four-manifolds $\CM_4$ we study in the present paper. The corresponding localisation formulas for partition functions $Z_{\CM_4}$ were extended to theories with matter and studied further in~\cite{Festuccia:2020yff, Mauch:2021wrl, Lundin:2021zeb, Lundin:2023tzw}, and the action of $S$-duality on such backgrounds was discussed in~\cite{Festuccia:2020xtv} in the abelian case. The formulas for $Z_{\CM_4}$ in those papers generalise Nekrasov's original proposal. They remain conjectural to a large extent, since they rely on abelianisation and on a prescription for the flux sums and the integration contour. Our new results should be understood as strong new evidence for the correctness of these 4d prescriptions --- our Conjecture~\ref{CFT:conj CFT} implies that the 4d proposals for $Z_{\CM_4}$ are indeed $S$-duality covariant.

Locally, each $T^2$-action fixed point carries its own copy of the original AGT correspondence~\cite{Alday:2009aq, Alba:2010qc}, and the question becomes how the local Virasoro algebras are coupled together due to gauge fluxes on the invariant spheres. For the blow-up of $\C^2$ at a point, the blow-up formula of Nakajima and Yoshioka~\cite{Nakajima:2003pg, Nakajima:2005fg} was given a representation-theoretic interpretation by Bershtein, Feigin and Litvinov, as the embedding of ${\rm Vir}\otimes\CU$, with $\CU$ the Urod algebra, into the product of two Virasoro algebras~\cite{Bershtein:2013oka}, and the Urod algebras were later generalised to all $W$-algebras of simply-laced type by Arakawa, Creutzig and Feigin~\cite{ArakawaCreutzigFeigin:2020}. For the resolution of the $A_1$ singularity, the Nekrasov partition functions were related to $\CN=1$ super-Virasoro conformal blocks~\cite{Bonelli:2011jx,Bonelli:2011kv, Belavin:2011pp, Ito:2011mw,Bonelli:2012ny}, in a realisation that goes back to Lashkevich's coset construction~\cite{Lashkevich:1993fz}, and instanton counting on $\C^2/\Z_p$ was related to coset and parafermionic Liouville theories~\cite{Nishioka:2011jk, Wyllard:2011mn, Alfimov:2011ju, Belavin:2011pp}. Bonelli, Maruyoshi, Tanzini and Yagi extended this to general cyclic quotient singularities, with central charges fixed by the 6d anomaly polynomial~\cite{Bonelli:2012ny, Alday:2009qq, Nishioka:2011jk}. 
On the compact surface $S^2\times S^2$, Bawane, Bonelli, Ronzani and Tanzini expressed the zero-flux contribution to the partition function of the equivariantly twisted $U(2)$ theory with $N_f=4$ in terms of Liouville gravity three-point functions and the square of a holomorphic four-point block~\cite{Bawane:2014uka}. On the chiral-algebra side, Feigin and Gukov proposed that the 6d theory on a closed four-manifold with the equivariant Donaldson--Witten twist gives a chiral algebra ${\rm VOA}[\CM_4]$, built from the Virasoro algebras at the fixed points~\cite{Feigin:2018bkf}, in the framework of~\cite{Gadde:2013sca, Dedushenko:2017tdw}; our proposal for VOA$[\CN_4]$ is a mild generalisation of their description of similar chiral algebras VOA$[\mathcal{M}_4]$ in cases where the four-manifold $\mathcal{M}_4=\CN_4$ has a boundary.  

The relation between Liouville theory and the quantisation of Teichm\"uller space, and hence the Virasoro TQFT, goes back to~\cite{Verlinde:1989ua, Teschner:2003em, teschner2007analog, Andersen2014}. It was recently given a complete formulation by Collier, Eberhardt and Zhang~\cite{Collier:2023fwi} (and earlier by Mikhaylov~\cite{Mikhaylov:2017ngi}, who explored its relationship with complex Chern--Simons), in which Liouville theory is the Virasoro TQFT on a slab, in analogy with the TQFT construction of rational CFTs~\cite{Witten:1988hf, Elitzur:1989nr, Moore:1989yh, Felder:1999mq, Fuchs:2002cm, Kong:2008ci}. In six-dimensional terms, the Virasoro TQFT is the 3d/3d image of the squashed three-sphere~\cite{Dimofte:2011ju, Terashima:2011qi, Yagi:2013fda, Lee:2013ida, Cordova:2013cea}, the lens space $L(p,1)_b$ gives complex Chern--Simons theory at level $p$~\cite{Dimofte:2014zga}, and Liouville theory itself arises from the 6d theory on $S^4_b$~\cite{Cordova:2016cmu}. On the four-dimensional side, the cutting and gluing of supersymmetric partition functions along three-manifolds was developed for the hemisphere in~\cite{Gava:2016oep} and put on a systematic footing by Dedushenko~\cite{Dedushenko:2018aox, Dedushenko:2018tgx}, whose Dirichlet polarisation we use throughout. In this formalism, a four-dimensional cobordism already acts as a linear map between the Hilbert spaces of its two boundaries, which is the starting point of our functorial picture. Gluing along a lens space also appeared in the AGT correspondence for unoriented and open four-manifolds~\cite{LeFloch:2017lbt, Bawane:2017gjf}, where the $\mathbb{RP}^4$ partition function is obtained by combining a lens-space and a hemisphere partition function~\cite{LeFloch:2017lbt}. There, $L(2,1)\cong\mathbb{RP}^3$ bounds a quotient of the hemisphere and the two-dimensional theory is Liouville theory on a quotient of $\CC$, whereas here $L(p,q)_b$ bounds a smooth filling $\CN_4$ with fluxes through its compact spheres, and the two-dimensional theory itself changes. The three-dimensional ingredients of our gluing measure, namely the partition functions and Wilson loops on lens spaces, are well established from 3d $\CN=2$ curved-space supersymmetry~\cite{Gang:2009wy, Benini:2011nc, Alday:2012au, Imamura:2012rq, Closset:2017zgf, Closset:2018ghr}. Finally, the idea that four-manifolds with boundary define boundary conditions for the theories associated with three-manifolds, glued along the boundary and transformed by Kirby moves, is central to the work of Pei, Gukov and collaborators~\cite{Gadde:2013sca, Dedushenko:2017tdw, Feigin:2018bkf}, where the roles of the three-manifold and of the Riemann surface are exchanged compared to ours. Most importantly, their recent work on global structures from 6d~\cite{Gukov:2020btk, Gukov:2025dol} underlies our discussion of relative and absolute field theories in section~\ref{sec.global}.

What is truly new in the present work, to the best of our knowledge, is the non-chiral theory ${\rm CFT}[\CM_4]$ itself, as the slab of 3d TQFT$[\CN_3]$ squeezed between ${\rm VOA}[\CN_4]$ and its mirror image, and the resulting AGT relations~\eqref{intro AGT}. In particular, we give a uniform construction for all negative-definite fillings of lens spaces. We determine the spectrum and the structure constants of ${\rm CFT}[\CM_4]$, we test crossing symmetry and modular covariance directly (albeit numerically), and we explain which combinations of four-dimensional partition functions are correlators of an absolute two-dimensional theory. In particular, ${\rm CFT}[\mathbb F_p]$ with $p\geq3$ is, as far as we know, a new infinite family of irrational non-unitary CFTs.

\medskip\noindent
{\bf Outlook.} We plan to address several natural extensions of this work in two companion papers. In part~II~\cite{Closset:2026partII}, we consider fillings that are not negative definite, starting with the cap $\CN_4=S^2\times D^2$ for $\CM_4=S^2\times S^2$. In that case the flux sums need not converge as $\q$-series, the gluing is not diagonal, and the resulting two-dimensional theory at $c=26$ is closely related to Liouville gravity. In part~III~\cite{Closset:2026partIII}, we study the $A_{p-1}$ chains of $(-2)$-spheres in detail, with boundary $L(p,p-1)_b$. These are the minimal resolutions of $\C^2/\Z_p$, and they are precisely the fillings for which we conjecture that ${\rm CFT}[\CM_4]$ is unitary. The case $p=2$ gives CFT$[\mathbb{F}_2]$ as considered in this paper. For general $p$, we expect our construction to give the CFT completion of the coset and parafermionic Liouville theories that were associated with instanton counting on $\C^2/\Z_p$ in~\cite{Nishioka:2011jk, Wyllard:2011mn, Alfimov:2011ju, Belavin:2011pp, Alfimov:2013cqa}.  

The most pressing open problem, within the present framework, is a proof of crossing symmetry and modular invariance, namely of our Conjecture~\ref{CFT:conj CFT}, together with a proof that ${\rm VOA}[\CN_4]$ is a well-defined vertex operator algebra (Conjecture~\ref{VOA:conj}). For Liouville theory, crossing symmetry follows from the properties of the Virasoro fusion kernel~\cite{Ponsot2001, Teschner:2001rv}, and it has since been proven rigorously by probabilistic methods~\cite{Guillarmou:2020wbo}. The analogous statements for ${\rm CFT}[\CM_4]$ require the fusion and modular kernels of ${\rm VOA}[\CN_4]$, which we only defined implicitly through~\eqref{CFT:F kernel}, and they would follow from an explicit construction of ${\rm TQFT}[L(p,q)_b]$, generalising the Virasoro TQFT~\cite{Collier:2023fwi} and complex Chern--Simons theory at level $p$~\cite{Dimofte:2014zga} with an appropriate choice of integration contour. The existence of ${\rm VOA}[\CN_4]$ should similarly follow from the theory of vertex algebra extensions~\cite{Huang:2014ixa, Creutzig:2019lyd, Creutzig:2020gkl}, as we sketch in this paper for a single invariant sphere.

The cutting-and-gluing methods of section~\ref{sec.2} should be put on a firmer footing by studying how 4d $\CN=2$ and 3d $\CN=2$ curved-space supersymmetry intertwine, starting with the first-principle background supergravity approach~\cite{Festuccia:2011ws, Dumitrescu:2012ha, Klare:2012gn, Closset:2012ru, Closset:2013vra, Klare:2013dka, Butter:2015tra}. This would be a crucial technical step towards a establishing the fully functorial AGT correspondence~\eqref{functor intro}, which we only use as a motivating ideology in this work. 
Finally, the doubled four-manifolds~\eqref{M4 split def} are only the simplest Pestunised backgrounds. For general signs, chiral and anti-chiral interfaces are interleaved as in figure~\ref{fig:functorial}(a), and the two-dimensional theory need not factorise into holomorphic and anti-holomorphic sectors. It would also be very interesting to consider Pestunised four-manifolds with only a circle action, which allow for cuts along more general Seifert manifolds~\cite{Closset:2018ghr}. Another obvious generalisation is to consider the 6d theories of type $A_{N-1}$, for which ${\rm CFT}[\CM_4]$ should be of Toda type~\cite{Wyllard:2009hg}.

\medskip
\noindent
{\bf Notation.} For the reader's convenience, we list here the notation used throughout the paper:

\medskip
{\small
\def\arraystretch{1.2}
\noindent\begin{longtable}{@{}p{0.26\textwidth}p{\dimexpr0.74\textwidth-2\tabcolsep\relax}@{}}
\hline
$\CM_4$, $\CN_4$, $\CN_3$ & closed Pestunised four-manifold; its holomorphic half; the cut $\CN_3=\partial\CN_4\cong L(p,q)_b$\\
$p_v^{(i)}$, $s^{(i)}=\pm$ & fixed points of the Killing vector $v$ and their signs; local quantities carry the superscript $(i)$\\
$D_j$, $n_j$, $Q$, $k$ & compact invariant spheres of $\CN_4$, their self-intersections, the intersection form $Q_{jl}=D_j\cdot D_l$ (negative definite), the number of spheres\\
$p$, $q$ & $\CN_3=L(p,q)$, with $p=|\det Q|$\\
$\CK$ & canonical class of $\CN_4$\\
$\boldsymbol\epsilon=(\epsilon_1,\epsilon_2)$ & equivariant parameters of $\CN_4$, defined by~\eqref{eps global N4}: the weights of the universal cover $S^3_b\subset \C^2$ of $\CN_3$; $\epsilon_+\equiv\epsilon_1+\epsilon_2$, $\hbar\equiv\sqrt{\epsilon_1\epsilon_2}$\\
$b$, $Q_b$, $b_i$ & $b^2=\epsilon_1/\epsilon_2$, the squashing of $\CN_3$; $Q_b=b+b^{-1}$; $b_i=\epsilon_1^{(i)}/\hbar_i$, $b_i^{-1}=\epsilon_2^{(i)}/\hbar_i$, with $\epsilon_+^{(i)}=\epsilon_1^{(i)}+\epsilon_2^{(i)}$\\
$a$, $\sigma$, $P_j$, $P$ & $a=i\hbar\sigma$ on an internal leg, $a_j=i\hbar P_j$ on an external leg, with $P$ for the torus insertion\\
$\sigma^{(i)}$, $P_j^{(i)}$ & unshifted local internal momentum $\hbar\sigma/\hbar_i$ and external momentum $a^{(i)}(a_j,\mathfrak m_j)/(i\hbar_i)$, including its flavour flux\\
$\hbar_i$, $\sigma^{(i)}_{\mathfrak m}$ & $\hbar_i^2=\epsilon_1^{(i)}\epsilon_2^{(i)}$ and $\sigma^{(i)}_{\mathfrak m}=a^{(i)}(a,\mathfrak m)/(i\hbar_i)$, the momentum of the local Virasoro module\\
$m_f$, $m$ & hypermultiplet masses (fundamental, adjoint)\\
$\q$, $q_e$, $\mathsf q$ & instanton counting parameter (a modulus of $\CC$), plumbing parameter of a tube $e$ and elliptic nome in appendix~\ref{app.numerics}\\
$\mathcal Z_{\C^2}$, $\mathcal Z^{\rm D}_{\C^2}$ & full local Nekrasov partition function and its Dirichlet version, see~\eqref{local Z} and~\eqref{eq.Zinst}\\
$\mathcal{Z}_{\CM_4}$ & full 4d partition function on $\CM_4$, including the classical and one-loop factors and the instanton or anti-instanton series at each fixed point, see~\eqref{Z M4 glued} and~\eqref{CFT:slab}\\
$Z^{\rm cl}_{\C^2}$, $Z^{\oneloop}_{\C^2}$, $Z^{\rm inst}_{\C^2}$ & local classical, one-loop and instanton factors. The last is the $U(2)$ series divided by $Z^{U(1)}_{\C^2}$ as in~\eqref{eq.local.inst}\\
$\CF$, $\CB$, $\widehat{\CF}$, $\widehat{\CB}$ & sphere four-point and torus one-point Virasoro blocks. A hat removes the leading power of $\q$ in~\eqref{eq.S4.block}\\
$\mathfrak m\in\frac12\Z^k$ & Cartan flux vector. In a trinion $\mathfrak m_j$ denotes the full vector of leg $j$, with components $(\mathfrak m_j)_l$ on $D_l$\\
$\hat\lambda$, $\lambda$ & dual homology classes, $\hat\lambda=-2Q^{-1}\mathfrak m$ and $\lambda=\hat\lambda+Q^{-1}\CK$, measured from the trivial bundle and from the vacuum flux. We write $\mathfrak e_j$ for the $j$-th coordinate vector, see~\eqref{intro lambda hat}, \eqref{intro m lambda}\\
$\lambda_\Sigma$ & integral difference of the two flux lifts on the double, defined by $2(\mathfrak m-\mathfrak m')=Q\lambda_\Sigma$ in~\eqref{CFT:lambda}\\
$\rho=[\mathfrak m]$, $w_2(\rho)$, $r(\rho)$ & flux sector in $\frac12\Z^k/Q\Z^k\cong\Gamma^*/\Gamma$; its 't~Hooft flux and the boundary holonomy of $L^2$. The integers $r_1,r_k$ in~\eqref{r of rho} are correlated lifts, see~\eqref{sector invariants 1}-\eqref{sector invariants 2}\\
$\nu$ & holonomy of $L$ for an $SU(2)$ bundle on $L(p,q)$, with $r=2\nu$ mod $p$, see~\eqref{holon nu}\\
$\Psi_{\CN_4}$, $\t\Psi_{\CN_4}$, $\mu_{\CN_3}$ & cap wavefunction, reflected wavefunction and gluing measure on the cut\\
$\psi^{\rm vec}_{\CN_4}$, $\psi^{\rm hyp}_{\CN_4}$ & Dirichlet one-loop determinants on the cap for a vector multiplet and a single hypermultiplet weight, respectively\\
$\CX_\lambda$, $\mathcal M_{a,\rho}$, $\chi_{a,\rho}$ & summands of ${\rm VOA}[\CN_4]$, $\lambda\in 2\Z_{\geq0}^k$; its modules and their characters\\
$\beta=(a,\mathfrak m)$, $V_\beta$ & chiral field label and corresponding chiral field on a cap\\
$\alpha=(a;\mathfrak m,\mathfrak m')$, $V_\alpha$ & label of a bulk field, with fluxes $\mathfrak m$ and $\mathfrak m'$ on the two halves of $\CM_4$\\
$\mathsf C_{\CM_4}$, $\mathsf B_{\CM_4}$, $\psi_{\CN_4}$ & three-point coefficient, two-point coefficient and chiral trinion amplitude. A sewn leg contributes the propagator $1/\mathsf B_{\CM_4}$\\
$\mathsf C^{(0)}_{\CM_4}$, $\mathsf C^{\rm loc}_{\CM_4}$, $C_b$ & TQFT-normalised trinion~\eqref{TP:C0}, cocycle-dressed trinion~\eqref{app:eq:Cloc} and Liouville DOZZ coefficient~\eqref{eq:DOZZ}\\
$s,s'=\pm$ & signs labelling the four weights of the trinion, see~\eqref{CFT:weights3}\\
$\mathcal P^{(s)}_\alpha$, $\mathcal P^{(t)}_\alpha$ & products of local Virasoro blocks in the two channels of~\eqref{CFT:block products}\\
$\mathsf K$, $\t{\mathsf K}$ & fusion kernels for the cap and its mirror in~\eqref{CFT:F kernel}--\eqref{CFT:F orthogonality}\\
$\varpi_{\CM_4}$, $\varpi_{\CM_4,{\rm tor}}$ & sphere and torus sewing densities at fixed fluxes, see~\eqref{eq.sewing.densities}\\
$w$, $\mathbb L$ & 't~Hooft flux on $\CM_4$, in $H^2(\CM_4,\Z_2)$; Lagrangian subgroup (section~\ref{sec.global})\\
$\ell$, $\mathsf L$, $\Lambda$ & mod-$2$ classes in $H_2(\CN_4,\Z_2)$; local sectors and edge data at a corner (section~\ref{sec.global})\\
${\rm CS}_7$, ${\rm CS}[X]$ & the 7d Chern--Simons theory~\eqref{7d TQFT Lag}; its reduction on a manifold $X$ (subsection~\ref{subsec:CS slab})\\
$\mathbf{TQFT}[\CN_3]$, $\mathbf{VOA}[\CN_4]$, $\mathbf{CFT}[\CM_4]$ & relative theories: 3d theory on the cut, chiral algebra with all the summands $\CX_\lambda$, 2d theory with a partition vector (section~\ref{sec.global})\\
${\rm TQFT}[\CN_3]_\Lambda$, ${\rm VOA}[\CN_4,\mathsf L]$, ${\rm CFT}[\CM_4,\mathbb L]$ & absolute theories for a choice of global structure; the undecorated symbols are the defaults~\eqref{default global}\\
\hline
\end{longtable}
}


\section{Supersymmetric Kirby calculus and AGT relations}\label{sec.2}

In this section, we describe the class of Pestunised four-manifolds $\CM_4$ considered in this work, and we sketch how the locality of the 6d theory leads to a --- conjectural ---  functorial version of the AGT correspondence. We first recall the relevant compactifications of the 6d $A_1$ SCFT in subsection~\ref{subsec:6d}. In subsection~\ref{subsec: susy Kirby}, we describe the Pestunised four-manifolds with a $T^2$-action using signed Kirby diagrams, where level sets are supersymmetric lens spaces. In subsection~\ref{subsec: functorial AGT}, we interpret the handle decomposition of $\CM_4$ as a sequence of interfaces between 3d TQFTs.

\subsection{From the 6d SCFT to 4d/2d, 3d/3d and 2d/4d correspondences}\label{subsec:6d}

The 6d $\CN=(2,0)$ SCFT of type $A_1$ is the world-volume theory of two M5-branes, once we decouple the abelian theory describing their centre of mass. This 6d SCFT is not an ordinary QFT but a {\it relative} field theory~\cite{Freed:2012bs}, which means that it is only defined relative to a higher-dimensional field theory.
It lives at the boundary of an abelian 7d  TQFT for a 3-form gauge field $C$~\cite{Witten:1998wy, Gukov:2020btk}:\footnote{For the 6d SCFT of type $\mathfrak{g}$, we have more abelian gauge fields, coupled through the Cartan matrix of $\mathfrak{g}$.}
\be\label{7d TQFT Lag}
    S_{\rm 7d} = {2i\ov 4\pi} \int C\wedge dC~.
\ee
We denote this 7d Chern--Simons theory by ${\rm CS}_7$, and its reduction on a manifold $X$ by ${\rm CS}[X]$, as in~\cite{Gukov:2025dol}. Intuitively, the 6d theory contains a chiral two-form gauge field with self-dual field strength, whose electric and magnetic fluxes through three-cycles are canonically conjugate and cannot be measured simultaneously~\cite{Freed:2006yc}. Its `partition function' on a closed 6-manifold $\CM_6$ is the component of a {\it partition vector}, a state in the Hilbert space of the 7d theory on $\CM_6$.  A partition function is only defined once we choose a polarisation, namely a maximal set of commuting fluxes,  corresponding to a Lagrangian subgroup of $H^3(\CM_6,\Z_2)$ with respect to the intersection pairing.%
\footnote{More precisely, the 7d theory requires a quadratic refinement of the pairing~\cite{Monnier:2017klz}, which determines the spins of the flux operators, and not only their mutual braiding. In our setting, it appears as the Pontryagin square $w\cdot w$ mod $4$ in the modular transformations of the partition vector, as one can see in~\eqref{intro VW}, and it decides whether a given choice of polarisation leads to a bosonic or a spin CFT. We will come back to this point in section~\protect\ref{sec.global}. Even after a choice of polarisation, the partition function is subject to the usual gravitational and conformal anomalies.}
Once we compactify the 6d theory on some $d$-manifold $M_d$ to obtain some $(6-d)$-dimensional QFT $T[M_d]$, we can often choose a polarisation of $M_d$ which fixes the `global form' of $T[M_d]$ --- unless we want to discuss $T[M_d]$ itself as a relative theory; indeed, a well-defined global form may not always exist. In cases when $M_d$ has a boundary, the notion of polarisation should be further refined to describe the 7d TQFT at a corner between the seventh direction and the direction transverse to $\partial M_d$~\cite{Gukov:2025dol}, as we will see for the four-manifolds $\CN_4$  discussed in the introduction. 
For $\CM_6=\CM_4\times\CC$ with $\CM_4$ closed and simply connected and $\CC$ a closed Riemann surface, the relevant cohomology is
\be\label{H3 M6}
    H^3(\CM_6,\Z_2)\cong H^2(\CM_4,\Z_2)\otimes H^1(\CC,\Z_2)~,
\ee
with the pairing given by the intersection form of $\CM_4$ times the symplectic form on $H^1(\CC,\Z_2)$. For the original AGT correspondence on $\CM_4=S^4$, this group vanishes. There is then nothing to choose: Liouville theory is an absolute 2d CFT, and the four-sphere is insensitive to the difference between $SU(2)$ and $SO(3)$ gauge groups of the 4d $\CN=2$ theories. For more general $\CM_4$, the decomposition~\eqref{H3 M6} gives us two natural choices. We can take the Lagrangian subgroup $H^2(\CM_4,\Z_2)\otimes L_\CC \subset H^3(\CM_6,\Z_2)$, with $L_\CC$ Lagrangian in $H^1(\CC,\Z_2)$, which fixes the global form of $T[\CC]$ as a 4d gauge theory~\cite{Tachikawa:2013hya} and is invariant under diffeomorphisms of $\CM_4$. Alternatively, we can choose the Lagrangian subgroup $\mathbb L\otimes H^1(\CC,\Z_2)$, with $\mathbb L$ Lagrangian in $H^2(\CM_4,\Z_2)$, which is invariant under the mapping class group of $\CC$ and defines an absolute 2d theory ${\rm CFT}[\CM_4,\mathbb L]$. We will mainly consider this second choice.%
\footnote{Let us note that $\mathbb L$ need not exist for a general $\CM_4$ --- it requires $b_2(\CM_4)$ to be even, and $\sigma(\CM_4)\equiv0$ mod $8$ for a bosonic theory. Our doubled four-manifolds have $\sigma(\CM_4)=0$, and we will build $\mathbb{L}$ from the refined ${\rm VOA}[\CN_4]$ data in section~\protect\ref{sec.global}.}

The relative nature of the 6d SCFT will manifest itself at every step of our construction. For simplicity of presentation, we will first gloss over some of these subtleties and work with the simplest consistent choices, before returning to the global structure in earnest in section~\ref{sec.global}.

\medskip
\noindent
{\bf Short review of field-theory correspondences.} To orient ourselves and to set up our notation, it is useful to recall some of the classes of quantum field theories we can obtain from compactifying the 6d theory:
\begin{itemize}
    \item {\bf Class-$S$ theories $T[\CC_{g,n}]$.} Wrapping the M5-branes on $\CC=\CC_{g,n}$, a genus-$g$ Riemann surface with $n$ punctures --- codimension-two defects of the 6d theory, located at points on $\CC$ and filling the four-dimensional spacetime --- with a partial topological twist, gives us the class-$\mathcal{S}$ theory $T[\CC_{g,n}]$~\cite{Gaiotto:2009we, Gaiotto:2009hg}.
    The 4d $\CN=2$ $SU(2)$ quiver gauge-theory presentations of $T[\CC_{g,n}]$ are determined by pair-of-pants decompositions of the Riemann surface. 
    The three most important examples are~\cite{Gaiotto:2009we}:
\bea\label{classS examples}
    &{T[\CC_{0,3}] } \quad =&& \quad \text{$\half$-hypermultiplet in the trifundamental $(\mathbf{2},\mathbf{2},\mathbf{2})$ of $SU(2)^3$;}\\
    &{T[\CC_{0,4}] } \quad =&& \quad \text{4d $\CN=2$ $SU(2)$ with $N_f=4$ fundamental hypermultiplets;}\\
    &{T[\CC_{1,1}] } \quad =&& \quad  \text{4d $\CN=2^\ast$ $SU(2)$, with one adjoint hypermultiplet.}
\eea
Often implicit in this description is a polarisation, namely the choice of Lagrangian subgroup $L_\CC \subset H^1(\CC_g, \Z_2)$ of the closed surface, as mentioned above.  For $T[\CC_{1,1}]$, for instance, the three Lagrangian subgroups of $H^1(T^2,\Z_2)\cong\Z_2^2$ correspond to the choice between an $SU(2)$ and an $SO(3)_\pm$ gauge group~\cite{Aharony:2013hda}, and there are even more subtle choices on non-spin manifolds~\cite{Wang:2018qoy, Ang:2019txy, Gukov:2020btk}.

    \item {\bf TQFTs from supersymmetric 3-manifolds.} The 3d/3d correspondence arises from considering the 6d SCFT on the product 6-manifold $\CN_3\times M_3$. Compactifying the 6d theory on a topologically twisted three-manifold $M_3$ gives us a 3d $\CN=2$ supersymmetric field theory $T[M_3]$ on $\CN_3$, while, in the other direction, compactifying on the 3d $\CN=2$ supersymmetric half-BPS three-manifold $\CN_3$ (as classified in~\cite{Closset:2012ru}) gives us a three-dimensional TQFT, which we dub TQFT$[\CN_3]$. This TQFT is not very well understood in general, but the most studied case is for $\CN_3= S^3_b$, the squashed three-sphere, where we have~\cite{Cordova:2013cea, Mikhaylov:2017ngi, Collier:2023fwi}:
    \bea
        &{\rm TQFT}[S^3_b]  &&=\;  \text{Virasoro TQFT} \\
        &&&\cong\; SL(2,\C) \ \text{ CS theory } \text{ at levels } k=1\,,\; v= -i{b^2-1\ov b^2+1}\,.
    \eea
    The Hilbert spaces of this TQFT on Riemann surfaces $\CC$ are isomorphic to the space of Virasoro ({\it i.e.} holomorphic Liouville) conformal blocks on $\CC$. The alternative --- and most often quoted --- description of this TQFT as a complex Chern--Simons theory is subtle and more formal, but it is also the one that generalises most readily to squashed lens spaces~\cite{Dimofte:2014zga}:
    \be
        {\rm TQFT}[L(p,1)_b]  \cong\; SL(2,\C) \ \text{ CS theory } \text{ at levels } k=p~, v= -ip{b^2-1\ov b^2+1}~.
    \ee
    The 3d/3d correspondence relates supersymmetric partition functions of $T[M_3]$ on $\CN_3$ to topological partition functions of TQFT$[\CN_3]$ on $M_3$. In this paper, we will never consider $T[M_3]$, but the 3d TQFTs associated to supersymmetric 3-manifolds will play a central role, albeit often discreetly. Note that ${\rm TQFT}[L(p,q)_b]$ has not been defined in general, to the best of our knowledge. Note also that, strictly speaking, the 3d theory on $\CN_3$ is also a relative theory, which we denote by $\mathbf{TQFT}[\CN_3]$, at the boundary of the 4d TQFT ${\rm CS}[\CN_3]$, and that it becomes absolute only after a choice of polarisation~\cite{Tachikawa:2013hya, Gukov:2025dol}. There is a unique choice for $S^3$ and for $L(p,q)$ with $p$ odd, and we will again suppress this subtlety until section~\ref{sec.global}. Until then, ${\rm TQFT}[\CN_3]$ denotes the absolute theory ${\rm TQFT}[\CN_3]_{\Lambda_{\rm flux}}$ of~\eqref{default global}.\footnote{${\rm CS}[\CN_3]$ is a discrete gauge theory in 4d with $\Z_2$ gauge fields indexed by $H^2(\CN_3, \Z_2)$, hence it is invertible for $\CN_3=L(p,q)$ with $p$ odd. We describe it in subsection~\protect\ref{subsec:CS slab}.}
    \item {\bf VOA from four-manifolds.} The 2d/4d correspondence assigns a 2d $\CN=(0,2)$ supersymmetric field theory $T[M_4]$ to topologically twisted four-manifolds $M_4$, and the elliptic genus of $T[M_4]$ captures Vafa--Witten invariants of $M_4$~\cite{Gadde:2013sca}. Going to the $\CQ$-cohomology of the 2d field theory $T[M_4]$, one finds a vertex operator algebra VOA$[M_4]$ --- that is, a chiral algebra --- as studied in detail by Feigin and Gukov~\cite{Feigin:2018bkf}.  In this work, we will consider a closely related concept, a VOA associated to a supersymmetric four-manifold $\CN_4$ with a boundary $\partial \CN_4=\CN_3$, endowed with an $\Omega$-background with a finite number of fixed points. This VOA$[\CN_4]$ should also be understood as a chiral boundary condition for TQFT$[\CN_3]$, through the standard relation between VOA modules and TQFT lines:
    \be
        \mathsf{M} \in {\rm VOA}[\CN_4]\text{-Mod} \qquad \longleftrightarrow \qquad        \text{topological line }\, \mathscr{L}_{\mathsf{M}} \in  {\rm TQFT}[\CN_3]~.
    \ee
    This VOA can be constructed rather systematically using the Feigin--Gukov approach while also taking into account the relation to the 3d TQFT, as we will explain momentarily. To fully specify the chiral algebra, one needs a `corner' polarisation of $\CN_4$ together with its $\CN_3$ boundary~\cite{Gukov:2025dol}. We will use the simplest choice until section~\ref{sec.global}, and ${\rm VOA}[\CN_4]$ denotes the corresponding chiral algebra, ${\rm VOA}[\CN_4,0]$ in the notation of~\eqref{default global}.
\end{itemize}
All these correspondences interact with each other in numerous ways, due to the locality property of quantum field theory. For our purpose, when we consider the 6d theory on $\CM_4\times \CC$, it will be most useful to cut the supersymmetric four-manifold $\CM_4$ along a supersymmetric three-manifold $\CN_3$. In a collar neighbourhood of the cut, we effectively have the 6d theory on
\be
    \CN_3 \times I \times \CC\;  \subset \; \CM_4\times \CC~.
\ee
Viewing the interval $I$ as the time direction for some topological quantum mechanics in $\CQ$-cohomology, the protected sector of the 6d theory on $\CN_3\times \CC$ can be understood in two equivalent ways:
\be\label{AGT hilbert spaces}
    \mathscr{H}_{\CN_3}^{T[\CC]} =\mathscr{H}_{\CC}^{{\rm TQFT}[\CN_3]}~,
\ee
where $\mathscr{H}_M^T$ denotes the (supersymmetric ground-state) Hilbert space of the theory $T$ quantised on $M$, once the supersymmetric background and the global form of the gauge group have been matched on both sides. Since the states depend on a continuous Coulomb-branch parameter, \eqref{AGT hilbert spaces} also requires a choice of function space and of pairing on both sides --- see section~\ref{sec:VOA corner}. Here $\CN_3$ stands for the slice together with its 3d $\CN=2$ curved-space supersymmetric background. 
The most important example of this correspondence between Hilbert spaces is for $\CN_3= S^3_b$, in which case the space of supersymmetric ground states of the 4d $\CN=2$ theory  $T[\CC]$  on $S^3_b$ is identified with the Hilbert space of the Virasoro TQFT on $\CC$, {\it i.e.}~with the Virasoro conformal blocks, by the AGT correspondence. In the rest of this section, we use the locality of the 6d SCFT to systematically explore the possibility of generalised AGT correspondences arising from the 6d SCFT on  $\CM_6=\CM_4\times \CC$.

\subsection{Kirby decomposition of Pestunised four-manifolds}\label{subsec: susy Kirby}

Let us now describe the `Pestunised' Riemannian manifolds $\CM_4$ which we consider in this paper. This large class of supersymmetric four-manifolds includes both the equivariant Donaldson--Witten twist and the Pestun four-sphere as special cases~\cite{Festuccia:2018rew, Festuccia:2019akm, Festuccia:2020yff}. For simplicity, we assume that $\CM_4$ is simply connected. The twisted supersymmetry is equivariant with respect to a real Killing vector $v$ on $\CM_4$, with the supercharge $\CQ$ satisfying~\cite{Festuccia:2018rew}
\be
    \CQ^2 = i \CL_v + \delta_{\Phi}~,
\ee
with $\delta_{\Phi}$ a gauge and flavour transformation. We further consider the case when $\CM_4$ admits an effective $T^2$-action with isolated fixed points and the following orbit structure, so that it can be understood as a $T^2$-fibration over a polygon $\Delta$ --- topologically a disc, but with $N$ edges and $N$ vertices:
\be\label{T2 fibration}
    T^2\longrightarrow \CM_4 \overset{\pi}{\longrightarrow} \Delta~,
\ee
with the supersymmetry-algebra Killing vector $v$ pointing along the $T^2$ fibre. In general, $\Delta$ is the orbit space $\CM_4/T^2$~\cite{Orlik:1970tor}. This includes, in particular, toric K\"ahler surfaces, for which $\Delta$ is the moment polygon, but also $S^4$, viewed as a $T^2$-fibration over a `polygon' with two edges. 

Let $\Lambda_{T^2}\subset \mathfrak{t}={\rm Lie}(T^2)$ denote the lattice of Killing vectors whose flows close with period $2\pi$, so that $T^2 = \mathfrak{t}/2\pi\Lambda_{T^2}$. We choose a basis $(v_1, v_2)$ of $\Lambda_{T^2}\cong \Z^2$, so that $v_1$ and $v_2$ generate the two circle factors of the $T^2$ fibre, and we write%
\footnote{From section~\ref{sec:VOA corner} onwards, for the doubled four-manifolds, we will instead use the frame~\eqref{eps global N4}, adapted to the cut, in which case $(\epsilon_1,\epsilon_2)$ are the weights on the universal cover $S^3_b$ of $\CN_3$. This should cause no confusion.} 
\be\label{v global}
    v= \epsilon_1 v_1 + \epsilon_2 v_2~, \qquad \boldsymbol{\epsilon}\equiv (\epsilon_1, \epsilon_2)~.
\ee
For irrational $\epsilon_1/\epsilon_2$ the flow of $v$ is dense on each principal torus orbit. Over an edge the orbit is a circle, and at a vertex it is a point.
The Killing vector $v$ has $N$ zeros in codimension $4$, at points $p_v^{(i)}$ which are the $N$ vertices of $\Delta$ and the fixed points of the $T^2$-action. Along the edges of $\Delta$, a specific linear combination of $v_1$ and $v_2$ degenerates. In a small neighbourhood of each fixed point, the supersymmetric background is modelled on the $\Omega$-background on $\C^2$, centred at $p_v^{(i)}$. That is, in local complex coordinates $z_a^{(i)} = |z_a^{(i)}| e^{i\phi_a^{(i)}}$, we have
\be\label{v Omega i}
    v= \epsilon_1^{(i)}\, \partial_{\phi_1^{(i)}} + \epsilon_2^{(i)}\, \partial_{\phi_2^{(i)}}~,
\ee
with local parameters $\boldsymbol{\epsilon}^{(i)}\equiv(\epsilon_1^{(i)}, \epsilon_2^{(i)})$ to be determined below. 

\begin{figure}[t]
\centering
\colorlet{plusc}{blue!70!black}
\colorlet{minusc}{red!70!black}
\resizebox{\linewidth}{!}{%
\begin{tikzpicture}[
  every node/.style={font=\footnotesize,inner sep=2pt},
  vplus/.style={circle,fill=plusc,inner sep=1.7pt},
  vminus/.style={circle,fill=minusc,inner sep=1.7pt},
  cutline/.style={thick,dashed},
  slice/.style={midway,fill=white,inner sep=1.5pt},
  morse/.style={->,gray,thin}]
  \begin{scope}[yscale=1.45]
    \def\bigon{(0,0) .. controls (-1.10,0.50) and (-1.10,1.30) .. (0,1.80)
      .. controls (1.10,1.30) and (1.10,0.50) .. (0,0) -- cycle}
    \begin{scope}
      \clip \bigon;
      \fill[plusc!10] (-1,0) rectangle (1,0.90);
      \fill[minusc!10] (-1,0.90) rectangle (1,1.80);
    \end{scope}
    \draw[thick] \bigon;
    \draw[cutline] (-0.825,0.90) -- (0.825,0.90) node[slice] {$S^3_b$};
    \node[left]  at (-0.74,1.28) {$(0)$};
    \node[right] at ( 0.74,1.28) {$(0)$};
    \node[vplus] at (0,0) {};
    \node[vminus] at (0,1.80) {};
    \node[plusc,below=2pt] at (0,0) {$h^0_+$};
    \node[minusc,above=2pt] at (0,1.80) {$h^4_-$};
    \draw[morse] (-1.71,0) -- (-1.71,1.80) node[above] {$f$};
  \end{scope}
  \begin{scope}
    \node[font=\normalsize] at (0,-1.34) {$\varnothing$};
    \node[gray] at (0,-1.86) {(no 2-handles)};
    \node[font=\small] at (0,-2.62) {(a) $S^4$};
  \end{scope}
  \begin{scope}[xshift=4.70cm,yscale=1.45]
    \fill[plusc!10] (-1.22,0) rectangle (1.22,0.90);
    \fill[minusc!10] (-1.22,0.90) rectangle (1.22,1.80);
    \draw[cutline] (-1.22,0.90) -- (1.22,0.90) node[slice] {$S^2\times S^1$};
    \draw[very thick,plusc] (-1.22,0) -- (1.22,0) node[midway,below=2pt] {$(0)$};
    \draw[very thick,minusc] (-1.22,1.80) -- (1.22,1.80) node[midway,above=2pt] {$(0)$};
    \draw[thick] (-1.22,0) -- (-1.22,1.80) node[pos=0.73,left] {$(0)$};
    \draw[thick] ( 1.22,0) -- ( 1.22,1.80) node[pos=0.73,right] {$(0)$};
    \foreach \xx in {-1.22,1.22}{
      \node[vplus] at (\xx,0) {};
      \node[vminus] at (\xx,1.80) {};
    }
    \node[plusc,below=2pt] at (-1.22,0) {$h^0_+$};
    \node[plusc,below=2pt] at ( 1.22,0) {$h^2_+$};
    \node[minusc,above=2pt] at (-1.22,1.80) {$h^2_-$};
    \node[minusc,above=2pt] at ( 1.22,1.80) {$h^4_-$};
    \draw[morse] (-2.19,0) -- (-2.,1.80) node[above] {$f$};
  \end{scope}
  \begin{scope}[xshift=4.70cm]
    \node[font=\small] at (0,-2.62) {(b) $S^2\times S^2$};
  \end{scope}
  \begin{scope}[shift={(8.19,-0.125)}]
    \coordinate (P1) at (0,0.98);
    \coordinate (P2) at (0.98,0);
    \coordinate (L)  at (0,2.03);
    \coordinate (R)  at (2.03,0);
    \coordinate (Q1) at (0,3.08);
    \coordinate (Q2) at (3.08,0);
    \fill[plusc!10] (P1) -- (P2) -- (R) -- (L) -- cycle;
    \fill[minusc!10] (L) -- (R) -- (Q2) -- (Q1) -- cycle;
    \draw[cutline] (L) -- (R) node[slice,sloped] {$L(p,1)_b$};
    \draw[very thick,plusc] (P1) -- (P2)
      node[midway,sloped,below=1pt] {$C_0\,(-p)$};
    \draw[very thick,minusc] (Q1) -- (Q2)
      node[midway,sloped,above=1pt] {$C_\infty\,(p)$};
    \draw[thick] (P1) -- (L);
    \draw[thick] (P2) -- (R);
    \draw[thick] (L) -- (Q1) node[midway,left=2pt] {$(0)$};
    \draw[thick] (R) -- (Q2) node[midway,below=2pt] {$(0)$};
    \node[vplus] at (P1) {};
    \node[vplus] at (P2) {};
    \node[vminus] at (Q1) {};
    \node[vminus] at (Q2) {};
    \node[plusc,left=4pt] at (P1) {$h^0_+$};
    \node[plusc,below=4pt] at (P2) {$h^2_+$};
    \node[minusc,left=2pt] at (Q1) {$h^2_-$};
    \node[minusc,below=2pt] at (Q2) {$h^4_-$};
    \draw[morse] (2.12,2.025) -- ++(25:1.30055) node[above left] {$f$};
    \end{scope}
  \node[font=\small] at (9.73,-2.62) {(c) $\mathbb F_p$};
  \foreach \xc/\framing in {4.70/0,9.73/{(-p)}}{
    \begin{scope}[shift={(\xc,-1.54)}]
      \draw[very thick,minusc] (0.40,0) circle (0.56);
      \draw[very thick,plusc,preaction={draw=white,line width=5pt}]
        (-0.40,0) circle (0.56);
      \draw[very thick,minusc,preaction={draw=white,line width=5pt}]
        (0.40,0) ++(205:0.56) arc[start angle=205,end angle=243,radius=0.56];
      \node[plusc,left] at (-0.92,0.35) {$\framing^+$};
      \node[minusc,right] at (0.92,0.35) {$0^-$};
    \end{scope}
  }
\end{tikzpicture}%
}
\caption{\label{fig:Kirby examples}Signed Kirby diagrams for (a) the Pestun four-sphere, (b) $S^2\times S^2$ and (c) $\mathbb F_p$ with $p>0$. In the top row, the numbers in parentheses are self-intersection numbers. The arrows indicate the direction of increasing $f$, chosen so that the critical values are distinct. Each fixed point gives a handle $h^k_s$. The dashed line separates $\CN_4$ (blue) from $\overline{\CN_4}$ (red). In (c), $\epsilon_1$ and $\epsilon_2$ multiply the generators of the circles that collapse on the vertical and horizontal ends of $\CN_4$, respectively, as in~\eqref{eps global N4}. The bottom row shows the attaching circles of the 2-handles with their signs and framings. In (b) and (c) the $(++)$ section $C_0$ and a $(+-)$ fibre give a Hopf link of linking number $\pm1$. The framing of $C_0$ is $-p$, with $p=0$ in (b). The 0- and 4-handles are omitted.}
\end{figure}
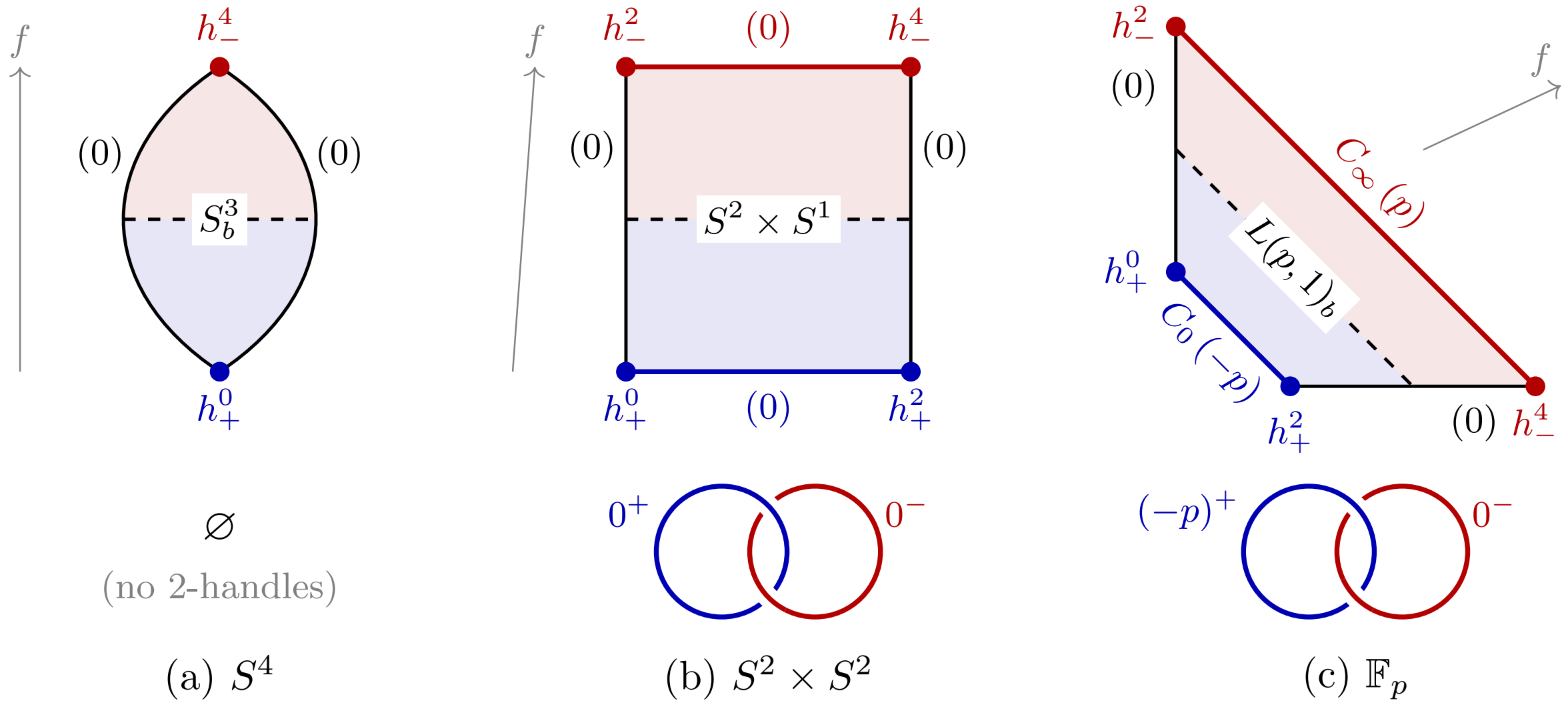

Compared to the equivariant Donaldson--Witten twist, the key feature of Pestunised manifolds is that the local description at $p_v^{(i)}$ can be either the $\Omega$-background on $\C^2$ that counts instantons, or the $\Omega$-background counting instantons on $\overline{\C^2}$ or equivalently anti-instantons on $\C^2$.
Here, $\overline{\C^2}$ denotes $\C^2$ with the orientation opposite to that of $\CM_4$. We denote these two possibilities by decorating the vertices of $\Delta$ with the signs $s^{(i)}=+$ or $-$, respectively. In this language, the Pestunised $S^4$~\eqref{S4 pestun intro} is the `bigon' with signs $+-$ --- see~figure~\ref{fig:Kirby examples}(a) below --- while the equivariant topological twist on $S^4$ would be $++$.

\medskip
\noindent 
{\bf Gluing $\C^2$ and $\overline{\C^2}$ patches.} 
The Pestunised structure on the compact manifold $\CM_4$ can be understood by specifying the gluing maps between $N$ distinct $\C^2$ or $\overline{\C^2}$ patches. Topologically, each patch is a ball centred at $p_v^{(i)}$, and we keep track of the signs $s^{(i)}$:
\be\label{B4 patches}
    \big(B^4_{(i)}~,\, \boldsymbol{\epsilon}^{(i)}~, \, s^{(i)}\big)~, \qquad \qquad \partial B^4_{(i)} = S^3_{b_i}~, \qquad b_i^2 = {\epsilon_1^{(i)}\ov \epsilon^{(i)}_2}~.
\ee
Topologically the boundary of each equivariant ball is $S^3$. The notation $S^3_{b_i}$ records the local equivariant parameters. When $b_i^2<0$ we use analytic continuation of the local expressions, as discussed at the end of subsection~\ref{subsec:VOA fusion}. In all cases, the patch at $p_v^{(i)}$ contributes a Nekrasov partition function to the integrand of the $\CM_4$ partition function of $T[\CC]$:
\be\label{local Z}
   \mathcal Z_{\C^2}\big(a^{(i)};\, \boldsymbol{\epsilon^{(i)}},\, \q^{(i)}\big)~, \qquad\quad \q^{(i)}=\begin{cases} \q & \text{if } s^{(i)}=+~,\\ \b \q & \text{if } s^{(i)}=-~.\end{cases}
\ee
Here $\mathcal Z_{\C^2}$ denotes the complete Nekrasov partition function, including its classical and one-loop factors; see appendix~\ref{app.special} and further discussion below. 

The gluing of patches is implicit in the $T^2$-fibration~\eqref{T2 fibration}, and we can make it explicit as follows. Let us number the fixed points $i=0, \cdots, N-1$ along $\partial\Delta$, with $i\in \Z_N$. Consecutive patches centred at $p_v^{(i)}$ and $p_v^{(i+1)}$ are glued together along the $T^2$-invariant sphere $D_i\cong S^2$ over the edge from $p_v^{(i)}$ to $p_v^{(i+1)}$, so that $p_v^{(i)}=D_{i-1}\cap D_i$. Over this edge, the circle generated by a Killing vector
\be
    v_{\mathbf{u}_i}\equiv u_i^1\, v_1 + u_i^2\, v_2~, \qquad \mathbf{u}_i=(u_i^1, u_i^2)\in \Z^2~,
\ee
degenerates, with $\mathbf{u}_i$ primitive and defined up to a sign. Smoothness at the fixed points requires $\det(\mathbf{u}_{i-1}, \mathbf{u}_i) = \pm 1$. We number the vertices in the direction along $\partial\Delta$ such that the chart in which $v_{\mathbf{u}_{i-1}}$ and $v_{\mathbf{u}_i}$ act with unit weights is oriented as $\CM_4$ if and only if $\det(\mathbf{u}_{i-1}, \mathbf{u}_i)=+1$. For a toric K\"ahler manifold, the $\mathbf{u}_i$ are the inward-pointing normals to the edges of $\Delta$, ordered counter-clockwise, and $\det(\mathbf{u}_{i-1}, \mathbf{u}_i)=1$ for all $i$. For $S^4$, instead, this determinant is $+1$ at one pole and $-1$ at the other because we have $N=2$ with $\mathbf{u}_0=(0,1)$ and $\mathbf{u}_1=(1,0)$.

On the patch centred at $p_v^{(i)}$, we choose the local coordinates in~\eqref{v Omega i} to be holomorphic coordinates on the local model, namely on $\C^2$ if $s^{(i)}=+$ and on $\overline{\C^2}$ if $s^{(i)}=-$. We take them such that $D_i=\{z_2^{(i)}=0\}$ and $D_{i-1}=\{z_1^{(i)}=0\}$. Then $v_{\mathbf{u}_{i-1}}$ rotates $z_1^{(i)}$ with unit weight, while $v_{\mathbf{u}_i}$ rotates $z_2^{(i)}$ with weight
\be\label{tau def}
    \tau^{(i)}\equiv s^{(i)} \det(\mathbf{u}_{i-1}, \mathbf{u}_i)\in\{+1,-1\}~,
\ee
which keeps track of whether the orientation of the local model agrees with that of the lattice basis $(\mathbf{u}_{i-1},\mathbf{u}_i)$. Comparing~\eqref{v Omega i} with~\eqref{v global}, we have
\be
    v=\epsilon_1^{(i)}\, v_{\mathbf{u}_{i-1}}+\tau^{(i)}\epsilon_2^{(i)}\, v_{\mathbf{u}_i}~, 
\ee
so that the local $\Omega$-background parameters are:
\be\label{local eps}
    \boldsymbol{\epsilon}^{(i)}= s^{(i)}  \Big(\tau^{(i)} \det(\boldsymbol{\epsilon},\mathbf{u}_i)~,\; \det(\mathbf{u}_{i-1},\boldsymbol{\epsilon})\Big)~.
\ee
Comparing~\eqref{local eps} at adjacent vertices gives the following gluing law across $D_i$.
\be\label{gluing law eps}
    \boldsymbol{\epsilon}^{(i+1)}=\tau^{(i)}\Big(\epsilon_2^{(i)}-s^{(i)}\, n_i\, \epsilon_1^{(i)}~,\; -s^{(i)}s^{(i+1)}\, \epsilon_1^{(i)}\Big)~, \qquad n_i\equiv D_i\cdot D_i~.
\ee
Equivalently, the self-intersection numbers follow from an equivariant localisation formula~\cite{Atiyah:1984px, Berline:1982} applied to the equivariant Euler class of the normal bundle of $D_i$:
\be\label{ni localisation}
    n_i = \int_{D_i}e(N_{D_i})= s^{(i)}\, {\epsilon_2^{(i)}\ov \epsilon_1^{(i)}}+ s^{(i+1)}\,{\epsilon_1^{(i+1)}\ov\epsilon_2^{(i+1)}}~.
\ee
For the equivariant Donaldson--Witten twist on a toric K\"ahler surface, $\tau^{(i)}=s^{(i)}=1$ and~\eqref{gluing law eps} reduces to $\boldsymbol{\epsilon}^{(i+1)}=(\epsilon_2^{(i)}-n_i\epsilon_1^{(i)}, -\epsilon_1^{(i)})$. This follows from the transition functions $z_1^{(i+1)}=z_2^{(i)}(z_1^{(i)})^{-n_i}$ and $z_2^{(i+1)}=1/z_1^{(i)}$ of the total space of $\CO(n_i)\rightarrow\mathbb{P}^1$~\cite{Bonelli:2020xps}. In general, the overall sign $\tau^{(i)}$ in~\eqref{gluing law eps} is a convention: it flips under $\mathbf{u}_i\rightarrow-\mathbf{u}_i$. Correspondingly, $\boldsymbol{\epsilon}^{(i)}\rightarrow-\boldsymbol{\epsilon}^{(i)}$ amounts to complex conjugating both coordinates of the local model, which leaves~\eqref{local Z} invariant up to Weyl reflections of the gauge and flavour symmetries.

\medskip
\noindent
{\bf Topology of $\CM_4$.} 
The above description clarifies the topology of our closed four-manifold $\CM_4$. The Euler characteristic counts the fixed points, and the invariant spheres $D_i$ generate the second homology, subject to two relations~\cite{Orlik:1970tor}:
\be\label{H2 M4}
    \chi(\CM_4)= N~, \qquad H_2(\CM_4, \Z) = \mathbb{Z}\langle D_0, \cdots, D_{N-1} \rangle\Big/\mathbb{Z}\Big\langle \sum_{i\in\Z_N} \mathbf{u}_i\, D_i \Big\rangle \cong \Z^{N-2}~,
\ee
and we have $b_1=b_3=0$ since $\CM_4$ is simply-connected. We orient each sphere $D_i$ such that, near $p_v^{(i)}$, it is rotated positively by $v_{\mathbf{w}}$ for any $\mathbf{w}\in\Lambda_{T^2}$ with $\det(\mathbf{w}, \mathbf{u}_i)=1$. Equivalently, $v$ rotates $D_i$ around $p_v^{(i)}$ with angular velocity $\det(\boldsymbol{\epsilon}, \mathbf{u}_i)$. 
The intersection form of 2-cycles is then
\be\label{intersection form}
  (Q_{\CM_4})_{ij} \equiv  D_i\cdot D_j = n_i\, \delta_{i,j} + \det(\mathbf{u}_{i-1}, \mathbf{u}_i)\,\delta_{j, i-1} + \det(\mathbf{u}_{i}, \mathbf{u}_{i+1})\,\delta_{j, i+1}~,
\ee
on the generators $D_i$, with the indices understood mod $N$, so that for $N=2$ the last two terms add up. The off-diagonal terms are the local intersection numbers at the fixed points $p_v^{(i)}=D_{i-1}\cap D_i$ and $p_v^{(i+1)}=D_i\cap D_{i+1}$. The two relations in~\eqref{H2 M4} are the statement that $\sum_j (D_i\cdot D_j)\, \mathbf{u}_j=0$, which is precisely the defining relation of $n_i$, namely $\det(\mathbf{u}_{i-1},\mathbf{u}_i)\,\mathbf{u}_{i-1}+\det(\mathbf{u}_i,\mathbf{u}_{i+1})\,\mathbf{u}_{i+1}=-n_i\,\mathbf{u}_i$. For a toric K\"ahler surface, all determinants in~\eqref{intersection form} are equal to $1$.

Equivariant localisation of the first Pontryagin class also gives us the signature of $\CM_4$ in terms of the local $\Omega$-background parameters:
\be\label{signature M4}
    \sigma(\CM_4) = {1\ov 3} \sum_{i\in \Z_N} s^{(i)}\Big(b_i^2 + b_i^{-2}\Big) = {1\ov 18} \sum_{i\in\Z_N} s^{(i)} \big(c_{(i)}-13\big)~, \qquad c_{(i)} = 1+ 6\big(b_i+b_i^{-1}\big)^2~.
\ee
Each term in this sum depends on the continuous squashing parameters, yet  the sum does not depend on them, and must be an integer by the Hirzebruch signature theorem. For the equivariant Donaldson--Witten twist, with $s^{(i)}=+1$ at all $N=\chi(\CM_4)$ fixed points, this implies the relation
\be\label{c of M4 DW}
    \sum_i c_{(i)} = 13\,\chi(\CM_4)+18\,\sigma(\CM_4)~,
\ee
a previously known result for the left-moving central charge of ${\rm VOA}[\CM_4]$~\cite{Feigin:2018bkf}. In particular, the total central charge is an integer, although the individual $c_{(i)}$ are not.
 
\medskip
\noindent
{\bf  Gauge flux through gluing spheres.}  
Finally, one can have a non-trivial flux of the abelianised gauge bundle $L\oplus L^{-1}$ through each sphere,
\be\label{mi flux def}
    \mathfrak{m}_i=\int_{D_i}c_1(L)~,
\ee
in conventions where $\pm a$ are the weights of the fundamental representation. More generally, we will consider $SO(3)$ bundles, discussed in the next section, for which only $L^2$ needs to exist; we then define $c_1(L)\equiv\frac12c_1(L^2)$, so that $\mathfrak m_i\in\frac12\Z$.
The local Coulomb parameters are shifted by the restrictions of the equivariant lift of $c_1(L)$ to the fixed points, and by localisation on $D_i$ they are related by
\be\label{gluing law a}
    a^{(i+1)}=a^{(i)}-\mathfrak{m}_i\,\det(\boldsymbol{\epsilon}, \mathbf{u}_i)~.
\ee
This is consistent around $\partial\Delta$ since $\sum_i \mathfrak{m}_i\, \mathbf{u}_i=0$ by~\eqref{H2 M4}.

\medskip
\noindent
{\bf Supersymmetric Kirby calculus.}   
Kirby calculus~\cite{Kirby:1978calc, Gompf:1999kirby, Kirby:1989top} helps us visualise four-manifolds by decomposing them into $k$-handles obtained from a Morse function $f: \CM_4 \rightarrow \R$. For the simply-connected four-manifolds with a $T^2$-action considered in this work, we can restrict ourselves to $0$-, $2$- and $4$-handles, and the Kirby diagram associated to the Kirby decomposition is a framed link in $S^3$. Recall that a Kirby decomposition gives us the four-manifold as a movie of evolving three-manifolds, the level sets
\be\label{level sets}
    \CN_3^{(t)} \equiv  f^{-1}(t)~,
\ee
starting from the 0-handle $D^0\times D^4\cong B^4$ growing a point into the ball boundary $\CN_3^{[1]}= S^3$, and continuing with successive handle attachments that transform the topology of $\CN_3^{(t)}$ according to Dehn surgeries on knots $K_i$, ending with a 4-handle that shrinks down $\CN_3^{[N-1]}= S^3$ to a point; the Kirby diagram is the link in $\CN_3^{[1]}= S^3$ obtained by projecting the attaching knots. The Pestunised four-manifolds $\CM_4$ admit simple $T^2$-invariant Morse functions, so that the equivariant patches \eqref{B4 patches} are the $k$-handles themselves. Indeed, let $\mathsf h\,:\,\Delta\rightarrow \R$ be a generic `height function' with no interior critical points, non-zero derivatives along open edges and a unique minimum and maximum, both at vertices of $\Delta$, and monotonic along the two arcs of $\partial\Delta$ that join them. We also take the two one-sided edge derivatives at every vertex to be non-zero and the vertex heights to be distinct. In local orbit coordinates $|z_1|^2,|z_2|^2$ these derivatives determine the quadratic part of the lift. We then have a Morse function
\be\label{Morse f}
    f = \mathsf h\circ \pi\; :\; \CM_4\rightarrow \R~,
\ee
whose critical points are the fixed points $p_v^{(i)}$.\footnote{For a toric K\"ahler surface, one can take $\mathsf h(x)=\langle x, \eta\rangle$ for $\eta\in \mathfrak{t}$ generic, so that $f=\langle \mu, \eta\rangle$ with $\mu$ the moment map.} They have index $0$ at the minimum, index $4$ at the maximum, and index $2$ at the remaining $N-2$ vertices. We may relabel the vertices so that the maximum is at $p_v^{(0)}$, and we denote by $p_v^{(m)}$ the minimum. A critical point of index $k$ corresponds to the attachment of a $k$-handle, which we can take to be the equivariant ball centred at the fixed point:
\be
    h^k \cong D^k\times D^{4-k}\cong  B^4_{(i)}~.
\ee
The fixed-point patches  then provide local models for the handles, with the attaching regions determined by the Morse function,  and each handle inherits the sign $s^{(i)}$ of its fixed point:
\be\label{signed handles}
    \CM_4\cong \Big[\varnothing \xlongrightarrow{\;h^0_{s^{(m)}}\;} \CN_3^{[1]}\cong S^3 \xlongrightarrow{\;h^2_{s^{(i_1)}}\;} \CN_3^{[2]} \xlongrightarrow{\;h^2_{s^{(i_2)}}\;} \cdots \xlongrightarrow{\;h^2_{s^{(i_{N-2})}}\;} \CN_3^{[N-1]}\cong S^3 \xlongrightarrow{\;h^4_{s^{(0)}}\;} \varnothing\Big]~.
\ee
Here $i_1,\cdots,i_{N-2}$ label the vertices of index $2$, ordered so that $f(p_v^{(i_1)})<\cdots<f(p_v^{(i_{N-2})})$, and the 2-handle at $p_v^{(i_n)}$ carries the sign $s^{(i_n)}$ of its fixed point. 
The intermediate three-manifolds $\CN_3^{[k]}$ are regular level sets of $f$, with $\CN_3^{[1]}\cong \CN_3^{[N-1]}\cong S^3$. In particular, whenever we choose a `bipartite' sign assignment $\{s^{(i)}\}$ such that all the $+$ signs are below the $-$ signs, we can split the four-manifold in the middle so that we have the decomposition into a `holomorphic' four-manifold $\CN_4$ and an `anti-holomorphic' one $\overline{\CN_4'}$,
\be
    \CM_4 \cong \CN_4 \cup_{\CN_3} \overline{\CN_4'}~.
\ee
The doubled manifolds~\eqref{M4 split def} discussed in the introduction are the special cases with $\CN_4' \cong \CN_4$ --- they are the most important bipartite Pestunised four-manifolds, and we will focus on them from now on.%
\footnote{In the more general case $\CN_4'\neq\CN_4$, both $\CN_4$ and $\CN_4'$ are obtained from the minimal resolution of the same cyclic quotient singularity by blow-ups at smooth points. This case can easily be treated in our formalism, but it does not lead to much new physics. The reason is that each equivariant blow-up, at a fixed point of the $T^2$-action, simply tensors the chiral algebra associated with $\CN_4$ by a Urod algebra factor~\cite{Nakajima:2003pg, Bershtein:2013oka, ArakawaCreutzigFeigin:2020}, as we will discuss for the blow-up of $\C^2$ in subsection~\ref{sec.F1}.}   
Simple examples, which will be the main examples discussed in section~\ref{sec.5}, are displayed in figure~\ref{fig:Kirby examples}. 

We first determine the topology of the regular slices. A regular level set~\eqref{level sets} is the $T^2$-fibration over an arc in $\Delta$ with endpoints on two edges, say $D_j$ and $D_k$, where one circle of $T^2$ collapses. Order the endpoints and choose signs as for the open chain below, so that $p=\det(\mathbf u_j,\mathbf u_k)\geq0$. Choose $\mathbf w$ with $\det(\mathbf u_j,\mathbf w)=1$. The solid tori with meridians $\mathbf u_j$ and $\mathbf u_k$ give a genus-one Heegaard splitting
\be\label{slices lens}
    \CN_3^{(t)}\cong L(p,q)~,\qquad \mathbf u_k=p\,\mathbf w-q\,\mathbf u_j~,
\ee
where $q=\det(\mathbf w,\mathbf u_k)$. Replacing $\mathbf w$ by $\mathbf w+n\mathbf u_j$ shifts $q$ by $np$. For the ordered chain of subsection~\ref{subsec:N4 geometry}, taking $\mathbf w=\mathbf u_{j+1}$ gives the representative in~\eqref{N3 lens}. As a check, $H_1(\CN_3^{(t)})=\Lambda_{T^2}/(\Z\mathbf u_j+\Z\mathbf u_k)\cong\Z/p\Z$. Equivalently, $\CN_3^{(t)}$ is the boundary of the linear plumbing of the spheres $D_{j+1},\cdots,D_{k-1}$,  as we will discuss further in subsection~\ref{subsec:N4 geometry}. This description includes $S^3$ for $p=1$ and $S^2\times S^1$ for $p=0$.

The $T^2$-invariance of $f$ makes $v$ tangent to each regular slice, where it has no zero. For the cuts used in gluing we further assume that the bulk background induces a half-BPS 3d $\CN=2$ background of the type classified in~\cite{Closset:2012ru}. This is an assumption on the supercharges and background fields. For $p\neq0$ the ratio of the two components of $v$ in the meridian frame fixes $b^2$ as in~\eqref{bdy eps}. The parallel-meridian case $p=0$ requires separate data.
These are the three-manifolds along which we will cut and glue, using the supersymmetric polarisations discussed in~\cite{Dedushenko:2018aox, Dedushenko:2018tgx}. We plan to address the relationship between Pestunised four-manifolds and 3d $\CN=2$ slices much more thoroughly in future work. 
 
 Removing the 4-handle at $p_v^{(0)}$ leaves a neighbourhood of the spheres $D_1, \cdots, D_{N-2}$ that do not pass through $p_v^{(0)}$. Since $D_j$ joins the fixed points $p_v^{(j)}$ and $p_v^{(j+1)}$, these spheres form a chain, where $D_j$ and $D_{j+1}$ meet transversally at $p_v^{(j+1)}$, and $D_j\cap D_{l}=\emptyset$ for $|j-l|>1$.
 Their neighbourhood is therefore the linear plumbing of disc bundles with Euler numbers $n_j=D_j\cdot D_j$, whose Kirby diagram is a chain of $N-2$ unknots $K_1, \cdots, K_{N-2}$, with consecutive ones forming Hopf links~\cite{Gompf:1999kirby}:
\be\label{Kirby chain}
    {\rm fr}(K_j) = n_j~, \qquad {\rm lk}(K_j, K_{j+1}) = \det(\mathbf{u}_j, \mathbf{u}_{j+1})=\pm1~.
\ee
The spheres form a $\Z$-basis of $H_2(\CM_4,\Z)$, with the tridiagonal intersection matrix~\eqref{intersection form}. In general, $|\det Q_X|=|H_1(\partial X)|$ for such a plumbing $X$; here $\partial X=S^3$, the boundary of the 4-handle, so that $Q_{\CM_4}$ is unimodular. 
Each $K_j$ corresponds to the 2-handle at the higher endpoint of $D_j$, namely $p_v^{(j)}$ for $j<m$ and $p_v^{(j+1)}$ for $j\geq m$, and inherits its sign:
\be
    \hat s_j\equiv s^{(j)}~~\text{for}~~ j<m~,\qquad \hat s_j\equiv s^{(j+1)}~~\text{for}~~ j\geq m~.
\ee
If $s'$ is the sign at the lower endpoint, we call $D_j$ an $(s', \hat s_j)$ sphere. The \emph{signed Kirby diagram} of the Pestunised four-manifold is then
\be\label{signed Kirby diagram}
    \big\{(K_j,\, n_j,\, \hat s_j)\big\}_{j=1}^{N-2}~,
\ee
together with the signs $s^{(m)}$ and $s^{(0)}$ of the 0- and 4-handles. The signs are extra data on top of the topology. They specify how the 4d theory is topologically twisted near the core of each handle, and hence which 3d $\CN=2$ background appears on each slice.

\subsection{Towards a functorial AGT correspondence}\label{subsec: functorial AGT}

The supersymmetric Kirby calculus framework opens the way towards computing supersymmetric partition functions of $T[\CC]$ on $\CM_4$ systematically, and towards interpreting those in terms of 2d CFT data, as we now sketch. The rest of this paper will endeavour to make this approach increasingly concrete and explicit in simple-enough cases. 

\medskip
\noindent
{\bf Cobordisms as interfaces.} Given the correspondence~\eqref{AGT hilbert spaces} between Hilbert spaces of supersymmetric ground states of $T[\CC]$ on $\CN_3$ and the Hilbert space of TQFT$[\CN_3]$ on $\CC$, let us use the shorthand notation:
\be\label{H N3 shorthand}
    \mathscr{H}_{\CN_3}\equiv \mathscr{H}_{\CC}^{{\rm TQFT}[\CN_3]}~.
\ee
Consider $W$ the cobordism between two slices, 
\be
    W=f^{-1}([t,t'])~, \qquad \text{with }\; f^{-1}(t)= \CN_3\;  \text{ and } \;   f^{-1}(t')= \CN_3'~,
\ee
with $\partial W=\overline{\CN_3}\sqcup\CN_3'$. The path integral of $T[\CC]$ on $W$, with supersymmetric boundary conditions on both ends, defines a linear map 
\be\label{eq:What}
    \h W: \mathscr{H}_{\CN_3}\rightarrow\mathscr{H}_{\CN_3'}~.
\ee
In the 3d TQFT language, the 6d theory on $W\times\CC$ reduces to an interface $I[W]$ along $\CC$. We thus expect a functor from some would-be category of Pestunised cobordisms to a category of 3d TQFTs whose morphisms are the interfaces $I[W]$:
\be\label{functor}
    \CN_3\;\longmapsto\;{\rm TQFT}[\CN_3]~,\quad
    \big(W:\CN_3\rightarrow\CN_3'\big)\;\longmapsto\;\Big(I[W]:\;{\rm TQFT}[\CN_3]\rightarrow{\rm TQFT}[\CN_3']\Big)~,
\ee
similarly to related constructions in the 2d/4d correspondence~\cite{Gadde:2013sca}. 
From this perspective, \eqref{eq:What} gives intertwiners between the Hilbert spaces of two 3d TQFTs on $\CC$ such that $\widehat{(W'\circ W)}=\h W'\,\h W$. 
The slices on either side of a 2-handle are related by surgery along its attaching circle, with the corresponding framing, so the interfaces generally interpolate between \emph{distinct} 3d TQFTs. For instance, a 2-handle attached to $S^3$ along an unknot with framing $-1$, $-2$ or $0$ gives an interface between ${\rm TQFT}[S^3_b]$ and ${\rm TQFT}[S^3_{b'}]$, ${\rm TQFT}[L(2,1)_{b'}]$ or ${\rm TQFT}[S^2\times S^1]$, respectively. A $0$-handle is a cobordism from the empty set, which gives a boundary condition $B[h^0]$ of ${\rm TQFT}[S^3_b]$, and similarly for the $4$-handle.

The signs $s^{(i)}$ determine the chirality of these interfaces. The local partition function~\eqref{local Z} of a $+$ patch is holomorphic in $\q$, that is, in the complex structure of $\CC$, and it is anti-holomorphic for a $-$ patch. A cobordism containing only $(+)$-handles therefore defines a \emph{chiral} interface, which supports a chiral algebra ${\rm VOA}[W]$, and a cobordism containing only $(-)$-handles defines an anti-chiral interface. The prototype is the $0$-handle $h^0_+$, namely $\C^2$ with the Nekrasov $\Omega$-background. It gives the chiral boundary condition of the Virasoro TQFT whose boundary algebra is ${\rm Vir}_b$, with $b^2=\epsilon_1^{(m)}/\epsilon_2^{(m)}$. More precisely, the $0$-handle prepares a state $\ket{h^0_+}\in\mathscr H_{S^3_b}$. In the position basis $\{\ket{a}\}$, the parameter $a=i\hbar\sigma$, with $\hbar\equiv\sqrt{\epsilon_1\epsilon_2}$ and $\sigma$ the Liouville momentum, specifies the Dirichlet boundary value of the Coulomb-branch scalar on $B^4$. The Dirichlet prescription for the vector multiplet~\cite{Dedushenko:2018tgx} gives the wavefunction
\be\label{Nek as wavefunction}
    \braket{a}{h^0_+}=\Psi_{B^4}(a;\q)=\Psi_{\C^2}(a;\q)=\mathcal Z^{\rm D}_{\C^2}\bigl(a;\boldsymbol{\epsilon};\q\bigr)~.
\ee
Its one-loop factors only count the modes of the 4d fields that are compatible with the Dirichlet boundary condition, as detailed in appendix~\ref{app.oneloop}; the remaining modes of the vector multiplet, which are supported on the cut, give the gluing measure in~\eqref{resolution identity} below. Similarly, $h^4_-$ gives the anti-chiral boundary condition, and $\langle h^4_-| a\rangle$ is the corresponding Dirichlet wavefunction, including the anti-holomorphic block.

\medskip
\noindent
{\bf Gluing.} Following the Kirby decomposition~\eqref{signed handles}, the supersymmetric partition function on $\CM_4$ takes the form
\be\label{Z cobordisms}
    \mathcal{Z}_{\CM_4} = \bra{h^4_{s^{(0)}}} \hat W_{N-2}\circ\cdots\circ \hat W_{1} \ket{h^0_{s^{(m)}}}~.
\ee
To compose the cobordisms explicitly, we use the supersymmetric polarisation of~\cite{Dedushenko:2018aox, Dedushenko:2018tgx}, in which the vector multiplet obeys Dirichlet boundary conditions on the slice. For $p>0$ and a single $SU(2)$ gauge factor the states are then labelled by the constant Coulomb parameter $a=i\hbar\sigma$ and by discrete data $\nu$ on $\CN_3$: a torsion holonomy $\nu\in\Z_p$ for $L(p,q)$, up to simultaneous Weyl reflection. For $S^2\times S^1$ one must specify the flux, the continuous variable and its contour separately.%
\footnote{There are two distinct backgrounds on $S^2\times S^1$, corresponding to the twisted index and the superconformal index. This will not be important in this paper, where we focus on $\CN_3=L(p,q)_b$ a squashed lens space, whose 3d $\CN=2$ backgrounds are unique up to $\CQ$-exact deformations~\protect\cite{Closset:2013vra}.} The identity on $\mathscr{H}_{\CN_3}$ decomposes as
\be\label{resolution identity}
    \mathbf{1}_{\CN_3}=\frac12\sum_{\nu}\int_{\R} d\sigma\;\mu_{\CN_3}(a,\nu)\;|a,\nu\rangle\langle a,\nu|~,
\ee
where $1/2$ accounts for the simultaneous Weyl reflection $(\sigma,\nu)\mapsto(-\sigma,-\nu)$. The gluing measure $\mu_{\CN_3}$ is the one-loop determinant of the 3d vector multiplet on $\CN_3$. For $S^3_b$ this gives the Virasoro TQFT measure~\eqref{gluing measure S3b intro}~\cite{Collier:2023fwi}. The lens-space measure is given in~\eqref{gluing N3}. Inserting~\eqref{resolution identity} on every slice, \eqref{Z cobordisms} becomes
\be\label{Z M4 glued}
\begin{split}
    \mathcal{Z}_{\CM_4}&=\sum_{\{\nu_k\}}\int_{\R^{N-1}}\prod_{k=1}^{N-1}\left[\frac{d\sigma_k}{2}\,\mu_{\CN_3^{[k]}}(a_k,\nu_k)\right]\\
    &\quad\times\big\langle h^4\big|a_{N-1},\nu_{N-1}\big\rangle\left(\prod_{i=1}^{N-2}\big\langle a_{i+1},\nu_{i+1}\big|\h W_i\big|a_i,\nu_i\big\rangle\right)\big\langle a_1,\nu_1\big|h^0\big\rangle~,
\end{split}
\ee
with the product ordered from right to left, and with trivial $\nu_1$ and $\nu_{N-1}$, since the first and last slices are three-spheres. Here the handles are in their Morse ordering, rather than the cyclic ordering around $\partial\Delta$ of~\eqref{gluing law a}. We expect the matrix element of $W_i$ to implement the shifts~\eqref{gluing law a} and to contain the local factor of the corresponding patch. A shift by a real equivariant weight generally takes $a$ off $i\R$. Thus a derivation by successive integrations would require a prescription for the shifted cycles and any crossed poles. We take the resulting single-integral expression as the abelianised localisation ansatz~\cite{Bershtein:2015xfa, Festuccia:2018rew, Bonelli:2020xps,Lundin:2021zeb,Lundin:2023tzw}, schematically
\be
    \mathcal{Z}_{\CM_4}=\frac12\int_{\R} d\sigma\sum_{\mathfrak{m}\in\mathbb{Z}^N \atop \sum_i\mathfrak{m}_i\mathbf u_i=0}\prod_{i=0}^{N-1} \mathcal Z_{\C^2}\big(a^{(i)};\boldsymbol{\epsilon}^{(i)};\q^{(i)}\big)~,
\ee
in which the measures $\mu_{\CN_3^{[k]}}$ combine with the Dirichlet one-loop factors of the patches into the one-loop determinant on $\CM_4$, as we show for the doubles in subsection~\ref{CFT:subsec gluing} and appendix~\ref{app.oneloop}. This schematic formula displays the integral-flux sector. For an adjoint bundle the restrictions to the slices need not determine the bulk class $w_2(E)$. In particular, a non-zero class may have trivial restriction. We return to this important subtlety in sections~\ref{sec:VOA corner} and~\ref{sec.global}.

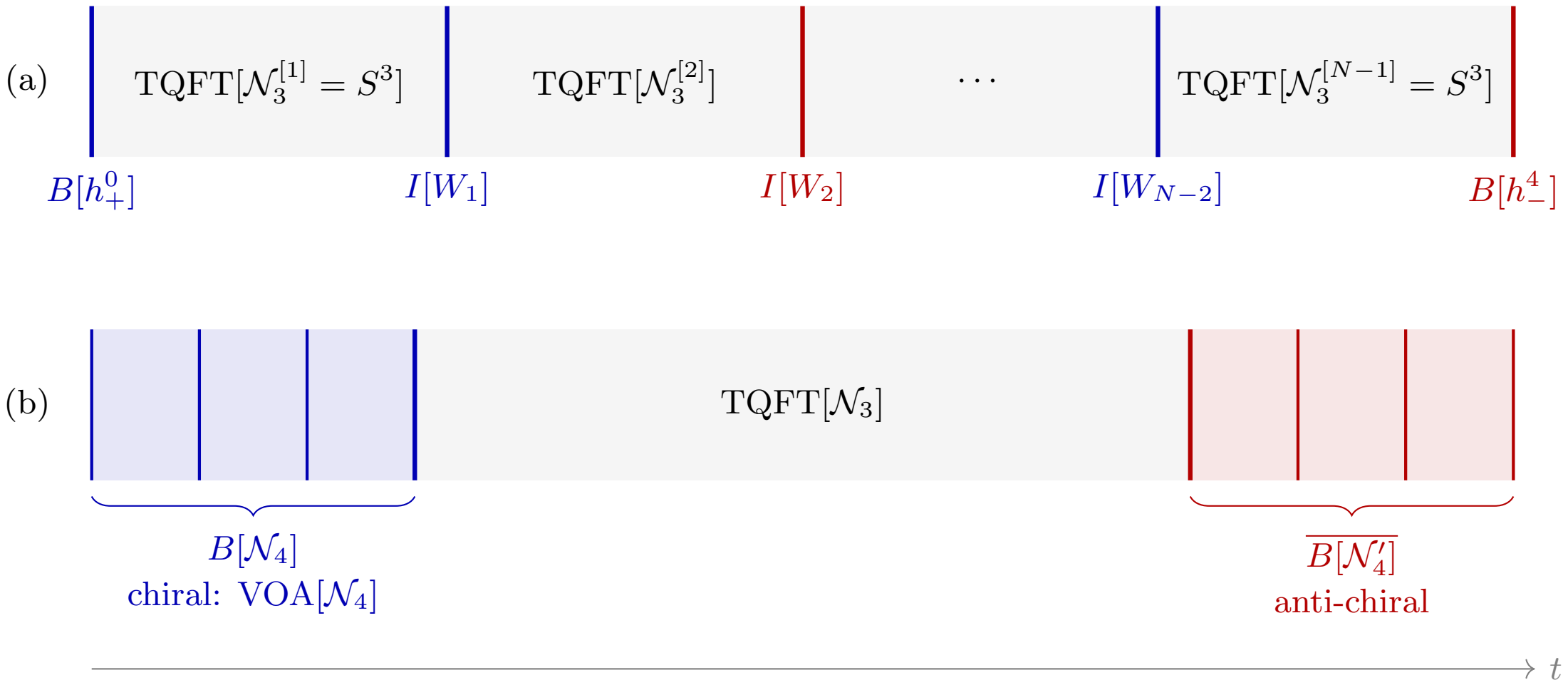
\begin{figure}[t]
\centering
\colorlet{plusc}{blue!70!black}
\colorlet{minusc}{red!70!black}
\begin{tikzpicture}[every node/.style={font=\footnotesize}]
  \def\H{1.4}
  \def\W{3.3}
  \fill[gray!8] (0,0) rectangle (4*\W,\H);
  \foreach \i/\c in {0/plusc, 1/plusc, 2/minusc, 3/plusc, 4/minusc}{
    \draw[very thick, \c] (\i*\W,0) -- (\i*\W,\H);}
  \node at (0.5*\W,0.5*\H) {${\rm TQFT}[\CN_3^{[1]}=S^3]$};
  \node at (1.5*\W,0.5*\H) {${\rm TQFT}[\CN_3^{[2]}]$};
  \node at (2.5*\W,0.5*\H) {$\cdots$};
  \node at (3.5*\W,0.5*\H) {${\rm TQFT}[\CN_3^{[N-1]}=S^3]$};
  \node[plusc, below] at (0,0) {$B[h^0_+]$};
  \node[plusc, below] at (\W,0) {$I[W_1]$};
  \node[minusc, below] at (2*\W,0) {$I[W_2]$};
  \node[plusc, below] at (3*\W,0) {$I[W_{N-2}]$};
  \node[minusc, below] at (4*\W,0) {$B[h^4_-]$};
  \node at (-0.6,0.5*\H) {(a)};
  \begin{scope}[yshift=-3.0cm]
    \fill[plusc!10] (0,0) rectangle (3.0,\H);
    \fill[gray!8] (3.0,0) rectangle (4*\W-3.0,\H);
    \fill[minusc!10] (4*\W-3.0,0) rectangle (4*\W,\H);
    \foreach \x in {0,1,2}{\draw[thick, plusc] (\x,0) -- (\x,\H);}
    \draw[very thick, plusc] (3.0,0) -- (3.0,\H);
    \foreach \x in {2,1,0}{\draw[thick, minusc] (4*\W-\x,0) -- (4*\W-\x,\H);}
    \draw[very thick, minusc] (4*\W-3.0,0) -- (4*\W-3.0,\H);
    \node at (2*\W,0.5*\H) {${\rm TQFT}[\CN_3]$};
    \draw[decorate, decoration={brace, mirror, amplitude=5pt}, plusc] (0,-0.15) -- (3.0,-0.15)
      node[midway, below=6pt, align=center] {$B[\CN_4]$\\ chiral: ${\rm VOA}[\CN_4]$};
    \draw[decorate, decoration={brace, mirror, amplitude=5pt}, minusc] (4*\W-3.0,-0.15) -- (4*\W,-0.15)
      node[midway, below=6pt, align=center] {$\overline{B[\CN_4']}$\\ anti-chiral};
    \node at (-0.6,0.5*\H) {(b)};
  \end{scope}
  \draw[->, gray] (0,-4.75) -- (4*\W+0.2,-4.75) node[right] {$t$};
\end{tikzpicture}
\caption{\label{fig:functorial} The signed handle decomposition~\eqref{signed handles} as a sequence of interfaces between 3d TQFTs on $\CC\times\R_t$, with $\CC$ suppressed and $t$ the value of the Morse function $f$. Each region is ${\rm TQFT}[\CN_3^{[k]}]$ for a slice $\CN_3^{[k]}$. Each vertical line is the interface $I[W_k]$ of a 2-handle, or the boundary condition of a 0- or 4-handle. It is chiral (blue) for a $+$ handle and anti-chiral (red) for a $-$ handle. (a) One possible interleaving of chiral and anti-chiral interfaces is shown. (b) For bipartite signs, the chiral interfaces fuse into a chiral boundary condition $B[\CN_4]$ of ${\rm TQFT}[\CN_3]$, with $\CN_3=\partial\CN_4$, and the anti-chiral ones into $\overline{B[\CN_4']}$. CFT$[\CM_4]$ is then the full slab.}
\end{figure}

\medskip
\noindent
{\bf Fusing interfaces.} When the chiral interface of a $+$ 2-handle is fused with another chiral interface below it, the integral over the intermediate Coulomb parameter becomes a discrete sum over the flux through the new invariant sphere $D_j$, which is a $(++)$ sphere. In the 3d language, the fused interface is obtained by summing over the lines of the intermediate TQFT that stretch between the two interfaces, and its chiral algebra is an extension of the product of the two boundary algebras by the modules on which these lines end~\cite{Feigin:2018bkf}. This is how the algebras ${\rm VOA}[\CN_4]$ arise from the flux sums of the localisation formula, as we explain in detail in section~\ref{sec:VOA corner}. Fusing a chiral interface with an anti-chiral one is a different operation: the flux sum through the corresponding $(+-)$ sphere pairs holomorphic with anti-holomorphic data, as in a non-chiral 2d CFT --- this will be discussed in section~\ref{sec.4}.

\medskip
\noindent
{\bf Bipartite four-manifolds.} For general signs, chiral and anti-chiral interfaces can be interleaved along~\eqref{signed handles}, and $\mathcal{Z}_{\CM_4}$ need not factorise into holomorphic and anti-holomorphic data on $\CC$, as depicted in figure~\ref{fig:functorial}(a). For the equivariant Donaldson--Witten twist on $\CM_4$,  all the signs are $+$, and the local instanton factors depend holomorphically on $\q$. A statement about the integrated partition function also requires control of zero modes and the integration cycle. In the rest of this paper, we focus on bipartite signs as shown in figure~\ref{fig:functorial}(b), for which we can fuse all the chiral interfaces first:
\be\label{B N4 def}
    \big|B[\CN_4]\big\rangle=\h W_{k}\cdots\h W_1\big|h^0_+\big\rangle\in\mathscr{H}_{\CN_3}~,\qquad\quad \mathcal{Z}_{\CM_4}=\big\langle\overline{B[\CN_4']}\,\big|\,B[\CN_4]\big\rangle_{{\rm TQFT}[\CN_3]}~,
\ee
where $k$ is the number of $+$ 2-handles and $\CN_3=\CN_3^{[k+1]}$ is the slice that separates the two halves of $\CM_4$ as in~\eqref{M4 split def}. In the 3d language, $B[\CN_4]$ is a chiral boundary condition of ${\rm TQFT}[\CN_3]$, with boundary algebra ${\rm VOA}[\CN_4]$, which we will construct in section~\ref{sec:VOA corner}. Then, in section~\ref{sec.4}, we will define ${\rm CFT}[\CM_4]$ as ${\rm TQFT}[\CN_3]$ on $\CC\times I$, the 3d TQFT squeezed between the chiral and the anti-chiral boundary conditions --- the interval can be squeezed by topological invariance, and the resulting 2d field theory has the chiral algebra ${\rm VOA}[\CN_4]\otimes\overline{{\rm VOA}[\CN_4']}$ and a partition function~\eqref{B N4 def}, by construction.

For the Pestun $S^4$, this is the AGT correspondence formulated in the formalism of Dedushenko~\cite{Dedushenko:2018tgx}, with Liouville theory viewed as the Virasoro TQFT on $\CC\times I$ between a chiral and an anti-chiral ${\rm Vir}_b$ boundary~\cite{Alday:2009aq, Collier:2023fwi}, and~\eqref{Z M4 glued} reduces to the Pestun partition function~\cite{Pestun:2007rz, Dedushenko:2018tgx}:
\be\label{eq.sec2.ZS4}
    \mathcal{Z}_{S^4}= \big\langle\overline{B[\C^2]}\,\big|\,B[\C^2]\big\rangle_{{\rm TQFT}[S^3_b]} = \int_0^\infty d\sigma\,\mu_{S^3_b}(a)\, \big\langle\overline{B[\C^2]}\,\big| a\big\rangle \big\langle a \big|\,B[\C^2]\big\rangle~,
\ee
where the wavefunctions are the Nekrasov partition functions of~\eqref{Nek as wavefunction}.

\medskip
\noindent
{\bf Line and surface operators --- preview.} The 3d slices $\CN_3^{(t)}$ can also support supersymmetric line operators, and supersymmetric surface defects can wrap the invariant spheres $D_j$. A half-BPS loop of the 3d $\CN=2$ vector multiplet along a curve $\gamma\subset\CN_3$, times a closed curve $\gamma_\CC\subset\CC$, is a codimension-four defect of the 6d theory~\cite{Alday:2009fs} --- that is, a line of ${\rm TQFT}[\CN_3]$ along $\gamma_\CC$, at the position of the slice. In the gluing formula~\eqref{Z M4 glued}, a Wilson loop acts diagonally on the states $|a,\nu\rangle$, while a 't~Hooft loop acts by shifts of $a$ and $\nu$. Squeezing the whole configuration of figure~\ref{fig:functorial} along $\R_t$ gives a two-dimensional theory on $\CC$, which for bipartite signs is the ${\rm CFT}[\CM_4]$ above.\footnote{For general signs this theory need not factorise into chiral and anti-chiral halves; for the equivariant Donaldson--Witten twist the fixed-point construction is chiral, so `CFT$[\CM_4]$' is really VOA$[\CM_4]$ in that case.} In this limit, the line becomes a Verlinde line --- that is, a topological defect line of ${\rm CFT}[\CM_4]$ (see~{\it e.g.}~\cite{Drukker:2010jp, Chang:2018iay}) --- as we will see explicitly in subsection~\ref{CFT:subsec lines}.

The same codimension-four defect can instead sit at a point $x\in\CC$ and wrap one of the $T^2$-invariant spheres $D_j\subset\CM_4$. In $T[\CC]$ it is then a surface operator~\cite{Alday:2009fs, Gomis:2014eya}, while in ${\rm CFT}[\CM_4]$ it is a local field at $x$. On $S^4$, these surface defects insert the degenerate fields of Liouville theory. On a general $\CM_4$, the two kinds of invariant spheres play different roles, as we will see in sections~\ref{subsec:VOA fusion} and~\ref{CFT:subsec lines} --- in short, defects on a $(++)$ sphere give us the chiral currents that extend products of Virasoro algebras to the full ${\rm VOA}[\CN_4]$, while defects on a $(+-)$ sphere insert degenerate fields of CFT$[\CM_4]$, as on the four-sphere.%
\footnote{Surface operators of Gukov--Witten type, which arise instead from codimension-two defects of the 6d theory wrapping a surface in $\CM_4$ times all of $\CC$~\cite{Alday:2010vg}, are not considered in this paper.}

\section{The chiral algebra \texorpdfstring{${\rm VOA}[\CN_4]$}{VOA[N4]}}\label{sec:VOA corner}

In this section, we study $\CN_4$, the holomorphic half of the doubled four-manifold $\CM_4$, and its boundary $\CN_3$. We first discuss its geometry, the 4d gauge flux sectors, the state $\CN_4$ prepares in the Hilbert space of ${\rm TQFT}[\CN_3]$, and the associated gluing measure. We then explain our proposal for the chiral algebra ${\rm VOA}[\CN_4]$ and give it a 3d TQFT derivation, at a physical level of rigour. Throughout, we work with the minimal VOA, leaving its extensions, which depend on choices of global structure, to section~\ref{sec.global}.

\subsection{Geometry and topology of the filling \texorpdfstring{$\CN_4$}{N4}}\label{subsec:N4 geometry}

\begin{figure}[t]
\centering
\colorlet{plusc}{blue!70!black}
\begin{tikzpicture}[scale=1.05, every node/.style={font=\footnotesize}]
  \coordinate (A) at (-0.357,3.0);   
  \coordinate (p1) at (0,2.0);
  \coordinate (p2) at (1.3,0.6);
  \coordinate (pk) at (4.3,0.6);
  \coordinate (pk1) at (5.6,2.0);
  \coordinate (B) at (5.957,3.0);    
  \fill[plusc!10] (A) -- (p1) -- (p2) -- (pk) -- (pk1) -- (B) -- cycle;
  \node[plusc] at (2.8,1.85) {\normalsize $\CN_4$};
  \draw[gray!60, thick] (A) -- (-0.5,3.4);
  \draw[gray!60, thick] (B) -- (6.1,3.4);
  \draw[very thick] (p1) -- (p2) node[midway, below left=-1pt] {$D_1\,(n_1)$};
  \draw[very thick, dotted] (p2) -- (pk) node[midway, below=2pt] {$D_2,\cdots,D_{k-1}$};
  \draw[very thick] (pk) -- (pk1) node[midway, below right=-1pt] {$D_k\,(n_k)$};
  \draw[very thick] (p1) -- (A) node[pos=0.45, left] {$D_0\ (\mathbf u_0)$};
  \draw[very thick] (pk1) -- (B) node[pos=0.45, right] {$D_{k+1}\ (\mathbf u_{k+1})$};
  \foreach \P in {p1,p2,pk,pk1}{ \fill[plusc] (\P) circle (2.2pt); }
  \node[plusc, right=2pt] at (p1) {$p_v^{(1)}$};
  \node[plusc, above right=-1pt] at (p2) {$p_v^{(2)}$};
  \node[plusc, above left=-1pt] at (pk) {$p_v^{(k)}$};
  \node[plusc, left=2pt] at (pk1) {$p_v^{(k+1)}$};
  \draw[thick, dashed] (A) -- (B);
  \node[above] at (2.8,3.05) {$\CN_3=\partial\CN_4\cong L(p,q)$};
  \draw[thick] (2.8,2.9) -- (2.8,3.1);
  \node[gray, below] at (1.2,2.98) {$D^2\times S^1$};
  \node[gray, below] at (4.4,2.98) {$D^2\times S^1$};
  \draw[thick, fill=white] (A) circle (2.4pt);
  \draw[thick, fill=white] (B) circle (2.4pt);
\end{tikzpicture}
\caption{\label{fig:open chain} The orbit polygon of $\CN_4$. The part of the boundary inherited from $\partial\Delta$ is an open chain with vertices $p_v^{(j)}$ ($s^{(j)}=1$ for all $j$), with the edges representing compact invariant spheres $D_j$ with self-intersections $n_j$. The open edges $D_0$ and $D_{k+1}$ represent discs. The dashed arc is the cut, $\CN_3=\partial\CN_4\cong L(p,q)$, with $p/q=[-n_1,\cdots,-n_k]$. Splitting it at an interior point (shown as a tick) gives us its genus-one Heegaard splitting into two solid tori $D^2\times S^1$, glued along the $T^2$ fibre over the tick. Their cores are the orbits over the endpoints of the arc (open circles), $D_0\cap\CN_3$ and $D_{k+1}\cap\CN_3$, and their meridians are the circles generated by $\mathbf u_0$ and $\mathbf u_{k+1}$. }
\end{figure}
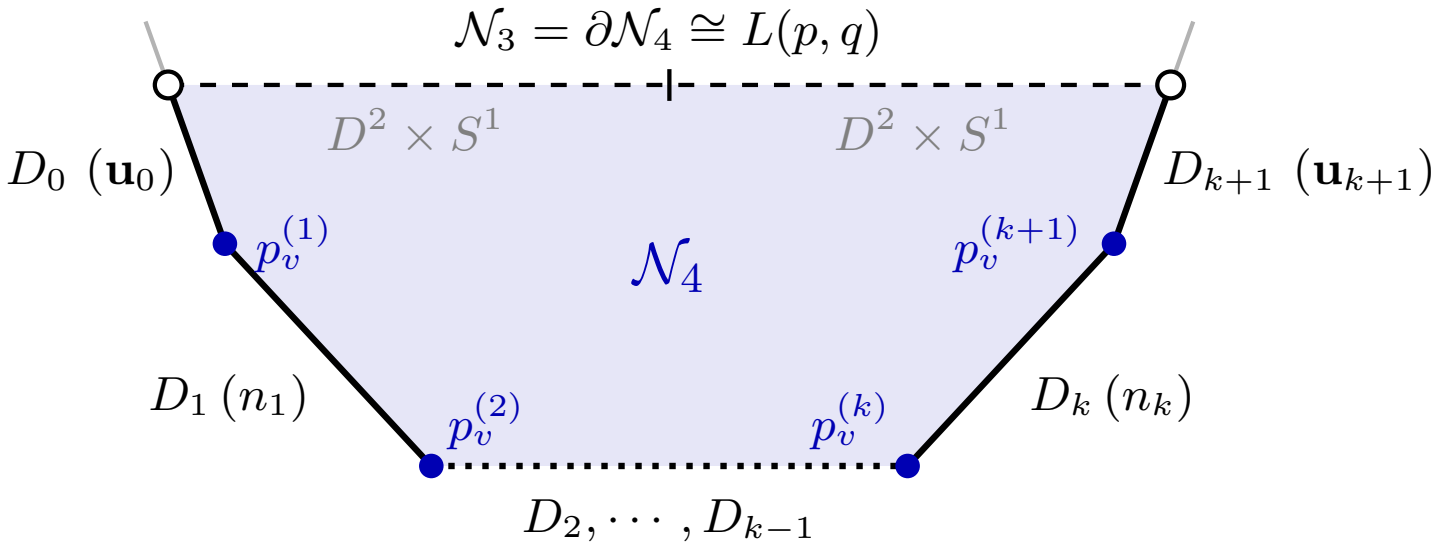

Let $\CN_4$ be a simply-connected Pestunised four-manifold with boundary, with signs $s^{(i)}=+$ only. Its orbit `polygon' is a half-disc bounded by the open chain of edges of $\partial\Delta$, as shown in figure~\ref{fig:open chain}, giving us a four-dimensional filling of the boundary three-manifold $\CN_3$. We relabel the vertices locally as $p_v^{(1)},\cdots,p_v^{(k+1)}$ and the compact invariant spheres as $D_1,\cdots,D_k$. Keeping the conventions of section~\ref{subsec: susy Kirby}, $D_j$ joins $p_v^{(j)}$ to $p_v^{(j+1)}$, and near $p_v^{(i)}$ we have $D_{i-1}=\{z_1^{(i)}=0\}$ and $D_i=\{z_2^{(i)}=0\}$. The two remaining invariant curves, $D_0$ and $D_{k+1}$, are discs in $\CN_4$. They are the $+$ halves of the two $(+-)$ spheres of $\CM_4$ that cross the cut, and their boundary circles are the cores of the Heegaard splitting of $\CN_3=\partial\CN_4$ into two solid tori whose meridians are the circles generated by $\mathbf{u}_0$ and $\mathbf{u}_{k+1}$, respectively, as explained around~\eqref{slices lens}.

Since the chain $\partial \Delta$ is open, we can orient the normal vectors $\mathbf{u}_i$ so that $\det(\mathbf{u}_{i-1},\mathbf{u}_i)=1$ for $i=1,\cdots,k+1$. Then $\tau^{(i)}=1$ at every fixed point of $\CN_4$, and the gluing law~\eqref{gluing law eps} across $D_j$ is that of $\CO(n_j)\rightarrow\mathbb{P}^1$:
\be\label{N4 gluing}
    \boldsymbol\epsilon^{(j+1)}=\big(\epsilon_2^{(j)}-n_j\,\epsilon_1^{(j)}~,\;-\epsilon_1^{(j)}\big)~,\qquad n_j=\frac{\epsilon_2^{(j)}}{\epsilon_1^{(j)}}+\frac{\epsilon_1^{(j+1)}}{\epsilon_2^{(j+1)}}~.
\ee
The intersection form $Q\equiv Q_{\CN_4}$ on $H_2(\CN_4,\Z)\cong\Z^k$ is the restriction of~\eqref{intersection form}, namely:
\be\label{Q N4}
    Q_{jl}=D_j\cdot D_l\equiv n_j\,\delta_{jl}+\delta_{|j-l|,1}~,
\ee
so that $\chi(\CN_4)=k+1$ and $\sigma(\CN_4)$ is the signature of $Q$. 
In the following, we assume that {\it $Q$ is negative definite}, that is,
\be\label{Q negative}
    Q(\lambda,\lambda)=\sum_{j,l=1}^k\lambda_j\,Q_{jl}\,\lambda_l<0\qquad\text{for all}\quad \lambda\in\R^k\setminus\{0\}~,
\ee
or equivalently $b_2^+(\CN_4)=0$ and $\sigma(\CN_4)=-k$. This will guarantee that the gauge flux sums, to be discussed below, converge as $\q$-series. Fillings that are not negative definite, such as the holomorphic half $D(\CO(0))$ of $S^2\times S^2$, are left for future work~\cite{Closset:2026partII}.

The local charts glue holomorphically, so $\CN_4$ is a complex surface, and its canonical class $\CK$ obeys $\CK\cdot D_j=-2-n_j$ by adjunction. The boundary three-manifold is the lens space slice~\eqref{slices lens} that crosses $D_0$ and $D_{k+1}$:
\be\label{N3 lens}
    \CN_3=\partial\CN_4\cong L(p,q)~,\qquad p=|\det Q|>0~, \qquad  q=|\det Q'|~,
\ee
with $Q'$ the intersection form of $D_2,\cdots,D_k$ (and $q=1$ for $k=1$, $q=0$ for $k=0$), so that for $k\geq1$
\be
    \frac pq=[-n_1,\cdots,-n_k]\equiv-n_1-\cfrac{1}{-n_2-\cfrac{1}{\ddots-\cfrac{1}{-n_k}}}~.
\ee
For $p>1$, reading the chain backwards replaces $q$ by $q^{-1}$ mod $p$, which gives the same oriented lens space. The important examples for us are:
\bea
    &\CN_4=B^4~, \quad && k=0~, \qquad &&\CN_3=S^3=L(1,0)\cong L(1,1)~,\\
    &\CN_4=D(\CO(-p))~,  \quad && k=1~, \qquad &&\CN_3=L(p,1)~,\\
    &\CN_4=X^{\rm tr}_{A_{p-1}}~,  \quad && k=p-1~, \qquad &&\CN_3=L(p,p-1)~,
\eea
where $X^{\rm tr}_{A_{p-1}}$ denotes the truncated minimal resolution. For $p\geq2$, the two non-empty examples resolve the actions $(\omega,\omega)$ and $(\omega,\omega^{-1})$ respectively, with $\omega$ a primitive $p$-th root of unity. At $p=1$ the one-sphere cap is the blow-up of a smooth point. The last one is the $A_{p-1}$ chain of $(-2)$-spheres, the crepant resolution of the $A_{p-1}$ du Val singularity.  We often denote a cap by its non-compact local model, writing for example $\CN_4=\C^2$ for the equivariant ball. In the empty chain convention $p=1$ and $q=q'=0$ in the weight formulae. All flux vectors, end vectors $\mathfrak e_1,\mathfrak e_k$ and the shifts $r_1,r_k$ (defined below) are then understood to vanish.

\medskip\noindent
{\bf Equivariant parameters.} The two invariant discs $D_0$ and $D_{k+1}$ provide a natural frame for the $T^2$-action near the boundary. Instead of~\eqref{v global}, let us parametrise the Killing vector by its components along the two circles that degenerate on those curves,
\be\label{eps global N4}
    v= \epsilon_1\, v_{\mathbf u_0}+\epsilon_2\, v_{\mathbf u_{k+1}}~.
\ee
Since $\det(\mathbf u_0,\mathbf u_{k+1})=p$, the vectors $v_{\mathbf u_0}$ and $v_{\mathbf u_{k+1}}$ generate a sublattice of index $p$ of $\Lambda_{T^2}$, that is, a $p$-fold cover of $T^2$, which acts by the standard rotations on the universal cover $S^3_b\subset\C^2$ of $\CN_3$. Indeed, $\CN_4$ is a resolution, not necessarily minimal, of $\C^2/\Z_p$, and the compact spheres are its exceptional divisors, so that for $k\geq1$ their complement in the truncated model is identified with $(B^4\setminus\{0\})/\Z_p$, with $B^4\subset\C^2$ the unit ball and $\Z_p$ acting as $(z_1,z_2)\mapsto(\omega^q z_1,\omega z_2)$ for $\omega=e^{2\pi i/p}$. Here we use coordinates such that $D_0=\{z_1=0\}$ and $D_{k+1}=\{z_2=0\}$ near the boundary, and $v$ lifts to $\epsilon_1\partial_{\phi_1}+\epsilon_2\partial_{\phi_2}$. Thus $\CN_3=S^3_b/\Z_p\cong L(p,q)_b$, with
\be\label{bdy eps}
    b^2\equiv\frac{\epsilon_1}{\epsilon_2}~,\qquad \epsilon_+\equiv \epsilon_1+\epsilon_2~,\qquad \hbar\equiv\sqrt{\epsilon_1\epsilon_2}~.
\ee
By~\eqref{local eps}, the local parameters at the two ends of the chain are
\be\label{eps ends}
    \boldsymbol\epsilon^{(1)}=\big(\epsilon_1-q\,\epsilon_2~,\;p\,\epsilon_2\big)~,\qquad\quad \boldsymbol\epsilon^{(k+1)}=\big(p\,\epsilon_1~,\;\epsilon_2-q'\epsilon_1\big)~,
\ee
which are the weights of the invariant monomials in the two end charts $(z_1z_2^{-q},\,z_2^p)$ and $(z_1^p,\,z_2z_1^{-q'})$, respectively. Here $q'\equiv|\det Q''|$, with $Q''$ the intersection form of $D_1,\cdots,D_{k-1}$ (and $q'=1$ for $k=1$, $q'=0$ for $k=0$), so that $qq'=1$ mod $p$. The other local parameters follow from~\eqref{N4 gluing}. For instance, $\boldsymbol\epsilon^{(1)}=\boldsymbol\epsilon$ for $\CN_4=\C^2$, and
\be\label{eps Op}
    \boldsymbol\epsilon^{(1)}=\big(\epsilon_1-\epsilon_2~,\;p\,\epsilon_2\big)~,\qquad\quad \boldsymbol\epsilon^{(2)}=\big(p\,\epsilon_1~,\;\epsilon_2-\epsilon_1\big) \qquad 
    \text{for }\; \CN_4=D(\CO(-p))~.
\ee
From now on, $\boldsymbol\epsilon=(\epsilon_1,\epsilon_2)$ always denotes these boundary parameters. Since the mirror half $\overline{\CN_4}$ has the same boundary, these also serve as global parameters for $\CM_4$, and $b$ is then the squashing parameter of the cut $\CN_3=L(p,q)_b$.

\subsection{Flux sectors and the boundary state}\label{subsec:wavefunction}

When we cut $\CM_4$ along $\CN_3=L(p,q)_b$, we impose Dirichlet boundary conditions on the 4d $\CN=2$ vector multiplet~\cite{Dedushenko:2018aox, Dedushenko:2018tgx}. This corresponds to a constant boundary value $a\in\C$ of the Coulomb-branch scalar, and to the restriction to $\CN_3$ of the abelianised gauge field, which is flat. For an $SU(2)$ bundle $E=L\oplus L^{-1}$ with $L$ a line bundle, 
this flat connection is labelled by the holonomy of $L$ around the generator of $\pi_1(\CN_3)\cong\Z_p$, namely $e^{2\pi i\nu/p}$ with 
\be\label{holon nu}
\nu\in\Z_p\cong H^2(\CN_3,\Z)~,
\ee
 up to the Weyl reflection $\nu\rightarrow-\nu$; these are essentially the labels $\nu$ of section~\ref{subsec: functorial AGT}. In the interior, the gauge bundle has the fluxes~\eqref{mi flux def} through the compact spheres $D_j$. These are summed over at fixed 't~Hooft flux, as we now explain.

\medskip\noindent
{\bf $SO(3)$ bundles and 't~Hooft flux.} The vector multiplet is sensitive to the gauge group $SO(3)=SU(2)/\Z_2$, so that the gauge bundle $E$ can be an $SO(3)$ bundle which does not lift to an $SU(2)$ bundle. The matter multiplets, on the other hand, only see the centre of $SU(2)$ in combination with the centres of the flavour symmetry groups and, on a non-spin $\CN_4$, with the spin structure. For instance, the half-hypermultiplet of $T[\CC_{0,3}]$ in the trifundamental $(\mathbf 2,\mathbf 2,\mathbf 2)$ is invariant under the simultaneous action of the centres of two of the three $SU(2)$ factors. A gauge bundle that does not lift to $SU(2)$ is therefore allowed, provided that the flavour backgrounds compensate for it. The obstruction to the lift is the second Stiefel--Whitney class
\be
    w_2(E)\in H^2(\CN_4,\Z_2)~,
\ee
which measures the flux of the centre $\Z_2$ through two-cycles. Physically, it is the 't~Hooft flux, a magnetic flux which is invisible to fields in the adjoint representation but which probes such as the fundamental Wilson line can detect as a sign.  
 On the localisation locus, the gauge bundle reduces to its maximal torus. For an $SU(2)$ bundle $E=L\oplus L^{-1}$, we have the fluxes~\eqref{mi flux def}, namely $\mathfrak m_j=\int_{D_j}c_1(L)$, which are integers. For an $SO(3)$ bundle, only the adjoint bundle $\R \oplus L^2$ needs to exist, so that $L^2$ is a genuine line bundle while $L$ itself may not be. The fluxes $\mathfrak m_j=\frac12\int_{D_j}c_1(L^2)$ are then half-integers, and
\be\label{w2 of m}
    w_2(E)=c_1(L^2)\ \ {\rm mod}\ 2 = 2\mathfrak m\ \ {\rm mod}\ 2~,
\ee
so that the bundles admitting an $SU(2)$ lift are those with $\mathfrak m\in\Z^k$. In the localisation formula on $\CN_4$, we therefore allow $\mathfrak m\in\frac12\Z^k$, and $w_2=2\mathfrak m$ mod $2$ is the 't~Hooft flux through the spheres $D_j$. The class $w_2$ gives a partial label of the state prepared by $\CN_4$. A choice of global structure will arise when we glue $\CN_4$ to its mirror image, because the gluing will determine which 't~Hooft fluxes are summed over on $\CM_4$. We  make the simplest such choice in section~\ref{sec.4} and discuss the general case in section~\ref{sec.global}.

\medskip\noindent
{\bf Flux sectors.} Tensoring the root line bundle $L^2$ with the square of a line bundle supported on the compact spheres shifts $\mathfrak m$ by an element of $Q\Z^k$. Since this leaves~\eqref{w2 of m} and the boundary data invariant, these fluxes are always summed over in the localisation formula. The states prepared by $\CN_4$ are therefore labelled by $a$ and by a \emph{flux sector}
\be\label{sectors}
    \rho\;\equiv\; [\mathfrak m]=\mathfrak m+Q\Z^k\;\;\in\;\tfrac12\Z^k/Q\Z^k\;\cong\;\Gamma^\ast/\Gamma~,\qquad\quad \Gamma\equiv\big(H_2(\CN_4,\Z),\,-2Q\big)~,
\ee
an element of a finite abelian group of order $2^kp$. The flux sector $\rho$ is the basic label of the states prepared by $\CN_4$ --- and of the modules of ${\rm VOA}[\CN_4]$, as we will see below. It determines both the boundary holonomy and the 't~Hooft flux, and for even $p$ it carries more information than that pair. We also find it convenient to parametrise the flux  $\mathfrak m$ by the dual homology class
\be\label{lambda hat def}
    \hat\lambda\equiv-2Q^{-1}\mathfrak m\;\in\;Q^{-1}\Z^k\subset H_2(\CN_4,\Q)~,\qquad\quad \mathfrak m=-\tfrac12Q\hat\lambda~,
\ee
in terms of which the shifts above are $\hat\lambda\rightarrow\hat\lambda+2\Z^k$, so that $\rho=[\hat\lambda]\in Q^{-1}\Z^k/2\Z^k$. Since $-\frac12\hat\lambda\in\Gamma^*$, this is the second description indicated in~\eqref{sectors}, which identifies the flux sectors with the discriminant group of the lattice of two-cycles with the pairing $-2Q$. We will constantly use two invariants of a flux sector, namely its 't~Hooft flux through the compact spheres,
\be\label{sector invariants 1}
    w_2(\rho)\equiv 2\mathfrak m \;\;{\rm mod}\;2\;\in H^2(\CN_4,\Z_2)\cong\Z_2^k~,
 \ee
whose restriction need not vanish for even $p$, and the holonomy of the root bundle,
\be\label{sector invariants 2}
    r(\rho)\equiv -p\,\hat\lambda_1\;\;{\rm mod}\;p\;\in H^2(\CN_3,\Z)\cong\Z_p~,
\ee
which does not depend on the representative $\hat\lambda \in \rho$. Note that  $\hat\lambda$ is integral if and only if $r(\rho)=0$,%
\footnote{\label{fn:tridiagonal} If $\hat\lambda_1\in\Z$, the successive rows of $Q\hat\lambda=-2\mathfrak m\in\Z^k$ give $\hat\lambda_2,\hat\lambda_3,\cdots\in\Z$, since $Q$ is tridiagonal with unit off-diagonal entries.} 
 and that \eqref{sector invariants 2} is the holonomy of $L^2$, the flat connection on $\CN_3$ seen by the $W$-bosons. For $SU(2)$ bundles, the holonomy $\nu$ of $L$ is defined as in~\eqref{holon nu}, with $r=2\nu$ mod $p$, while for $SO(3)$ bundles only $r$ is defined. 
The flux sectors with $w_2(\rho)=0$ are the $SU(2)$ bundles, which form the subgroup $\Z^k/Q\Z^k\cong H^2(\CN_3,\Z)\cong\Z_p$.  

\medskip
\noindent
In general, we find that the flux sectors fit in the short exact sequence:
\be\label{sectors sequence}
0\;\longrightarrow\;H^2(\CN_3,\Z)\cong \Z_p \;\longrightarrow\;\tfrac12\Z^k/Q\Z^k
\;\xrightarrow{\;w_2\;}\;H^2(\CN_4,\Z_2)\cong \Z_2^k\;\longrightarrow\;0~,
\ee
giving us an extension of the abelian group of 't~Hooft fluxes by the group of boundary holonomies. At fixed $w_2$ the sectors form a torsor for $\Z_p$. Translation by a boundary class $\nu$ shifts $r$ by $2\nu$. Thus for odd $p$ the pair $(r,w_2)$ determines $\rho$ uniquely. For even $p$ the parity of $r$ is the restriction of $w_2$ to the cut, and each compatible pair has two lifts. For $k\geq1$ the Smith form of $Q$ is ${\rm diag}(1,\ldots,1,p)$ up to signs, since the minor with rows $1,\ldots,k-1$ and columns $2,\ldots,k$ has determinant one. Hence the sector group is $\Z_2^{k-1}\oplus\Z_{2p}$, and~\eqref{sectors sequence} does not split for even $p$. For $D(\CO(-2))$, for instance, $\mathfrak m\in\{0,\frac12,1,\frac32\}$ mod $2$, and the four flux sectors are indexed by $\Z_4$, the non-trivial extension of $\Z_2$ by $\Z_2$. The same group also fits in a complementary sequence~\eqref{sectors sequence CS}, with $H_2(\CN_4,\Z_2)$ as the subgroup and the root holonomy $r$ as the quotient map, which is the one seen by the 7d theory (subsection~\ref{subsec:CS slab}). The sum over the 't~Hooft fluxes upon gluing is much like the sum over spin structures of a fermionic CFT, and in some examples this will be precisely its two-dimensional interpretation.%
\footnote{Let us already mention that having flux sectors indexed by a non-trivial extension is deeply related to the relative nature of the 6d theory, as the 3d theory $\mathbf{TQFT}[\CN_3]$ is itself relative when $H^2(\CN_3, \Z_2)$ is non-trivial.}

\medskip\noindent
{\bf The boundary state.} In the language of subsection~\ref{subsec: functorial AGT}, the state prepared by $\CN_4$ has the components
\be
    \Psi_{\CN_4}(a, \rho; \q) \equiv \big\langle a, \rho \, \big|   B[\CN_4] \big\rangle~,
\ee
labelled by the boundary value $a$ and by the flux sector $\rho$. For $k\geq1$ the sector $\rho$ contains more information than the boundary data $(a,r)$. Thus $\big|B[\CN_4]\big\rangle$ is not, strictly speaking, a single vector in $\mathscr H_{\CN_3}$. For fixed $(a,r)$ the $2^k$ components differ by $\rho\mapsto\rho+[\tfrac12Q\ell]$ with $\ell\in H_2(\CN_4,\Z_2)$, using any integral lift in this formula. The class $w_2$ changes by $Q\ell$ mod $2$, which may vanish for non-zero $\ell$. This is a manifestation of the relative nature of the 6d theory --- these are the components of the boundary state of the relative chiral algebra $\mathbf{VOA}[\CN_4]$ --- and we will explain in section~\ref{sec.global} how they assemble into the states of an absolute theory.  
By supersymmetric localisation at the fixed points, $\Psi_{\CN_4}$ is a sum over gauge fluxes in the sector $\rho$. For the line bundle $L=\CO(-\frac12\sum_j\hat\lambda_jD_j)$, the local Coulomb-branch parameters are
\be\label{bdy frame}
a^{(i)}(a,\mathfrak m)=a-\tfrac12\hat\lambda_{i-1}\,\epsilon_1^{(i)}-\tfrac12\hat\lambda_i\,\epsilon_2^{(i)}~,\qquad \hat\lambda_0=\hat\lambda_{k+1}=0~,
\ee
which solve~\eqref{gluing law a}. The conditions $\hat\lambda_0=\hat\lambda_{k+1}=0$ fix the equivariant lift of $L$ so that the non-compact curves $D_0$ and $D_{k+1}$ do not contribute, and $a$ is then the value of the Coulomb parameter at the boundary. The wavefunction then reads:
\be\label{cap state}
    \Psi_{\CN_4}(a,\rho;\q)=\sum_{\mathfrak m\in \rho}\;\prod_{i=1}^{k+1}\mathcal Z^{\rm D}_{\C^2}\big(a^{(i)}(a,\mathfrak m);\boldsymbol\epsilon^{(i)};\q\big)~.
\ee
Each flux contributes a product of local Nekrasov partition functions, whose vector multiplet one-loop factors are those of the Dirichlet boundary condition~\cite{Dedushenko:2018tgx}. At the fixed point $p_v^{(i)}$, the vector multiplet contributes $1/\Gamma_2^{\rm loc}(\epsilon^{(i)}_1+\epsilon^{(i)}_2\pm2a^{(i)}\,|\,\boldsymbol\epsilon^{(i)})$, and each weight $x$ of a hypermultiplet contributes $\Gamma_2^{\rm loc}(x^{(i)}\,|\,\boldsymbol\epsilon^{(i)})$; for instance, $x=m_f\pm a$ for a fundamental hypermultiplet of mass $m_f$ (see appendix~\ref{app.oneloop}). For $\CN_4=\C^2$, this is the wavefunction~\eqref{Nek as wavefunction}.

\medskip\noindent
{\it Classical contributions and conformal weights.} At the $i$-th fixed point, the classical factor of the Nekrasov partition function is
\be\label{local weight}
    Z^{\rm cl}_{\C^2}\big(a^{(i)};\boldsymbol\epsilon^{(i)};\q\big)=\q^{-\frac{(a^{(i)})^2}{\epsilon_1^{(i)}\epsilon_2^{(i)}}}=\q^{\,\Delta^{(i)}-\frac14Q_{b_i}^2}~,\qquad\quad
    \Delta^{(i)}\equiv \frac{\big(\epsilon_1^{(i)}+\epsilon_2^{(i)}\big)^2-4\big(a^{(i)}\big)^2}{4\,\epsilon_1^{(i)}\epsilon_2^{(i)}}~,
\ee
where $Q_{b_i}\equiv b_i+b_i^{-1}$. The Liouville weight $\Delta^{(i)}$ corresponds to the local momentum $a^{(i)}/(i\hbar_i)$, with $\hbar_i=\sqrt{\epsilon_1^{(i)}\epsilon_2^{(i)}}$, at central charge $c_{(i)}=1+6Q_{b_i}^2$. Before we include the finite background counterterm of subsection~\ref{subsec.5.1}, the leading exponent of $\q$ in each term of~\eqref{cap state} is $\sum_i\big(\Delta^{(i)}-\frac14Q_{b_i}^2\big)$. It simplifies thanks to two identities which follow from~\eqref{bdy frame} and~\eqref{N4 gluing}:
\be\label{charges add}
    \sum_{i=1}^{k+1}\frac{\big(a^{(i)}\big)^2}{\epsilon_1^{(i)}\epsilon_2^{(i)}}
    =\frac{a^2}{p\,\epsilon_1\epsilon_2}+\frac14Q(\hat\lambda,\hat\lambda)~,\qquad
    \sum_{i=1}^{k+1}\frac{\big(\epsilon_1^{(i)}+\epsilon_2^{(i)}\big)^2}{4\,\epsilon_1^{(i)}\epsilon_2^{(i)}}
    =\frac{\epsilon_+^2}{4p\,\epsilon_1\epsilon_2}+\frac14\CK^2~,
\ee
with $\CK^2=\CK^TQ^{-1}\CK\leq0$. The first identity separates the boundary `momentum' $a$ from the fluxes, and the second one determines the central charge of ${\rm VOA}[\CN_4]$ --- see~\eqref{c VOAN4 0} below. Together, they imply that the local conformal weights add up to
\be\label{weight additivity}
    \sum_{i=1}^{k+1}\Delta^{(i)}\big(a^{(i)}(a,\mathfrak m)\big)=\Delta_\partial(a)-\frac14Q(\hat\lambda,\hat\lambda)~,
    \qquad\quad
    \Delta_\partial(a)\equiv\frac14\CK^2+\frac1p\Big(\frac{Q_b^2}{4}+\sigma^2\Big)~.
\ee
That is, the total weight is the sum of the weight $\Delta_\partial(a)$ which is independent of the flux at fixed filling, and of
\be\label{Qll def}
    -\tfrac14Q(\hat\lambda,\hat\lambda)=-\int_{\CN_4}{\rm ch}_2(E)=-\tfrac14\int_{\CN_4}p_1({\rm ad}\,E)\;\geq0~,
\ee
the (generally fractional) instanton number carried by the magnetic fluxes of the abelianised bundle $E=L\oplus L^{-1}$, which is rational because $L$ is flat but non-trivial on the $\CN_3$ boundary. Since $Q$ is negative definite by assumption, \eqref{Qll def} grows quadratically with the flux, so that each power of $\q$ receives contributions from finitely many fluxes and~\eqref{cap state} is a well-defined $\q$-series.

\medskip\noindent
{\it One-loop contributions.} At a fixed point with $\epsilon_1^{(i)}\epsilon_2^{(i)}<0$, which always occurs for $k\geq1$, the local one-loop factor is only defined by analytic continuation. The product over the fixed points is always well-defined, however. By an identity of equivariant characters proven in appendix~\ref{app.oneloop}, each hypermultiplet weight $x$ with flux $v$ contributes
\be\label{oneloop orbifold}
    \psi^{\rm hyp}_{\CN_4}(x,v)\equiv\prod_{i=1}^{k+1}\Gamma_2^{\rm loc}\big(x^{(i)}\,\big|\,\boldsymbol\epsilon^{(i)}\big)=\frac{G_{c(v)}(x)}{E_v(x)}~,
\ee
where $G_{c}$ is the one-loop determinant of the orbifold $\C^2/\Z_p$ obtained by contracting the compact spheres, in the holonomy sector $c\in\Z_p$ determined by the flux, and $E_v(x)$ is a rational function, the \emph{edge factor}, which accounts for the finitely many modes supported on the compact spheres; see~\eqref{CFT:cone G} below and~\eqref{app:eq:hemi} in appendix~\ref{app:subsec modes}. We take the right-hand side of~\eqref{oneloop orbifold} as the definition of the perturbative part of~\eqref{cap state}. The edge factors will be reinterpreted as the structure constants of a VOA extension in subsection~\ref{subsec:VOA def}.

\subsection{The gluing measure}\label{subsec:measure}

To glue $\CN_4$ to another four-manifold along $\CN_3$, we need to insert the resolution of the identity~\eqref{resolution identity} on $\mathscr H_{\CN_3}$. Since the boundary state is a family of $2^k$ vectors, the corresponding pairing sums over all the $2^kp$ flux sectors,
\be\label{resolution identity rho}
    \mathbf 1_{\CN_3}=\frac12\sum_\rho\int_\R d\sigma\;\mu_{\CN_3}(a,\rho)\;|a,\rho\rangle\langle a,\rho|~.
\ee
Strictly speaking, the sum over the $2^k$ sectors with the same boundary data is not part of the identity on $\mathscr H_{\CN_3}$. It pairs the components of the two relative boundary states diagonally, and these components carry a residual topological sector which ${\rm TQFT}[\CN_3]$ does not see. For instance, for the blow-up of $\C^2$, $\CN_3=S^3$ and $\mathscr H_{\CN_3}$ is that of the Virasoro TQFT, while the two flux sectors also carry the two Urod modules. We explain this in section~\ref{sec.global}, where~\eqref{resolution identity rho} is the default choice~\eqref{default global}.
While the wavefunction~\eqref{cap state} is a meromorphic function of $a$, and special states such as the vacuum of ${\rm VOA}[\CN_4]$ sit at imaginary $\sigma$, only the states with real $\sigma$ enter~\eqref{resolution identity rho}. These are the \emph{normalisable} states, normalisable to a delta function in $\sigma$ as for a free particle on a line or for the primaries of Liouville theory with real momentum. They will make up the spectrum of CFT$[\CM_4]$ as we will see in section~\ref{sec.4}. The \emph{gluing measure} $\mu_{\CN_3}$ is the density in~\eqref{resolution identity rho}. It is the part of the one-loop determinant of the 4d vector multiplet on $\CM_4$ which is not accounted for by the Dirichlet wavefunctions of the two halves, namely the regularised product over the modes of the roots that are supported on the cut; in 3d terms, it is the one-loop determinant of the 3d $\CN=2$ vector multiplet on $L(p,q)_b$~\cite{Imamura:2012rq, Alday:2012au, Closset:2018ghr}. We derive it in appendix~\ref{app.oneloop}.

At the two ends of the chain $\partial\Delta$, \eqref{bdy frame} reads $a^{(1)}=a-\frac p2\hat\lambda_1\epsilon_2$ and $a^{(k+1)}=a-\frac p2\hat\lambda_k\epsilon_1$, so that the root $2a$ is shifted by integer multiples of $\epsilon_2$ and of $\epsilon_1$, namely
\be\label{r of rho}
r_1\equiv -p\,\hat\lambda_1~,\qquad r_k\equiv -p\,\hat\lambda_k~,\qquad\quad r(\rho)\equiv r_1 \mod p~,\qquad r_k= q'\, r_1 \mod p~,
\ee
with $r_1,r_k\in\Z$, $q q'=1$ mod $p$, and $r(\rho)$ the boundary holonomy~\eqref{sector invariants 2}. (For $p$ even, $r$ mod $2$ is the restriction of $w_2(E)$ to $\CN_3$.) We find
\be\label{gluing N3}
\mu_{\CN_3}(a,\rho)=(-1)^{\sum_j 2\mathfrak m_j}\;4\,\sinh\!\Big[\frac{\pi}{p}\big(2b\sigma-i\,r_1\big)\Big]\,
\sinh\!\Big[\frac{\pi}{p}\Big(\frac{2\sigma}{b}-i\,r_k\Big)\Big]~,
\ee
for any flux $\mathfrak m\in\rho$.%
\footnote{For $b^2\in\mathbb Q$, $L(p,q)_b$ is a supersymmetric Seifert manifold, and~\eqref{gluing N3} can be compared with the 3d vector-multiplet determinant computed from the Seifert fibering operators~\protect\cite{Closset:2018ghr}. If $\CN_4$ is spin, the two agree in the spin structure on $\CN_3$ that extends over $\CN_4$; for the $A_{p-1}$ chain, this reproduces the result of~\protect\cite{Imamura:2012rq}. If $\CN_4$ is not spin, they differ by a flux-dependent sign: $\CN_4$ then induces a spin$^c$ structure on its boundary, and~\eqref{gluing N3} should be the 3d determinant in the corresponding background.}
Under $\hat\lambda\rightarrow\hat\lambda+2\Z^k$, $r_1$ and $r_k$ shift by multiples of $2p$ and the sign does not change, so that~\eqref{gluing N3} does not depend on the representative $\mathfrak m$. It does depend on $\rho$, however, and not only on $r(\rho)$: the lifts of $r_1$ and $r_k$ to $\Z$ are correlated with each other, and with the sign, through the flux. Equivalently, the measure is a product of the $S^3_{b_i}$ measures of the $\C^2$ patches, divided by a factor $4\sin^2$ for each compact sphere along which two patches are glued, see~\eqref{gluing local}.

\medskip\noindent
For $\CN_4=D(\CO(-p))$, for instance, $r_1=r_k=-2\mathfrak m$, and
\be\label{gluing Op}
\mu_{L(p,1)_b}(a,\rho)=(-1)^{2\mathfrak m}\;4\,\sinh\!\Big[\frac{\pi}{p}\big(2b\sigma+2i\,\mathfrak m\big)\Big]\,
\sinh\!\Big[\frac{\pi}{p}\Big(\frac{2\sigma}{b}+2i\,\mathfrak m\Big)\Big]~.
\ee
The measure~\eqref{gluing N3} is invariant under the Weyl reflection $(\sigma,\rho)\rightarrow(-\sigma,-\rho)$, like the wavefunction itself, and it has three properties that will be important when gluing. First, it is not positive in general. For the blow-up $D(\CO(-1))$, whose boundary is $S^3_b$, \eqref{gluing Op} gives $\mu=(-1)^{2\mathfrak m}\mu_{S^3_b}$: this is \emph{minus} the Liouville measure in the sector $\mathfrak m\in\frac12+\Z$ that contains the vacuum of ${\rm VOA}[D(\CO(-1))]$, where the Dirichlet determinant of the vector multiplet is purely imaginary, while the determinant on the closed manifold is positive. Secondly, for $2r\neq 0$ mod $p$ the measure is not real, with $\overline{\mu_{\CN_3}(a,\rho)}=\mu_{\CN_3}(a,-\rho)$ for real $\sigma$. This reflects the fact that the natural pairing on $\mathscr{H}_{\CN_3}$ is bilinear rather than sesquilinear. Finally, the measure is proportional to the vacuum row of the modular $\mathsf S$-matrix of ${\rm VOA}[\CN_4]$, with the normalisation given in~\eqref{CFT:S vac}.

\subsection{The chiral algebra and its modules}\label{subsec:VOA def}

We are now ready to explain our proposal for ${\rm VOA}[\CN_4]$, the chiral algebra corresponding to the 6d SCFT on $\CN_4$.  By the local AGT correspondence, each summand of~\eqref{cap state} is a product of Dirichlet one-loop factors and a conformal block of the product of the Virasoro algebras of the fixed points,
\be\label{V product def}
    V\equiv\bigotimes_{i=1}^{k+1}{\rm Vir}_{b_i}~,\quad \qquad  b_i^2\equiv\epsilon_1^{(i)}/\epsilon_2^{(i)}~,
\ee
in the $V$-module 
\be
\mathcal W_{\mathfrak m}(a)\equiv\bigotimes_i\mathcal V^{(b_i)}_{\sigma^{(i)}_{\mathfrak m}}~,\qquad \sigma^{(i)}_{\mathfrak m}\equiv\frac{a^{(i)}(a,\mathfrak m)}{i\hbar_i}~,
\ee
where $\mathcal V^{(b_i)}_{\sigma^{(i)}_{\mathfrak m}}$ has highest weight $\Delta^{(i)}=Q_{b_i}^2/4+(\sigma^{(i)}_{\mathfrak m})^2$ as in~\eqref{local weight}. The modules $\mathcal W_{\mathfrak m}(a)$ are indexed by $a\in\C$ and $\mathfrak m\in\frac12\Z^k$, modulo the Weyl symmetry.
 The boundary condition $B[\CN_4]$ supports a single chiral algebra ${\rm VOA}[\CN_4]\supset V$, a conformal extension of $V$ with stress-energy tensor~\cite{Feigin:2018bkf, Dedushenko:2017tdw}
 \be\label{T of V def}
 T=\sum_iT_{(i)}~,
 \ee
  and the flux sum~\eqref{cap state} assembles the one-loop weighted $V$-blocks into a single conformal block of ${\rm VOA}[\CN_4]$.

\medskip\noindent
{\bf The chiral algebra.} The identity operator of VOA$[\CN_4]$ sits at the local vacuum of every fixed point, $a^{(i)}=-\frac12(\epsilon_1^{(i)}+\epsilon_2^{(i)})$, which by~\eqref{bdy frame} means:
\be\label{vacuum sector}
    a_{\rm vac}=-\tfrac12\epsilon_+~,\qquad\quad \mathfrak m_{\rm vac}=\tfrac12\CK~,\qquad\quad\hat\lambda_{\rm vac}=-\kappa~,\qquad\kappa\equiv Q^{-1}\CK~.
\ee
This is the flux of the positive-chirality spinor bundle $S^+=\CK^{\frac12}\oplus\CK^{-\frac12}$ when $\CN_4$ is spin, and in general that of the $SO(3)$ bundle $\Omega^{2,+}$ of self-dual two-forms. We naturally measure the flux from the vacuum by writing $\hat\lambda=\lambda-\kappa$, that is:
\be\label{m of lambda}
    \mathfrak m=\frac12(\CK-Q\lambda)~.
\ee
The class $\lambda$ is integral precisely in the $2^k$ flux sectors with the boundary holonomy of the vacuum, and there it counts how many times each sphere $D_j$ is wrapped. We use $\hat\lambda$, measured from the trivial bundle, in the gauge-theory formulas, and $\lambda$, measured from the vacuum, for the chiral algebra. For $\lambda\in\Z^k_{\geq0}$, with $\lambda_0=\lambda_{k+1}=0$, the local Coulomb parameter at $p_v^{(i)}$ is $a^{(i)}=-\tfrac12\big((1+\lambda_{i-1})\epsilon_1^{(i)}+(1+\lambda_i)\epsilon_2^{(i)}\big)$. Thus $\sigma^{(i)}_{\mathfrak m}=\tfrac i2\big((1+\lambda_{i-1})b_i+(1+\lambda_i)b_i^{-1}\big)$. We take $b_i=\epsilon_1^{(i)}/\hbar_i$.

Following~\cite{Feigin:2018bkf, Gukov:2025dol}, we propose that the chiral algebra is an extension of \eqref{V product def} by degenerate modules:
\be\label{VOA min}
{\rm VOA}[\CN_4]=\bigoplus_{\lambda\in2\Z^k_{\geq0}}\CX_{\lambda}~,\qquad\quad\CX_{\lambda}\equiv \bigotimes_{i=1}^{k+1}\mathcal L^{(b_i)}_{\langle 1+\lambda_{i-1},\,1+\lambda_i\rangle}~,
\ee
where $\mathcal L_{\langle n,n'\rangle}^{(b)}$ denotes the irreducible degenerate ${\rm Vir}_b$ modules.%
\footnote{Note that the sum in~\protect\eqref{VOA min} is over $\lambda\in2\Z^k_{\geq0}$, while the wavefunction~\protect\eqref{cap state} sums over all the fluxes in a sector. At the vacuum momentum, the fluxes with some $\lambda_j<0$ give Verma modules at the momenta of singular vectors of those with $\lambda\geq0$, by the Weyl reflection of the local momenta; this is shown by the character identity~\protect\eqref{vac character} below.} 
Since $\lambda\in2\Z^k$ shifts the flux by an element of $Q\Z^k$, all the summands lie in the flux sector of the vacuum, $\rho=[\mathfrak m_{\rm vac}]$. The fields $\CX_\lambda$ also exist for $\lambda\notin2\Z^k$, but they lie in other flux sectors, which only depend on $\lambda$ mod $2$, and they are in general not mutually local with the rest of the algebra; adjoining some of them, when this is consistent, gives more general extensions VOA$[\CN_4, \mathsf L]$ as we will show in section~\ref{sec.global} --- see~\eqref{VOA main result}.

\medskip
\noindent
By~\eqref{weight additivity}, the summands of~\eqref{VOA min} have the conformal weights
\be\label{VOA weights}
    h(\CX_{\lambda})=-\frac14\,Q(\lambda,\lambda)+\frac12\,\CK\cdot\lambda~,
\ee
independently of $\boldsymbol\epsilon$; this is the instanton number of the flux measured from the vacuum flux. For $\lambda\in2\Z^k$ it is an integer, so that ${\rm VOA}[\CN_4]$ is a bosonic vertex algebra with integer conformal weights (in section~\ref{sec.global} we will also allow for fermionic VOAs).  As for any extension, its stress-energy tensor is still given by~\eqref{T of V def} and thus its central charge is
\be\label{c VOAN4 0}
    c = \sum_ic_{(i)}=\chi(\CN_4)+6\CK^2+\frac6p Q_b^2~,\qquad Q_b\equiv b+b^{-1}~,
\ee
where we used the second identity in~\eqref{charges add}. 
Thanks to the relation $\CK^2=2\chi(\CN_4)+3\sigma(\CN_4)-\frac2p-12\,s(q,p)$~\cite{gompf1998handlebody, bhupal2026gompf}, this can be rewritten as
\be\label{c VOAN4}
    c=13\,\chi(\CN_4)+18\,\sigma(\CN_4)+ c_{\CN_3}~, \qquad  c_{\CN_3=L(p,q)_b} \equiv\frac6p\big(b^2+b^{-2}\big)-72\,s(q,p)~,
\ee
with $s(q,p)$ the Dedekind sum
\be\label{Dedekind sum}
    s(q,p)\equiv\sum_{j=1}^{p-1}\Big(\!\Big(\frac jp\Big)\!\Big)\Big(\!\Big(\frac{qj}p\Big)\!\Big)~,\qquad\quad
    ((x))\equiv\begin{cases} x-\lfloor x\rfloor-\frac12~, & x\notin\Z~,\\ 0~, & x\in\Z~.\end{cases}
\ee
For instance, $s(1,p)=(p-1)(p-2)/12p$, and $s(q,p)=0$ for $p=1$.
 Note that~\eqref{c VOAN4} generalises~\eqref{c of M4 DW} by adding a contribution for the boundary $\CN_3$. 
 Note also that $\chi(\CN_4)=k+1$ and $\sigma(\CN_4)=-k$ for a negative-definite chain of $k$ spheres, so that 
 \be
 c=13-5k+\frac6p\big(b^2+b^{-2}\big)-72\,s(q,p)~,
 \ee
 which reduces to the Liouville central charge for $k=0$ (and hence $p=1$).

 Finally, for generic $b$, each $\mathcal L_{\langle n,n'\rangle}^{(b)}$ is the Verma module $\mathcal V_{\langle n,n'\rangle}$ modulo its singular vector at level $nn'$~\cite{DiFrancesco:1997nk}, and expanding the product over the fixed points one finds the vacuum character
\be\label{vac character}
    \chi_{{\rm VOA}[\CN_4]}=\chi_{a_{\rm vac},\,\rho_{\rm vac}}-\chi_{a'_{\rm vac},\,\rho'_{\rm vac}}~,\qquad\quad a'_{\rm vac}\equiv-\tfrac12(\epsilon_2-\epsilon_1)~,\qquad \rho'_{\rm vac}\equiv\big[\tfrac12\CK+\mathfrak e_1\big]~,
\ee
in terms of the generic characters defined in~\eqref{Mas} below, with $\mathfrak e_1=(1,0,\cdots,0)$. This suggests that ${\rm VOA}[\CN_4]$ is the quotient of the generic module at the vacuum momentum by the one at $a'_{\rm vac}$, just as the Virasoro vacuum module is $\mathcal V_{\langle1,1\rangle}/\mathcal V_{\langle1,-1\rangle}$.

\medskip\noindent
{\bf Generic ${\rm VOA}[\CN_4]$ modules.} Recall that the masses and flavour fluxes of $T[\CC]$ label the external fields inserted at the punctures of $\CC$. For generic values of these parameters, the wavefunction~\eqref{cap state} is a non-trivial conformal block of ${\rm VOA}[\CN_4]$, in which the internal channel (indexed by the dynamical 4d $\CN=2$ vector multiplet) carries the module
\be\label{Mas}
    \mathcal M_{a,\rho}=\bigoplus_{\mathfrak m\in \rho}\mathcal W_{\mathfrak m}(a)~,\qquad\quad
    \chi_{a,\rho}(\q)=\frac{\q^{\Delta_\partial(a)-\frac{c-k-1}{24}}}{\eta(\q)^{k+1}}
    \sum_{\mathfrak m\in \rho}\q^{-\frac14Q(\hat\lambda,\hat\lambda)}~,
\ee
with $\hat\lambda=-2Q^{-1}\mathfrak m$. Here the character follows directly from~\eqref{weight additivity}. At fixed $a$, the generic modules are labelled by the $2^kp$ flux sectors.
These characters are the simplest conformal blocks, namely those for the torus with the trivial puncture. In the 4d $\CN=2$ gauge theory, this is the $\CN=2^*$ theory at the special value of the adjoint mass, the $\CN=4$ point, at which the adjoint hypermultiplet cancels the vector multiplet. Each instanton series then becomes $\prod_{n\geq1}(1-\q^n)^{-1}$, the one-loop factors including the gluing measure cancel out, and the classical factors sum to the theta function of the coset $\rho$. This gives the Vafa--Witten form $\Theta_\rho/\eta^{\chi(\CN_4)}$~\cite{Vafa:1994tf}. Note that, while the characters look like those of $k+1$ free bosons on a lattice, ${\rm VOA}[\CN_4]$ itself is not free as one can see {\it e.g.}~from the one-point functions at a generic mass.

\medskip\noindent
{\bf Modules as endpoints of lines.} The currents of the minimal chiral algebra~\eqref{VOA min} are mutually local, with integer weights, but its modules $\mathcal M_{a,\rho}$ are endpoints of lines coming in from the third direction, as for any chiral boundary condition of a 3d TQFT~\cite{Witten:1988hf, Elitzur:1989nr, Collier:2023fwi}. The chiral algebra itself is the vacuum module and in the 3d picture it sits at the end of the trivial line, while a non-trivial line ending on the boundary at a point of $\CC$ gives a non-vacuum module. A line running parallel to the boundary, along a closed curve in $\CC$, instead acts on the space of conformal blocks as a Verlinde loop operator~\cite{Verlinde:1988sn, Alday:2009fs, Drukker:2009id}.

Due to the relative nature of the 6d SCFT, there are really two kinds of lines at play here. Besides the lines of $\mathbf{TQFT}[\CN_3]$, the modules also sit at the end of lines of a second 3d TQFT, ${\rm CS}[\CN_4]$, obtained by reducing the 7d theory~\eqref{7d TQFT Lag} on $\CN_4$~\cite{Gukov:2025dol}, to be discussed further in section~\ref{sec.global}. Its genuine lines are the 't~Hooft fluxes through the interior spheres, $\ell\in H_2(\CN_4,\Z_2)$, with the spins $-\frac14Q(\lambda,\lambda)$ mod $1$ of the flux terms in~\eqref{weight additivity}, for any lift $\lambda$ of $\ell$. $\mathbf{TQFT}[\CN_3]$ only sees part of the data of a flux sector, namely the boundary momentum $a$ and the boundary holonomy $r(\rho)$, and the rest is carried by the line of ${\rm CS}[\CN_4]$, as in the sequence~\eqref{sectors sequence CS}. A given line of $\mathbf{TQFT}[\CN_3]$ therefore ends on $2^k$ modules, which differ by the lines $\ell$, and whose relative non-locality is not accounted for by $\mathbf{TQFT}[\CN_3]$ alone. This is true even for the trivial line: besides the vacuum module, it ends on the simple-current modules $\CD_{1,1;\ell}$ with $\ell\in H_2(\CN_4,\Z_2)$ defined in~\eqref{deg modules} below, which collect the summands $\CX_\lambda$ with $\lambda=\ell\neq0$ mod $2$. Their vertex operators have the same boundary data as the currents of~\eqref{VOA min}, but they are attached to a non-trivial line of ${\rm CS}[\CN_4]$. 
In this sense, the chiral algebra is \emph{relative}. The relative chiral algebra $\mathbf{VOA}[\CN_4]$ includes all the summands $\CX_\lambda$, $\lambda\in\Z^k_{\geq0}$, and the choice of which of them are adjoined to the local algebra is a choice of global structure, to be discussed in section~\ref{sec.global}. The minimal choice~\eqref{VOA min} is the simplest, and in the notation of that section it is ${\rm VOA}[\CN_4]\equiv{\rm VOA}[\CN_4,0]$.
   
\medskip\noindent
{\bf Degenerate modules.} The vacuum is the first member of a family of modules attached to the degenerate lines of ${\rm TQFT}[\CN_3]$. For $r,s\in\Z_{\geq1}$ and an auxiliary Kac-label vector $n\in\Z^k$ (unrelated to the self-intersections $D_j^2$), consider the boundary momentum and the fluxes
\be\label{deg data}
    a_{r,s}\equiv-\tfrac12\big(r\,\epsilon_1+s\,\epsilon_2\big)~,\qquad
    \mathfrak m(n)\equiv\tfrac12\big(\CK-Q(n-\mathbf 1)\big)-\tfrac12(r-1)\,\mathfrak e_1-\tfrac12(s-1)\,\mathfrak e_k~,
\ee
with $\mathbf 1=(1,\cdots,1)$ and $\mathfrak e_k=(0,\cdots,0,1)$, which generalise~\eqref{vacuum sector} and~\eqref{m of lambda}; equivalently, $\hat\lambda=n-\mathbf 1-\kappa+(r-1)\,Q^{-1}\mathfrak e_1+(s-1)\,Q^{-1}\mathfrak e_k$. By~\eqref{bdy frame}, the local Coulomb parameters take the following form, with positive $n_j$ giving degenerate Kac labels,
\be
    a^{(i)}=-\tfrac12\big(n_{i-1}\,\epsilon_1^{(i)}+n_i\,\epsilon_2^{(i)}\big)~,\qquad n_0\equiv r~,\quad n_{k+1}\equiv s~,
\ee
so that the labels $r$ and $s$ only enter at the two ends of the chain, where the fixed points see the boundary. The sector $[\mathfrak m(n)]$ only depends on $n-\mathbf 1$ mod $2$, which we denote by $\ell\in\Z_2^k\cong H_2(\CN_4,\Z_2)$; for $r=s=1$ it is the class mod $2$ of the $\lambda$ of~\eqref{m of lambda}. We define the degenerate modules:
\be\label{deg modules}
    \CD_{r,s;\ell}\equiv\bigoplus_{\substack{n\in\mathbf 1+\ell+2\Z^k\\ n_j\geq1}}\ \bigotimes_{i=1}^{k+1}\mathcal L^{(b_i)}_{\langle n_{i-1},\,n_i\rangle}~,\qquad \ell\in\Z_2^k~,
\ee
so that $\CD_{1,1;0}={\rm VOA}[\CN_4]$, and $\CD_{1,1;\ell}$ collects the summands $\CX_{\lambda}$ with $\lambda=\ell$ mod $2$. Their characters generalise~\eqref{vac character}. Indeed, for generic $b$,
\be\label{deg character}
    \chi_{\CD_{r,s;\ell}}=\chi_{a_{r,s},\,\rho}-\chi_{a_{-r,s},\,\rho+r\mathfrak e_1}~,\qquad \rho=\big[\mathfrak m(n)\big]~,
\ee
as we show in appendix~\ref{TP:subsec modular}. Every local factor in~\eqref{deg modules} has a singular vector, but in the sum over the fluxes all of them cancel except the one at the end of the chain. In other words, the reducibility of $\CD_{r,s;\ell}$ is a property of the line $\langle r,s\rangle$ of ${\rm TQFT}[\CN_3]$, not of the filling. The $2^k$ modules with the same $(r,s)$ end on the same line of ${\rm TQFT}[\CN_3]$  but they are attached to different lines $\ell$ of ${\rm CS}[\CN_4]$, as discussed above for the generic modules.

\subsection{Algebra extension from fusing interfaces}\label{subsec:VOA fusion}

Let us now explain how~\eqref{VOA min} arises from the 3d picture of section~\ref{subsec: functorial AGT}. Following Feigin and Gukov~\cite{Feigin:2018bkf}, we view ${\rm VOA}[\CN_4]$ as an extension of $V$ by some of its modules, which results from fusing the chiral interfaces at the fixed points. Interestingly, the surface defects of the 6d theory give us the local picture of this extension --- when wrapped on the compact spheres of $\CN_4$ they create the chiral currents, and they create the modules of ${\rm VOA}[\CN_4]$ when wrapped on the two non-compact discs.

Recall from section~\ref{sec.2} that a surface defect of $T[\CC]$ in the representation of dimension $1+n$ of $\mathfrak{su}(2)$, sitting at a point of $\CC$ and along a coordinate plane of $\C^2$, inserts the degenerate field $\langle 1+n,1\rangle$ or $\langle1,1+n\rangle$ of the Virasoro algebra, depending on the plane it wraps~\cite{Alday:2009fs, Drukker:2010jp, Gomis:2014eya}. That is, it shifts the local momentum by $n$ times half the weight transverse to the plane. A compact sphere $D_j$ is a coordinate plane at both of its fixed points. Hence a defect of charge $\lambda_j\geq0$ wrapped on $D_j$ inserts $\langle\,\cdot\,,1+\lambda_j\rangle$ at $p_v^{(j)}$ and $\langle1+\lambda_j,\,\cdot\,\rangle$ at $p_v^{(j+1)}$. By~\eqref{bdy frame} and~\eqref{m of lambda}, wrapping $D_j$ with charge $\lambda_j$ shifts the flux vector from the vacuum by $\delta\mathfrak m=-\tfrac12\lambda_j Q\mathfrak e_j$. In particular, the degree on each adjacent compact sphere changes by $-\lambda_j/2$. The flux sum alone already produces the summands $\CX_\lambda$, as we saw in section~\ref{subsec:VOA def}, and the defects provide the corresponding local operators. A flux through $D_j$ labels the states on $\CN_3$ and has no position on $\CC$, while the defect wrapped on $\{x\}\times D_j$ is the operator at $x\in\CC$ that creates it --- similarly to how a monopole operator creates a magnetic flux through the sphere that surrounds it. The defect picture also explains why the chiral algebra is a sum over $\lambda\geq0$, while the wavefunction~\eqref{cap state} sums over all fluxes. Defect charges are non-negative, and at the vacuum momentum the fluxes with some $\lambda_j<0$ only give the singular vectors of the configurations with $\lambda\geq0$, as in~\eqref{vac character}. Similarly, defects of charges $r-1$ and $s-1$ on the non-compact discs $D_0$ and $D_{k+1}$ give the degenerate modules~\eqref{deg data}, which shift the boundary momentum as well as the end fluxes and therefore cannot be obtained by compact wrappings alone.

In the 3d picture of figure~\ref{fig:functorial}, the handle decomposition of $\CN_4$ presents the 6d theory as a sequence of 3d theories ${\rm TQFT}[\CN_3^{[j]}]$ on slabs $\CC\times I$, separated by chiral interfaces at the fixed points $p_v^{(i)}$, each of which supports ${\rm Vir}_{b_i}$. A defect wrapped on $D_j$ is then a line stretched across the $j$-th slab, which ends on the two interfaces at the two coordinate planes that contain $D_j$. When we squeeze the slab, its two endpoints, which are degenerate fields with non-trivial monodromies, combine into a single operator at a point of $\CC$, with no line attached, provided that their weights add up to an integer --- this is a current of the extended chiral algebra. More generally, when two chiral interfaces $I[W]$ and $I[W']$ are fused, the lines $\lambda$ of the intermediate TQFT that can stretch between them give an extension of the schematic form~\cite{Feigin:2018bkf}
\be\label{VOA gluing}
    {\rm VOA}[W'\circ W]=\bigoplus_{\lambda}M_\lambda[W]\otimes M^\vee_\lambda[W']~,
\ee
where $M_\lambda[W]$ is the ${\rm VOA}[W]$-module on which the line $\lambda$ ends, and $M^\vee_\lambda[W']$ is the module on which the same line ends with the opposite orientation~\cite{Huang:2014ixa}. In our examples, all the lines are self-dual, $M=M^\vee$.

%
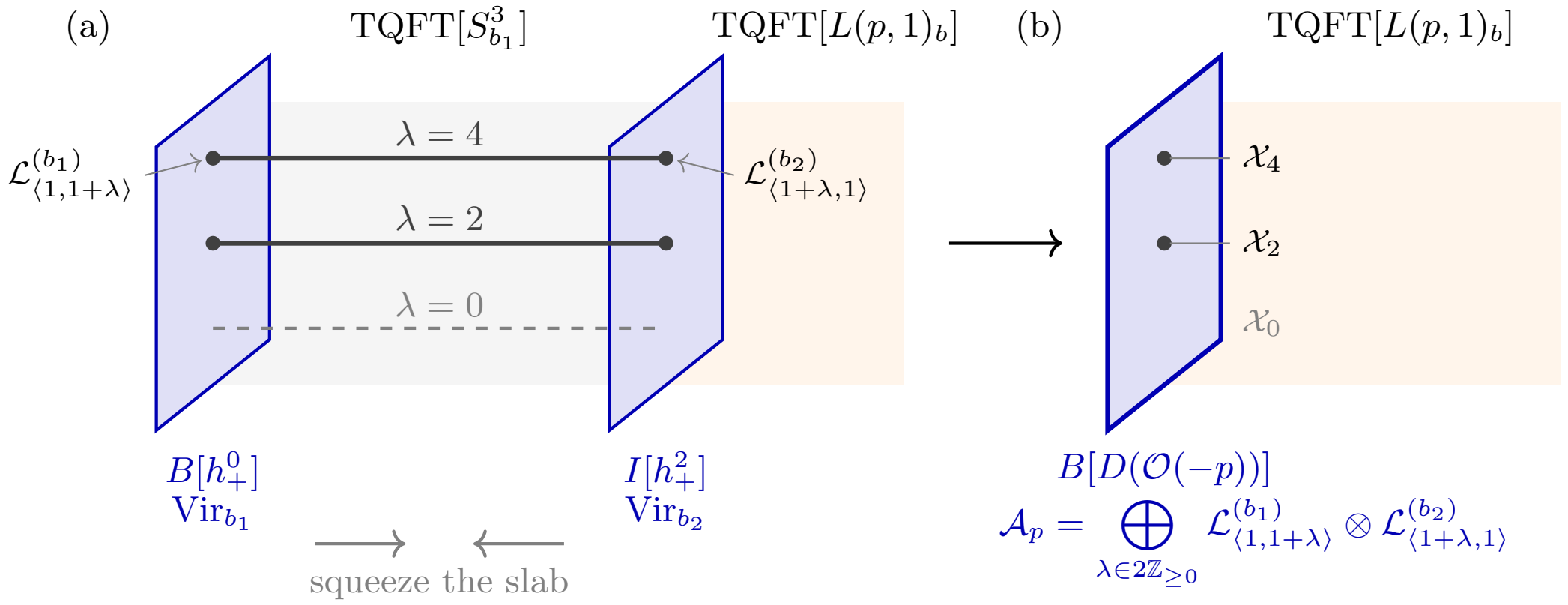
\begin{figure}[t]
\centering
\colorlet{plusc}{blue!70!black}
\tikzset{
  sheet/.style={fill=plusc!12, draw=plusc, thick},
  tline/.style={very thick, black!75},
  triv/.style={thick, gray, dashed},
  endpt/.style={circle, fill=black!75, inner sep=1.3pt},
}
\begin{tikzpicture}[every node/.style={font=\footnotesize}]
  \fill[gray!8] (0.5,0.4) -- (4.5,0.4) -- (4.5,2.9) -- (0.5,2.9) -- cycle;
  \fill[orange!8] (4.5,0.4) -- (6.6,0.4) -- (6.6,2.9) -- (4.5,2.9) -- cycle;
  \node at (2.5,3.55) {${\rm TQFT}[S^3_{b_1}]$};
  \node at (6.0,3.55) {${\rm TQFT}[L(p,1)_b]$};
  \draw[sheet] (0,0) -- (1,0.8) -- (1,3.3) -- (0,2.5) -- cycle;
  \node[plusc, below] at (0.5,-0.05) {$B[h^0_+]$};
  \node[plusc, below] at (0.5,-0.45) {${\rm Vir}_{b_1}$};
  \draw[sheet] (4,0) -- (5,0.8) -- (5,3.3) -- (4,2.5) -- cycle;
  \node[plusc, below] at (4.5,-0.05) {$I[h^2_+]$};
  \node[plusc, below] at (4.5,-0.45) {${\rm Vir}_{b_2}$};
  \draw[triv] (0.5,0.9) -- (4.5,0.9) node[pos=0.5, above=-1pt, gray] {$\lambda=0$};
  \draw[tline] (0.5,1.65) -- (4.5,1.65) node[pos=0.5, above=-1pt] {$\lambda=2$};
  \draw[tline] (0.5,2.4) -- (4.5,2.4) node[pos=0.5, above=-1pt] {$\lambda=4$};
  \foreach \y in {1.65,2.4}{ \node[endpt] at (0.5,\y) {}; \node[endpt] at (4.5,\y) {}; }
  \node[left, font=\scriptsize] at (-0.05,2.25) {$\mathcal L^{(b_1)}_{\langle1,1+\lambda\rangle}$};
  \node[right, font=\scriptsize] at (5.05,2.25) {$\mathcal L^{(b_2)}_{\langle 1+\lambda,1\rangle}$};
  \draw[->, gray, thin] (-0.1,2.25) -- (0.4,2.38);
  \draw[->, gray, thin] (5.1,2.25) -- (4.6,2.38);
  \draw[->, thick, gray] (1.4,-1.0) -- (2.2,-1.0);
  \draw[->, thick, gray] (3.6,-1.0) -- (2.8,-1.0);
  \node[gray] at (2.5,-1.35) {squeeze the slab};
  \node at (-0.6,3.55) {(a)};
  \begin{scope}[xshift=8.4cm]
    \fill[orange!8] (0.5,0.4) -- (4.0,0.4) -- (4.0,2.9) -- (0.5,2.9) -- cycle;
    \node at (2.5,3.55) {${\rm TQFT}[L(p,1)_b]$};
    \draw[sheet, very thick] (0,0) -- (1,0.8) -- (1,3.3) -- (0,2.5) -- cycle;
    \foreach \y/\l in {1.65/2, 2.4/4}{ \node[endpt] at (0.5,\y) {}; \node[right, font=\scriptsize] at (1.05,\y) {$\CX_{\l}$}; \draw[gray, thin] (0.55,\y) -- (1.08,\y); }
    \node[gray, right, font=\scriptsize] at (1.05,0.95) {$\CX_0$};
    \node[plusc, below] at (0.5,-0.05) {$B[D(\CO(-p))]$};
    \node[plusc, below, align=center] at (1.3,-0.45) {$\CA_p=\displaystyle\bigoplus_{\lambda\in 2\Z_{\geq0}}\mathcal L^{(b_1)}_{\langle1,1+\lambda\rangle}\otimes \mathcal L^{(b_2)}_{\langle 1+\lambda,1\rangle}$};
    \node at (-0.6,3.55) {(b)};
  \end{scope}
  \draw[->, thick] (7.0,1.65) -- (8.0,1.65);
\end{tikzpicture}
\caption{\label{fig:extension squeeze} Fusing chiral interfaces for the cap
$D(\CO(-p))=h^0_+\cup h^2_+$, with each blue sheet a copy of $\CC$ and the Morse direction running horizontally. (a)~A degenerate line $\lambda$ of ${\rm TQFT}[S^3_{b_1}]$ stretches between the chiral boundary $B[h^0_+]$ and the chiral interface $I[h^2_+]$, ending on the modules shown; the trivial line $\lambda=0$ is dashed. (b)~Squeezing the slab gives the boundary $B[D(\CO(-p))]$, on which each stretched line becomes a field in the summand $\CX_\lambda$ of the boundary chiral algebra $\CA_p$ in~\protect\eqref{Ap}.}
\end{figure}

\medskip
\noindent
{\bf Extension for a single sphere.} Consider first the cap $\CN_4=D(\CO(-p))$, which has two fixed points and one sphere $D_1$, with $n_1=-p$. Its Morse decomposition is $h^0_+\cup h^2_+$, as shown in figure~\ref{fig:extension squeeze}(a). The $0$-handle gives the chiral boundary $B[h^0_+]$ of ${\rm TQFT}[S^3_{b_1}]$, the Virasoro TQFT~\cite{Collier:2023fwi}, with boundary algebra ${\rm Vir}_{b_1}$. The $2$-handle gives a chiral interface $I[h^2_+]$ from ${\rm TQFT}[S^3_{b_1}]$ to ${\rm TQFT}[L(p,1)_b]$, which supports ${\rm Vir}_{b_2}$. The squashing parameters at the two fixed points are related by the localisation formula~\eqref{ni localisation},
\be\label{squashing relation}
    b_1^{-2}+b_2^{2}=n_1=-p~.
\ee
Squeezing the slab gives us the boundary condition $B[D(\CO(-p))]$ of ${\rm TQFT}[L(p,1)_b]$. A local operator at $x\in\CC$ on the squeezed boundary is a state of ${\rm TQFT}[S^3_{b_1}]$ on the annulus that surrounds $\{x\}\times I$, possibly with a line of ${\rm TQFT}[L(p,1)_b]$ with data $(a,r(\rho))$ and a compatible corner label $\rho$ leaving $x$ to the right. Since the slab is topological, such a state is a superposition of the states created by single lines $\lambda$ stretched along $\{x\}\times I$. Every line can end on $B[h^0_+]$, since the lines of the Virasoro TQFT correspond to the modules of ${\rm Vir}_{b_1}$, so the constraints come from the other end. For a current of the minimal algebra we require the trivial outgoing line and trivial interior class $\ell$. The boundary data are then those of the vacuum~\eqref{vacuum sector}, and the momenta at the two fixed points are the local vacua shifted by the flux through $D_1$, that is, by multiples of half the weight normal to $D_1$. These momenta are $\frac{i}{2}\big(b_1+(1+\lambda)\,b_1^{-1}\big)$ and $\frac{i}{2}\big((1+\lambda)\,b_2+b_2^{-1}\big)$, with $\lambda\in\Z_{\geq0}$, which lie on the Kac table. The lines that can stretch across the slab are therefore the degenerate lines $\lambda$, ending on $\mathcal L^{(b_1)}_{\langle1,1+\lambda\rangle}$ and on $\mathcal L^{(b_2)}_{\langle 1+\lambda,1\rangle}$. The conformal weight of each endpoint depends continuously on the squashing, but their sum does not thanks to~\eqref{squashing relation}, so
\be\label{cap twists}
    h_{\langle1,1+\lambda\rangle}\big(b_1\big)+h_{\langle1+\lambda,1\rangle}\big(b_2\big)=-\frac{n_1}4\lambda(\lambda+2)-\lambda=\frac p4\lambda(\lambda+2)-\lambda~,
\ee
in agreement with~\eqref{VOA weights}. This is an integer for every even $\lambda$. For odd $\lambda$, it is an integer for $p\in4\Z$, a half-integer for $p\in4\Z+2$, and $\pm\frac14$ mod $1$ for $p$ odd --- for $p=1$, the weight $-\frac14$ of $\lambda=1$ is the lowest weight of the Urod module $\CU_1$ to be discussed below. The odd labels lie in a different flux sector and are discussed in section~\ref{sec.global}. Finally, nothing in the topological slab selects among the allowed lines, so all of them appear, each exactly once. On the gauge-theory side, this is the sum over the internal fluxes. We thus find the chiral algebra
\be\label{Ap}
    \CA_p\equiv{\rm VOA}[D(\CO(-p))]=\bigoplus_{\lambda\in 2\Z_{\geq0}}\CX_\lambda~,\qquad\quad
    \CX_\lambda=\mathcal L^{(b_1)}_{\langle1,1+\lambda\rangle}\otimes \mathcal L^{(b_2)}_{\langle 1+\lambda,1\rangle}~,
\ee
in agreement with~\eqref{VOA min}. Its OPE follows the fusion of the stretched lines, $\lambda\otimes\lambda'=\bigoplus_{\lambda''}\lambda''$ with $\lambda''=|\lambda-\lambda'|,\,|\lambda-\lambda'|+2,\,\cdots,\,\lambda+\lambda'$. The modules arise in the same way. If a line $(a,\rho)$ leaves to the right, the stretched lines compatible with it are labelled by the fluxes $\mathfrak m\in \rho$, which reproduces $\mathcal M_{a,\rho}$ and the flux sum~\eqref{cap state}.

That $\CA_p$ is a vertex operator algebra is a theorem for $p=1$, where $\CA_1\cong\CU\otimes{\rm Vir}_b$ with $\CU$ the Urod algebra --- this is the blow-up formula~\cite{Nakajima:2003pg} in the form $B[\widehat{\C^2}]\cong B[\C^2]\otimes\CU$~\cite{Bershtein:2013oka} --- and for $p=2$, where $\CA_2$ is the bosonic subalgebra of a free Majorana fermion times the $\CN=1$ super-Virasoro algebra~\cite{Lashkevich:1993fz, Bershtein:2013oka}. Let us define
\be\label{t1 t2}
    t_1=-b_1^{-2}~,\qquad\quad t_2=-b_2^{2}~,\qquad\quad t_1+t_2=p~.
\ee
The two ends of a stretched line are objects of the braided tensor categories $\mathcal C_{t_1}$ and $\mathcal C_{t_2}$ of degenerate Virasoro modules in a single row of the Kac table, at central charge $c=13-6(t+t^{-1})$. These two categories are the reverse of each other, up to a shift of $t$ by $p$. The diagonal sum~\eqref{Ap} is then the canonical commutative algebra of a braided category paired with its reverse, as in the full-centre construction~\cite{Kong:2008ci, Huang:2014ixa, Creutzig:2019lyd}, and one can show that the existence of $\CA_p$ for all $p\geq1$ follows from the cases $p=1,2$ (see also~\cite[Theorem~9.1]{ArakawaCreutzigFeigin:2020}, discussed in subsection~\ref{sec.Fp.generalizations}).\footnote{Whether $\bigoplus_\lambda\lambda\boxtimes\lambda$ is a vertex (super)algebra only depends on the two braided categories~\protect\cite{Huang:2014ixa, Creutzig:2019lyd}. Since $\mathcal C_{-t}$ is the reverse of $\mathcal C_t$, and the shift $t\rightarrow t+2$ is an equivalence of tensor categories that only changes the twists and braidings by signs, which are trivial on even labels~\protect\cite{Koshida:2022ggv, Creutzig:2020zvv}, the algebra can be transported from $p$ to $p+2$ at fixed $t_1$.} For $p\geq3$, we expect that $\CA_p$ admits no conformal tensor factorisation.

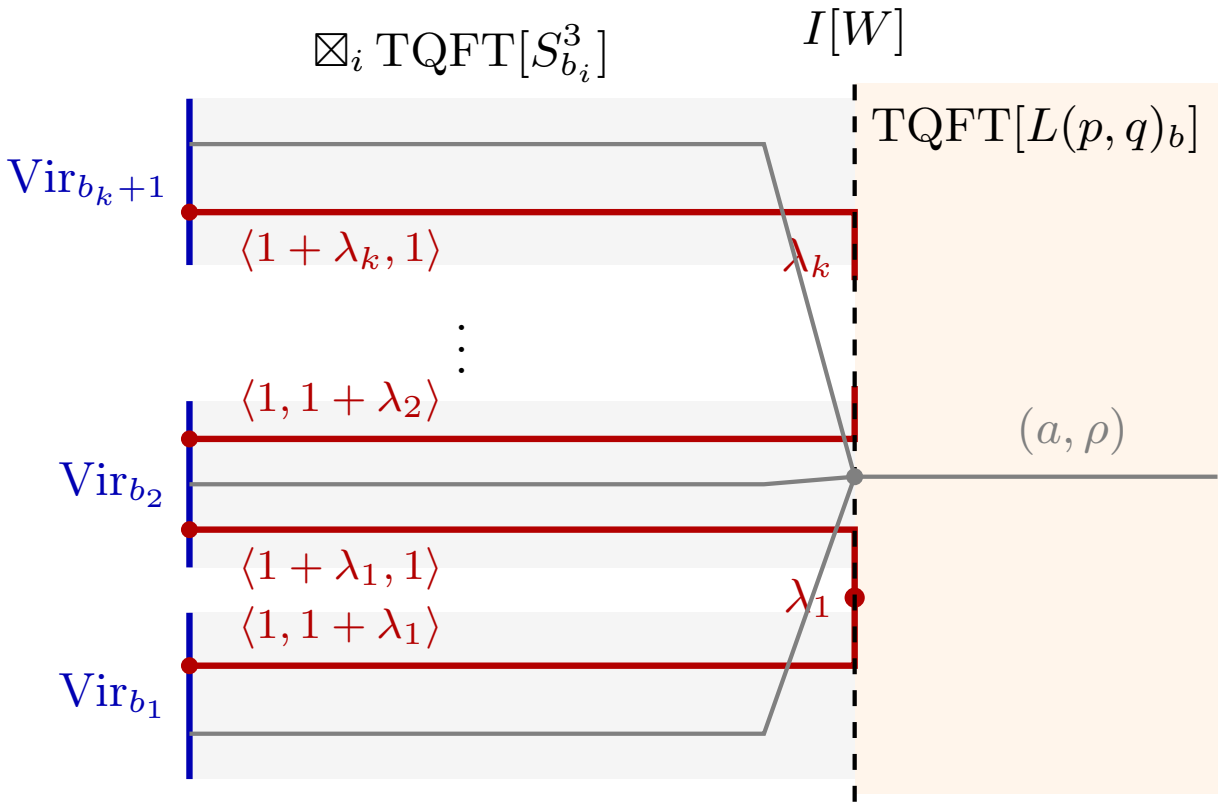
\begin{figure}[t]
\centering
\colorlet{plusc}{blue!70!black}
\colorlet{condc}{red!70!black}
\begin{tikzpicture}[scale=1.0, every node/.style={font=\footnotesize}]
  \def\IW{4.4}
  \foreach \y/\lab in {0/{1}, 1.4/{2}, 3.4/{k+1}}{
    \fill[gray!8] (0,\y) rectangle (\IW,\y+1.1);
    \draw[very thick, plusc] (0,\y) -- (0,\y+1.1);
    \node[plusc, left] at (0,\y+0.55) {${\rm Vir}_{b_\lab}$};
  }
  \node at (1.8,2.95) {$\vdots$};
  \node at (1.8,4.8) {$\boxtimes_i\,{\rm TQFT}[S^3_{b_i}]$};
  \fill[orange!8] (\IW,-0.1) rectangle (6.8,4.6);
  \node at (5.6,4.3) {${\rm TQFT}[L(p,q)_b]$};
  \draw[very thick, condc] (0,0.75) -- (\IW,0.75) -- (\IW,1.65) -- (0,1.65);
  \fill[condc] (0,0.75) circle (1.6pt); \fill[condc] (0,1.65) circle (1.6pt);
  \fill[condc] (\IW,1.2) circle (1.9pt);
  \node[condc, left] at (\IW,1.2) {$\lambda_1$};
  \node[condc, above, font=\scriptsize] at (1.0,0.73) {$\langle1,1+\lambda_1\rangle$};
  \node[condc, below, font=\scriptsize] at (1.0,1.67) {$\langle 1+\lambda_1,1\rangle$};
  \draw[very thick, condc] (0,2.25) -- (\IW,2.25) -- (\IW,2.6);
  \fill[condc] (0,2.25) circle (1.6pt);
  \node[condc, above, font=\scriptsize] at (1.0,2.23) {$\langle1,1+\lambda_2\rangle$};
  \draw[very thick, condc] (\IW,3.3) -- (\IW,3.75) -- (0,3.75);
  \fill[condc] (0,3.75) circle (1.6pt);
  \node[condc, left] at (\IW,3.45) {$\lambda_k$};
  \node[condc, below, font=\scriptsize] at (1.0,3.77) {$\langle 1+\lambda_k,1\rangle$};
  \draw[thick, dashed] (\IW,-0.15) -- (\IW,4.65);
  \node[above] at (\IW,4.65) {$I[W]$};
  \draw[thick, gray] (0,0.3) -- (3.8,0.3) -- (\IW,2.0);
  \draw[thick, gray] (0,1.95) -- (3.8,1.95) -- (\IW,2.0);
  \draw[thick, gray] (0,4.2) -- (3.8,4.2) -- (\IW,2.0);
  \draw[thick, gray] (\IW,2.0) -- (6.8,2.0) node[pos=0.6, above] {$(a,\rho)$};
  \fill[gray] (\IW,2.0) circle (1.6pt);
\end{tikzpicture}
\caption{\label{fig:condensation} The 3d picture of~\eqref{B N4 excision}, with $\CC$ suppressed. Each fixed point $p_v^{(i)}$ gives a slab of ${\rm TQFT}[S^3_{b_i}]$ ending on its chiral boundary, which supports ${\rm Vir}_{b_i}$ (blue). All the slabs end on the topological interface $I[W]$ (dashed), beyond which lies ${\rm TQFT}[L(p,q)_b]$. A label $\lambda_j$ on the annulus $D_j\cap W$ is a pair of degenerate lines, $\langle1,1+\lambda_j\rangle$ in the $j$-th slab and $\langle 1+\lambda_j,1\rangle$ in the $(j+1)$-th slab (red). The pair is a single line of $\boxtimes_i{\rm TQFT}[S^3_{b_i}]$ in the algebra $A_W$, so that it can end on $I[W]$, but it does not continue into ${\rm TQFT}[L(p,q)_b]$. After squeezing, these give the summands $\CX_\lambda$ of ${\rm VOA}[\CN_4]$. A line $(a,\rho)$ of ${\rm TQFT}[L(p,q)_b]$ ending on $I[W]$ (grey) fans out into lines of generic momenta $a^{(i)}(a,\mathfrak m)$ in all the slabs, and gives us the module $\mathcal M_{a,\rho}$.}
\end{figure}

\medskip\noindent
{\bf The general chain.} For a longer chain, the Morse decomposition passes through intermediate lens spaces $\CN_3^{[j]}$ whose TQFTs we do not control, and it is much simpler to excise all the fixed points at once. Let
\be\label{excision W}
    W=\CN_4\setminus\bigsqcup_{i=1}^{k+1}B_{(i)}~,\qquad\quad \partial W=\overline{\bigsqcup_iS^3_{b_i}}\;\sqcup\;L(p,q)_b~,
\ee
with $B_{(i)}$ a small invariant ball around $p_v^{(i)}$, so that each compact sphere $D_j$ becomes an annulus $D_j\cap W$ between $S^3_{b_j}$ and $S^3_{b_{j+1}}$. Each ball gives the chiral boundary $B[\C^2_{(i)}]$ of ${\rm TQFT}[S^3_{b_i}]$, with boundary algebra ${\rm Vir}_{b_i}$. Since $W$ contains no fixed points, only classical and one-loop contributions live there. We therefore propose that its 3d reduction $I[W]$ is a \emph{topological} interface, from the product of the theories ${\rm TQFT}[S^3_{b_i}]$ to ${\rm TQFT}[L(p,q)_b]$, so that
\be\label{B N4 excision}
    B[\CN_4]=I[W]\circ\boxtimes_{i=1}^{k+1}B[\C^2_{(i)}]~,
\ee
as shown in figure~\ref{fig:condensation}. We further assume that $I[W]$ is of condensation type, so that it is specified by the commutative algebra $A_W$ of lines that can end on it. Fusing it with the chiral boundaries then gives ${\rm VOA}[\CN_4]$ as the extension of $V=\bigotimes_i{\rm Vir}_{b_i}$ by $A_W$. This presentation treats all the fixed points on the same footing and only involves Virasoro TQFTs. Attaching the handles one at a time amounts to condensing one sphere at a time, the cap being the simplest instance. It also predicts that ${\rm TQFT}[L(p,q)_b]$ is the condensation of $\boxtimes_i{\rm TQFT}[S^3_{b_i}]$ by $A_W$, up to the residual lines discussed in section~\ref{sec.global}.

The lines absorbed by $I[W]$ are those that never reach $L(p,q)_b$, namely the lines supported on the annuli $D_j\cap W$. They span $H_2(W,\bigsqcup_iS^3_{b_i};\Z)\cong H_2(\CN_4,\Z)\cong\Z^k$, the lattice of labels $\lambda$. A label $\lambda_j$ is the surface defect wrapped on $D_j$ --- a pair of lines $\langle1,1+\lambda_j\rangle$ in ${\rm TQFT}[S^3_{b_j}]$ and $\langle 1+\lambda_j,1\rangle$ in ${\rm TQFT}[S^3_{b_{j+1}}]$, joined across $I[W]$. The lines supported on $D_0$ and $D_{k+1}$, on the other hand, reach $L(p,q)_b$ and give us the VOA modules. Sphere by sphere, the analysis is that of the cap we just discussed. By~\eqref{ni localisation}, we have $b_j^{-2}+b_{j+1}^2=n_j$, so that the pair $\lambda_j$ has the total weight $-\frac{n_j}4\lambda_j(\lambda_j+2)-\lambda_j$, as in~\eqref{cap twists}. The only new ingredient is the fusion at the interior fixed points. At $p_v^{(j+1)}$, the end $\langle 1+\lambda_j,1\rangle$ of the pair on $D_j$ meets the end $\langle1,1+\lambda_{j+1}\rangle$ of the pair on $D_{j+1}$, and they fuse into $\mathcal L^{(b_{j+1})}_{\langle 1+\lambda_j,\,1+\lambda_{j+1}\rangle}$ with a single channel, which reproduces~\eqref{VOA min}. This shifts the weight by the $b$-independent amount
\be\label{cross term}
    h_{\langle n,n'\rangle}-h_{\langle n,1\rangle}-h_{\langle1,n'\rangle}=-\tfrac12\lambda_j\lambda_{j+1}~,\qquad n=1+\lambda_j~,\quad n'=1+\lambda_{j+1}~.
\ee
The mutual monodromy of the two pairs is thus $(-1)^{\lambda_j\lambda_{j+1}}$, and since $D_j\cdot D_{j+1}=1$, the total weight is~\eqref{VOA weights}. In particular, two pairs on adjacent spheres that are not local on their own can combine into a current.

\begin{conjecture}[{\bf VOA$[\CN_4]$ is well-defined}]\label{VOA:conj}{\it
For any negative-definite chain of spheres $\CN_4$, the sum~\eqref{VOA min} of the degenerate modules $\CX_\lambda$, $\lambda\in2\Z^k_{\geq0}$, with the structure constants determined by the edge factors $E_v$ of the one-loop determinants~\eqref{oneloop orbifold}, is a vertex operator algebra of central charge~\eqref{c VOAN4}, whose generic modules are the $\mathcal M_{a,\rho}$ of~\eqref{Mas}.}
\end{conjecture}

\noindent
Here the edge factors play the role of the structure constants of the extension $V\subset{\rm VOA}[\CN_4]$. The currents $\CX_\lambda$ relate the $V$-primaries of different fluxes in a module $\mathcal M_{a,\rho}$, and the three-point blocks of these $V$-primaries differ by ratios of edge factors, which are products of Pochhammer symbols by~\eqref{app:eq:recursion}. The conjecture can be established for a single sphere, as discussed above, and for the iterated blow-ups of $\C^2$~\cite{Bershtein:2013oka}. For a general chain, our main evidence is the analysis of appendix~\ref{TP:subsec bootstrap}, which shows that crossing symmetry with the simple currents $\CX_{\mathfrak e_j}$ fixes these ratios, and that they agree with the edge factors.

Our physical derivation of ${\rm VOA}[\CN_4]$ has two important caveats, which any proof of Conjecture~\ref{VOA:conj} would likely need to address. First, the Virasoro TQFT is not rational, since it has infinitely many degenerate lines and a continuum of normalisable ones. The above argument only involves the degenerate lines, which form a semisimple braided tensor category at generic $b$~\cite{Koshida:2022ggv}, and the infinite sums over them require a suitable completion~\cite{Creutzig:2020gkl}. Secondly, the local squashing parameters cannot all be real since, for instance,~\eqref{squashing relation} implies $b_2^2<0$ whenever $b_1^2>0$. The theories ${\rm TQFT}[S^3_{b_i}]$ and their degenerate lines should therefore be understood by analytic continuation in $b_i$ from the Virasoro TQFT of~\cite{Collier:2023fwi}. We leave a rigorous proof of Conjecture~\ref{VOA:conj} for future work.

\section{Squeezing the slab: from \texorpdfstring{${\rm VOA}[\CN_4]$}{VOA[N4]} to \texorpdfstring{${\rm CFT}[\CM_4]$}{CFT[M4]}}\label{sec.4}

In this section, we consider gluing the chiral boundary condition $B[\CN_4]$ of section~\ref{sec:VOA corner} to its mirror image, which corresponds to the 6d SCFT on the doubled four-manifold \eqref{M4 split def}, namely
\be\label{doubled M4}
 \CM_4=\CN_4\cup_{\CN_3}\overline{\CN_4}
\ee
with the bipartite signs.   
This allows us to construct the non-chiral theory on $\CC$, which is best summarised by the 3d slab picture of figure~\ref{fig:functorial}(b):
\be\label{CFT:double}
    {\rm CFT}[\CM_4]\;\equiv\;{\rm TQFT}[\CN_3]\ \text{on}\ \CC\times I\ \text{between}\ B[\CN_4]\ \text{and}\ \overline{B[\CN_4]}~.
\ee
We now show that the gluing determines the spectrum and the structure constants of a would-be 2d CFT with chiral algebra ${\rm VOA}[\CN_4]\otimes\overline{{\rm VOA}[\CN_4]}$. We then provide strong evidence that this construction indeed defines a full-fledged 2d CFT. 

\subsection{Doubled four-manifold \texorpdfstring{$\CM_4$}{M4} and gluing fluxes}\label{CFT:subsec double}

\begin{figure}[t]
\centering
\colorlet{plusc}{blue!70!black}
\colorlet{minusc}{red!70!black}
\begin{minipage}[b]{0.58\textwidth}
\centering
\begin{tikzpicture}[scale=0.9, every node/.style={font=\footnotesize}]
  \coordinate (p1) at (0,1.9);
  \coordinate (p2) at (1.3,0.6);
  \coordinate (pk) at (4.3,0.6);
  \coordinate (pk1) at (5.6,1.9);
  \coordinate (A) at (0,2.9);
  \coordinate (B) at (5.6,2.9);
  \coordinate (q1) at (0,3.9);
  \coordinate (q2) at (1.3,5.2);
  \coordinate (qk) at (4.3,5.2);
  \coordinate (qk1) at (5.6,3.9);
  \fill[plusc!10] (A) -- (p1) -- (p2) -- (pk) -- (pk1) -- (B) -- cycle;
  \fill[minusc!10] (A) -- (q1) -- (q2) -- (qk) -- (qk1) -- (B) -- cycle;
  \node[plusc] at (2.8,1.75) {\normalsize $\CN_4$};
  \node[plusc] at (2.8,1.25) {$\mathfrak m\in\rho$};
  \node[minusc] at (2.8,4.05) {\normalsize $\overline{\CN_4}$};
  \node[minusc] at (2.8,4.55) {$\mathfrak m'\in\rho$};
  \draw[very thick, plusc] (p1) -- (p2) node[midway, below left=-1pt] {$D_1\,(n_1)$};
  \draw[very thick, plusc, dotted] (p2) -- (pk) node[midway, below=2pt] {$D_2,\cdots,D_{k-1}$};
  \draw[very thick, plusc] (pk) -- (pk1) node[midway, below right=-1pt] {$D_k\,(n_k)$};
  \draw[very thick, minusc] (q1) -- (q2) node[midway, above left=-1pt] {$\varphi(D_1)\,(-n_1)$};
  \draw[very thick, minusc, dotted] (q2) -- (qk);
  \draw[very thick, minusc] (qk) -- (qk1) node[midway, above right=-1pt] {$\varphi(D_k)\,(-n_k)$};
  \draw[very thick] (p1) -- (q1);
  \draw[very thick] (pk1) -- (qk1);
  \node[left] at (0,2.85) {$F_L\,(0)$};
  \node[right] at (5.6,2.85) {$F_R\,(0)$};
    \draw[<->, gray, thin] (4.6,1.3) -- (4.6,4.5) node[pos=0.3, right] {$\varphi$};
  \draw[thick, dashed] (A) -- (B);
   \node[above=1pt] at (2.8,2.9) {$\CN_3=L(p,q)_b$};
  \foreach \P in {p1,p2,pk,pk1}{ \fill[plusc] (\P) circle (2.2pt); }
  \foreach \P in {q1,q2,qk,qk1}{ \fill[minusc] (\P) circle (2.2pt); }
  \node[plusc, left=2pt] at (p1) {$p_v^{(1)}$};
  \node[plusc, right=2pt] at (pk1) {$p_v^{(k+1)}$};
  \node[minusc, left=2pt] at (q1) {$\varphi(p_v^{(1)})$};
  \node[minusc, right=2pt] at (qk1) {$\varphi(p_v^{(k+1)})$};
\end{tikzpicture}\\[4pt]
(a)
\end{minipage}\hfill
\begin{minipage}[b]{0.38\textwidth}
\centering
\begin{tikzpicture}[scale=0.9, every node/.style={font=\footnotesize}]
  \begin{scope}
    \clip (0,0) ellipse (2.3 and 2.3);
    \fill[plusc!10] (-2.5,-2.5) rectangle (2.5,0);
    \fill[minusc!10] (-2.5,0) rectangle (2.5,2.5);
  \end{scope}
  \draw[thick] (0,0) ellipse (2.3 and 2.3);
  \draw[thick, dashed] (-2.3,0) -- (2.3,0);
  \node[right] at (2.3,0) {$\CN_3$};
  \draw[very thick, plusc] (-0.15,-1.2) ellipse (1.1 and 0.42);
  \draw[very thick, minusc] (-0.15,1.2) ellipse (1.1 and 0.42);
  \node[plusc] at (-0.5,-1.2) {$D_j$};
  \node[minusc] at (-0.5,1.2) {$\varphi(D_j)$};
  \draw[white, line width=4pt] (0.75,0) ellipse (0.45 and 1.75);
  \draw[very thick] (0.75,0) ellipse (0.45 and 1.75);
  \node at (1.6,0.75) {$\Sigma_j$};
  \node at (1.55,-0.75) {$D^\vee_j$};
  \fill (0.345,-0.82) circle (1.6pt);
  \fill (0.345,0.82) circle (1.6pt);
\end{tikzpicture}\\[4pt]
(b)
\end{minipage}
\caption{\label{CFT:fig double} (a) The orbit polygon $\Delta=\CM_4/T^2$ of the double $\CM_4$ in the conventions of figure~\ref{fig:open chain}. It need not be a moment polygon of a toric K\"ahler surface. The slopes of the edges are schematic and do not determine the generators of the degenerating circles. For instance, $F_L$ and $F_R$ are drawn parallel, although $\det(\mathbf u_0,\mathbf u_{k+1})=p$. The orbit polygon consists of the holomorphic half $\CN_4$ (\textsc{blue}) with its $+$ fixed points and its chain of $(++)$ spheres $D_j$, the mirror image $\overline{\CN_4}$ (\textsc{red}) with the $-$ fixed points and the $(--)$ spheres $\varphi(D_j)$, and the cut along $\CN_3$ (dashed). Self-intersection numbers in $\CM_4$ are given in brackets. The two vertical edges are the $T^2$-invariant $(+-)$ spheres $F_L$ and $F_R$ from~\protect\eqref{CFT:FLR} (\textsc{black}). (b) A cartoon of the homology of $\CM_4$. The sphere $\Sigma_j$ is the double of the disc $D^\vee_j\subset\CN_4$ dual to $D_j$. It crosses the cut, meets $D_j$ (and hence $\varphi(D_j)$) once, and has self-intersection zero. The $(+-)$ spheres of (a) represent the classes $[F_L]=\Sigma_1$ and $[F_R]=\Sigma_k$.}
\end{figure}
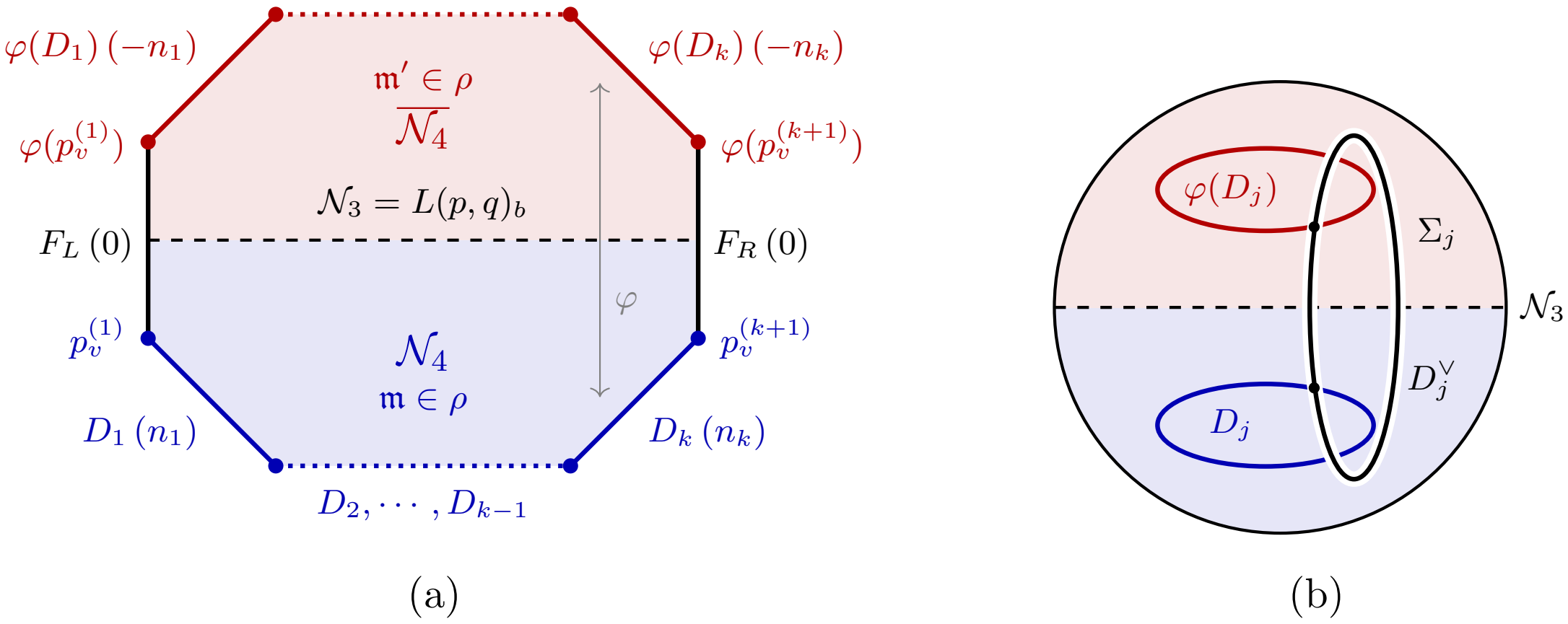

The double~\eqref{doubled M4} has an orientation-reversing involution $\varphi$ that exchanges its two halves, fixes $\CN_3$ pointwise and commutes with the $T^2$-action. Its orbit polygon $\Delta$ is shown in figure~\ref{CFT:fig double}(a). The fixed points are the $p_v^{(i)}$, with signs $s=+$, and their images $\varphi(p_v^{(i)})$, with $s=-$, so that $\chi(\CM_4)=2k+2$ and $\sigma(\CM_4)=0$. The $T^2$-invariant spheres are the $(++)$ spheres $D_j$, the $(--)$ spheres $\varphi(D_j)$, and the two $(+-)$ spheres
\be\label{CFT:FLR}
    F_L\equiv D_0\cup\varphi(D_0)~,\qquad\quad F_R\equiv D_{k+1}\cup\varphi(D_{k+1})~,
\ee
obtained by gluing the non-compact discs of $\CN_4$ to their images. These two are the only invariant spheres that cross the cut. For the Hirzebruch surface $\mathbb F_p$ of figure~\ref{fig:Kirby examples}(c), which is a $\mathbb P^1$-bundle over $\mathbb P^1$ with the zero section $C_0=D_1$ of self-intersection $-p$, they are the two fibres over the poles of $C_0$.

\medskip\noindent
{\bf Topology of the double.}  Let $D^\vee_j\subset\CN_4$ be a disc that meets the sphere $D_j$ transversally at a single point, does not meet the other compact spheres, and has its boundary circle on $\CN_3$, so that $D^\vee_j\cdot D_l=\delta_{jl}$. One can think of $D^\vee_j$ as a fibre of the normal bundle of $D_j$, extended until it reaches the boundary --- {\it e.g.}~for $\CN_4=D(\CO(-p))$ it is simply a fibre of the disc bundle. These discs generate the relative homology $H_2(\CN_4,\CN_3;\Z)\cong\Z^k$, which is dual to $H_2(\CN_4,\Z)$ under the intersection pairing.%
\footnote{In Kirby-calculus language, they are the cocores of the 2-handles~\protect\cite{Gompf:1999kirby}.}
 At the two ends of the chain, they are the invariant discs $D^\vee_1=D_0$ and $D^\vee_k=D_{k+1}$.
Their doubles are spheres that cross the cut,
\be\label{CFT:Sigma}
    \Sigma_j\equiv D^\vee_j\cup\varphi(D^\vee_j)~,\qquad\quad \Sigma_j\cdot\Sigma_l=0~,\qquad \Sigma_j\cdot D_l=\delta_{jl}~,
\ee
as sketched in figure~\ref{CFT:fig double}(b), so that $F_L$ and $F_R$ represent the classes $\Sigma_1$ and $\Sigma_k$. The second homology of the double is then
\be\label{CFT:H2 hom}
    H_2(\CM_4,\Z)=\Z\langle D_1,\cdots,D_k\rangle\oplus\Z\langle\Sigma_1,\cdots,\Sigma_k\rangle\cong \Z^{2k}~,\qquad\quad
    Q_{\CM_4}=\mat{Q & \mathbf 1\\ \mathbf 1 & 0}~,
\ee
with $Q$ the intersection form~\eqref{Q N4} of $\CN_4$. Since $\det Q_{\CM_4}=(-1)^k$, this lattice is unimodular, as it must be on any closed four-manifold --- the spheres $\Sigma_j$ provide the compact duals of the $D_j$ that were missing in $\CN_4$. It has signature zero, and it is even if and only if all the $n_j$ are even, in which case $\CM_4$ is spin. The mirror spheres are not independent, since 
\be
[\varphi(D_j)]=[D_j]-\sum_lQ_{jl}\,[\Sigma_l]~,
\ee
 with $\varphi(D_j)\cdot\varphi(D_l)=-Q_{jl}$. For the Hirzebruch surface $\mathbb F_p$, for instance, $D_1=C_0$, $\Sigma_1=F$ is the fibre, and $\varphi(D_1)=C_\infty=C_0+pF$. 
 
 Dually, a cohomology class in $H^2(\CM_4,\Z)$ is a pair of classes on the two halves with the same restriction to $\CN_3$. Denoting by $\mathsf x_j$ and $\mathsf x'_j$ its values on $D_j$ and on $\varphi(D_j)$, we have
\be\label{CFT:H2}
    H^2(\CM_4,\Z)\cong\big\{(\mathsf x,\mathsf x')\in\Z^k\oplus\Z^k\;\big|\;\mathsf x-\mathsf x'\in Q\Z^k\big\}~,
\ee
and the value of $(\mathsf x,\mathsf x')$ on the sphere $\Sigma_j$ is $\big(Q^{-1}(\mathsf x-\mathsf x')\big)_j$. The cup product then reads
\be\label{CFT:cup}
    \int_{\CM_4}(\mathsf x,\mathsf x')\cup(\mathsf y,\mathsf y')=\mathsf x^TQ^{-1}\mathsf y-\mathsf x'^TQ^{-1}\mathsf y'~.
\ee
Each half contributes its own pairing $Q^{-1}$ on $H^2(\CN_4,\Z)$, with opposite signs since $\varphi$ reverses the orientation. The two terms are fractional in general, but their difference is an integer. Writing $\mathsf x'=\mathsf x-Q\mathsf u$ and $\mathsf y'=\mathsf y-Q\mathsf v$, with $\mathsf u,\mathsf v\in\Z^k$, \eqref{CFT:cup} equals $\mathsf x\cdot\mathsf v+\mathsf u\cdot\mathsf y-\mathsf u^TQ\mathsf v$. The gluing condition $\mathsf x-\mathsf x'\in Q\Z^k$ is thus what makes the lattice unimodular.

\medskip\noindent
{\bf Fluxes on the double.} On the localisation locus, the gauge bundle on $\CM_4$ restricts to $L\oplus L^{-1}$ on each half, with fluxes $\mathfrak m$ on $\CN_4$ and $\mathfrak m'$ on $\overline{\CN_4}$, both in $\frac12\Z^k$, as discussed in the previous section. Here $\mathfrak m'$ denotes the fluxes of $\varphi^*L$ through the spheres $D_j$, so that the two halves are described in the same way. The adjoint bundle exists on $\CM_4$ if and only if $(2\mathfrak m,2\mathfrak m')$ is a class in~\eqref{CFT:H2}, that is,
\be\label{CFT:lambda}
    \mathfrak m'=\mathfrak m-\tfrac12\,Q\lambda_\Sigma~,\qquad \lambda_\Sigma\in\Z^k~,
\ee
where $(\lambda_\Sigma)_j$ is the flux of $L^2$ through $\Sigma_j$. Thus $\lambda_\Sigma$ measures the difference between the two halves, whereas $\lambda$ in~\eqref{m of lambda} measures the flux of a single cap relative to the vacuum. If $\lambda_\Sigma$ is even, the two halves lie in the same flux sector~\eqref{sectors}. An odd component signals a non-zero 't~Hooft flux through the corresponding sphere $\Sigma_j$ crossing the cut. In this section and in the next, we restrict to
\be\label{CFT:diag fluxes}
    \lambda_\Sigma\in2\Z^k\qquad\Longleftrightarrow\qquad \mathfrak m'-\mathfrak m\in Q\Z^k\qquad\Longleftrightarrow\qquad \rho'=\rho~.
\ee
The fluxes through the spheres $D_j$ remain arbitrary in $\frac12\Z^k$, so that the bundles with $w_2(\rho)\neq0$, which do not lift to $SU(2)$ bundles, are included on the same footing as the others. This defines the default theory, which we will simply denote by ${\rm CFT}[\CM_4]$. The more general gauge bundles over $\CM_4$ with $\rho'\neq\rho$ are discussed in section~\ref{sec.global}.

\subsection{The 4d \texorpdfstring{$\CN=2$}{N=2} localisation formula as a CFT slab}\label{CFT:subsec gluing}

{\bf Bra and ket.} In the coordinates of $\overline{\CN_4}$ which are holomorphic for the local models $\overline{\C^2}$, the mirror half has the same local parameters $\boldsymbol\epsilon^{(i)}$ and the same boundary value $a$ as $\CN_4$, while its Nekrasov partition functions depend on $\b\q$ as in~\eqref{local Z}. The one-loop determinants need more care. As in appendix~\ref{app.oneloop}, let us call \emph{weight} a pair $(x,v)$ of a linear function $x$ of the Coulomb and mass parameters and of an integral flux $v\in\Z^k$, such as $(m_f\pm a,\pm\mathfrak m)$ for a fundamental hypermultiplet of mass $m_f$. In the wavefunction~\eqref{cap state}, a hypermultiplet weight contributes the regularised product over the holomorphic sections of the corresponding line bundle on $\CN_4$. On the mirror half, the same modes are those of the \emph{conjugate weight}
\be\label{CFT:conj weight}
    (\b x,\b v)\equiv\big(\epsilon_+-x\,,\;-v-\CK\big)~,
\ee
which is the Serre dual. Indeed, the reflection $\varphi$ exchanges the half of the hypermultiplet which is free at the boundary of $\CN_4$ with the half which is fixed. The state prepared by $\overline{\CN_4}$ is therefore the \emph{reflection} of the ket, with the wavefunction
\be\label{CFT:bra}
    \big\langle\overline{B[\CN_4]}\,\big|\,a,\rho\big\rangle=\t\Psi_{\CN_4}(a,\rho;\b\q)~,
\ee
where $\t\Psi_{\CN_4}$ is the function~\eqref{cap state} with every hypermultiplet weight replaced by its conjugate~\eqref{CFT:conj weight} in the one-loop factors, while the vector multiplet and the instanton series are unchanged. 
Since the conformal blocks only depend on the conformal weights of the external fields, 
this amounts to a Weyl reflection of the external momenta, $P_{2,3}\rightarrow-P_{2,3}$, together with the corresponding flavour fluxes.%
\footnote{When using the standard $U(2)$ Nekrasov instanton partition formulas later on, this holds up to the abelian factors of the $U(2)$ instanton series at each fixed point, such as the factors in~\protect\eqref{eq.S4.instblocks}, which correspond to the Heisenberg algebra in the AGT correspondence~\protect\cite{Alday:2009aq} and are not invariant under this reflection. We peel these factors off throughout, as explained in subsection~\protect\ref{subsec.5.1}.} 
 With this choice of polarisation for the hypermultiplets, no three-dimensional matter is left on the cut, and the only boundary determinant is that of the vector multiplet.%
\footnote{One may instead use the same polarisation on both sides, as in~\protect\cite{Dedushenko:2018tgx}. The resolution of the identity~\protect\eqref{resolution identity rho} then contains the one-loop determinant of a 3d $\CN=2$ chiral multiplet on $\CN_3$ for each hypermultiplet weight, in addition to $\mu_{\CN_3}$, and the symmetric normalisation used in this paper is the geometric mean of the two choices. All prescriptions agree on the closed four-manifold $\CM_4$.}

Note that the bra defined through~\eqref{CFT:bra} is \emph{not} the complex conjugate of the ket. For real $\sigma$, and for hypermultiplet masses on the Liouville contour, where $\b x$ is the complex conjugate of $x$, the complex conjugate of $\Psi_{\CN_4}(a,\rho;\q)$ is the reflected wavefunction of the sector $-\rho$, whose boundary holonomy is $-r(\rho)$ instead of $r(\rho)$. The two notions can only agree when $2r=0$ in all the sectors, that is for $p\leq2$, and then only for self-conjugate external data, including the flux lifts of the external fields. This fact only depends on the boundary $\CN_3=L(p,q)_b$, and it includes $S^4$, all the blow-ups of $\C^2$, and $\mathbb F_1$ and $\mathbb F_2$. For $p\geq3$, the distinction is therefore relevant both for the Hirzebruch surfaces $\mathbb F_p$ and for the doubles of the $A_{p-1}$ resolutions. This is the bilinear pairing already noticed below~\eqref{gluing Op}.

\medskip\noindent
{\bf The partition function from the slab.} Inserting the resolution of the identity~\eqref{resolution identity rho} into~\eqref{B N4 def}, we obtain the partition function of $T[\CC]$ on $\CM_4$. For a single gauge group, it takes the simple form:
\be\label{CFT:slab}
 \mathcal{Z}_{\CM_4}\big[T[\CC]\big]=\frac12\sum_{\rho\in\Gamma^*/\Gamma}\int_{\R}d\sigma\;\mu_{\CN_3}(a,\rho)\;\Psi_{\CN_4}(a,\rho;\q)\;\t\Psi_{\CN_4}(a,\rho;\b\q)~,
\ee
with $a=i\hbar\sigma$ and $\mu_{\CN_3}$ the gluing measure~\eqref{gluing N3}. The sum runs over all the $2^kp$ flux sectors $\rho$ while the sum over gauge fluxes $\mathfrak m, \mathfrak m'\in \rho$ within each sector is accounted for by the wavefunctions. The factor $\frac12$ accounts for the Weyl reflection $(\sigma,\rho)\rightarrow(-\sigma,-\rho)$, and the constant Jacobian $da=i\hbar\, d\sigma$ is absorbed in the normalisation of $\mathcal{Z}$. In general, there is one such integral and sum for each gauge group. The formula~\eqref{CFT:slab} is precisely the localisation formula of~\cite{Festuccia:2018rew,Festuccia:2019akm,Festuccia:2020yff}, restricted to the bundles~\eqref{CFT:diag fluxes}. Indeed, by~\eqref{CFT:lambda} we see that summing over $\mathfrak m\in\rho$ and $\mathfrak m'\in\rho$ independently is the same as summing over the fluxes through the spheres $D_j$ and through the spheres $\Sigma_j$, at fixed $\rho$. It is the sum over the fluxes through the spheres that cross the cut which makes the anti-holomorphic flux sum independent of the holomorphic one. This is where the $(+-)$ gluing differs crucially from the $(++)$ fusion of two chiral interfaces in section~\ref{sec:VOA corner} --- here the integral over $a$ survives, no new holomorphic current appears, and the result is a non-chiral theory with a continuous spectrum.

\medskip
\noindent
Three properties of~\eqref{CFT:slab} will be important in the following.
\begin{itemize}
    \item[(i)] \emph{The integrand is the full localisation integrand on $\CM_4$.} For each pair of fluxes $(\mathfrak m,\mathfrak m')$, the measure and the Dirichlet determinants of the two wavefunctions combine into the one-loop determinant of the vector multiplet on $\CM_4$, and the hypermultiplet factors into that of the hypermultiplets, with no further sign or phase (appendix~\ref{app.oneloop}).
    \item[(ii)] \emph{Holomorphic factorisation.} Each term is the product of a conformal block of ${\rm VOA}[\CN_4]$ in the module $\mathcal M_{a,\rho}$ and of a block of the conjugate algebra in $\overline{\mathcal M_{a,\rho}}$, at the same central charge~\eqref{c VOAN4 0}. In other words, the modules are glued diagonally, $\mathcal M_{a,\rho}$ with $\overline{\mathcal M_{a,\rho}}$. 
    \item[(iii)] \emph{Reality and unitarity.} The pairing is bilinear, and $\mu_{\CN_3}$ is complex in general. Complex conjugation maps the sector $\rho$ to $-\rho$, as explained above, and it acts in the same way on the flavour fluxes of the external fields, so that it maps a correlator to the correlator of the conjugated insertions. When the external data are invariant under this conjugation, with real momenta and flavour fluxes invariant under $\mathfrak m_j\rightarrow-\mathfrak m_j$ up to the Weyl reflection, the sectors $\rho$ and $-\rho$ combine into
 \be
    2\,{\rm Re}\big[\mu_{\CN_3}(a,\rho)\,\Psi_{\CN_4}(a,\rho;\q)\,\overline{\Psi_{\CN_4}(a,-\rho;\q)}\big]~,
\ee
and the integrand is real. Even for $p\leq2$, where the boundary holonomies are self-conjugate, this is a condition on the complete external data, including the flux lifts $\mathfrak m_j$ of the external fields. Other correlators are complex in general, as in the $\mathbb F_3$ example of appendix~\ref{app:num C04}.
The real part of the measure, which is proportional to the density of states in the dual channel of the vacuum character, is non-negative in all the flux sectors if and only if $\CK=0$, that is for the $A_{p-1}$ chains of $(-2)$-spheres (appendix~\ref{app.unitarity}). We therefore expect ${\rm CFT}[\CM_4]$ to be non-unitary whenever $\CK\neq0$, as for the blow-up of $\C^2$ reviewed in the next section, whose Urod algebra factor has $c=-5$. Conversely, we expect the doubles of the $A_{p-1}$ resolutions to give unitary CFTs: Liouville theory for $A_0$, the bosonic projection of $\CN=1$ super-Liouville theory times a free Majorana fermion for $A_1$, and presumably parafermionic Liouville theories for the higher $A_{p-1}$ resolutions, which we will study further in future work.
\end{itemize}

\noindent
Taken together, these properties show us that the localisation formula~\eqref{CFT:slab} on $\CM_4$ already has the form of a 2d CFT correlator. What remains is to show that the three basic ingredients appearing here --- the gluing measure, the CFT spectrum and the structure constants --- are those of a consistent 2d conformal field theory. While we leave a complete proof for future work, we will now present strong evidence that this is indeed the case.

\medskip\noindent
{\bf The measure as modular data.} In a 3d TQFT with a chiral boundary condition, the measure in the resolution of the identity is proportional to the vacuum row of the boundary chiral algebra's modular $\mathsf S$-matrix. For the Virasoro TQFT, this is the familiar statement that the Liouville measure is proportional to $\mathsf S_{\mathbf{1}\sigma}$~\cite{Collier:2023fwi}. The same holds here by the same reasoning. By~\eqref{Mas}, the characters of the generic VOA$[\CN_4]$-modules $\mathcal M_{a,\rho}$ are $\chi_{a,\rho}=\q^{\sigma^2/p}\,\Theta_\rho/\eta^{k+1}$, with $\Theta_\rho=\sum_{\mathfrak m\in\rho}\q^{-Q^{-1}(\mathfrak m,\mathfrak m)}$ the theta function of the coset $\rho$, and they transform as
\be\label{CFT:S kernel}
    \chi_{a,\rho}\big(-\tfrac1\tau\big)=\int_\R d\sigma'\sum_{\rho'\in\Gamma^*/\Gamma}\mathsf S_{(a,\rho),(a',\rho')}\,\chi_{a',\rho'}(\tau)
 \ee
 with
 \be
  \mathsf S_{(a,\rho),(a',\rho')}=\frac{\sqrt2}{p\,2^{k/2}}\,e^{-4\pi i\left(\frac{\sigma\sigma'}{p}-Q^{-1}(\mathfrak m,\mathfrak m')\right)}~,
\ee
for any $\mathfrak m\in\rho$ and $\mathfrak m'\in\rho'$. 
This is a Gaussian Fourier transform in $\sigma$ times the modular $\mathsf S$-matrix of the abelian Chern--Simons theory $U(1)^k_{-2Q}$, whose anyons are the flux sectors (that is, the Weil representation of the discriminant group $\Gamma^*/\Gamma$). This theory combines ${\rm CS}[\CN_4]$ with the boundary holonomy of $\mathbf{TQFT}[\CN_3]$, as explained in subsection~\ref{subsec:CS slab}. 
Since the labels are continuous, $\mathsf S$ is an integral kernel rather than a matrix, and it acts on functions of $(\sigma,\rho)$ through $f\mapsto\sum_\rho\int d\sigma\,f(\sigma,\rho)\,\chi_{a,\rho}$. 
 Together with the $\mathsf T$ transformation, which multiplies $\chi_{a,\rho}$ by $e^{2\pi i(h-c/24)}$ with
\be\label{CFT:T}
    h-\frac c{24}=\frac{\sigma^2}{p}-Q^{-1}(\mathfrak m,\mathfrak m)-\frac{k+1}{24}\qquad {\rm mod}\ 1~,
\ee
for any $\mathfrak m\in\rho$ (the right-hand side is the exact weight of the $V$-primary of flux $\mathfrak m$, and it only depends on $\mathfrak m\in\rho$ by integers), it gives a representation of $SL(2,\Z)$,
\be\label{CFT:SL2Z}
    \mathsf S^2=\mathsf C~,\qquad (\mathsf S\mathsf T)^3=\mathsf S^2~,\qquad \mathsf C\;:\;(\sigma,\rho)\mapsto(-\sigma,-\rho)~,
\ee
where $\mathsf C$ is the Weyl reflection.%
\footnote{Both relations follow from the factorisation of~\protect\eqref{CFT:S kernel} into a Gaussian Fourier transform in $\sigma$, the Weil representation of $\Gamma^*/\Gamma$, and the factor $\eta^{k+1}$. When checking~\protect\eqref{CFT:SL2Z}, the phases $e^{2\pi i/8}$ from the Gaussian and $e^{2\pi ik/8}$ from the Gauss--Milgram sum cancel against those from $\eta^{k+1}$; see {\it e.g.}~\protect\cite{Milnor:1973sym}. Since the characters are Weyl invariant, they only determine the even part of the kernel, and the sign of the phase in~\protect\eqref{CFT:S kernel} is the one for which $\mathsf S$ and $\mathsf T$ represent $SL(2,\Z)$ on all functions of $(\sigma,\rho)$.}
 Applying~\eqref{CFT:S kernel} to the right-hand side of~\eqref{vac character} for the vacuum character, we find
\be\label{CFT:cardy}
    \chi_{{\rm VOA}[\CN_4]}\big(-\tfrac1\tau\big)=\int_\R d\sigma\sum_{\rho\in\Gamma^*/\Gamma}\mathsf S_{\mathbf 1,(a,\rho)}\;\chi_{a,\rho}(\tau)~,
\ee
with the vacuum row
\be\label{CFT:S vac}
    \mathsf S_{\mathbf 1,(a,\rho)}=\frac{(-1)^{\sum_j2\mathfrak m_j}}{\sqrt2\,p\,2^{k/2}}\;4\sinh\Big[\frac{\pi}{p}\big(2b\sigma-i\,r_1\big)\Big]\sinh\Big[\frac{\pi}{p}\Big(\frac{2\sigma}{b}-i\,r_k\Big)\Big]=\frac{\mu_{\CN_3}(a,\rho)}{\sqrt2\,p\,2^{k/2}}~,
\ee
where $\mu_{\CN_3}$ is precisely the measure~\eqref{gluing N3}, including its sign. 
The vacuum row of the $\mathsf S$-matrix of ${\rm VOA}[\CN_4]$ is thus proportional to the one-loop determinant of the 3d $\CN=2$ vector multiplet on $L(p,q)_b$, and it includes all the $2^kp$ flux sectors, each with its own measure. This gives a purely two-dimensional derivation of the gluing measure, which we first obtained in section~\ref{subsec:measure} from supersymmetric localisation. It also explains why~\eqref{gluing N3} depends on the filling $\CN_4$ and not only on $\CN_3$, since different fillings of the same lens space have different chiral algebras.

The same computation with the degenerate characters~\eqref{deg character} gives us  the degenerate rows of the $\mathsf S$-matrix (see appendix~\ref{TP:subsec modular}):
\be\label{CFT:S deg}
    \mathsf S_{(r,s;\ell),(a,\rho)}=\frac{(-1)^{2n\cdot\mathfrak m}}{\sqrt2\,p\,2^{k/2}}\;4\sinh\Big[\frac{\pi r}{p}\big(2b\sigma-i\,r_1\big)\Big]\sinh\Big[\frac{\pi s}{p}\Big(\frac{2\sigma}{b}-i\,r_k\Big)\Big]~,
\ee
for any $n\in\mathbf 1+\ell+2\Z^k$ and any $\mathfrak m\in\rho$, with $r_1$ and $r_k$ defined as in~\eqref{r of rho}. The row $(r,s;\ell)=(1,1;0)$ is~\eqref{CFT:S vac}, and the other rows correspond to supersymmetric Wilson loops on $\CN_3$, as we will see in subsection~\ref{CFT:subsec lines}. As in Liouville theory, the $\mathsf S$-transform of any character, generic, vacuum or degenerate, is an integral over generic characters at real $\sigma$. The $\mathsf S$-matrix is therefore rectangular. The vacuum and the degenerate modules label rows of $\mathsf S$, but they never appear in the dual channel, which only contains the normalisable modules. Accordingly, the spectrum~\eqref{CFT:spectrum} contains neither the vacuum nor the degenerate modules, although the latter still label non-trivial local CFT operators and Verlinde lines.

\subsection{Spectrum and structure constants of CFT\texorpdfstring{$[\CM_4]$}{[M4]}}\label{CFT:subsec data}

\begin{figure}[t]
\centering
\colorlet{plusc}{blue!70!black}
\colorlet{minusc}{red!70!black}
\tikzset{
  sheetp/.style={fill=plusc!12, draw=plusc, thick},
  sheetm/.style={fill=minusc!12, draw=minusc, thick},
  sheetb/.style={fill=violet!10, draw=violet!70!black, very thick},
  tline/.style={very thick, black!75},
  endpt/.style={circle, fill=black!75, inner sep=1.3pt},
}
\begin{tikzpicture}[every node/.style={font=\footnotesize}]
  \fill[orange!8] (0.5,0.4) -- (4.5,0.4) -- (4.5,2.9) -- (0.5,2.9) -- cycle;
  \node at (2.5,3.55) {${\rm TQFT}[\CN_3]$};
  \draw[sheetp] (0,0) -- (1,0.8) -- (1,3.3) -- (0,2.5) -- cycle;
  \node[plusc, below] at (0.5,-0.05) {$B[\CN_4]$};
  \node[plusc, below] at (0.5,-0.45) {${\rm VOA}[\CN_4]$};
  \draw[sheetm] (4,0) -- (5,0.8) -- (5,3.3) -- (4,2.5) -- cycle;
  \node[minusc, below] at (4.5,-0.05) {$\overline{B[\CN_4]}$};
  \node[minusc, below] at (4.5,-0.45) {$\overline{{\rm VOA}[\CN_4]}$};
  \draw[tline] (0.5,2.2) -- (4.5,2.2) node[pos=0.5, above=-1pt] {$(a,r)$};
  \node[endpt] at (0.5,2.2) {}; \node[endpt] at (4.5,2.2) {};
  \node[left, font=\scriptsize] at (-0.05,2.05) {$\mathcal M_{a,\rho}$};
  \node[right, font=\scriptsize] at (5.05,2.05) {$\overline{\mathcal M_{a,\rho}}$};
  \draw[->, gray, thin] (-0.1,2.05) -- (0.4,2.18);
  \draw[->, gray, thin] (5.1,2.05) -- (4.6,2.18);
  \draw[thick, gray, dashed] (0.5,1.0) -- (4.5,1.0) node[pos=0.5, above=-1pt, gray] {trivial line};
  \node[left, font=\scriptsize, gray] at (-0.05,0.95) {$\CX_\lambda$};
  \node[right, font=\scriptsize, gray] at (5.05,0.95) {$\overline{\CX_{\lambda'}}$};
  \draw[->, thick, gray] (1.4,-1.0) -- (2.2,-1.0);
  \draw[->, thick, gray] (3.6,-1.0) -- (2.8,-1.0);
  \node[gray] at (2.5,-1.35) {squeeze the slab};
  \node at (-0.9,3.55) {(a)};
  \begin{scope}[xshift=8.6cm]
    \draw[sheetb] (0,0) -- (1,0.8) -- (1,3.3) -- (0,2.5) -- cycle;
    \node[endpt] at (0.5,2.2) {};
    \node[right, font=\scriptsize] at (1.05,2.2) {$V_{a,\rho}$};
    \draw[gray, thin] (0.55,2.2) -- (1.08,2.2);
    \node[endpt, gray, fill=gray] at (0.5,1.0) {};
    \node[gray, right, font=\scriptsize] at (1.05,1.0) {$\CX_\lambda\,\overline{\CX_{\lambda'}}$};
    \draw[gray, thin] (0.55,1.0) -- (1.08,1.0);
    \node[violet!70!black, below] at (0.5,-0.05) {${\rm CFT}[\CM_4]$};
    \node[below, align=center] at (1.5,-0.45) {$\displaystyle\bigoplus_{\rho}\int^\oplus\! d\sigma\;\mathcal M_{a,\rho}\otimes\overline{\mathcal M_{a,\rho}}$};
    \node at (-0.7,3.55) {(b)};
  \end{scope}
  \draw[->, thick] (6.6,1.65) -- (7.6,1.65);
\end{tikzpicture}
\caption{\label{CFT:fig slab} The two-dimensional theory as a 3d TQFT slab, with each sheet a copy of $\CC$. (a)~${\rm TQFT}[\CN_3]$ on $\CC\times I$ between the chiral boundary $B[\CN_4]$ (blue) and its anti-chiral mirror image (red). A line with boundary data $(a,r)$ stretched across the slab ends on a module $\mathcal M_{a,\rho}$ on the left and on $\overline{\mathcal M_{a,\rho}}$ on the right, where $\rho$ is a flux sector with boundary holonomy $r$. (In section~\ref{sec.global}, the two sectors may differ by a 't~Hooft flux.) The trivial line (dashed) ends on the currents. (b)~Squeezing the slab gives a non-chiral theory on $\CC$, in which each stretched line becomes a bulk field $V_{a,\rho}$, and the trivial line gives the holomorphic and anti-holomorphic currents.}
\end{figure}
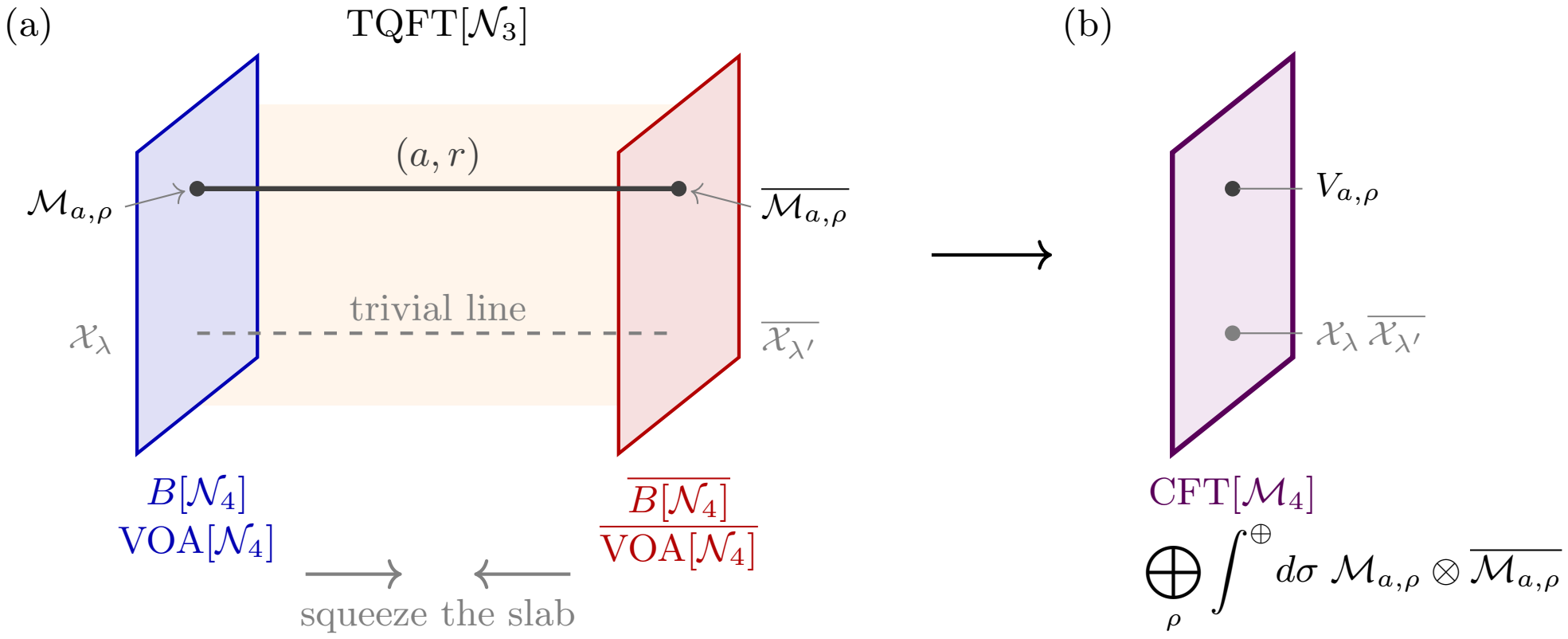

By property~(ii) above, the states of the 3d TQFT on $\CC\times I$ that propagate through a cut of $\CC$ are those of the modules $\mathcal M_{a,\rho}\otimes\overline{\mathcal M_{a,\rho}}$, for real $\sigma$ and for all the flux sectors $\rho$, as depicted in figure~\ref{CFT:fig slab}. We use $V_{a,\rho}$ for a primary field of ${\rm VOA}[\CN_4]\otimes\overline{{\rm VOA}[\CN_4]}$, which only depends on the sector $\rho$.%
\footnote{Below, we will also use the primaries $V_\alpha$ of the smaller algebra $V\otimes\overline V$, which in addition depend on a choice of fluxes $\mathfrak m,\mathfrak m'\in\rho$ on the two halves of $\CM_4$.} 
The space of states is therefore
\be\label{CFT:spectrum}
    \mathscr H=\bigoplus_{\rho\in\Gamma^*/\Gamma}\;\int^\oplus_{\R}d\sigma\;\;\mathcal M_{a,\rho}\otimes\overline{\mathcal M_{a,\rho}}~,
\ee
modulo the Weyl reflection. This is the diagonal pairing of the modules of ${\rm VOA}[\CN_4]$. Other choices of pairings giving rise to other absolute 2d theories are discussed in section~\ref{sec.global}.

\medskip\noindent
{\bf Spectrum.} The module $\mathcal M_{a,\rho}\otimes\overline{\mathcal M_{a,\rho}}$ contains one primary of $V\otimes\overline V$ for each pair of fluxes $\mathfrak m,\mathfrak m'\in\rho$. 
By the state--operator correspondence, each primary state of $V\otimes\overline V$ in $\mathcal M_{a,\rho}\otimes\overline{\mathcal M_{a,\rho}}$ corresponds to a local field of ${\rm CFT}[\CM_4]$. We denote these fields and their labels by
\be
    V_\alpha~,\qquad \alpha=(a;\mathfrak m,\mathfrak m')~.
\ee
The fields of the spectrum~\eqref{CFT:spectrum} have real $\sigma$, while the correlators are meromorphic in $\sigma$ and the identity operator and the degenerate fields sit at imaginary values of $\sigma$. We keep the notation $\sigma$ for the momentum that is integrated over in an internal channel, and in section~\ref{sec.5} we also denote the momenta of the external fields by $P_j$, with $a_j=i\hbar P_j$.
By~\eqref{weight additivity}, the conformal weights of $V_\alpha$ are
\be\label{CFT:weights}
    (\Delta_\alpha,\b\Delta_\alpha)=\Big(\Delta_\partial(a)-Q^{-1}(\mathfrak m,\mathfrak m)\,,\;\Delta_\partial(a)-Q^{-1}(\mathfrak m',\mathfrak m')\Big)~,
\ee
so that, writing $\mathfrak m'=\mathfrak m-Q\mathsf u$ with $\mathsf u=\lambda_\Sigma/2\in\Z^k$ as in~\eqref{CFT:diag fluxes}, the spin
\be\label{CFT:spin}
    \Delta_\alpha-\b\Delta_\alpha=Q(\mathsf u,\mathsf u)-2\,\mathfrak m\cdot\mathsf u\;\in\;\Z
\ee
is an integer --- hence we have a bosonic CFT. The spectrum is continuous and, as in Liouville theory, it does not contain the vacuum module. The fields $V_\alpha$ are primary for $V\otimes\overline V$, but most of them are descendants of ${\rm VOA}[\CN_4]\otimes\overline{{\rm VOA}[\CN_4]}$ primaries, since the currents $\CX_\lambda$ relate the different fluxes in a sector. The primaries of the full chiral algebra are the states of lowest weight in each module, which come from the fluxes that minimise $-Q^{-1}(\mathfrak m,\mathfrak m)$ in their sector.

\medskip\noindent
{\bf Three-point functions.} Recall that the 4d $\CN=2$ theory $T[\CC_{0,3}]$ is a free half-hypermultiplet in the trifundamental representation, so that the three-point function of ${\rm CFT}[\CM_4]$ is a one-loop determinant on $\CM_4$, in a background $\alpha_j=(a_j;\mathfrak m_j,\mathfrak m'_j)$ for each of the three flavour groups. It is a product over four weights,
\be\label{CFT:weights3}
    x_{ss'}=\tfrac12\epsilon_++a_2+s\,a_1+s'a_3~,\qquad v_{ss'}=\mathfrak m_2+s\,\mathfrak m_1+s'\,\mathfrak m_3-\tfrac12\CK~,\qquad s,s'=\pm~,
\ee
and similarly with $v'_{ss'}$ on the mirror half. The half-hypermultiplet must be a section of a bundle on $\CM_4$, so that the $v_{ss'}$ must be integral, and then so are the $v'_{ss'}$. This gives the following selection rule for the trinions:
\be\label{CFT:selection}
    \mathfrak m_1+\mathfrak m_2+\mathfrak m_3-\tfrac12\CK\in\Z^k\qquad\Longleftrightarrow\qquad w_2(\rho_1)+w_2(\rho_2)+w_2(\rho_3)=w_2(\CN_4)~,
\ee
with $w_2(\CN_4)=\CK$ mod $2$. In other words, the 't~Hooft flux through the spheres $D_j$ is conserved when measured from that of the vacuum. There is no independent selection rule on the root holonomies. For even $p$, restricting~\eqref{CFT:selection} to the cut gives $r(\rho_1)+r(\rho_2)+r(\rho_3)=0\bmod 2$, since the restriction of $w_2(\CN_4)$ to $\CN_3$ vanishes.

It is simplest to first describe the one-loop determinant on each holomorphic half $\CN_4$ and $\overline{\CN_4}$. Recall from~\eqref{oneloop orbifold} that the modes of a weight $(x,v)$ on $\CN_4$ are those of the orbifold $\C^2/\Z_p$ in the class $c(v)\equiv p\,(Q^{-1}v)_1$ mod $p$, together with finitely many modes supported on the compact spheres. Let us define
\be\label{CFT:Upsilon}
    \Upsilon^{[c]}(x)\equiv\frac{1}{G_c(x)\;G_{-c-1-q}\big(\epsilon_+-x\big)}~,
  \ee
written in terms of
  \be\label{CFT:cone G}
    G_c(x)\equiv\prod_{t=0}^{p-1}\Gamma_2\Big(x+t\,\epsilon_1+\widehat{(c-qt)}\,\epsilon_2\;\Big|\;p\,\epsilon_1,\,p\,\epsilon_2\Big)~,
\ee
with $\widehat n\in\{0,\cdots,p-1\}$ the residue of $n$ mod $p$, so that $1/G_c(x)$ is the regularised product of $x+n_1\epsilon_1+n_2\epsilon_2$ over $n_1,n_2\geq0$ with $q\,n_1+n_2=c$ mod $p$. The shift in~\eqref{CFT:Upsilon} follows from $\CK=-Q\mathbf 1-\mathfrak e_1-\mathfrak e_k$ and $p(Q^{-1})_{11}=-q$, $p(Q^{-1})_{1k}=-1$ for $k\geq1$. Thus $c(\CK)=q+1$ mod $p$. Since $v'-v\in Q\Z^k$ in the diagonal pairing, 
\begin{equation}
     c(\b v')=c(-v'-\CK)=-c(v)-1-q\pmod p~.
\end{equation}
For $p=1$ there is only one cone class. The additional modes are encoded in a rational function $E_v(x)$, the \emph{edge factor}, defined in~\eqref{app:eq:GE}. Let $\beta_j\equiv(a_j,\mathfrak m_j)$ and $\beta'_j\equiv(a_j,\mathfrak m'_j)$ denote the two chiral halves of $\alpha_j$. The partition function of the trinion on $\CN_4$, with the boundary condition that fixes the conjugate weights on $\CN_3$, is the regularised product over the holomorphic sections of the four line bundles. By~\eqref{app:eq:hemi}, it has two equivalent expressions,
\bea\label{TP:psi}
&\psi_{\CN_4}(\beta_1,\beta_2,\beta_3)&\equiv &\; \prod_{s,s'=\pm}\,\prod_{i=1}^{k+1}\Gamma_2^{\rm loc}\Big(\tfrac12\epsilon^{(i)}_+{+}a^{(i)}_2{+}s\,a^{(i)}_1{+}s'a^{(i)}_3\,\Big|\,\boldsymbol\epsilon^{(i)}\Big)\\
&&=&\; \prod_{s,s'=\pm}\psi^{\rm hyp}_{\CN_4}(x_{ss'},v_{ss'})=\prod_{s,s'=\pm}\frac{G_{c(v_{ss'})}(x_{ss'})}{E_{v_{ss'}}(x_{ss'})}~,
\eea
with $\epsilon^{(i)}_+\equiv\epsilon^{(i)}_1+\epsilon^{(i)}_2$ and $a_j^{(i)}=a^{(i)}(a_j,\mathfrak m_j)$ the local parameters~\eqref{bdy frame}. We call $\psi_{\CN_4}$ the \emph{chiral three-point function}. The first expression is the product over the fixed points of the one-loop factors of the trinion in the $\Omega$-background, which are the chiral halves of the Liouville three-point functions at $b_i$, evaluated at the local momenta of the three legs. It makes manifest that $\psi_{\CN_4}$ is what the Kirby decomposition of section~\ref{sec.2} assigns to $\CC_{0,3}$, with one factor for each handle and with momenta locked by the fluxes. The second line defines the product when some of the $b_i^2$ are negative (that is, whenever $k>0$), and it separates two kinds of data:
\begin{itemize}
    \item[1.] The functions $G_c$ are the determinants of the cone $\C^2/\Z_p$. They only depend on the momenta and on the classes $c(v_{ss'})\in\Z_p\cong H^2(\CN_3,\Z)$, the holonomies on $\CN_3$ of the four line bundles of the trinion. In this sense they see the boundary $\CN_3=L(p,q)_b$ but not its filling.
    \item[2.] The edge factors $E_v$ are rational functions of the momenta, which depend on the fluxes themselves. They are the contributions of the finitely many modes supported on the compact spheres.
\end{itemize}
For $\CN_4=\C^2$, for instance, with $x_{ss'}=\frac{Q_b}2+i(P_2+sP_1+s'P_3)$ in Liouville units, we simply have
\be\label{TP:psi S4}
    \psi_{\C^2}=\prod_{s,s'=\pm}\Gamma_b\Big(\frac{Q_b}2+i\big(P_2+sP_1+s'P_3\big)\Big)~,
\ee
which supplies half of the numerator factors of the universal three-point coefficient $C_0$ of the Virasoro TQFT~\cite{Collier:2023fwi}, the other half coming from the mirror hemisphere. The leg factors in the denominator arise from the change of normalisation~\eqref{TP:C0}.

Since the 4d theory $T[\CC_{0,3}]$ has no vector multiplet, the gluing along $\CN_3$ involves no integral and no measure. By~\eqref{CFT:bra}, the partition function on $\CM_4$ is the product of the chiral three-point function and of its reflection. The reflection replaces each weight by its conjugate~\eqref{CFT:conj weight}, which for the weights~\eqref{CFT:weights3} is the Weyl reflection $\b\beta_2\equiv(-a_2,-\mathfrak m_2)$ of the leg in the middle position. Hence,
\be\label{TP:glue}
    \mathsf C_{\CM_4}(\alpha_1,\alpha_2,\alpha_3)=\psi_{\CN_4}\big(\beta_1,\beta_2,\beta_3\big)\;\psi_{\CN_4}\big(\beta'_1,\b{\beta'_2},\beta'_3\big)~.
\ee
Only the middle leg is reflected because the polarisation~\eqref{CFT:weights3} fixes the sign of $a_2$, while $a_1$ and $a_3$ appear with both signs. Equivalently, the trinion is a bifundamental hypermultiplet of the first and third flavour groups with mass $a_2$, and the reflection exchanges its two chiral halves, which reverses the sign of the mass. 
The structure constants are thus the product of a chiral and of an anti-chiral three-point function, with no further coefficient. For Liouville theory, this is the elementary identity $1/\Upsilon_b(x)=\Gamma_b(x)\,\Gamma_b(Q_b-x)$, which expresses the DOZZ coefficient with its three leg factors stripped off~\cite{Dorn:1994xn, Zamolodchikov:1995aa} as the product of the two hemisphere determinants~\eqref{TP:psi S4}~\cite{Gava:2016oep, Dedushenko:2018tgx, Collier:2023fwi}. Equation~\eqref{eq:DOZZ} restores the leg factors. In general, the cone determinants of the two halves combine into the functions $\Upsilon^{[c]}$, one for each weight, which only depend on the sectors, while each half contributes its own edge factors. Explicitly, a hypermultiplet weight with fluxes $(v,v')$ on the two halves contributes
\be\label{CFT:Zhyp}
    Z^{\rm hyp}_{\CM_4}(x;v,v')=\frac{1}{\Upsilon^{[c(v)]}(x)\;E_v(x)\;E_{\b v'}(\b x)}~,
\ee
and the three-point function reads
\be\label{CFT:C3}
 \mathsf C_{\CM_4}(\alpha_1,\alpha_2,\alpha_3)=\prod_{s,s'=\pm}Z^{\rm hyp}_{\CM_4}\big(x_{ss'};v_{ss'},v'_{ss'}\big)~.
\ee
Note that the mirror half enters through the conjugate weights. With $E_{v'}(x)$ instead of $E_{\b v'}(\b x)$, the formula would differ by the signs~\eqref{app:eq:conj}, and it would fail to satisfy the crossing equations discussed below. On the gauge-theory side, the edge factors are the flux-dependent parts of the one-loop determinants. On the CFT side, they give the three-point functions of all the $V\otimes\overline V$-primaries of three modules in terms of a single one, and they are fixed by the extended chiral algebra, as we show in more detail in appendix~\ref{TP:subsec bootstrap}.

\medskip\noindent
{\bf Two-point functions.} As in Liouville theory, the two-point function of fields with real momenta is a distribution, obtained from the three-point function by taking one insertion to be the identity. Let $\alpha^\delta_{\rm vac}=(a_{\rm vac}+\delta;\frac12\CK,\frac12\CK)$ be the vacuum~\eqref{vacuum sector} with its momentum shifted by $\delta$, in the middle position in the trinion. As $\delta\to0$ and $a_3\to a_1$ for two fields in the same flux sector, we find
\be\label{TP:identity}
    \mathsf C_{\CM_4}\big(\alpha_1,\alpha^\delta_{\rm vac},\alpha_3\big)\;\longrightarrow\;\frac{1}{\Upsilon^{[0]\prime}(0)^2}\;\frac{1}{\delta^2-(a_1-a_3)^2}\;\frac{\delta_{\mathfrak m_1\mathfrak m_3}\,\delta_{\mathfrak m'_1\mathfrak m'_3}}{Z^{\rm vec}_{\CM_4}(a_1;\mathfrak m_1,\mathfrak m_1')}~,
\ee
up to terms with at most a simple pole. Indeed, two of the four weights~\eqref{CFT:weights3} become $(\delta\pm(a_1-a_3);0)$, which have no edge factors and give the double pole, and the other two become $(\delta\pm2a_1;\pm2\mathfrak m_1)$, which give the inverse of the vector multiplet by the $\CN=4$ identity~\eqref{app:eq:N=4}. In particular, the edge factors of the hypermultiplets cancel out, and the different $V\otimes\overline V$-primaries of a module are orthogonal. Since $1/(\delta^2-y^2)\rightarrow(\pi/\delta)\,\delta(iy)$, with $y=a_1-a_3=i\hbar(\sigma_1-\sigma_3)$, the field $\frac{\hbar}{\pi}\Upsilon^{[0]\prime}(0)^2\,\delta\,V_{\alpha^\delta_{\rm vac}}$ tends to the identity operator, and
\be\label{TP:two point}
    \langle V_{\alpha_1}V_{\alpha_3}\rangle=\Big[\delta(\sigma_1-\sigma_3)\,\delta_{\mathfrak m_1\mathfrak m_3}\delta_{\mathfrak m'_1\mathfrak m'_3}+\delta(\sigma_1+\sigma_3)\,\delta_{\mathfrak m_1,-\mathfrak m_3}\delta_{\mathfrak m'_1,-\mathfrak m'_3}\Big]\,\mathsf B_{\CM_4}(\alpha_1)~,
\ee
where the second term comes from the Weyl image of $\alpha_3$, and
\be\label{CFT:B2}
    \frac{1}{\mathsf B_{\CM_4}(\alpha)}=Z^{\rm vec}_{\CM_4}(a;\mathfrak m,\mathfrak m')=\mu_{\CN_3}(a,\rho)\;\psi^{\rm vec}_{\CN_4}(a,\mathfrak m)\;\psi^{\rm vec}_{\CN_4}(a,\mathfrak m')~.
\ee
The inverse of the two-point coefficient is thus the one-loop determinant of the vector multiplet on $\CM_4$. In this way, the gluing measure and the Dirichlet determinants, which we obtained from the gauge theory in subsection~\ref{CFT:subsec gluing}, are recovered from the trinion alone.

\medskip\noindent
{\bf Normalisation of the fields.} We use the ordered coefficient~\eqref{CFT:C3} in the trinion polarisation~\eqref{CFT:weights3}. In a side position, the weights occur in Weyl pairs and~\eqref{CFT:B2} fixes the normalisation of the propagating states. On these states we use the identification
\be\label{Valpha Weyl}
    V_{\b\alpha}=V_\alpha~,\quad\qquad \b\alpha\equiv(-a;-\mathfrak m,-\mathfrak m')~.
\ee
When $\alpha$ occurs in the middle position the same change of representative must include the corresponding change of trinion convention. The bare ordered determinant can acquire a sign, as explained below~\eqref{CFT:two point renormalised}. We distinguish it from the cocycle-dressed local coefficient $\mathsf C^{\rm loc}_{\CM_4}$ of~\eqref{app:eq:Cloc}. Sewing along a tube in $\CC$ is the insertion of a complete set of states, each weighted by its inverse two-point coefficient. In the normalisation~\eqref{TP:two point}, the identity on the space of states~\eqref{CFT:spectrum} therefore decomposes as
\be\label{CFT:identity}
    \mathbf 1=\frac12\sum_{\rho}\int_\R d\sigma\sum_{\mathfrak m,\mathfrak m'\in\rho}\frac{|\alpha\rangle\langle\alpha|}{\mathsf B_{\CM_4}(\alpha)}+\text{descendants}~,\qquad \alpha=(a;\mathfrak m,\mathfrak m')~,\quad a=i\hbar\sigma~,
\ee
where the factor $\frac12$ accounts for the Weyl reflection, and the descendants of the $V\otimes\overline V$-primaries are summed with the inverse of their Gram matrix, which reproduces the conformal blocks. Inserting~\eqref{CFT:identity} between two three-point functions gives the sewing formula for the four-point function, given in~\eqref{CFT:4pt} below. By~\eqref{CFT:B2}, this decomposition is the gauge-theory resolution of the identity~\eqref{resolution identity rho}, with the Dirichlet determinants of the vector multiplet absorbed into the normalisation of the states.

Any other normalisation of the fields, $V'_\alpha\equiv N(\alpha)\,V_\alpha$, changes the three-point function to
\be\label{CFT:renormalisation}
    \mathsf C'_{\CM_4}(\alpha_1,\alpha_2,\alpha_3)=N(\alpha_1)N(\alpha_2)N(\alpha_3)\,\mathsf C_{\CM_4}(\alpha_1,\alpha_2,\alpha_3)~,
\ee
and the two-point function~\eqref{TP:two point} to
\be\label{CFT:two point renormalised}
\begin{split}
    \big\langle V'_{\alpha_1}V'_{\alpha_3}\big\rangle
    &=\Big[\delta(\sigma_1-\sigma_3)\,\delta_{\mathfrak m_1\mathfrak m_3}\delta_{\mathfrak m'_1\mathfrak m'_3}
    +\frac{N(\b\alpha_1)}{N(\alpha_1)}\,\delta(\sigma_1+\sigma_3)\,\delta_{\mathfrak m_1,-\mathfrak m_3}\delta_{\mathfrak m'_1,-\mathfrak m'_3}\Big]\,\mathsf B'_{\CM_4}(\alpha_1)~,\\
    \mathsf B'_{\CM_4}(\alpha)&\equiv N(\alpha)^2\,\mathsf B_{\CM_4}(\alpha)~.
\end{split}
\ee
Note that the fields $V'_\alpha$ are Weyl invariant only if $N(\b\alpha)=N(\alpha)$, with $V'_{\b\alpha}=\big(N(\b\alpha)/N(\alpha)\big)V'_\alpha$ in general. We find the gauge-theory normalisation~\eqref{CFT:B2} more convenient for our purposes, but other normalisations are common in the literature.%
\footnote{On each internal leg, the two factors $N(\alpha)$ from the adjacent trinions cancel against the factor $N(\alpha)^2$ in $\mathsf B'(\alpha)$. Thus~\eqref{CFT:identity} and~\eqref{CFT:4pt} retain their form, and the correlator acquires one factor $N(\alpha_j)$ per external insertion. For $\CM_4=S^4$, the DOZZ convention~\cite{Dorn:1994xn, Zamolodchikov:1995aa} uses $N_b(P)=\Upsilon_b(Q_b+2iP)=\Upsilon_b(-2iP)$, up to the overall and cosmological-constant factors suppressed in~\eqref{eq:DOZZ}. In the TQFT normalisation~\cite{Collier:2023fwi} of~\eqref{TP:C0}, $N(\alpha)=[\psi^{\rm vec}_{\CN_4}(a,\mathfrak m)\,\psi^{\rm vec}_{\CN_4}(a,\mathfrak m')]^{1/2}$ and $1/\mathsf B'_{\CM_4}(\alpha)=\mu_{\CN_3}(a,\rho)$.}

The identity is the case $(r,s)=(1,1)$ of the degenerate fields~\eqref{deg data}. Taking the middle field of the trinion to any degenerate momentum, two poles of the three-point function pinch, and their residues give the fusion of the degenerate field with $V_{\alpha_1}$, with finitely many channels (see appendix~\ref{TP:sec}).

\medskip\noindent
{\bf Normalisability.} The spectrum~\eqref{CFT:spectrum} is the support of the decomposition~\eqref{CFT:identity}, that is the set of $\delta$-normalisable states of ${\rm TQFT}[\CN_3]$ on $\CC$. The modules $\mathcal M_{a,\rho}$ exist for all $a\in\C$, but only those with real $\sigma$ give normalisable states, as for the momenta of a free particle. The vacuum and the degenerate modules are not normalisable, and they appear instead as rows of the $\mathsf S$-matrix~\eqref{CFT:S deg} and as degenerate insertions. In contrast with Liouville theory, the pairing~\eqref{resolution identity rho} is neither Hermitian nor positive in general. It is bilinear, and it pairs $\rho$ with $-\rho$ as soon as $2r(\rho)\neq0$ mod $p$. Moreover, ${\rm Re}\,\mu_{\CN_3}$ is non-negative in all sectors only if $\CK=0$ (appendix~\ref{app.unitarity}). Normalisability therefore refers to the gluing pairing. It can only be a positive inner product for the $A_{p-1}$ chains, where ${\rm Re}\,\mu_{\CN_3}\geq0$. For $p\geq3$, the pairing is not Hermitian, and whether it defines a positive Hermitian form on the spectrum is open (appendix~\ref{app.unitarity}).

\medskip\noindent
{\bf Examples and remarks.} For $\CN_4=\C^2$, $\Upsilon^{[0]}(x)=\Upsilon_b(x)$ in units of $\hbar$. Equations~\eqref{CFT:C3} and~\eqref{CFT:B2} give the Weyl-invariant Liouville coefficients of subsection~\ref{subsec:S4}. Restoring the external leg factors gives the DOZZ formula~\eqref{eq:DOZZ}~\cite{Zamolodchikov:1995aa}. For $\CN_3=L(2,1)$, with $x$ measured in units of $2\hbar$, we have $\Upsilon^{[0]}(x)=\Upsilon_{\rm NS}(2x)$ and $\Upsilon^{[1]}(x)=\Upsilon_{\rm R}(2x)$ in the conventions of $\CN=1$ super-Liouville theory used in subsection~\ref{sec.F2}.

The determinant~\eqref{CFT:C3} is written with the field $V_{\alpha_2}$ in the `middle' position. It is invariant under the Weyl reflections of the other two legs, which are the positions in which a leg can be gauged, and under their exchange. Permuting the middle leg with another one, or reflecting it, gives a sign that depends on the 't~Hooft fluxes and on the spins of the three fields. These signs are trivial for fields with $\mathfrak m'=\mathfrak m$. They are given in appendix~\ref{app.oneloop} and discussed further in section~\ref{sec.global}.

Finally, the structure constants~\eqref{CFT:C3} are also determined by internal consistency in two dimensions. For Liouville theory, the three-point function of~\cite{Dorn:1994xn, Zamolodchikov:1995aa} is the unique solution of the shift equations that follow from the crossing symmetry of four-point functions with a degenerate field~\cite{Teschner:1995yf}. The same logic applies here, up to the constants that relate different 't~Hooft sectors, as we explain in appendix~\ref{TP:sec}.

\subsection{Correlators and the generalised AGT correspondence}\label{CFT:subsec AGT}

We are finally ready to state the generalised AGT relations for $\CM_4$. As for the original AGT correspondence, we can focus on $T[\CC_{0,4}]$ and $T[\CC_{1,1}]$ without loss of generality, since any correlator is built from three-point functions by sewing, and its consistency reduces to crossing symmetry on the four-punctured sphere and modular covariance on the one-punctured torus~\cite{Moore1989, Sonoda:1988fq}.

\medskip
\noindent
{\bf The sphere four-point function.} Correlators on $\CC_{g,n}$ are computed by sewing along a pants decomposition. Each trinion contributes the ordered coefficient~\eqref{CFT:C3} with the cocycle prescription of~\eqref{app:eq:Cloc} when required, each internal edge a sum over the fluxes and an integral over $\sigma$ weighted by the propagator $1/\mathsf B_{\CM_4}$ of~\eqref{CFT:B2}, and each fixed point its Virasoro conformal blocks. By the property~(i) listed above, this is precisely the 4d $\CN=2$ supersymmetric localisation formula for $T[\CC_{g,n}]$ on $\CM_4$. For $T[\CC_{0,4}]$, the four-point function of CFT$[\CM_4]$ then reads
\be\label{CFT:4pt}
\begin{split}
    &\big\langle V_{\alpha_1}(0)\,V_{\alpha_2}(\q)\,V_{\alpha_3}(1)\,V_{\alpha_4}(\infty)\big\rangle_{\rm {CFT}[{\CM_4}]}\\
    &\equiv \frac12\sum_{\rho}\int_\R\! d\sigma\!\sum_{\mathfrak m,\mathfrak m'\in\rho}\frac{\mathsf C_{\CM_4}(\alpha_1,\alpha_2,\alpha)\,\mathsf C_{\CM_4}(\alpha,\alpha_3,\alpha_4)}{\mathsf B_{\CM_4}(\alpha)}\prod_{i=1}^{k+1}\CF^{(i)}_{\mathfrak m}(a;\q)\,\CF^{(i)}_{\mathfrak m'}(a;\b\q)~,
\end{split}
\ee
with $\alpha=(a;\mathfrak m,\mathfrak m')$. Here $\q$ is the cross-ratio of the four punctures, namely the position of $V_{\alpha_2}$ on $\CC_{0,4}\cong\mathbb P^1$ when the other three fields sit at $0$, $1$ and $\infty$. In the gauge theory, it is of course the instanton-counting parameter $\q=e^{2\pi i\tau_{\rm UV}}$ of the $SU(2)$ theory with $N_f=4$~\cite{Alday:2009aq}, which enters the Nekrasov partition functions at all the $+$ fixed points, while $\b\q$ enters at their mirror images, as in~\eqref{local Z}. Finally, $\CF^{(i)}_{\mathfrak m}(a;\q)$ denotes the four-point conformal block of ${\rm Vir}_{b_i}$ with the four external momenta $P_j^{(i)}$, $j=1,\ldots,4$, and the internal momentum $\sigma^{(i)}_{\mathfrak m}$ obtained from~\eqref{bdy frame} using the corresponding $a_j$ and $a$, including its leading power of $\q$. In the factor at $\b\q$ the external fluxes are $\mathfrak m'_j$ and the internal flux is $\mathfrak m'$. The two sets of local weights need not be complex conjugates. Throughout, $\b\alpha$ denotes the Weyl image~\eqref{Valpha Weyl}, $\b x$ the reflected weight~\eqref{CFT:conj weight}, and $\b\Delta$ a right-moving weight.
The sum runs over the sectors allowed by~\eqref{CFT:selection}, which have a fixed 't~Hooft flux $w_2(\rho)$. By~\eqref{sectors sequence}, these sectors form a torsor for $H^2(\CN_3,\Z)\cong\Z_p$. We label the channels by the momentum and the full sector $\rho$, since for even $p$ the root holonomy alone does not distinguish the two lifts at fixed $w_2$.
Performing the flux sums first gives us back~\eqref{CFT:slab}, with $\Psi_{\CN_4}$ the normalised conformal block of ${\rm VOA}[\CN_4]$. Crossing symmetry is the statement that~\eqref{CFT:4pt} equals the expansion in the other channel,
\be\label{CFT:crossing}
\begin{split}
    &\big\langle V_{\alpha_1}(0)\,V_{\alpha_2}(\q)\,V_{\alpha_3}(1)\,V_{\alpha_4}(\infty)\big\rangle\\
    &=\frac12\sum_{\rho}\int_\R\! d\sigma\!\sum_{\mathfrak m,\mathfrak m'\in\rho}\frac{\mathsf C_{\CM_4}(\alpha_3,\alpha_2,\alpha)\,\mathsf C_{\CM_4}(\alpha,\alpha_1,\alpha_4)}{\mathsf B_{\CM_4}(\alpha)}\prod_{i=1}^{k+1}\CF^{(i),t}_{\mathfrak m}(a;1{-}\q)\,\CF^{(i),t}_{\mathfrak m'}(a;1{-}\b\q)\,,
\end{split}
\ee
where the blocks are those of the $t$-channel, with the legs $1$ and $3$ exchanged. The $S$-duality group acts naturally on $\tau_0$, defined by $\q=\boldsymbol\lambda(\tau_0)\equiv\vartheta_2(\tau_0)^4/\vartheta_3(\tau_0)^4$, which is the low-energy coupling when the flavours are massless~\cite{Grimm:2007tm, Alday:2009aq}. Since $\boldsymbol\lambda$ is invariant under $\Gamma(2)\subset SL(2,\Z)$, the duality group acts on the cross-ratio through $SL(2,\Z)/\Gamma(2)\cong S_3$, the permutations of the punctures at $0$, $1$ and $\infty$. In particular, $\tau_0\to-1/\tau_0$ acts as $\q\to1-\q$, together with a triality of the $SO(8)$ flavour symmetry that permutes the masses~\cite{Seiberg:1994aj}. The crossing relation~\eqref{CFT:crossing} is therefore the $S$-duality of the $N_f=4$ theory on $\CM_4$, as expected.
 This is an identity between two different integrals over products of $2k+2$ Virasoro blocks at different central charges, which we do not know how to prove in general, but we will provide evidence for it in subsection~\ref{CFT:subsec crossing}. As written, \eqref{CFT:crossing} holds for external fields with $\mathfrak m'_j=\mathfrak m_j$; in general, there is an additional sign $(-1)^{B_{13}}$ depending only on the external legs, see~\eqref{app:eq:pairings} in appendix~\ref{app:subsec signs}.

\medskip\noindent
{\bf The torus.} The simplest correlator of all is the torus partition function, the trace over the VOA modules. With the characters~\eqref{Mas}, it reads
\be\label{CFT:torus}
    Z_{T^2}(\tau)=\frac12\sum_{\rho}\int_\R d\sigma\;\chi_{a,\rho}(\q)\,\chi_{a,\rho}(\b\q)
    =\frac14\sqrt{\frac{p}{\tau_2}}\;\frac{1}{|\eta(\tau)|^{2(k+1)}}\sum_{\rho}\big|\Theta_\rho(\tau)\big|^2~.
\ee
Here $\tau$ is the complex structure of the torus $\CC_{1,1}$, and $\q=e^{2\pi i\tau}$. In the gauge theory, $\tau=\tau_{\rm UV}$ is the UV coupling of the $\CN=2^*$ theory, on which the $S$-duality group acts directly by $SL(2,\Z)$ transformations, so that modular covariance on the torus is $S$-duality, as crossing symmetry is on the sphere.  
The torus partition function~\eqref{CFT:torus} is that of the $\CN=2^*$ theory at the $\CN=4$ point $m=0$, where the adjoint hypermultiplet cancels the vector multiplet, including the measure. In the dictionary $m=\frac12\epsilon_++i\hbar P$ of appendix~\ref{app.special}, this is $P=\frac i2Q_b$, for which the insertion $V_{\alpha_e}$ of~\eqref{CFT:torus 1pt} is the identity. Its effective central charge, $c_{\rm eff}\equiv c-24\Delta_{\rm min}$ with $\Delta_{\rm min}$ the lowest conformal weight in the spectrum, is $c_{\rm eff}=k+1=\chi(\CN_4)$, independently of $b$. It governs the growth of the density of states at large $\Delta$, which is that of $k+1$ free bosons, as in Liouville theory where $c_{\rm eff}=1$.
 
 For a generic 4d hypermultiplet mass, the same sum computes the one-point function of a field $V_{\alpha_e}$ with $\alpha_e=(i\hbar P;\mathfrak m_e,\mathfrak m'_e)$:
\be\label{CFT:torus 1pt}
    \big\langle V_{\alpha_e}\big\rangle_{T^2}(\tau)=\frac12\sum_{\rho}\int_\R d\sigma\sum_{\mathfrak m,\mathfrak m'\in\rho}\;\frac{\mathsf C_{\CM_4}(\alpha,\alpha_e,\alpha)}{\mathsf B_{\CM_4}(\alpha)}\;\prod_{i=1}^{k+1}\CB^{(i)}_{\mathfrak m}(a;\q)\;\prod_{i=1}^{k+1}\CB^{(i)}_{\mathfrak m'}(a;\b\q)~,
\ee
with $\CB^{(i)}$ the torus one-point blocks at the fixed points, using $\mathfrak m_e$ on the first cap and $\mathfrak m'_e$ on the mirror. By the selection rule~\eqref{CFT:selection}, the external fluxes satisfy $\mathfrak m_e,\mathfrak m'_e\in\mathfrak m_{\rm vac}+\Z^k$, where $\mathfrak m_e-\mathfrak m_{\rm vac}$ and $\mathfrak m'_e-\mathfrak m_{\rm vac}$ are the flavour fluxes of the adjoint mass on the two halves. 
 The case without flavour flux, $\mathfrak m_e=\mathfrak m'_e=\mathfrak m_{\rm vac}$, is discussed further in section~\ref{sec.5}.
 In both~\eqref{CFT:torus} and~\eqref{CFT:torus 1pt}, the sum over $\rho$ includes the sectors with $w_2(\rho)\neq0$. Indeed, on the torus the 't~Hooft flux of the gauge bundle drops out of the selection rule~\eqref{CFT:selection}, unlike on the sphere. The terms with a fixed 't~Hooft flux are the components of the partition vector of the relative theory $\mathbf{CFT}[\CM_4]$, which we discuss in section~\ref{sec.global}, and the diagonal theory is ${\rm CFT}[\CM_4]\equiv{\rm CFT}[\CM_4,\mathbb L_0]$.
 
\medskip\noindent
{\bf The generalised AGT correspondence.} We can now state the generalised AGT relation~\eqref{intro AGT} precisely and in full. For any pants decomposition of $\CC=\CC_{g,n}$, we claim that
\be\label{CFT:AGT}
    \Big\langle\prod_{i=1}^nV_{\alpha_i}\Big\rangle^{{\rm CFT}[\CM_4]}_{\CC_{g,n}}=\;\mathcal{Z}_{\CM_4}\Big[T[\CC_{g,n}]\Big]~,
\ee
where the right-hand side is the partition function of the class-$\mathcal S$ theory on $\CM_4$, given by~\eqref{CFT:slab} for each gauge group and by~\eqref{CFT:C3} for each trinion, including the cocycle phases of~\eqref{app:eq:Cloc} in a general sewing. The external data $\alpha_i$ are the masses and the fluxes of the flavour symmetry groups, and each gluing along a tube includes a sum over the bundles~\eqref{CFT:diag fluxes}, without 't~Hooft flux through the spheres $\Sigma_j$ that cross the cut. 
Note that, for $g\geq1$, this is not the 4d gauge theory with a fixed gauge group --- in particular, it is not the theory with gauge group $SU(2)$. It is instead a sum of partition functions of the $SU(2)$ quiver theory in backgrounds for its $\Z_2^{\,g}$ one-form symmetry~\cite{Tachikawa:2013hya, Gaiotto:2014kfa}, which amounts to a partial gauging of this symmetry. The partition function of the $SU(2)$ theory itself is not the correlator of an absolute two-dimensional theory, as we explain in subsection~\ref{CFT:subsec forms}. For $g=0$ there is no difference, since the 't~Hooft fluxes of all the gauge groups are then fixed by the external legs and by the selection rule~\eqref{CFT:selection}. 

The equality~\eqref{CFT:AGT} holds by construction, since both sides are defined by the same formula in a given pants decomposition. Its physical content lies in two deeper statements. On the two-dimensional side, the left-hand side should be a correlation function of a consistent CFT, and in particular it should not depend on the pants decomposition. On the six-dimensional side, the right-hand side should be the partition function of the 6d theory on $\CM_4\times\CC$ in a definite polarisation. We discuss the first statement in the next subsection, and defer addressing the second one to section~\ref{sec.global} --- see subsection~\ref{CFT:subsec forms}.

\subsection{Crossing symmetry and modular covariance}\label{CFT:subsec crossing}\label{CFT:subsec evidence}

\begin{table}[t]
\centering\small
\renewcommand{\arraystretch}{1.25}
\setlength{\tabcolsep}{4pt}
\begin{tabular}{@{}ll>{\raggedright\arraybackslash}p{0.31\textwidth}@{}}
\toprule
${\rm CFT}[\CM_4]$ & formula & 4d $\CN=2$ origin\\
\midrule
chiral algebra & ${\rm VOA}[\CN_4]\otimes\overline{{\rm VOA}[\CN_4]}$ \;\eqref{VOA min} & fluxes and defects on the $(++)$ spheres of $\CN_4$\\
central charge & $c=\b c=13\,\chi(\CN_4)+18\,\sigma(\CN_4)+c_{\CN_3}$ \;\eqref{c VOAN4} & topology of $\CN_4$ and squashing of $\CN_3=L(p,q)_b$\\
spectrum & $\bigoplus_\rho\int^\oplus\! d\sigma\,\CM_{a,\rho}\otimes\overline{\CM_{a,\rho}}$ \;\eqref{CFT:spectrum} & boundary value $a$ and cap flux sector $\rho$\\
propagator & $1/\mathsf B_{\CM_4}(\alpha)=Z^{\rm vec}_{\CM_4}$ \;\eqref{CFT:B2} & vector multiplet on $\CM_4$\\
three-point function & $\mathsf C^{\rm loc}_{\CM_4}$ from \eqref{CFT:C3}, \eqref{app:eq:Cloc} & trifundamental half-hypermultiplet on $\CM_4$\\
conformal blocks & $\prod_i\CF^{(i)}_{\mathfrak m}(a;\q)\,\CF^{(i)}_{\mathfrak m'}(a;\b\q)$ & renormalised classical and instanton factors at the fixed points~\eqref{eq.defK}\\
\bottomrule
\end{tabular}
\caption{\label{CFT:tab data} Summary of the data defining ${\rm CFT}[\CM_4]$, with their four-dimensional origin.}
\end{table}

Given the spectrum~\eqref{CFT:spectrum} and the structure constants discussed in subsection~\ref{CFT:subsec data}, the sewing prescription of~\eqref{CFT:AGT} defines consistent CFT observables provided that the result does not depend on the pants decomposition of $\CC$. In the gauge theory, this is the invariance of the partition functions on $\CM_4$ under the $S$-dualities of $T[\CC]$. It is expected from the six-dimensional point of view, but it does not follow from the localisation formula. By the sewing theorem~\cite{Moore1989, Sonoda:1988fq}, it is enough to establish crossing symmetry of the sphere four-point functions and modular covariance of the torus one-point functions, for all possible insertions.  We formalise this as the {\it main conjecture} of this paper. 

\begin{conjecture}[{\bf CFT$[\CM_4]$ is well-defined}]\label{CFT:conj CFT}{\it 
Let $\CN_4$ be a negative-definite chain of spheres with boundary $L(p,q)_b$, and $\CM_4$ its double. The data of table~\ref{CFT:tab data}, with the three-point functions dressed by the cocycle factors of appendix~\ref{app.oneloop}, define a consistent non-chiral CFT on any Riemann surface, with central charge
\be\label{CFT:conj c}
    c=\b c=13\,\chi(\CN_4)+18\,\sigma(\CN_4)+\frac6p\big(b^2+b^{-2}\big)-72\,s(q,p)~.
\ee
Equivalently, for all the fields $V_{\alpha_j}$, 
$\alpha_j=(i\hbar P_j;\mathfrak m_j,\mathfrak m'_j)$ with $P_j\in\R$ and with fluxes allowed by the selection rule~\eqref{CFT:selection}, two properties hold true:
\begin{itemize}
    \item[(i)] \emph{Crossing symmetry.} For equal external flux lifts $\mathfrak m'_j=\mathfrak m_j$, the four-point functions satisfy
    \be\label{CFT:conj crossing}
    \begin{split}
        &\sum_{\rho}\int_\R\! d\sigma\!\sum_{\mathfrak m,\mathfrak m'\in\rho}\frac{\mathsf C_{\CM_4}(\alpha_1,\alpha_2,\alpha)\,\mathsf C_{\CM_4}(\alpha,\alpha_3,\alpha_4)}{\mathsf B_{\CM_4}(\alpha)}\,\mathcal P^{(s)}_{\alpha}(\q,\b\q)\\
        &\qquad=\sum_{\rho}\int_\R\! d\sigma\!\sum_{\mathfrak m,\mathfrak m'\in\rho}\frac{\mathsf C_{\CM_4}(\alpha_3,\alpha_2,\alpha)\,\mathsf C_{\CM_4}(\alpha,\alpha_1,\alpha_4)}{\mathsf B_{\CM_4}(\alpha)}\,\mathcal P^{(t)}_{\alpha}(1{-}\q,1{-}\b\q)~,
    \end{split}
    \ee
  where $\alpha=(a;\mathfrak m,\mathfrak m')$ and
\be\label{CFT:block products}
    \begin{aligned}
    \mathcal P^{(s)}_{\alpha}(\q,\b\q)&\equiv\prod_{i=1}^{k+1}\CF^{(i)}_{\mathfrak m}(a;\q)\,\CF^{(i)}_{\mathfrak m'}(a;\b\q)~,\\
    \mathcal P^{(t)}_{\alpha}(\q,\b\q)&\equiv\prod_{i=1}^{k+1}\CF^{(i),t}_{\mathfrak m}(a;\q)\,\CF^{(i),t}_{\mathfrak m'}(a;\b\q)~,
    \end{aligned}
\ee
are the products of the $s$- and $t$-channel conformal blocks of the fixed points, respectively, the latter with the legs $1$ and $3$ exchanged.
The common Weyl factor $1/2$ cancels between the two sides. For general external fluxes the crossing relation includes the cocycle factors~\eqref{app:eq:Cloc}. In terms of the undressed coefficients displayed above, the two channels then differ by the external sign $(-1)^{B_{13}}$ of appendix~\ref{app:subsec signs}, with $B_{13}$ defined in~\eqref{app:eq:pairings}.
  
    \item[(ii)] \emph{Modular covariance.} The torus one-point functions~\eqref{CFT:torus 1pt} of scalar fields, with conformal weights $\Delta_e=\b\Delta_e\equiv\Delta_{\alpha_e}$ given by~\eqref{CFT:weights}, satisfy
    \be\label{CFT:modular 1pt}
        \big\langle V_{\alpha_e}\big\rangle_{T^2}\big(-\tfrac1\tau\big)=|\tau|^{2\Delta_e}\,\big\langle V_{\alpha_e}\big\rangle_{T^2}(\tau)~.
    \ee
\end{itemize}}
\end{conjecture} 

\noindent
For more general external fields, such as the degenerate fields~\eqref{deg data}, the correlators are defined by analytic continuation in the momenta $P_j$. As in Liouville theory, the contour of $\sigma$ must then be deformed, and it can pick up discrete contributions from poles that cross the real axis~\cite{Teschner:2001rv}. Crossing symmetry for such fields then follows from Conjecture~\ref{CFT:conj CFT} by analytic continuation.  For external fields of non-zero spin, the one-point functions transform with $\tau^{\Delta_e}\b\tau^{\b\Delta_e}$ instead of $|\tau|^{2\Delta_e}$ in~\eqref{CFT:modular 1pt}, once their components are dressed by the cocycle factors of appendix~\ref{app.oneloop}, and the crossing relation~\eqref{CFT:conj crossing} acquires a sign that only depends on the external legs.

For $\CM_4=S^4$, the crossing relation~\eqref{CFT:crossing} is that of Liouville theory, which was established in~\cite{Teschner:2001rv} and proven rigorously in~\cite{Guillarmou:2020wbo}. For a chain of $k\geq1$ spheres, each side of~\eqref{CFT:crossing} involves products of $2k+2$ Virasoro blocks, holomorphic and anti-holomorphic, at the $k+1$ different central charges $c_{(i)}$ of the fixed points. These products are then summed over the fluxes and the flux sectors, and integrated over $\sigma$. The integrands of the two channels are different, and crossing symmetry only holds after the sums and the integral are performed. It therefore tests all the ingredients of the construction at once, namely the chiral algebra ${\rm VOA}[\CN_4]$, the spectrum, the gluing measure and the structure constants. Equivalently, it tests the $S$-duality of the $N_f=4$ theory on a Pestunised four-manifold other than $S^4$.

\medskip\noindent
{\bf Analytic evidence.} There already exists much indirect evidence for our main conjecture. Firstly, Conjecture~\ref{CFT:conj CFT} holds in the cases where ${\rm CFT}[\CM_4]$ is a known CFT, as we will discuss in section~\ref{sec.5}. For $\CN_4=\C^2$ we recover Liouville theory. For the iterated blow-ups of $\C^2$, the blow-up formulas~\cite{Nakajima:2003pg, Bershtein:2013oka} give us Liouville theory times a rational theory of Urod modules. For $\CN_4=D(\CO(-2))$, we obtain the bosonic projection of $\CN=1$ super-Liouville theory times a free Majorana fermion. Secondly, several consequences of the conjecture hold analytically for every chain. The gluing measure is proportional to the vacuum row of the modular $\mathsf S$-matrix~\eqref{CFT:S vac},
the torus partition function~\eqref{CFT:torus} is modular invariant, while its components at fixed 't~Hooft flux on $\CM_4$, which are those of $\mathbf{CFT}[\CM_4]$, mix under $SL(2,\Z)$ like the Vafa--Witten partition vector~\cite{Vafa:1994tf}, see~\eqref{CFT:VW} and the discussion of section~\ref{sec.global}. 
The three-point functions~\eqref{CFT:C3} are also the unique solution of the shift equations that crossing symmetry imposes on four-point functions with a degenerate field, up to one constant for each triple of 't~Hooft sectors (appendix~\ref{TP:sec}). Finally, crossing symmetry and modular covariance are invariant under blowing up a fixed point of $\CN_4$, so that for each lens space it is enough to consider its minimal resolution.

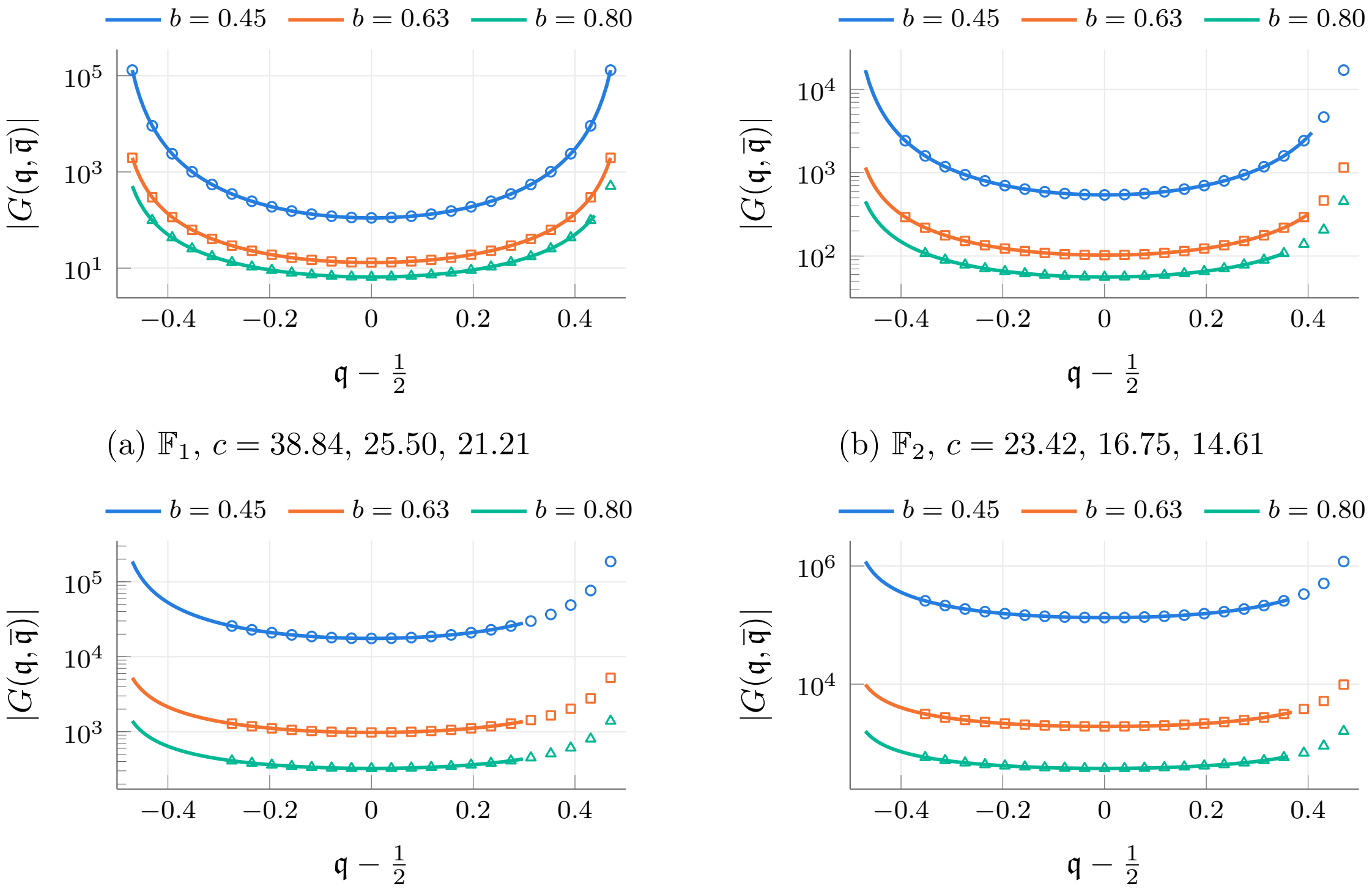
\begin{figure}[!tbp]
\centering
\begin{subfigure}[t]{0.49\textwidth}
\centering
\begin{tikzpicture}
\begin{axis}[fp axis, ymode=log, xlabel={$\q-\frac12$}, ylabel={$|G(\q,\b\q)|$}, xmin=-0.5, xmax=0.5, legend style={at={(0.5,1.03)}, anchor=south, /tikz/every even column/.append style={column sep=4pt}}, legend columns=3]
\addplot[fp lineA] coordinates {
(-0.47,1.3086e+05) (-0.46217,61394) (-0.45433,33514) (-0.4465,20277) (-0.43867,13217) (-0.43083,9113.7) (-0.423,6568.1) (-0.41517,4904.6)
(-0.40733,3771) (-0.3995,2971) (-0.39167,2389.9) (-0.38383,1957) (-0.376,1627.7) (-0.36817,1372.3) (-0.36033,1171) (-0.3525,1010.1)
(-0.34467,879.72) (-0.33683,772.9) (-0.329,684.45) (-0.32117,610.53) (-0.31333,548.21) (-0.3055,495.27) (-0.29767,449.98) (-0.28983,410.97)
(-0.282,377.18) (-0.27417,347.75) (-0.26633,321.99) (-0.2585,299.33) (-0.25067,279.33) (-0.24283,261.59) (-0.235,245.8) (-0.22717,231.71)
(-0.21933,219.1) (-0.2115,207.77) (-0.20367,197.58) (-0.19583,188.39) (-0.188,180.08) (-0.18017,172.56) (-0.17233,165.75) (-0.1645,159.57)
(-0.15667,153.95) (-0.14883,148.85) (-0.141,144.22) (-0.13317,140.01) (-0.12533,136.19) (-0.1175,132.73) (-0.10967,129.59) (-0.10183,126.76)
(-0.094,124.21) (-0.086167,121.93) (-0.078333,119.89) (-0.0705,118.08) (-0.062667,116.5) (-0.054833,115.12) (-0.047,113.95) (-0.039167,112.97)
(-0.031333,112.17) (-0.0235,111.56) (-0.015667,111.12) (-0.0078333,110.86) (0,110.78) (0.0078333,110.86) (0.015667,111.12) (0.0235,111.56)
(0.031333,112.17) (0.039167,112.97) (0.047,113.95) (0.054833,115.12) (0.062667,116.5) (0.0705,118.08) (0.078333,119.89) (0.086167,121.93)
(0.094,124.21) (0.10183,126.76) (0.10967,129.59) (0.1175,132.73) (0.12533,136.19) (0.13317,140.01) (0.141,144.22) (0.14883,148.85)
(0.15667,153.95) (0.1645,159.57) (0.17233,165.75) (0.18017,172.56) (0.188,180.08) (0.19583,188.39) (0.20367,197.58) (0.2115,207.77)
(0.21933,219.1) (0.22717,231.71) (0.235,245.8) (0.24283,261.59) (0.25067,279.33) (0.2585,299.33) (0.26633,321.99) (0.27417,347.75)
(0.282,377.18) (0.28983,410.97) (0.29767,449.98) (0.3055,495.27) (0.31333,548.21) (0.32117,610.53) (0.329,684.45) (0.33683,772.9)
(0.34467,879.72) (0.3525,1010.1) (0.36033,1171) (0.36817,1372.3) (0.376,1627.7) (0.38383,1957) (0.39167,2389.9) (0.3995,2971)
(0.40733,3771) (0.41517,4904.6) (0.423,6568.1) (0.43083,9113.7) (0.43867,13217) (0.4465,20277) (0.45433,33514) (0.46217,61394)
(0.47,1.3086e+05)
};
\addlegendentry{$b=0.45$}
\addplot[fp markA, forget plot] coordinates {
(-0.47,1.3086e+05) (-0.43083,9113.7) (-0.39167,2389.9) (-0.3525,1010.1) (-0.31333,548.21) (-0.27417,347.75) (-0.235,245.8) (-0.19583,188.39)
(-0.15667,153.95) (-0.1175,132.73) (-0.078333,119.89) (-0.039167,112.97) (0,110.78) (0.039167,112.97) (0.078333,119.89) (0.1175,132.73)
(0.15667,153.95) (0.19583,188.39) (0.235,245.8) (0.27417,347.75) (0.31333,548.21) (0.3525,1010.1) (0.39167,2389.9) (0.43083,9113.7)
(0.47,1.3086e+05)
};
\addplot[fp lineB] coordinates {
(-0.47,1967.8) (-0.46217,1150.3) (-0.45433,748.7) (-0.4465,524.23) (-0.43867,386.97) (-0.43083,297.3) (-0.423,235.68) (-0.41517,191.59)
(-0.40733,159.01) (-0.3995,134.28) (-0.39167,115.08) (-0.38383,99.876) (-0.376,87.643) (-0.36817,77.655) (-0.36033,69.397) (-0.3525,62.492)
(-0.34467,56.66) (-0.33683,51.692) (-0.329,47.425) (-0.32117,43.734) (-0.31333,40.521) (-0.3055,37.707) (-0.29767,35.228) (-0.28983,33.036)
(-0.282,31.087) (-0.27417,29.347) (-0.26633,27.789) (-0.2585,26.389) (-0.25067,25.126) (-0.24283,23.984) (-0.235,22.949) (-0.22717,22.009)
(-0.21933,21.153) (-0.2115,20.372) (-0.20367,19.658) (-0.19583,19.006) (-0.188,18.408) (-0.18017,17.86) (-0.17233,17.357) (-0.1645,16.896)
(-0.15667,16.473) (-0.14883,16.084) (-0.141,15.728) (-0.13317,15.401) (-0.12533,15.102) (-0.1175,14.829) (-0.10967,14.58) (-0.10183,14.353)
(-0.094,14.148) (-0.086167,13.963) (-0.078333,13.797) (-0.0705,13.65) (-0.062667,13.52) (-0.054833,13.406) (-0.047,13.309) (-0.039167,13.228)
(-0.031333,13.162) (-0.0235,13.111) (-0.015667,13.075) (-0.0078333,13.053) (0,13.046) (0.0078333,13.053) (0.015667,13.075) (0.0235,13.111)
(0.031333,13.162) (0.039167,13.228) (0.047,13.309) (0.054833,13.406) (0.062667,13.52) (0.0705,13.65) (0.078333,13.797) (0.086167,13.963)
(0.094,14.148) (0.10183,14.353) (0.10967,14.58) (0.1175,14.829) (0.12533,15.102) (0.13317,15.401) (0.141,15.728) (0.14883,16.084)
(0.15667,16.473) (0.1645,16.896) (0.17233,17.357) (0.18017,17.86) (0.188,18.408) (0.19583,19.006) (0.20367,19.658) (0.2115,20.372)
(0.21933,21.153) (0.22717,22.009) (0.235,22.949) (0.24283,23.984) (0.25067,25.126) (0.2585,26.389) (0.26633,27.789) (0.27417,29.347)
(0.282,31.087) (0.28983,33.036) (0.29767,35.228) (0.3055,37.707) (0.31333,40.521) (0.32117,43.734) (0.329,47.425) (0.33683,51.692)
(0.34467,56.66) (0.3525,62.492) (0.36033,69.397) (0.36817,77.655) (0.376,87.643) (0.38383,99.876) (0.39167,115.08) (0.3995,134.28)
(0.40733,159.01) (0.41517,191.59) (0.423,235.68) (0.43083,297.3) (0.43867,386.97) (0.4465,524.23) (0.45433,748.7) (0.46217,1150.3)
(0.47,1967.8)
};
\addlegendentry{$b=0.63$}
\addplot[fp markB, forget plot] coordinates {
(-0.47,1967.8) (-0.43083,297.3) (-0.39167,115.08) (-0.3525,62.492) (-0.31333,40.521) (-0.27417,29.347) (-0.235,22.949) (-0.19583,19.006)
(-0.15667,16.473) (-0.1175,14.829) (-0.078333,13.797) (-0.039167,13.228) (0,13.046) (0.039167,13.228) (0.078333,13.797) (0.1175,14.829)
(0.15667,16.473) (0.19583,19.006) (0.235,22.949) (0.27417,29.347) (0.31333,40.521) (0.3525,62.492) (0.39167,115.08) (0.43083,297.3)
(0.47,1967.8)
};
\addplot[fp lineC] coordinates {
(-0.47,508.21) (-0.46217,318.82) (-0.45433,219.58) (-0.4465,161.14) (-0.43867,123.8) (-0.43083,98.473) (-0.423,80.488) (-0.41517,67.242)
(-0.40733,57.196) (-0.3995,49.389) (-0.39167,43.196) (-0.38383,38.197) (-0.376,34.101) (-0.36817,30.701) (-0.36033,27.846) (-0.3525,25.424)
(-0.34467,23.351) (-0.33683,21.563) (-0.329,20.01) (-0.32117,18.651) (-0.31333,17.455) (-0.3055,16.398) (-0.29767,15.458) (-0.28983,14.62)
(-0.282,13.868) (-0.27417,13.192) (-0.26633,12.582) (-0.2585,12.03) (-0.25067,11.528) (-0.24283,11.072) (-0.235,10.656) (-0.22717,10.276)
(-0.21933,9.9284) (-0.2115,9.6095) (-0.20367,9.3168) (-0.19583,9.0477) (-0.188,8.8002) (-0.18017,8.5724) (-0.17233,8.3626) (-0.1645,8.1693)
(-0.15667,7.9914) (-0.14883,7.8275) (-0.141,7.6768) (-0.13317,7.5382) (-0.12533,7.411) (-0.1175,7.2945) (-0.10967,7.1881) (-0.10183,7.0911)
(-0.094,7.003) (-0.086167,6.9235) (-0.078333,6.852) (-0.0705,6.7884) (-0.062667,6.7322) (-0.054833,6.6832) (-0.047,6.6412) (-0.039167,6.606)
(-0.031333,6.5773) (-0.0235,6.5552) (-0.015667,6.5395) (-0.0078333,6.5301) (0,6.5269) (0.0078333,6.5301) (0.015667,6.5395) (0.0235,6.5552)
(0.031333,6.5773) (0.039167,6.606) (0.047,6.6412) (0.054833,6.6832) (0.062667,6.7322) (0.0705,6.7884) (0.078333,6.852) (0.086167,6.9235)
(0.094,7.003) (0.10183,7.0911) (0.10967,7.1881) (0.1175,7.2945) (0.12533,7.411) (0.13317,7.5382) (0.141,7.6768) (0.14883,7.8275)
(0.15667,7.9914) (0.1645,8.1693) (0.17233,8.3626) (0.18017,8.5724) (0.188,8.8002) (0.19583,9.0477) (0.20367,9.3168) (0.2115,9.6095)
(0.21933,9.9284) (0.22717,10.276) (0.235,10.656) (0.24283,11.072) (0.25067,11.528) (0.2585,12.03) (0.26633,12.582) (0.27417,13.192)
(0.282,13.868) (0.28983,14.62) (0.29767,15.458) (0.3055,16.398) (0.31333,17.455) (0.32117,18.651) (0.329,20.01) (0.33683,21.563)
(0.34467,23.351) (0.3525,25.424) (0.36033,27.846) (0.36817,30.701) (0.376,34.101) (0.38383,38.197) (0.39167,43.196) (0.3995,49.389)
(0.40733,57.196) (0.41517,67.242) (0.423,80.488) (0.43083,98.473) (0.43867,123.8) (0.4465,nan) (0.45433,nan) (0.46217,nan)
(0.47,nan)
};
\addlegendentry{$b=0.80$}
\addplot[fp markC, forget plot] coordinates {
(-0.43083,98.473) (-0.39167,43.196) (-0.3525,25.424) (-0.31333,17.455) (-0.27417,13.192) (-0.235,10.656) (-0.19583,9.0477) (-0.15667,7.9914)
(-0.1175,7.2945) (-0.078333,6.852) (-0.039167,6.606) (0,6.5269) (0.039167,6.606) (0.078333,6.852) (0.1175,7.2945) (0.15667,7.9914)
(0.19583,9.0477) (0.235,10.656) (0.27417,13.192) (0.31333,17.455) (0.3525,25.424) (0.39167,43.196) (0.43083,98.473) (0.47,508.21)
};
\end{axis}
\end{tikzpicture}
\caption{$\mathbb F_1$, $c=38.84,\,25.50,\,21.21$}
\label{fig:num C04 real:1}
\end{subfigure}
\hfill
\begin{subfigure}[t]{0.49\textwidth}
\centering
\begin{tikzpicture}
\begin{axis}[fp axis, ymode=log, xlabel={$\q-\frac12$}, ylabel={$|G(\q,\b\q)|$}, xmin=-0.5, xmax=0.5, legend style={at={(0.5,1.03)}, anchor=south, /tikz/every even column/.append style={column sep=4pt}}, legend columns=3]
\addplot[fp lineA] coordinates {
(-0.47,17024) (-0.46217,11774) (-0.45433,8766.5) (-0.4465,6862.8) (-0.43867,5570.8) (-0.43083,4647.9) (-0.423,3962.2) (-0.41517,3436.6)
(-0.40733,3023.4) (-0.3995,2691.7) (-0.39167,2420.8) (-0.38383,2196.1) (-0.376,2007.4) (-0.36817,1847.2) (-0.36033,1709.7) (-0.3525,1590.8)
(-0.34467,1487.2) (-0.33683,1396.2) (-0.329,1315.9) (-0.32117,1244.6) (-0.31333,1180.9) (-0.3055,1123.9) (-0.29767,1072.5) (-0.28983,1026.1)
(-0.282,984.08) (-0.27417,945.85) (-0.26633,911.01) (-0.2585,879.16) (-0.25067,849.99) (-0.24283,823.22) (-0.235,798.6) (-0.22717,775.94)
(-0.21933,755.04) (-0.2115,735.74) (-0.20367,717.91) (-0.19583,701.41) (-0.188,686.15) (-0.18017,672.03) (-0.17233,658.95) (-0.1645,646.84)
(-0.15667,635.64) (-0.14883,625.28) (-0.141,615.71) (-0.13317,606.88) (-0.12533,598.75) (-0.1175,591.27) (-0.10967,584.41) (-0.10183,578.14)
(-0.094,572.44) (-0.086167,567.28) (-0.078333,562.63) (-0.0705,558.48) (-0.062667,554.81) (-0.054833,551.61) (-0.047,548.85) (-0.039167,546.54)
(-0.031333,544.66) (-0.0235,543.21) (-0.015667,542.17) (-0.0078333,541.55) (0,541.35) (0.0078333,541.55) (0.015667,542.17) (0.0235,543.21)
(0.031333,544.66) (0.039167,546.54) (0.047,548.85) (0.054833,551.61) (0.062667,554.81) (0.0705,558.48) (0.078333,562.63) (0.086167,567.28)
(0.094,572.44) (0.10183,578.14) (0.10967,584.41) (0.1175,591.27) (0.12533,598.75) (0.13317,606.88) (0.141,615.71) (0.14883,625.28)
(0.15667,635.64) (0.1645,646.84) (0.17233,658.95) (0.18017,672.03) (0.188,686.15) (0.19583,701.41) (0.20367,717.91) (0.2115,735.74)
(0.21933,755.04) (0.22717,775.94) (0.235,798.6) (0.24283,823.22) (0.25067,849.99) (0.2585,879.16) (0.26633,911.01) (0.27417,945.85)
(0.282,984.08) (0.28983,1026.1) (0.29767,1072.5) (0.3055,1123.9) (0.31333,1180.9) (0.32117,1244.6) (0.329,1315.9) (0.33683,1396.2)
(0.34467,1487.2) (0.3525,1590.8) (0.36033,1709.7) (0.36817,1847.2) (0.376,2007.4) (0.38383,2196.1) (0.39167,2420.8) (0.3995,2691.7)
(0.40733,3023.4) (0.41517,nan) (0.423,nan) (0.43083,nan) (0.43867,nan) (0.4465,nan) (0.45433,nan) (0.46217,nan)
(0.47,nan)
};
\addlegendentry{$b=0.45$}
\addplot[fp markA, forget plot] coordinates {
(-0.39167,2420.8) (-0.3525,1590.8) (-0.31333,1180.9) (-0.27417,945.85) (-0.235,798.6) (-0.19583,701.41) (-0.15667,635.64) (-0.1175,591.27)
(-0.078333,562.63) (-0.039167,546.54) (0,541.35) (0.039167,546.54) (0.078333,562.63) (0.1175,591.27) (0.15667,635.64) (0.19583,701.41)
(0.235,798.6) (0.27417,945.85) (0.31333,1180.9) (0.3525,1590.8) (0.39167,2420.8) (0.43083,4647.9) (0.47,17024)
};
\addplot[fp lineB] coordinates {
(-0.47,1153.8) (-0.46217,890.57) (-0.45433,723.98) (-0.4465,609.65) (-0.43867,526.61) (-0.43083,463.73) (-0.423,414.57) (-0.41517,375.16)
(-0.40733,342.9) (-0.3995,316.04) (-0.39167,293.36) (-0.38383,273.98) (-0.376,257.23) (-0.36817,242.64) (-0.36033,229.83) (-0.3525,218.49)
(-0.34467,208.4) (-0.33683,199.37) (-0.329,191.25) (-0.32117,183.91) (-0.31333,177.26) (-0.3055,171.21) (-0.29767,165.68) (-0.28983,160.62)
(-0.282,155.97) (-0.27417,151.69) (-0.26633,147.75) (-0.2585,144.1) (-0.25067,140.73) (-0.24283,137.61) (-0.235,134.71) (-0.22717,132.01)
(-0.21933,129.5) (-0.2115,127.17) (-0.20367,125) (-0.19583,122.98) (-0.188,121.1) (-0.18017,119.34) (-0.17233,117.71) (-0.1645,116.19)
(-0.15667,114.77) (-0.14883,113.45) (-0.141,112.23) (-0.13317,111.1) (-0.12533,110.05) (-0.1175,109.09) (-0.10967,108.2) (-0.10183,107.38)
(-0.094,106.64) (-0.086167,105.96) (-0.078333,105.35) (-0.0705,104.81) (-0.062667,104.32) (-0.054833,103.9) (-0.047,103.53) (-0.039167,103.23)
(-0.031333,102.98) (-0.0235,102.79) (-0.015667,102.65) (-0.0078333,102.57) (0,102.54) (0.0078333,102.57) (0.015667,102.65) (0.0235,102.79)
(0.031333,102.98) (0.039167,103.23) (0.047,103.53) (0.054833,103.9) (0.062667,104.32) (0.0705,104.81) (0.078333,105.35) (0.086167,105.96)
(0.094,106.64) (0.10183,107.38) (0.10967,108.2) (0.1175,109.09) (0.12533,110.05) (0.13317,111.1) (0.141,112.23) (0.14883,113.45)
(0.15667,114.77) (0.1645,116.19) (0.17233,117.71) (0.18017,119.34) (0.188,121.1) (0.19583,122.98) (0.20367,125) (0.2115,127.17)
(0.21933,129.5) (0.22717,132.01) (0.235,134.71) (0.24283,137.61) (0.25067,140.73) (0.2585,144.1) (0.26633,147.75) (0.27417,151.69)
(0.282,155.97) (0.28983,160.62) (0.29767,165.68) (0.3055,171.21) (0.31333,177.26) (0.32117,183.91) (0.329,191.25) (0.33683,199.37)
(0.34467,208.4) (0.3525,218.49) (0.36033,229.83) (0.36817,242.64) (0.376,257.23) (0.38383,273.98) (0.39167,293.36) (0.3995,316.04)
(0.40733,nan) (0.41517,nan) (0.423,nan) (0.43083,nan) (0.43867,nan) (0.4465,nan) (0.45433,nan) (0.46217,nan)
(0.47,nan)
};
\addlegendentry{$b=0.63$}
\addplot[fp markB, forget plot] coordinates {
(-0.39167,293.36) (-0.3525,218.49) (-0.31333,177.26) (-0.27417,151.69) (-0.235,134.71) (-0.19583,122.98) (-0.15667,114.77) (-0.1175,109.09)
(-0.078333,105.35) (-0.039167,103.23) (0,102.54) (0.039167,103.23) (0.078333,105.35) (0.1175,109.09) (0.15667,114.77) (0.19583,122.98)
(0.235,134.71) (0.27417,151.69) (0.31333,177.26) (0.3525,218.49) (0.39167,293.36) (0.43083,463.73) (0.47,1153.8)
};
\addplot[fp lineC] coordinates {
(-0.47,453.02) (-0.46217,362.22) (-0.45433,302.89) (-0.4465,261.1) (-0.43867,230.08) (-0.43083,206.15) (-0.423,187.13) (-0.41517,171.66)
(-0.40733,158.84) (-0.3995,148.03) (-0.39167,138.81) (-0.38383,130.85) (-0.376,123.92) (-0.36817,117.82) (-0.36033,112.43) (-0.3525,107.62)
(-0.34467,103.32) (-0.33683,99.44) (-0.329,95.932) (-0.32117,92.745) (-0.31333,89.841) (-0.3055,87.185) (-0.29767,84.748) (-0.28983,82.507)
(-0.282,80.441) (-0.27417,78.533) (-0.26633,76.766) (-0.2585,75.129) (-0.25067,73.608) (-0.24283,72.194) (-0.235,70.878) (-0.22717,69.652)
(-0.21933,68.509) (-0.2115,67.442) (-0.20367,66.447) (-0.19583,65.517) (-0.188,64.65) (-0.18017,63.84) (-0.17233,63.084) (-0.1645,62.379)
(-0.15667,61.722) (-0.14883,61.111) (-0.141,60.542) (-0.13317,60.014) (-0.12533,59.525) (-0.1175,59.074) (-0.10967,58.658) (-0.10183,58.276)
(-0.094,57.927) (-0.086167,57.61) (-0.078333,57.323) (-0.0705,57.066) (-0.062667,56.839) (-0.054833,56.64) (-0.047,56.468) (-0.039167,56.324)
(-0.031333,56.206) (-0.0235,56.115) (-0.015667,56.051) (-0.0078333,56.012) (0,55.999) (0.0078333,56.012) (0.015667,56.051) (0.0235,56.115)
(0.031333,56.206) (0.039167,56.324) (0.047,56.468) (0.054833,56.64) (0.062667,56.839) (0.0705,57.066) (0.078333,57.323) (0.086167,57.61)
(0.094,57.927) (0.10183,58.276) (0.10967,58.658) (0.1175,59.074) (0.12533,59.525) (0.13317,60.014) (0.141,60.542) (0.14883,61.111)
(0.15667,61.722) (0.1645,62.379) (0.17233,63.084) (0.18017,63.84) (0.188,64.65) (0.19583,65.517) (0.20367,66.447) (0.2115,67.442)
(0.21933,68.509) (0.22717,69.652) (0.235,70.878) (0.24283,72.194) (0.25067,73.608) (0.2585,75.129) (0.26633,76.766) (0.27417,78.533)
(0.282,80.441) (0.28983,82.507) (0.29767,84.748) (0.3055,87.185) (0.31333,89.841) (0.32117,92.745) (0.329,95.932) (0.33683,99.44)
(0.34467,103.32) (0.3525,107.62) (0.36033,nan) (0.36817,nan) (0.376,nan) (0.38383,nan) (0.39167,nan) (0.3995,nan)
(0.40733,nan) (0.41517,nan) (0.423,nan) (0.43083,nan) (0.43867,nan) (0.4465,nan) (0.45433,nan) (0.46217,nan)
(0.47,nan)
};
\addlegendentry{$b=0.80$}
\addplot[fp markC, forget plot] coordinates {
(-0.3525,107.62) (-0.31333,89.841) (-0.27417,78.533) (-0.235,70.878) (-0.19583,65.517) (-0.15667,61.722) (-0.1175,59.074) (-0.078333,57.323)
(-0.039167,56.324) (0,55.999) (0.039167,56.324) (0.078333,57.323) (0.1175,59.074) (0.15667,61.722) (0.19583,65.517) (0.235,70.878)
(0.27417,78.533) (0.31333,89.841) (0.3525,107.62) (0.39167,138.81) (0.43083,206.15) (0.47,453.02)
};
\end{axis}
\end{tikzpicture}
\caption{$\mathbb F_2$, $c=23.42,\,16.75,\,14.61$}
\label{fig:num C04 real:2}
\end{subfigure}
\\[6pt]
\begin{subfigure}[t]{0.49\textwidth}
\centering
\begin{tikzpicture}
\begin{axis}[fp axis, ymode=log, xlabel={$\q-\frac12$}, ylabel={$|G(\q,\b\q)|$}, xmin=-0.5, xmax=0.5, legend style={at={(0.5,1.03)}, anchor=south, /tikz/every even column/.append style={column sep=4pt}}, legend columns=3]
\addplot[fp lineA] coordinates {
(-0.47,1.8623e+05) (-0.46217,1.4463e+05) (-0.45433,1.1816e+05) (-0.4465,99900) (-0.43867,86591) (-0.43083,76481) (-0.423,68555) (-0.41517,62183)
(-0.40733,56957) (-0.3995,52597) (-0.39167,48908) (-0.38383,45751) (-0.376,43019) (-0.36817,40635) (-0.36033,38539) (-0.3525,36682)
(-0.34467,35027) (-0.33683,33544) (-0.329,32210) (-0.32117,31003) (-0.31333,29908) (-0.3055,28911) (-0.29767,27999) (-0.28983,27164)
(-0.282,26396) (-0.27417,25690) (-0.26633,25038) (-0.2585,24435) (-0.25067,23877) (-0.24283,23359) (-0.235,22878) (-0.22717,22432)
(-0.21933,22016) (-0.2115,21629) (-0.20367,21269) (-0.19583,20933) (-0.188,20620) (-0.18017,20328) (-0.17233,20057) (-0.1645,19804)
(-0.15667,19568) (-0.14883,19349) (-0.141,19146) (-0.13317,18957) (-0.12533,18783) (-0.1175,18622) (-0.10967,18474) (-0.10183,18338)
(-0.094,18214) (-0.086167,18101) (-0.078333,18000) (-0.0705,17909) (-0.062667,17828) (-0.054833,17758) (-0.047,17697) (-0.039167,17646)
(-0.031333,17604) (-0.0235,17572) (-0.015667,17549) (-0.0078333,17535) (0,17531) (0.0078333,17535) (0.015667,17549) (0.0235,17572)
(0.031333,17604) (0.039167,17646) (0.047,17697) (0.054833,17758) (0.062667,17828) (0.0705,17909) (0.078333,18000) (0.086167,18101)
(0.094,18214) (0.10183,18338) (0.10967,18474) (0.1175,18622) (0.12533,18783) (0.13317,18957) (0.141,19146) (0.14883,19349)
(0.15667,19568) (0.1645,19804) (0.17233,20057) (0.18017,20328) (0.188,20620) (0.19583,20933) (0.20367,21269) (0.2115,21629)
(0.21933,22016) (0.22717,22432) (0.235,22878) (0.24283,23359) (0.25067,23877) (0.2585,24435) (0.26633,25038) (0.27417,25690)
(0.282,26396) (0.28983,27164) (0.29767,27999) (0.3055,nan) (0.31333,nan) (0.32117,nan) (0.329,nan) (0.33683,nan)
(0.34467,nan) (0.3525,nan) (0.36033,nan) (0.36817,nan) (0.376,nan) (0.38383,nan) (0.39167,nan) (0.3995,nan)
(0.40733,nan) (0.41517,nan) (0.423,nan) (0.43083,nan) (0.43867,nan) (0.4465,nan) (0.45433,nan) (0.46217,nan)
(0.47,nan)
};
\addlegendentry{$b=0.45$}
\addplot[fp markA, forget plot] coordinates {
(-0.27417,25690) (-0.235,22878) (-0.19583,20933) (-0.15667,19568) (-0.1175,18622) (-0.078333,18000) (-0.039167,17646) (0,17531)
(0.039167,17646) (0.078333,18000) (0.1175,18622) (0.15667,19568) (0.19583,20933) (0.235,22878) (0.27417,25690) (0.31333,29908)
(0.3525,36682) (0.39167,48908) (0.43083,76481) (0.47,1.8623e+05)
};
\addplot[fp lineB] coordinates {
(-0.47,5230.4) (-0.46217,4370.6) (-0.45433,3786) (-0.4465,3360.5) (-0.43867,3036.1) (-0.43083,2779.9) (-0.423,2572.1) (-0.41517,2400)
(-0.40733,2254.9) (-0.3995,2131) (-0.39167,2023.8) (-0.38383,1930.1) (-0.376,1847.6) (-0.36817,1774.3) (-0.36033,1708.8) (-0.3525,1650)
(-0.34467,1596.8) (-0.33683,1548.5) (-0.329,1504.5) (-0.32117,1464.3) (-0.31333,1427.4) (-0.3055,1393.4) (-0.29767,1362.1) (-0.28983,1333.2)
(-0.282,1306.3) (-0.27417,1281.4) (-0.26633,1258.2) (-0.2585,1236.7) (-0.25067,1216.5) (-0.24283,1197.8) (-0.235,1180.2) (-0.22717,1163.8)
(-0.21933,1148.5) (-0.2115,1134.1) (-0.20367,1120.7) (-0.19583,1108.1) (-0.188,1096.3) (-0.18017,1085.3) (-0.17233,1075) (-0.1645,1065.3)
(-0.15667,1056.3) (-0.14883,1047.9) (-0.141,1040.1) (-0.13317,1032.8) (-0.12533,1026.1) (-0.1175,1019.8) (-0.10967,1014.1) (-0.10183,1008.8)
(-0.094,1003.9) (-0.086167,999.53) (-0.078333,995.55) (-0.0705,991.97) (-0.062667,988.8) (-0.054833,986.02) (-0.047,983.63) (-0.039167,981.61)
(-0.031333,979.97) (-0.0235,978.7) (-0.015667,977.8) (-0.0078333,977.25) (0,977.07) (0.0078333,977.25) (0.015667,977.8) (0.0235,978.7)
(0.031333,979.97) (0.039167,981.61) (0.047,983.63) (0.054833,986.02) (0.062667,988.8) (0.0705,991.97) (0.078333,995.55) (0.086167,999.53)
(0.094,1003.9) (0.10183,1008.8) (0.10967,1014.1) (0.1175,1019.8) (0.12533,1026.1) (0.13317,1032.8) (0.141,1040.1) (0.14883,1047.9)
(0.15667,1056.3) (0.1645,1065.3) (0.17233,1075) (0.18017,1085.3) (0.188,1096.3) (0.19583,1108.1) (0.20367,1120.7) (0.2115,1134.1)
(0.21933,1148.5) (0.22717,1163.8) (0.235,1180.2) (0.24283,1197.8) (0.25067,1216.5) (0.2585,1236.7) (0.26633,1258.2) (0.27417,1281.4)
(0.282,1306.3) (0.28983,1333.2) (0.29767,1362.1) (0.3055,nan) (0.31333,nan) (0.32117,nan) (0.329,nan) (0.33683,nan)
(0.34467,nan) (0.3525,nan) (0.36033,nan) (0.36817,nan) (0.376,nan) (0.38383,nan) (0.39167,nan) (0.3995,nan)
(0.40733,nan) (0.41517,nan) (0.423,nan) (0.43083,nan) (0.43867,nan) (0.4465,nan) (0.45433,nan) (0.46217,nan)
(0.47,nan)
};
\addlegendentry{$b=0.63$}
\addplot[fp markB, forget plot] coordinates {
(-0.27417,1281.4) (-0.235,1180.2) (-0.19583,1108.1) (-0.15667,1056.3) (-0.1175,1019.8) (-0.078333,995.55) (-0.039167,981.61) (0,977.07)
(0.039167,981.61) (0.078333,995.55) (0.1175,1019.8) (0.15667,1056.3) (0.19583,1108.1) (0.235,1180.2) (0.27417,1281.4) (0.31333,1427.4)
(0.3525,1650) (0.39167,2023.8) (0.43083,2779.9) (0.47,5230.4)
};
\addplot[fp lineC] coordinates {
(-0.47,1389.4) (-0.46217,1188.6) (-0.45433,1049.2) (-0.4465,945.92) (-0.43867,866.04) (-0.43083,802.17) (-0.423,749.81) (-0.41517,706.01)
(-0.40733,668.79) (-0.3995,636.73) (-0.39167,608.81) (-0.38383,584.26) (-0.376,562.49) (-0.36817,543.06) (-0.36033,525.6) (-0.3525,509.84)
(-0.34467,495.53) (-0.33683,482.5) (-0.329,470.57) (-0.32117,459.62) (-0.31333,449.54) (-0.3055,440.24) (-0.29767,431.63) (-0.28983,423.64)
(-0.282,416.23) (-0.27417,409.32) (-0.26633,402.89) (-0.2585,396.88) (-0.25067,391.27) (-0.24283,386.02) (-0.235,381.1) (-0.22717,376.5)
(-0.21933,372.18) (-0.2115,368.14) (-0.20367,364.35) (-0.19583,360.79) (-0.188,357.46) (-0.18017,354.33) (-0.17233,351.41) (-0.1645,348.67)
(-0.15667,346.11) (-0.14883,343.71) (-0.141,341.48) (-0.13317,339.41) (-0.12533,337.48) (-0.1175,335.7) (-0.10967,334.05) (-0.10183,332.53)
(-0.094,331.15) (-0.086167,329.88) (-0.078333,328.74) (-0.0705,327.71) (-0.062667,326.8) (-0.054833,326.01) (-0.047,325.32) (-0.039167,324.74)
(-0.031333,324.27) (-0.0235,323.9) (-0.015667,323.64) (-0.0078333,323.49) (0,323.43) (0.0078333,323.49) (0.015667,323.64) (0.0235,323.9)
(0.031333,324.27) (0.039167,324.74) (0.047,325.32) (0.054833,326.01) (0.062667,326.8) (0.0705,327.71) (0.078333,328.74) (0.086167,329.88)
(0.094,331.15) (0.10183,332.53) (0.10967,334.05) (0.1175,335.7) (0.12533,337.48) (0.13317,339.41) (0.141,341.48) (0.14883,343.71)
(0.15667,346.11) (0.1645,348.67) (0.17233,351.41) (0.18017,354.33) (0.188,357.46) (0.19583,360.79) (0.20367,364.35) (0.2115,368.14)
(0.21933,372.18) (0.22717,376.5) (0.235,381.1) (0.24283,386.02) (0.25067,391.27) (0.2585,396.88) (0.26633,402.89) (0.27417,409.32)
(0.282,416.23) (0.28983,423.64) (0.29767,431.63) (0.3055,nan) (0.31333,nan) (0.32117,nan) (0.329,nan) (0.33683,nan)
(0.34467,nan) (0.3525,nan) (0.36033,nan) (0.36817,nan) (0.376,nan) (0.38383,nan) (0.39167,nan) (0.3995,nan)
(0.40733,nan) (0.41517,nan) (0.423,nan) (0.43083,nan) (0.43867,nan) (0.4465,nan) (0.45433,nan) (0.46217,nan)
(0.47,nan)
};
\addlegendentry{$b=0.80$}
\addplot[fp markC, forget plot] coordinates {
(-0.27417,409.32) (-0.235,381.1) (-0.19583,360.79) (-0.15667,346.11) (-0.1175,335.7) (-0.078333,328.74) (-0.039167,324.74) (0,323.43)
(0.039167,324.74) (0.078333,328.74) (0.1175,335.7) (0.15667,346.11) (0.19583,360.79) (0.235,381.1) (0.27417,409.32) (0.31333,449.54)
(0.3525,509.84) (0.39167,608.81) (0.43083,802.17) (0.47,1389.4)
};
\end{axis}
\end{tikzpicture}
\caption{$\mathbb F_3$, $c=14.28,\,9.83,\,8.40$}
\label{fig:num C04 real:3}
\end{subfigure}
\hfill
\begin{subfigure}[t]{0.49\textwidth}
\centering
\begin{tikzpicture}
\begin{axis}[fp axis, ymode=log, xlabel={$\q-\frac12$}, ylabel={$|G(\q,\b\q)|$}, xmin=-0.5, xmax=0.5, legend style={at={(0.5,1.03)}, anchor=south, /tikz/every even column/.append style={column sep=4pt}}, legend columns=3]
\addplot[fp lineA] coordinates {
(-0.47,1.1914e+06) (-0.46217,9.3141e+05) (-0.45433,7.6644e+05) (-0.4465,6.5283e+05) (-0.43867,5.7001e+05) (-0.43083,5.0705e+05) (-0.423,4.5763e+05) (-0.41517,4.1785e+05)
(-0.40733,3.8515e+05) (-0.3995,3.5783e+05) (-0.39167,3.3467e+05) (-0.38383,3.148e+05) (-0.376,2.9758e+05) (-0.36817,2.8252e+05) (-0.36033,2.6924e+05) (-0.3525,2.5746e+05)
(-0.34467,2.4694e+05) (-0.33683,2.375e+05) (-0.329,2.2898e+05) (-0.32117,2.2127e+05) (-0.31333,2.1425e+05) (-0.3055,2.0785e+05) (-0.29767,2.0199e+05) (-0.28983,1.9661e+05)
(-0.282,1.9166e+05) (-0.27417,1.8709e+05) (-0.26633,1.8287e+05) (-0.2585,1.7896e+05) (-0.25067,1.7534e+05) (-0.24283,1.7197e+05) (-0.235,1.6885e+05) (-0.22717,1.6593e+05)
(-0.21933,1.6322e+05) (-0.2115,1.6069e+05) (-0.20367,1.5834e+05) (-0.19583,1.5614e+05) (-0.188,1.5408e+05) (-0.18017,1.5217e+05) (-0.17233,1.5038e+05) (-0.1645,1.4872e+05)
(-0.15667,1.4717e+05) (-0.14883,1.4573e+05) (-0.141,1.4439e+05) (-0.13317,1.4314e+05) (-0.12533,1.4199e+05) (-0.1175,1.4093e+05) (-0.10967,1.3995e+05) (-0.10183,1.3905e+05)
(-0.094,1.3823e+05) (-0.086167,1.3749e+05) (-0.078333,1.3681e+05) (-0.0705,1.3621e+05) (-0.062667,1.3567e+05) (-0.054833,1.3521e+05) (-0.047,1.348e+05) (-0.039167,1.3446e+05)
(-0.031333,1.3419e+05) (-0.0235,1.3397e+05) (-0.015667,1.3382e+05) (-0.0078333,1.3373e+05) (0,1.337e+05) (0.0078333,1.3373e+05) (0.015667,1.3382e+05) (0.0235,1.3397e+05)
(0.031333,1.3419e+05) (0.039167,1.3446e+05) (0.047,1.348e+05) (0.054833,1.3521e+05) (0.062667,1.3567e+05) (0.0705,1.3621e+05) (0.078333,1.3681e+05) (0.086167,1.3749e+05)
(0.094,1.3823e+05) (0.10183,1.3905e+05) (0.10967,1.3995e+05) (0.1175,1.4093e+05) (0.12533,1.4199e+05) (0.13317,1.4314e+05) (0.141,1.4439e+05) (0.14883,1.4573e+05)
(0.15667,1.4717e+05) (0.1645,1.4872e+05) (0.17233,1.5038e+05) (0.18017,1.5217e+05) (0.188,1.5408e+05) (0.19583,1.5614e+05) (0.20367,1.5834e+05) (0.2115,1.6069e+05)
(0.21933,1.6322e+05) (0.22717,1.6593e+05) (0.235,1.6885e+05) (0.24283,1.7197e+05) (0.25067,1.7534e+05) (0.2585,1.7896e+05) (0.26633,1.8287e+05) (0.27417,1.8709e+05)
(0.282,1.9166e+05) (0.28983,1.9661e+05) (0.29767,2.0199e+05) (0.3055,2.0785e+05) (0.31333,2.1425e+05) (0.32117,2.2127e+05) (0.329,2.2898e+05) (0.33683,2.375e+05)
(0.34467,2.4694e+05) (0.3525,2.5746e+05) (0.36033,2.6924e+05) (0.36817,nan) (0.376,nan) (0.38383,nan) (0.39167,nan) (0.3995,nan)
(0.40733,nan) (0.41517,nan) (0.423,nan) (0.43083,nan) (0.43867,nan) (0.4465,nan) (0.45433,nan) (0.46217,nan)
(0.47,nan)
};
\addlegendentry{$b=0.45$}
\addplot[fp markA, forget plot] coordinates {
(-0.3525,2.5746e+05) (-0.31333,2.1425e+05) (-0.27417,1.8709e+05) (-0.235,1.6885e+05) (-0.19583,1.5614e+05) (-0.15667,1.4717e+05) (-0.1175,1.4093e+05) (-0.078333,1.3681e+05)
(-0.039167,1.3446e+05) (0,1.337e+05) (0.039167,1.3446e+05) (0.078333,1.3681e+05) (0.1175,1.4093e+05) (0.15667,1.4717e+05) (0.19583,1.5614e+05) (0.235,1.6885e+05)
(0.27417,1.8709e+05) (0.31333,2.1425e+05) (0.3525,2.5746e+05) (0.39167,3.3467e+05) (0.43083,5.0705e+05) (0.47,1.1914e+06)
};
\addplot[fp lineB] coordinates {
(-0.47,9839.9) (-0.46217,8175.5) (-0.45433,7061.9) (-0.4465,6261.4) (-0.43867,5656.5) (-0.43083,5182.2) (-0.423,4799.9) (-0.41517,4484.7)
(-0.40733,4220.1) (-0.3995,3994.7) (-0.39167,3800.3) (-0.38383,3630.9) (-0.376,3481.9) (-0.36817,3349.9) (-0.36033,3232) (-0.3525,3126.2)
(-0.34467,3030.7) (-0.33683,2944.1) (-0.329,2865.3) (-0.32117,2793.2) (-0.31333,2727.2) (-0.3055,2666.4) (-0.29767,2610.4) (-0.28983,2558.6)
(-0.282,2510.6) (-0.27417,2466.1) (-0.26633,2424.7) (-0.2585,2386.1) (-0.25067,2350.2) (-0.24283,2316.7) (-0.235,2285.3) (-0.22717,2256)
(-0.21933,2228.7) (-0.2115,2203) (-0.20367,2179) (-0.19583,2156.5) (-0.188,2135.5) (-0.18017,2115.8) (-0.17233,2097.4) (-0.1645,2080.2)
(-0.15667,2064.1) (-0.14883,2049.1) (-0.141,2035.1) (-0.13317,2022.1) (-0.12533,2010.1) (-0.1175,1998.9) (-0.10967,1988.6) (-0.10183,1979.2)
(-0.094,1970.5) (-0.086167,1962.6) (-0.078333,1955.5) (-0.0705,1949.1) (-0.062667,1943.5) (-0.054833,1938.5) (-0.047,1934.2) (-0.039167,1930.6)
(-0.031333,1927.7) (-0.0235,1925.4) (-0.015667,1923.8) (-0.0078333,1922.8) (0,1922.5) (0.0078333,1922.8) (0.015667,1923.8) (0.0235,1925.4)
(0.031333,1927.7) (0.039167,1930.6) (0.047,1934.2) (0.054833,1938.5) (0.062667,1943.5) (0.0705,1949.1) (0.078333,1955.5) (0.086167,1962.6)
(0.094,1970.5) (0.10183,1979.2) (0.10967,1988.6) (0.1175,1998.9) (0.12533,2010.1) (0.13317,2022.1) (0.141,2035.1) (0.14883,2049.1)
(0.15667,2064.1) (0.1645,2080.2) (0.17233,2097.4) (0.18017,2115.8) (0.188,2135.5) (0.19583,2156.5) (0.20367,2179) (0.2115,2203)
(0.21933,2228.7) (0.22717,2256) (0.235,2285.3) (0.24283,2316.7) (0.25067,2350.2) (0.2585,2386.1) (0.26633,2424.7) (0.27417,2466.1)
(0.282,2510.6) (0.28983,2558.6) (0.29767,2610.4) (0.3055,2666.4) (0.31333,2727.2) (0.32117,2793.2) (0.329,2865.3) (0.33683,2944.1)
(0.34467,3030.7) (0.3525,3126.2) (0.36033,3232) (0.36817,3349.9) (0.376,nan) (0.38383,nan) (0.39167,nan) (0.3995,nan)
(0.40733,nan) (0.41517,nan) (0.423,nan) (0.43083,nan) (0.43867,nan) (0.4465,nan) (0.45433,nan) (0.46217,nan)
(0.47,nan)
};
\addlegendentry{$b=0.63$}
\addplot[fp markB, forget plot] coordinates {
(-0.3525,3126.2) (-0.31333,2727.2) (-0.27417,2466.1) (-0.235,2285.3) (-0.19583,2156.5) (-0.15667,2064.1) (-0.1175,1998.9) (-0.078333,1955.5)
(-0.039167,1930.6) (0,1922.5) (0.039167,1930.6) (0.078333,1955.5) (0.1175,1998.9) (0.15667,2064.1) (0.19583,2156.5) (0.235,2285.3)
(0.27417,2466.1) (0.31333,2727.2) (0.3525,3126.2) (0.39167,3800.3) (0.43083,5182.2) (0.47,9839.9)
};
\addplot[fp lineC] coordinates {
(-0.47,1599.5) (-0.46217,1355.7) (-0.45433,1189.7) (-0.4465,1068.8) (-0.43867,976.33) (-0.43083,903.13) (-0.423,843.59) (-0.41517,794.13)
(-0.40733,752.34) (-0.3995,716.52) (-0.39167,685.45) (-0.38383,658.23) (-0.376,634.18) (-0.36817,612.78) (-0.36033,593.59) (-0.3525,576.31)
(-0.34467,560.66) (-0.33683,546.42) (-0.329,533.42) (-0.32117,521.5) (-0.31333,510.54) (-0.3055,500.44) (-0.29767,491.1) (-0.28983,482.45)
(-0.282,474.42) (-0.27417,466.95) (-0.26633,459.99) (-0.2585,453.5) (-0.25067,447.45) (-0.24283,441.78) (-0.235,436.48) (-0.22717,431.52)
(-0.21933,426.88) (-0.2115,422.52) (-0.20367,418.44) (-0.19583,414.62) (-0.188,411.03) (-0.18017,407.67) (-0.17233,404.53) (-0.1645,401.58)
(-0.15667,398.83) (-0.14883,396.26) (-0.141,393.87) (-0.13317,391.64) (-0.12533,389.57) (-0.1175,387.66) (-0.10967,385.89) (-0.10183,384.26)
(-0.094,382.77) (-0.086167,381.42) (-0.078333,380.19) (-0.0705,379.09) (-0.062667,378.12) (-0.054833,377.26) (-0.047,376.52) (-0.039167,375.9)
(-0.031333,375.4) (-0.0235,375.01) (-0.015667,374.73) (-0.0078333,374.56) (0,374.5) (0.0078333,374.56) (0.015667,374.73) (0.0235,375.01)
(0.031333,375.4) (0.039167,375.9) (0.047,376.52) (0.054833,377.26) (0.062667,378.12) (0.0705,379.09) (0.078333,380.19) (0.086167,381.42)
(0.094,382.77) (0.10183,384.26) (0.10967,385.89) (0.1175,387.66) (0.12533,389.57) (0.13317,391.64) (0.141,393.87) (0.14883,396.26)
(0.15667,398.83) (0.1645,401.58) (0.17233,404.53) (0.18017,407.67) (0.188,411.03) (0.19583,414.62) (0.20367,418.44) (0.2115,422.52)
(0.21933,426.88) (0.22717,431.52) (0.235,436.48) (0.24283,441.78) (0.25067,447.45) (0.2585,453.5) (0.26633,459.99) (0.27417,466.95)
(0.282,474.42) (0.28983,482.45) (0.29767,491.1) (0.3055,500.44) (0.31333,510.54) (0.32117,521.5) (0.329,533.42) (0.33683,546.42)
(0.34467,560.66) (0.3525,576.31) (0.36033,593.59) (0.36817,nan) (0.376,nan) (0.38383,nan) (0.39167,nan) (0.3995,nan)
(0.40733,nan) (0.41517,nan) (0.423,nan) (0.43083,nan) (0.43867,nan) (0.4465,nan) (0.45433,nan) (0.46217,nan)
(0.47,nan)
};
\addlegendentry{$b=0.80$}
\addplot[fp markC, forget plot] coordinates {
(-0.3525,576.31) (-0.31333,510.54) (-0.27417,466.95) (-0.235,436.48) (-0.19583,414.62) (-0.15667,398.83) (-0.1175,387.66) (-0.078333,380.19)
(-0.039167,375.9) (0,374.5) (0.039167,375.9) (0.078333,380.19) (0.1175,387.66) (0.15667,398.83) (0.19583,414.62) (0.235,436.48)
(0.27417,466.95) (0.31333,510.54) (0.3525,576.31) (0.39167,685.45) (0.43083,903.13) (0.47,1599.5)
};
\end{axis}
\end{tikzpicture}
\caption{$\mathbb F_4$, $c=6.71,\,3.37,\,2.30$}
\label{fig:num C04 real:4}
\end{subfigure}
\\[6pt]
\caption{Crossing symmetry of the four-point function $G(\q,\b\q)=\langle V_{\alpha_1}(0)V_{\alpha_2}(\q)V_{\alpha_3}(1)V_{\alpha_4}(\infty)\rangle$ of ${\rm CFT}[\mathbb F_p]$ for real cross-ratio $0<\q<1$, with momenta $P=(0.31,0.27,0.31,0.19)$ and $\alpha_j=(i\hbar P_j;\mathfrak m_{\rm vac},\mathfrak m_{\rm vac})$ on all four external legs, in the normalisation~\eqref{CFT:C3} (see appendix \ref{app.numerics} for more details). 
Lines show the $s$-channel expansion~\eqref{CFT:4pt}
and markers the $t$-channel expansion~\eqref{CFT:crossing}, each drawn only where its truncation bound is below $10^{-10}$. Since $P_3=P_1$, crossing is the reflection $\q\to1-\q$. While we plot the absolute value of $G$, we also checked that $G$ itself, which is complex in general, is crossing symmetric to the same accuracy. The data are produced by \texttt{CrossingFigure} in the notebook of appendix~\ref{app.numerics}, or by \texttt{surface\_N4.py --only FIG}, see appendix~\ref{app:num C04}.}
\label{fig:num C04 real}
\end{figure}

\medskip\noindent
{\bf Numerical evidence.} Brute-force numerical evaluations of the correlators give very sensitive tests of all our formulas. Figure~\ref{fig:num C04 real} shows the four-point function of ${\rm CFT}[\mathbb F_p]$ for $p=1,2,3,4$, as a function of the cross-ratio on the real segment $0<\q<1$, at three values of $b$ for each $p$ and for real external momenta $P_j$. Taking $P_3=P_1$, crossing symmetry becomes the reflection symmetry $\q\to1-\q$ visible in the figures. The $s$- and $t$-channel expansions, computed independently, agree to high accuracy wherever both converge, including the phase of the correlator when it is complex. No parameter is adjusted, and the agreement is sensitive to the details of the construction --- for instance, it fails as soon as $p\geq3$ if we use the complex-conjugate wavefunction instead of~\eqref{CFT:bra}, or if we drop the signs of the edge factors in~\eqref{CFT:Zhyp}.

\begin{figure}[tp]
\centering
\begin{tikzpicture}[every node/.style={font=\small}, line width=0.9pt]
  \begin{scope}
    \draw (0,0) circle (1);
    \draw (-1,0) -- (-1.8,0) node[left] {$V_{\alpha_2}$};
    \draw (1,0) -- (1.8,0) node[right] {$V_{\alpha_1}$};
    \node[above] at (0,1) {$\alpha_A$};
    \node[below] at (0,-1) {$\alpha_B$};
    \fill (-1,0) circle (1.6pt); \fill (1,0) circle (1.6pt);
    \node at (0,-2.0) {(a) necklace channel};
  \end{scope}
  \begin{scope}[xshift=6.2cm]
    \draw (0,0.55) circle (0.75);
    \draw (0,-0.2) -- (0,-0.9) node[midway, right] {$\alpha_C$};
    \draw (0,-0.9) -- (-0.8,-1.5) node[left] {$V_{\alpha_2}$};
    \draw (0,-0.9) -- (0.8,-1.5) node[right] {$V_{\alpha_1}$};
    \node[above] at (0,1.3) {$\alpha_A$};
    \fill (0,-0.2) circle (1.6pt); \fill (0,-0.9) circle (1.6pt);
    \node at (0,-2.0) {(b) OPE channel};
  \end{scope}
\end{tikzpicture}
\caption{\label{fig:torus 2pt channels} The two pants decompositions of the torus with two punctures, drawn as trivalent graphs, with a trinion at each vertex and a summed leg on each internal edge. They share the leg $\alpha_A$ along a cycle of the torus. (a)~In the necklace channel, the middle legs of the trinions $(\alpha_A,\alpha_2,\alpha_B)$ and $(\alpha_B,\alpha_1,\alpha_A)$ are external. (b)~In the OPE channel, the trinion $(\alpha_A,\alpha_C,\alpha_A)$ has three summed legs, and it is dressed by the cocycle factor~\eqref{app:eq:Cloc}.}
\end{figure}
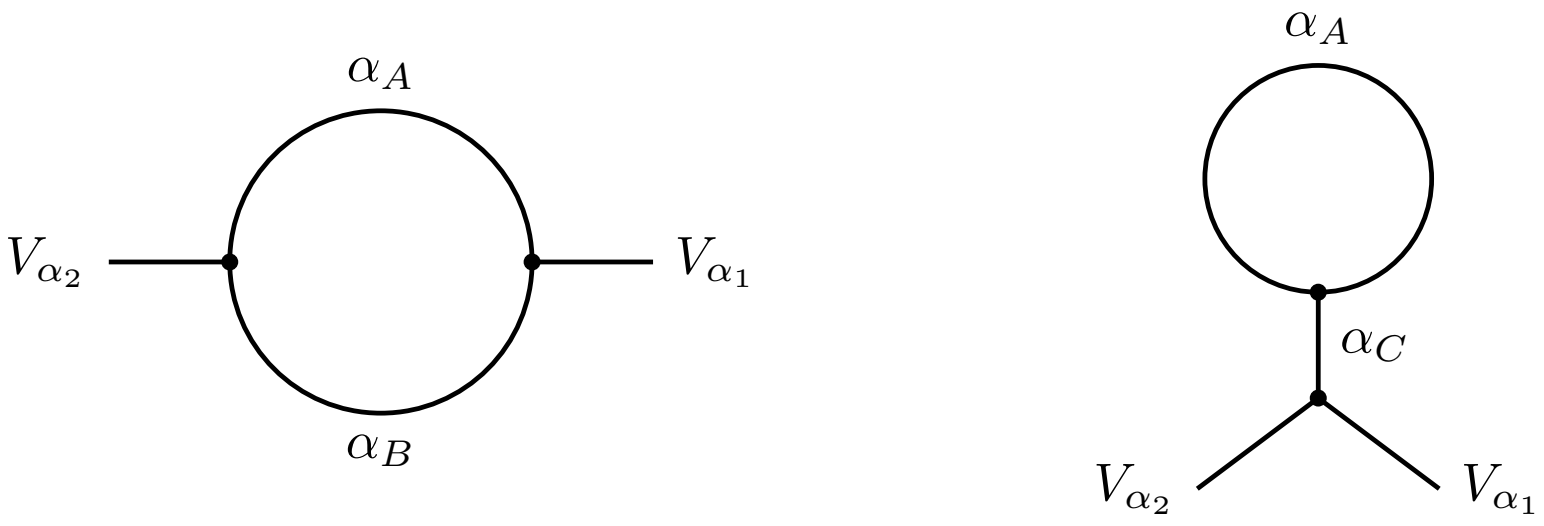

We performed many similar checks, including four-point functions on doubles with $\CN_3=L(p,q)_b$ up to $(p,q)=(8,3)$, with external fields carrying 't~Hooft flux or spin, and the modular covariance~\eqref{CFT:VW} of torus one-point functions. The amplitudes with a trinion whose three legs are all summed over test the cocycle factors~\eqref{app:eq:Cloc}. A key example is the torus two-point function, whose necklace and OPE channels, shown in figure~\ref{fig:torus 2pt channels}, are modular covariant and agree with each other within our numerical accuracy, but only once the cocycle factors are included. Analogous tests of the genus-two partition function and of the six-point function on the sphere, at lower precision, and tests of the other absolute theories ${\rm CFT}[\CM_4,\mathbb L]$ of section~\ref{sec.global}, also pass. Appendix~\ref{app.numerics} explains how to reproduce such checks with the codes that we release with this paper.

\medskip\noindent
{\bf Towards a proof of crossing symmetry.} The CFT conjecture would follow from a stronger statement about the conformal blocks of ${\rm VOA}[\CN_4]$, as for Liouville theory~\cite{Teschner:2001rv, Collier:2023fwi}. Let us again express the four-point function~\eqref{CFT:4pt} as 
\be
    \begin{aligned}
        &\big\langle V_{\alpha_1}(0)\,V_{\alpha_2}(\q)\,V_{\alpha_3}(1)\,V_{\alpha_4}(\infty)\big\rangle \\ &\qquad= \frac12\sum_\rho\int_\R d\sigma\,\mu_{\CN_3}(a,\rho)\,\Psi^{(s)}_{\CN_4}(a,\rho;\q)\,\t\Psi^{(s)}_{\CN_4}(a,\rho;\b\q)~,
    \end{aligned}
\ee
 with
\be\label{CFT:normalised block}
    \begin{aligned}
        \Psi^{(s)}_{\CN_4}(a,\rho;\q)&\equiv\sum_{\mathfrak m\in\rho}\psi_{\CN_4}(\beta_1,\beta_2,\beta)\,\psi_{\CN_4}(\beta,\beta_3,\beta_4)\\
        &\qquad\times\psi^{\rm vec}_{\CN_4}(a,\mathfrak m)\,\prod_{i=1}^{k+1}\CF^{(i)}_{\mathfrak m}(a;\q)~,
    \end{aligned}
\ee
the normalised $s$-channel block of ${\rm VOA}[\CN_4]$ --- that is, the wavefunction~\eqref{cap state} of the $N_f=4$ theory. Here $\beta=(a,\mathfrak m)$ and $\beta_j=(a_j,\mathfrak m_j)$ is the holomorphic half of the external label $\alpha_j=(a_j;\mathfrak m_j,\mathfrak m'_j)$. The reflected block $\t\Psi^{(s)}_{\CN_4}(a,\rho;\b\q)$ is defined in the same way from the anti-holomorphic halves $\beta'_j=(a_j,\mathfrak m'_j)$, with the middle legs Weyl-reflected as in~\eqref{TP:glue}, so that the integrand is of the form $\mathsf C\,\mathsf C/\mathsf B$ by~\eqref{TP:glue} and~\eqref{CFT:B2}.
We expect that the blocks of the two channels are related by integral kernels generalising the Moore--Seiberg fusion matrices~\cite{Moore1989}, like the Ponsot--Teschner fusion kernel of the Virasoro algebra~\cite{Ponsot2001, Teschner:2001rv}, namely
\be\label{CFT:F kernel}
    \Psi^{(s)}_{\CN_4}(a,\rho;\q)=\frac12\sum_{\rho'}\int_\R d\sigma'\;\mathsf K_{(a,\rho),(a',\rho')}\;\Psi^{(t)}_{\CN_4}(a',\rho';1-\q)~,
\ee
and similarly for the reflected blocks with a kernel $\t{\mathsf K}$, and that these kernels are orthogonal with respect to the gluing measure,
\be\label{CFT:F orthogonality}
    \begin{aligned}
        &\frac12\sum_{\rho}\int_\R d\sigma\;\mu_{\CN_3}(a,\rho)\;\mathsf K_{(a,\rho),(a',\rho')}\;\t{\mathsf K}_{(a,\rho),(a'',\rho'')}\\
        &\qquad=\mu_{\CN_3}(a',\rho')\;\delta_{\rm W}\big((\sigma',\rho'),(\sigma'',\rho'')\big)~,
    \end{aligned}
\ee
where the Weyl-invariant delta distribution is
\[
  \delta_{\rm W}\big((\sigma',\rho'),(\sigma'',\rho'')\big)
  =\delta(\sigma'-\sigma'')\,\delta_{\rho'\rho''}
  +\delta(\sigma'+\sigma'')\,\delta_{\rho',-\rho''}~.
\]
It reproduces Weyl-invariant functions under $\frac12\sum_{\rho''}\int_\R d\sigma''$.
 Inserting~\eqref{CFT:F kernel} into the $s$-channel expansion and using~\eqref{CFT:F orthogonality} gives~\eqref{CFT:crossing} for equal external flux lifts, with the phases described below~\eqref{CFT:block products} in the general case. The torus one-point functions would work in the same way using a modular kernel. We expect $\mathsf K$ to be the partition function of a 3d $\CN=2$ duality wall on $L(p,q)_b$, and~\eqref{CFT:F kernel}--\eqref{CFT:F orthogonality} to define the fusion move of ${\rm TQFT}[L(p,q)_b]$, as for the Virasoro TQFT~\cite{Collier:2023fwi}. An analytic proof of Conjecture~\ref{CFT:conj CFT} along these lines is left as an outstanding challenge for future work.

\subsection{Line operators and surface defects}\label{CFT:subsec lines}

As anticipated in section~\ref{subsec: functorial AGT}, the codimension-four defects of the 6d theory give us two kinds of observables. Wrapped on a curve in $\CN_3$ and on a closed curve in $\CC$, they are loop operators of $T[\CC]$ and topological lines of ${\rm CFT}[\CM_4]$. Wrapped on an invariant sphere of $\CM_4$ and sitting at a point of $\CC$, they are surface operators of $T[\CC]$ and degenerate fields of ${\rm CFT}[\CM_4]$~\cite{Alday:2009fs, Drukker:2009id, Drukker:2010jp}. Both kinds of defects give independent tests of the generalised AGT correspondence, beyond the construction of the previous subsections. Note that they are both topological lines of the 3d TQFTs on $\CC\times I$ --- either along a closed curve in $\CC$, or at a point of $\CC$ and stretched between the two boundaries or interfaces of the handle decomposition. 

\medskip\noindent
{\bf Verlinde lines and half-BPS loops on $\CN_3$.} In a diagonal theory, the Verlinde line $\CL_\CD$ of a module $\CD$ is a topological line which commutes with the chiral algebra, and which acts on the bulk field $V_{a,\rho}$ by the scalar $\mathsf S_{\CD,(a,\rho)}/\mathsf S_{\mathbf 1,(a,\rho)}$~\cite{Petkova:2000ip, Frohlich:2006ch}. Here we focus on $\CD$ a degenerate module~\eqref{deg modules}, whose 3d TQFT lines have finitely many fusion channels, in which case \eqref{CFT:S deg} gives
\be\label{CFT:verlinde}
    \frac{\mathsf S_{(r,s;\ell),(a,\rho)}}{\mathsf S_{(1,1;0),(a,\rho)}}=(-1)^{\ell\cdot w_2(\rho)}\;\chi_{\frac{r-1}2}(x_1)\;\chi_{\frac{s-1}2}(x_2)~,\quad
    x_1=e^{\frac\pi p(2b\sigma-ir_1)}~,\;\, x_2=e^{\frac\pi p(\frac{2\sigma}b-ir_k)}~,
\ee
with $\chi_j(x)=\sum_{m=-j}^jx^{2m}$ the characters of $SU(2)$. This is the localised value of the half-BPS Wilson loops of the 3d $\CN=2$ vector multiplet, in the spins $\frac{r-1}2$ and $\frac{s-1}2$, respectively, along the two exceptional circles $\gamma_1=\{z_1=0\}/\Z_p$ and $\gamma_2=\{z_2=0\}/\Z_p$ of $L(p,q)_b=S^3_b/\Z_p$~\cite{Kapustin:2009kz, Imamura:2012rq, Closset:2018ghr}. On $\gamma_1$ the rotating coordinate is $z_2$. The period is $2\pi/(p\epsilon_2)$, giving $2\pi b\sigma/p$, and the closing deck transformation is the generator. On $\gamma_2$ the period is $2\pi/(p\epsilon_1)$, giving $2\pi\sigma/(pb)$, and the closing transformation is the $q'$-th power of the generator, in agreement with $r_k=q'r_1$ mod $p$. The sign is the braiding of the line $\ell$ of ${\rm CS}[\CN_4]$ with the 't~Hooft flux of $\rho$. For the torus with the line along the 
A-cycle, we thus find
\be\label{CFT:AGT lines}
    \big\langle\CL_{\CD_{r,s;\ell}}\big\rangle^{{\rm CFT}[\CM_4]}_{T^2}(\tau)=\mathcal{Z}^{\CN=4}_{\CM_4}\Big[W_{\frac{r-1}2}(\gamma_1)\,W_{\frac{s-1}2}(\gamma_2)\,;\ell\Big](\tau)~,
\ee
where the right-hand side is the partition function~\eqref{CFT:torus} at the $\CN=4$ point, with the two Wilson loops and the line $\ell$ of ${\rm CS}[\CN_4]$ inserted on the cut. For $\CN_4=\C^2$, this is the identification of Verlinde loops with Wilson loops of~\cite{Alday:2009fs, Drukker:2009id, Drukker:2010jp}. 
Unlike~\eqref{CFT:AGT}, whose two sides are given by the same sewing formula, the two sides of~\eqref{CFT:AGT lines} are computed independently --- the left-hand side only involves the modular transformation of the degenerate characters of ${\rm VOA}[\CN_4]$, while the right-hand side is the localised value of half-BPS Wilson loops on the lens space. The non-trivial agreement is a nice test of the generalised AGT correspondence.  

These line operators also characterise the spectrum~\eqref{CFT:spectrum}. The Wilson loop on $\gamma_1$ determines $\sigma$ and $r_1$ modulo $2p$, and the lines $\ell$ determine $w_2(\rho)$. Since two sectors with the same $w_2$ and the same $r_1$ modulo $2p$ coincide, by induction along the chain,%
\footnote{If $w_2(\rho)=w_2(\rho')$, then $\mathfrak m-\mathfrak m'=Q\mathsf u$ with $\mathsf u\in Q^{-1}\Z^k$, and equal $r_1$ modulo $2p$ means that $\mathsf u_1\in\Z$. By the argument of footnote~\ref{fn:tridiagonal}, the rows of $Q\mathsf u\in\Z^k$ then give $\mathsf u\in\Z^k$, that is $\rho=\rho'$.} 
 these line operators separate all the labels $(\sigma,\rho)$ of the spectrum, up to the Weyl reflection. The separation statement uses the full set of formal characters. Which loops are genuine depends on the global form and the chosen line spectrum. In particular a half-integral Wilson representation requires a lift to $SU(2)$ or additional surface data.

Under $\tau\to-1/\tau$, the line runs along the 
B-cycle. By the Verlinde formula, each monomial $x_1^{n_1}x_2^{n_2}$ of~\eqref{CFT:verlinde} shifts the labels of the kernel~\eqref{CFT:S kernel}, which gives the fusion rules
\be\label{CFT:fusion}
    \CD_{r,s;\ell}\times\mathcal M_{a,\rho}=\bigoplus_{n_1,n_2}\mathcal M_{a+\frac12(n_1\epsilon_1+n_2\epsilon_2),\ \rho+\frac{n_1}2\mathfrak e_1+\frac{n_2}2\mathfrak e_k-\frac12Q\ell}~,
\ee
where $n_1=1-r,3-r,\ldots,r-1$ and $n_2=1-s,3-s,\ldots,s-1$, both in steps of two. Here $\ell$ in $Q\ell/2$ denotes any integral lift. The shifted momentum generally lies off the real $\sigma$ contour, so we first interpret the formula as a relation of analytically continued characters. The corresponding defect trace is
\be\label{CFT:WT}
    \mathcal{Z}^{\CN=4}_{\CM_4}\big[W;\ell\big]\big(-\tfrac1\tau\big)=\frac12\sum_\rho\int_\R d\sigma\sum_{n_1,n_2}\chi_{a,\rho}(\q)\;\chi_{a+\frac12(n_1\epsilon_1+n_2\epsilon_2),\ \rho+\frac{n_1}2\mathfrak e_1+\frac{n_2}2\mathfrak e_k-\frac12Q\ell}(\b\q)~.
\ee
In the gauge theory, this is the $S$-duality of the $\CN=4$ theory on $\CM_4$~\cite{Kapustin:2006pk}, under which the Wilson loops on the cut become 't~Hooft loops. These act as shift operators between the two halves, shifting the Coulomb parameter as on $S^4$~\cite{Alday:2009fs, Drukker:2009id, Drukker:2010jp}, and shifting by half a unit the flux through the sphere $D_1$ or $D_k$ that they link. A single half-unit shift flips the corresponding component of $w_2$. In the usual spin-manifold convention the minimal purely magnetic line is genuine in $SO(3)_+$, while the minimal line of odd magnetic charge in $SO(3)_-$ is dyonic~\cite{Aharony:2013hda}. In our setting the allowed dressing also depends on the chosen global structure.
\footnote{Similarly, the sign $(-1)^{\ell\cdot w_2}$ becomes the shift $w_2\rightarrow w_2+Q\ell$, in agreement with~\eqref{CFT:VW}.} 
 We derive these relations in appendix~\ref{TP:subsec modular}; we checked them numerically for seven chains with boundaries up to $L(7,5)$, but we have not computed the 't~Hooft loops independently in four dimensions.

\medskip\noindent
{\bf Degenerate fields as surface defects.} A defect on a compact sphere $D_j$ of $\CN_4$ creates a component $\CX_\lambda$, which belongs to the minimal chiral algebra for even labels, as we saw in subsection~\ref{subsec:VOA fusion}. Besides the compact spheres of the two caps, the double contains the two $(+-)$ spheres $F_L$ and $F_R$ of~\eqref{CFT:FLR}, which cross the cut. Each of them meets $\CN_4$ at a single fixed point, at an end of the chain. A defect of charge $r-1$ on $F_L$ and $s-1$ on $F_R$ therefore changes the local labels at $p_v^{(1)}$ and $p_v^{(k+1)}$ only, and similarly on the mirror half. By~\eqref{deg data} with $n=\mathbf 1$, it inserts the degenerate field
\be\label{DEF:Vrs}
\begin{gathered}
    V_{r,s}\equiv V_{\alpha_{r,s}}~,\qquad \alpha_{r,s}=\big(a_{r,s};\mathfrak m_{r,s},\mathfrak m_{r,s}\big)~,\\
    a_{r,s}=-\tfrac12\big(r\,\epsilon_1+s\,\epsilon_2\big)~,\qquad \mathfrak m_{r,s}=\tfrac12\CK-\tfrac12(r-1)\,\mathfrak e_1-\tfrac12(s-1)\,\mathfrak e_k~,
\end{gathered}
\ee
whose local labels for $k\geq1$ are $\langle r,1\rangle$ at $p_v^{(1)}$, $\langle1,s\rangle$ at $p_v^{(k+1)}$, and $\langle1,1\rangle$ at the other fixed points, so that $V_{r,s}$ is a primary field of $\CD_{r,s;0}\otimes\overline{\CD_{r,s;0}}$. For $k=0$ the two ends coincide and the single patch carries $\langle r,s\rangle$. The other classes $\ell\neq 0$ are obtained by adding defects on the compact spheres. The charge-one defects, $V_L\equiv V_{2,1}$ on $F_L$ and $V_R\equiv V_{1,2}$ on $F_R$, generate the shift relations of appendix~\ref{TP:sec}, and on $S^4$ they are the degenerate fields $V_{\langle2,1\rangle}$ and $V_{\langle1,2\rangle}$ of Liouville theory~\cite{Alday:2009fs, Dimofte:2010tz, Kozcaz:2010af,Gomis:2016ljm}.

\section{Examples: the four-sphere and Hirzebruch surfaces}\label{sec.5}

In this section, we showcase the general construction of sections~\ref{sec:VOA corner} and~\ref{sec.4} in explicit examples. To set our notation, and to better illustrate the general construction in the simplest case, we first discuss the original AGT correspondence~\cite{Alday:2009aq}, for $\CN_4\cong\C^2$ and $\CM_4=S^4$ with signs $+-$~\cite{Pestun:2007rz, Hama:2012bg}. We then work out in full detail the case of the Hirzebruch surfaces
\be
    \mathbb{F}_p\cong D\big(\CO(-p)\big)\cup_{L(p,1)}\overline{D\big(\CO(-p)\big)}~,\qquad p\geq1~,
\ee
with bipartite signs $++--$~\cite{Festuccia:2018rew, Festuccia:2019akm}. On $S^4$, the gluing formula~\eqref{eq.sec2.ZS4} pairs the two hemisphere wavefunctions~\cite{Gava:2016oep,Dedushenko:2018tgx} so that, in particular, the partition function of $T[\CC_{0,4}]$ reproduces the Liouville four-point function~\cite{Alday:2009aq}. On $\mathbb F_p$, the gauge flux through the compact sphere in each cap $\CN_4=D\big(\CO(-p)\big)$ labels a product of two Virasoro conformal blocks~\cite{Nakajima:2003pg, Bonelli:2011jx, Bonelli:2012ny}. Summing over the fluxes in a fixed sector $\rho=[\mathfrak m]$ of~\eqref{sectors} gives us a conformal block of ${\rm VOA}[\CN_4]$ in the module~\eqref{Mas}.

The cases $p=1$ and $p=2$ are particularly instructive. For $p=1$, the cap is the blow-up of $\C^2$ at the origin, and the four-point function gives back the Liouville four-point function by the blow-up formula~\cite{Nakajima:2003pg, Nakajima:2005fg, Jeong:2020uxz}. We explain this, and the corresponding statement for the torus one-point function, using the fact that ${\rm VOA}[\CN_4]$ for $p=1$ is the tensor product of ${\rm Vir}_b$ with the Urod algebra~\cite{Bershtein:2013oka, ArakawaCreutzigFeigin:2020}. For $p=2$, the cap is the resolved $A_1$ singularity, and we similarly show that our construction gives us $\CN=1$ super-Liouville theory times a free fermion~\cite{Belavin:2011pp, Bonelli:2011jx, Bonelli:2011kv, Ito:2011mw}. More precisely, in this section we obtain its bosonic projection, while the full fermionic CFT requires more technical aspects of the correspondence that we develop in section~\ref{sec.global}. For $p\geq3$, the corresponding VOAs were anticipated in~\cite{Feigin:2018bkf}, and a simple vertex algebra on the same sum of modules was constructed in~\cite[Theorem~9.1]{ArakawaCreutzigFeigin:2020}. We propose a family of non-chiral CFTs with these chiral algebras and determine their spectrum, structure constants and correlation functions from the four-dimensional gauge theory.

\subsection{From \texorpdfstring{$U(2)$}{U(2)} instanton counting to \texorpdfstring{${\rm CFT}[\CM_4]$}{CFT[M4]}}\label{subsec.5.1}

Partition functions of gauge theories coupled to matter on four-manifolds with a Killing vector and isolated fixed points will be computed using the prescription of~\cite{Nekrasov:2003vi, Festuccia:2018rew, Festuccia:2019akm, Festuccia:2020yff}, which assembles local Nekrasov partition functions~\cite{Nekrasov:2002qd, Nekrasov:2003rj} at the fixed points, as in~\eqref{local Z}. In all our examples the vector multiplet will be coupled either to two anti-fundamental and two fundamental hypermultiplets, with masses $\boldsymbol m=(m_1,m_2,m_3,m_4)$,%
\footnote{This parametrisation makes the flavour symmetry $U(2)_1\times U(2)_2$ manifest. The two factors act on the anti-fundamental masses $m_{1,2}$ and on the fundamental masses $m_{3,4}$, respectively. The $SU(2)^4\subset SO(8)$ flavour symmetry of the $SU(2)$ $N_f=4$ theory, which acts on the four external legs, is only manifest in the combinations~\eqref{eq.mass dictionary} below.}
or to an adjoint hypermultiplet of mass $m$. In the second case we write $\boldsymbol m=(m)$ and include the free hypermultiplet of the same mass that arises on sewing the trinion, as explained below~\eqref{eq.Zinst}.

\medskip\noindent
{\bf Instantons, background counterterms and Virasoro conformal blocks.}
All the explicit computations of conformal blocks in this paper rely on standard instanton-counting results in 4d~\cite{Nekrasov:2002qd, Nekrasov:2003rj, Nekrasov:2003vi}. The standard combinatorial formulas for the Nekrasov partition functions are those of the $U(2)$ gauge theory while the theories $T[\CC]$ have gauge algebra $\mathfrak{su}(2)$. This means our instanton partition functions on $\mathbb{C}^2$, for either the $N_f=4$ or $\mathcal{N}=2^*$ theories, take the form~\cite{Alday:2009aq, Alba:2010qc}
\begin{equation}\label{eq.local.inst}
    \begin{aligned}
    Z^{\rm inst}_{\C^2}(a;\boldsymbol\epsilon;\boldsymbol m;\q)
       &=\frac{1}{Z^{U(1)}_{\C^2}}Z^{\rm inst,U(2)}_{\C^2}\big|_{\boldsymbol a=(a,-a)}\\
       &=\frac{1}{Z^{U(1)}_{\C^2}}\sum_{\boldsymbol Y}\q^{|\boldsymbol Y|}\,
         z_{\boldsymbol Y}(\boldsymbol a;\boldsymbol\epsilon;\boldsymbol m)~.
    \end{aligned}
\end{equation}
Here $\boldsymbol a=(a,-a)$, $\boldsymbol\epsilon=(\epsilon_1,\epsilon_2)$ and $\q=e^{2\pi i\tau_{\rm UV}}$. The weights of the pairs of Young diagrams $\boldsymbol Y=(Y_1,Y_2)$, with $|\boldsymbol Y|=|Y_1|+|Y_2|$, are given in~\eqref{eq.blocks.Nekrasov} and~\eqref{eq.blocks.Nekrasov.adj}. We divide out the Heisenberg factor in the instanton series and fix the leading powers of the blocks by a finite background counterterm. The Heisenberg factor is~\cite{Alday:2009aq}
\begin{equation}\label{eq.S4.instblocks}
    Z^{U(1)}_{\C^2}(\q)=\begin{cases}
        (1-\q)^{\frac{1}{2\epsilon_1\epsilon_2}(m_1+m_2)(2\epsilon_+-m_3-m_4)} & N_f=4~,\\[3pt]
        (\q;\q)_\infty^{\frac{2m}{\epsilon_1\epsilon_2}(\epsilon_+-m)-1} & \CN=2^*~.
    \end{cases}
\end{equation}
Here $(\q;\q)_\infty=\prod_{n=1}^{\infty}(1-\q^n)$. This division concerns the instanton series alone. The full partition function will also include a classical contribution
\be\label{eq.blocks.classical}
    Z^{\rm cl}_{\C^2}(a;\boldsymbol\epsilon;\q)=\q^{-\frac{a^2}{\epsilon_1\epsilon_2}}~,
\ee
which receives contributions only from the vector multiplet.

The local AGT relation identifies the instanton series~\eqref{eq.local.inst} with the Virasoro conformal block stripped of its leading power \cite{Alday:2009aq, Alba:2010qc}. In this relation, the masses of the $N_f=4$ theory are related to the external momenta of a Virasoro four-point conformal block in the Liouville parametrisation by\footnote{In the general notation, these are the weights~\eqref{CFT:weights3} of the two trinions.}
\be\label{eq.mass dictionary}
    m_{1,2}=\frac{\epsilon_+}{2}+i\hbar(P_2\pm P_1)~,\qquad m_{3,4}=\frac{\epsilon_+}{2}+i\hbar(P_3\pm P_4)~,\qquad \epsilon_+:=\epsilon_1+\epsilon_2,
\ee
while the adjoint mass is $m=\frac12\epsilon_++i\hbar P$. 

On $\C^2$ we choose a finite counterterm for the background fields so that the renormalised classical factor reproduces the leading power of $\q$ in the Virasoro conformal block.\footnote{This choice is local on the conformal manifold and depends on the duality frame.} We denote by $e_T$ and $p_{1,T}$ the $T^2$-equivariant Euler and first Pontryagin classes of the tangent bundle of $\C^2$, respectively. For $N_f=4$, let $A_{12}$ be the sum of the quadratic equivariant classes of the background flavour vector multiplets associated with the punctures at $0$ and $\q$. In terms of the two anti-fundamental masses in~\eqref{eq.mass dictionary}, we normalise this class by
\begin{equation}
    A_{12}\big|_0=\frac12\sum_{f=1}^2\left(m_f-\frac{\epsilon_+}{2}\right)^2~.
\end{equation}
In the cohomological formulation of~\cite{Festuccia:2020xtv}, we take
\be
    S_{\rm ct}^{(+)}=(\log\q)\int_{\C^2}^{T}\omega_{\rm ct}~,\qquad
    \omega_{\rm ct}=
    \begin{cases}
        \displaystyle\frac12 e_T+\frac14 p_{1,T}-A_{12} & N_f=4~,\\[5pt]
        \displaystyle\frac1{24}e_T & \CN=2^*~.
    \end{cases}
\ee
We define the equivariant integral on $\C^2$ by the contribution of the origin, $\int_{\C^2}^{T}\omega=\omega|_0/(\epsilon_1\epsilon_2)$. Using $e_T|_0=\epsilon_1\epsilon_2$ and $p_{1,T}|_0=\epsilon_1^2+\epsilon_2^2$, we obtain
\be\label{eq.KN4}
    e^{-S_{\rm ct}^{(+)}}=\q^{-d}~,\qquad
    d=\begin{cases}
        \displaystyle\frac{m_1(\epsilon_+-m_1)+m_2(\epsilon_+-m_2)}{2\epsilon_1\epsilon_2} & N_f=4~,\\[7pt]
        1/24 & \CN=2^*~.
    \end{cases}
\ee
For $a=i\hbar\sigma$, the classical factor~\eqref{eq.blocks.classical} is $\q^{\sigma^2}$, so that $e^{-S_{\rm ct}^{(+)}}Z^{\rm cl}_{\C^2}=\q^{\sigma^2-d}$. With $\Delta_P=Q_b^2/4+P^2$ and $c(b)=1+6Q_b^2$, the four-point block on the sphere and the one-point block on the torus take the form
\be\label{eq.S4.block}
\begin{aligned}
    \CF(\sigma;\q)&=\q^{\Delta_\sigma-\Delta_{P_1}-\Delta_{P_2}}\,\widehat{\CF}(\sigma;\q)~,\\
    \CB(\sigma,P;\q)&=\q^{\Delta_\sigma-c(b)/24}\,\widehat{\CB}(\sigma,P;\q)~.
\end{aligned}
\ee
For $N_f=4$, the mass dictionary~\eqref{eq.mass dictionary} gives $d=Q_b^2/4+P_1^2+P_2^2$, while on the torus $\Delta_\sigma-c(b)/24=\sigma^2-1/24$. Thus both exponents equal $\sigma^2-d$.

The hatted blocks are normalised to start with $1+\mathcal O(\q)$. With the Heisenberg factor removed as in~\eqref{eq.local.inst}, the local AGT correspondence~\cite{Alday:2009aq,Alba:2010qc} gives
\be
    Z^{\rm inst}_{\C^2}=
    \begin{cases}
        \widehat{\CF}(\sigma;\q) & N_f=4~,\\
        \widehat{\CB}(\sigma,P;\q) & \CN=2^*~.
    \end{cases}
\ee
Including the renormalised classical factor gives the full conformal blocks,
\be\label{eq.defK}
    \big[Z^{\rm cl}_{\C^2}Z^{\rm inst}_{\C^2}\big]_{\rm ren}
    \equiv \q^{-d} Z^{\rm cl}_{\C^2}Z^{\rm inst}_{\C^2}
    =\begin{cases}
        \CF(\sigma;\q) & N_f=4~,\\
        \CB(\sigma,P;\q) & \CN=2^*~.
    \end{cases}
\ee
On a general cap we use this prescription at each fixed point, with the local equivariant parameters and the local masses. The mirror uses the same expression with $\q$ replaced by $\b\q$ and with its own flavour lifts. This specifies the finite normalisation in the chosen duality frame.

In the rest of this section $Z^{\oneloop}_{\C^2}$ denotes the one-loop factor with the Dirichlet vector prescription of subsection~\ref{subsec:wavefunction}. The local factor entering~\eqref{cap state} is then
\be\label{eq.Zinst}
    \mathcal Z^{\rm D}_{\C^2}=Z^{\oneloop}_{\C^2}\,\big[Z^{\rm cl}_{\C^2}Z^{\rm inst}_{\C^2}\big]_{\rm ren}~.
\ee
The matter determinants follow directly from the trinion. In particular, sewing its two side legs gauges the diagonal $SU(2)$, under which $\mathbf 2\otimes\mathbf 2=\mathbf 3\oplus\mathbf 1$. Thus $T[\CC_{1,1}]$ includes a free singlet hypermultiplet of the same mass as the adjoint~\cite{Alday:2009aq}. In the notation of~\eqref{eq.blocks.one-loop.explicit}, we have
\be\label{eq.blocks.one-loop}
\begin{aligned}
   Z^{\oneloop}_{\C^2,N_f=4}
    &=Z^{\oneloop}_{\C^2,\rm vec}
      \prod_{f=1}^2 Z^{\oneloop}_{\C^2,\text{anti-fund}}(m_f)
      \prod_{f=3}^4 Z^{\oneloop}_{\C^2,\rm fund}(m_f)~,\\
   Z^{\oneloop}_{\C^2,\CN=2^*}
    &=Z^{\oneloop}_{\C^2,\rm vec}\,Z^{\oneloop}_{\C^2,\rm adj}(m)\,
      \Gamma_2^{\rm loc}(m\,|\,\boldsymbol\epsilon)~.
\end{aligned}
\ee
The last factor supplies the second occurrence of $m$ among the four weights $(m+2a,m,m,m-2a)$. For the interacting $\CN=2^*$ theory alone one omits this factor at each fixed point, or equivalently divides by $Z^{\rm hyp}_{\CM_4}(m;0,0)$ for the backgrounds considered here, as in~\eqref{CFT:torus 1pt}. This determinant is a non-polynomial function of the mass and cannot be removed by the counterterms above. At the identity insertion one must treat the neutral zero modes separately. After factoring out both neutral weights, the charged weights at $m=0$ cancel the vector multiplet by~\eqref{app:eq:N=4}, giving the character trace~\eqref{CFT:torus} in the normalisation of~\eqref{TP:identity}--\eqref{TP:two point}.

For both theories we use the flat Cartan measure with the Weyl factor. The cut measure is inserted once, when pairing the two caps, as in~\eqref{CFT:B2}. The constant ghosts cancel the Vandermonde Jacobian around the trivial connection~\cite{Mauch:2021wrl}.

\medskip\noindent
{\bf $SU(2)$ and $SO(3)$ bundles.} The theories $T[\CC]$ have gauge algebra $\mathfrak{su}(2)$. On the cap $\CN_4$, a $U(2)$ bundle on the localisation locus is labelled by the degrees of its two Cartan line bundles. For an $SU(2)$ bundle $E=L\oplus L^{-1}$ these are $\mathfrak m$ and $-\mathfrak m$, with $\mathfrak m\in\Z^k$ as in~\eqref{mi flux def}, and the local Coulomb parameters at the fixed points are $\pm a^{(i)}(a,\mathfrak m)$, with $a^{(i)}$ given by~\eqref{bdy frame}. An $SO(3)$ bundle fails to lift to a $U(2)$ bundle with traceless Cartan flux precisely when $w_2(E)\neq0$, that is, when at least one component of $\mathfrak m$ is strictly half-integral. The local formulas nevertheless apply to such bundles, since the vector multiplet and the adjoint hypermultiplet only see the adjoint bundle $\R\oplus L^2$, whose degrees $2\mathfrak m$ are integral. The fundamental hypermultiplets see the line bundles $L^{\pm1}$ themselves twisted by a flavour bundle, and the integrality of their degrees is the selection rule~\eqref{CFT:selection}. We will see that this feature has some concrete consequences when considering CFT correlators on the torus.

\medskip\noindent
{\bf Combining local factors.}
For a sector $\rho$ of~\eqref{sectors}, the cap wavefunction is
\be\label{eq.ZM+}
    \Psi_{\CN_4}(a,\rho;\q)=\sum_{\mathfrak m\in\rho}\prod_{i=1}^{k+1}\mathcal Z^{\rm D}_{\C^2}\big(a^{(i)}(a,\mathfrak m);\boldsymbol\epsilon^{(i)};\boldsymbol m;\q\big)~.
\ee
The flux of the gauge bundle enters through $a^{(i)}(a,\mathfrak m)$. For the external fields chosen below the masses $\boldsymbol m$ are the same in every patch. When the two tangent weights at a fixed point have opposite signs, the product of the one-loop factors over all the fixed points is defined by the global equivariant index, as in~\eqref{oneloop orbifold}. On the mirror half $\overline{\CN_4}$, we use the coordinates which are holomorphic for the local models $\overline{\C^2}$, in which the fixed points have the same local parameters $\boldsymbol\epsilon^{(i)}$ and the same boundary value $a$ as on $\CN_4$, while the Nekrasov partition functions depend on $\b\q$ as in~\eqref{local Z}.%
\footnote{One may instead keep the same coordinates on both halves and reverse the sign of one of the tangent weights at each anti-instanton fixed point. The two possible sign reversals are not equivalent at fixed equivariant masses, and relating the instanton series in the two charts also reverses the Coulomb parameters and the masses~\cite{Festuccia:2018rew, Mauch:2021wrl}. The holomorphic charts of $\overline{\C^2}$ avoid this ambiguity.}
We denote its wavefunction, in the same instanton-counting convention and with the reflection of~\eqref{CFT:bra}, by $\t\Psi_{\CN_4}(a,\rho;\b\q)$, with the fluxes $\mathfrak m'\in\rho$.

\medskip\noindent
{\bf Normalisation and gluing measures.}
We use the side-leg normalisation~\eqref{Valpha Weyl} and the ordered trinions of~\eqref{TP:glue}. Each trinion contributes the partition function $\mathsf C_{\CM_4}$ of the trifundamental half-hypermultiplet~\eqref{CFT:C3}, and each
tube contributes $1/\mathsf B_{\CM_4}(\alpha)=Z^{\rm vec}_{\CM_4}(a;\mathfrak m,\mathfrak m')$. For the sphere and the torus, respectively, the sewing densities at fixed $\alpha=(i\hbar\sigma;\mathfrak m,\mathfrak m')$ are therefore
\be\label{eq.sewing.densities}
\begin{aligned}
    \varpi_{\CM_4}(\alpha)&=\frac{\mathsf C_{\CM_4}(\alpha_1,\alpha_2,\alpha)\,\mathsf C_{\CM_4}(\alpha,\alpha_3,\alpha_4)}{\mathsf B_{\CM_4}(\alpha)}~,\\
    \varpi_{\CM_4,{\rm tor}}(\alpha)&=\frac{\mathsf C_{\CM_4}(\alpha,\alpha_e,\alpha)}{\mathsf B_{\CM_4}(\alpha)}~.
\end{aligned}
\ee
The three-dimensional measure $\mu_{\CN_3}$ already enters $1/\mathsf B_{\CM_4}$ through the pairing of the two Dirichlet determinants in~\eqref{CFT:B2}. A field rescaling as in~\eqref{CFT:renormalisation} cancels on every internal leg and multiplies the answer by one factor per external insertion.

We measure all arguments and periods in the one-loop determinants in units of $p\hbar$, so that the periods of the cone are $b,b^{-1}$. The same unit applies to the rational edge factors. We absorb only a common overall constant as in appendix~\ref{app.special}. For an even integrand,
\be\label{eq.S4.coulomb-jacobian}
    \frac12\int_{i\mathbb{R}}\frac{da}{i\hbar}\,f(a)=\frac12\int_{\mathbb{R}}d\sigma\,f(i\hbar\sigma)=\int_0^\infty d\sigma\,f(i\hbar\sigma)~,
\ee
where, in the presence of fluxes, evenness holds after summing over the Weyl images $(\mathfrak m,\mathfrak m')$ and $(-\mathfrak m,-\mathfrak m')$.

\subsection{The four-sphere}\label{subsec:S4}

We now review the squashed four-sphere partition function~\cite{Pestun:2007rz, Hama:2012bg}. Using the cutting and gluing formalism of section~\ref{sec.2}, we explain how the two hemisphere wavefunctions and their boundary pairing reproduce the decomposition of a Liouville correlator into holomorphic and anti-holomorphic blocks~\cite{Alday:2009aq}.\footnote{Supersymmetric cutting and gluing on $S^4$ was studied in~\cite{Dedushenko:2018tgx}.} 

For $\CN_4=\C^2$, there is a single fixed point, with $\boldsymbol\epsilon^{(1)}=\boldsymbol\epsilon$, no compact sphere and a single flux sector. The mirror fixed point has the same local parameters, in the holomorphic chart of $\overline{\C^2}$, as summarised in table~\ref{tab.S4equivpar}. The two blocks have counting parameters $\q$ and $\b\q$, respectively.
\begin{table}[!htbp]
    \centering\small
    \begin{tabular}{c|c|c}
        & $p_v$ (north pole) & $\varphi(p_v)$ (south pole) \\ \hline
        $\boldsymbol{\epsilon^{(i)}}$ & $(\epsilon_1,\epsilon_2)$ & $(\epsilon_1,\epsilon_2)$ \\ \hline
        $a^{(i)}$ & $a$ & $a$ \\ \hline
         & $+$ & $-$
    \end{tabular}
    \caption{Local parameters for the $+-$ configuration on $S^4$, with the south pole in the holomorphic chart of $\overline{\C^2}$.}
    \label{tab.S4equivpar}
\end{table}

\noindent
In the hemisphere pairing~\eqref{eq.sec2.ZS4}, both wavefunctions are evaluated at the same boundary value,
\be\label{eq.S4.Z+-}
    \mathcal{Z}_{S^4}=\frac{1}{2}\int_{i\mathbb{R}}\frac{da}{i\hbar}\;\mu_{S^3_b}(a)\;
      \Psi_{\C^2}(a;\q)\,\t\Psi_{\C^2}(a;\b\q)~,
\ee
with the Dirichlet wavefunctions in the $SU(2)$ convention of subsection~\ref{subsec.5.1} and the reflection~\eqref{CFT:bra}. The factor $\frac12$ is the $SU(2)$ Weyl factor. The instanton and anti-instanton sums at the two poles are independent.\footnote{The boundary Chern--Simons terms induced by the 4d $\theta$-term have opposite orientations and cancel on gluing. The bulk instanton and anti-instanton weights retain their respective $\theta$ phases.} The gluing measure~\eqref{gluing N3} is
\be\label{eq.S3.multiplets}
    \mu_{S^3_b}(a)=4\sinh(2\pi b\sigma)\sinh(2\pi b^{-1}\sigma)~,
\ee
and it matches the one-loop determinant of an $SU(2)$ vector multiplet on $S^3$.

\medskip\noindent
{\bf Conformal blocks and hemisphere partition functions.} The fixed point determines a Virasoro algebra ${\rm Vir}_b$ with central charge
\be\label{eq.S4.b}
    c=1+6Q_b^2~,\qquad Q_b=b+b^{-1}~,
\ee
whose Verma modules $\mathcal V_\sigma$ have the weights $\Delta_\sigma$ of~\eqref{eq.S4.block}. Since the two fixed points have the same local parameters, the holomorphic algebra ${\rm Vir}_b$ of the instanton contribution and the anti-holomorphic algebra $\overline{\rm Vir}_b$ of the anti-instanton contribution have equal central charges. Throughout this subsection, we assume that $\epsilon_1,\epsilon_2>0$ and $\sigma, P_j\in\mathbb{R}$, corresponding to the usual Liouville spectrum, see for instance~\cite{Ribault2018}. 

For the $N_f=4$ theory the two wavefunctions in~\eqref{eq.S4.Z+-} are
\be\label{eq.S4.capblocks}
    \Psi_{\C^2}(a;\q)=Z^{\oneloop}_{\C^2,N_f=4}(a;\boldsymbol m)\,\CF(\sigma;\q)~,\qquad\t\Psi_{\C^2}(a;\b\q)=\t Z^{\oneloop}_{\C^2,N_f=4}(a;\boldsymbol m)\,\CF(\sigma;\b\q)~.
\ee
We suppress the periods $\boldsymbol\epsilon$ in the local determinants. The tilde implements~\eqref{CFT:bra} on the hypermultiplet weights. For real $b,\sigma,P_j$ and conjugate choices of branches, $\CF(\sigma;\b\q)=\overline{\CF(\sigma;\q)}$.

\medskip\noindent
{\bf The Liouville spectrum and sewing density.}
The common boundary value $a$ fixes the same momentum in both blocks. Using~\eqref{eq.S4.coulomb-jacobian}, we obtain
\be\label{eq.S4.BB}
    \mathcal{Z}_{S^4}\big[T[\CC_{0,4}]\big]=\int_0^\infty d\sigma\;\varpi_{S^4}(\sigma)\,\CF(\sigma;\q)\,\CF(\sigma;\b\q)~,
\ee
where
\be\label{eq:LiouvilleKernel}
    \varpi_{S^4}(\sigma)=\mu_{S^3_b}(a)\,Z^{\oneloop}_{\C^2}(a;\boldsymbol m)\,\t Z^{\oneloop}_{\C^2}(a;\boldsymbol m)~.
\ee
The common momentum of the two blocks gives the continuous diagonal spectrum
\be\label{eq.S4.diagonalspectrum}
        \mathscr H_{\rm L}=\int^\oplus_{\R_{\geq 0}}d\sigma\;\;\mathcal{V}_\sigma\otimes\overline{\mathcal{V}}_\sigma~,
\ee
in agreement with~\eqref{CFT:spectrum}. The restriction $\sigma\geq0$   implements the Weyl identification. The measure~\eqref{eq.S3.multiplets} is proportional to the vacuum row of the Virasoro modular $\mathsf S$-matrix, with the proportionality fixed by~\eqref{CFT:S vac}, and agrees up to normalisation with the Plancherel density of the modular double of $U_{q_b}(\mathfrak{sl}_{2,\R})$, $q_b=e^{i\pi b^2}$ \cite{Ponsot2001,Ip2012,Collier:2023fwi}.

\medskip\noindent
{\bf Three-point functions and match.}
On $S^4$ the momentum alone specifies the field. We abbreviate $V_{(i\hbar P;0,0)}$ to $V_P$ and use the same shorthand for $\mathsf C_{S^4}$ and $\mathsf B_{S^4}$. The four weights of one trinion and the two roots of the gauged $SU(2)$ give, respectively,
\be\label{eq.S4.CB}
\begin{aligned}
    \mathsf C_{S^4}(P_1,P_2,P_3)&=\prod_{s,s'=\pm1}\frac{1}{\Upsilon_b\big(\tfrac{Q_b}{2}+i(P_2+sP_1+s'P_3)\big)}~,\\
    \frac{1}{\mathsf B_{S^4}(\sigma)}&=Z^{\rm vec}_{S^4}(a)=\Upsilon_b(2i\sigma)\,\Upsilon_b(-2i\sigma)~.
\end{aligned}
\ee
Indeed, the product of the two trinions is $\prod_{f=1}^4\prod_{s=\pm1}\Upsilon_b((m_f+sa)/\hbar)^{-1}$ by~\eqref{eq.mass dictionary}. This accounts for all the matter weights in~\eqref{eq:LiouvilleKernel}. The remaining factors combine as in~\eqref{CFT:B2}, giving
\be\label{eq.S4.one-loop}
    \varpi_{S^4}(\sigma)=\frac{\mathsf C_{S^4}(P_1,P_2,\sigma)\,\mathsf C_{S^4}(\sigma,P_3,P_4)}{\mathsf B_{S^4}(\sigma)}~.
\ee
Thus the AGT relation~\cite{Alday:2009aq} takes the form
\be\label{eq.S4.4pt}
    \mathcal{Z}_{S^4}\big[T[\CC_{0,4}]\big]=\big\langle V_{P_1}(0)V_{P_2}(\q)V_{P_3}(1)V_{P_4}(\infty)\big\rangle_{\rm L}~.
\ee

The DOZZ three-point function~\cite{Dorn:1994xn,Zamolodchikov:1995aa} in the convention of~\eqref{eq:DOZZ} is obtained by multiplying each field by $\Upsilon_b(Q_b+2iP)=\Upsilon_b(-2iP)$, the contribution of one root of the flavour vector multiplet. Here the usual cosmological-constant dependence and an overall constant are suppressed. On a sewn leg the factors at $\sigma$ and $-\sigma$ multiply to $1/\mathsf B_{S^4}(\sigma)$. This explains the opposite internal momenta in~\eqref{eq:Liouville4pt}. The Virasoro TQFT convention~\cite{Collier:2023fwi} absorbs the Dirichlet vector determinants symmetrically into each field as in~\eqref{TP:C0}. It gives $C_0$ up to a constant and leaves $\mu_{S^3_b}$ as the propagator. In this section the Liouville correlators always refer to~\eqref{eq.S4.CB}.

Sewing the two side legs of a single trinion gives the torus one-point function. From now on we abbreviate $\CB(\sigma,P;\q)$ to $\CB(\sigma;\q)$ at fixed external momentum $P$, and likewise for the extended and graded torus blocks. In these conventions
\be\label{eq.S4.torus}
\begin{aligned}
    \mathcal{Z}_{S^4}\big[T[\CC_{1,1}]\big]&=\langle V_P\rangle_{{\rm L},T^2}=\int_0^\infty d\sigma\;\varpi_{S^4,{\rm tor}}(\sigma)\,\CB(\sigma;\q)\,\CB(\sigma;\b\q)~,\\
    \varpi_{S^4,{\rm tor}}(\sigma)&=\frac{\mathsf C_{S^4}(\sigma,P,\sigma)}{\mathsf B_{S^4}(\sigma)}=\frac{\Upsilon_b(2i\sigma)\Upsilon_b(-2i\sigma)}{\Upsilon_b(M)^2\prod_{s=\pm1}\Upsilon_b(M+2is\sigma)}~,
\end{aligned}
\ee
where $M\equiv m/\hbar=Q_b/2+iP$. The square in the denominator counts the two neutral weights of~\eqref{eq.blocks.one-loop}.

\subsection{Hirzebruch surfaces}\label{sec.Fp}

We now apply the cutting and gluing construction to the Hirzebruch surfaces $\mathbb{F}_p$, with $p\geq1$. Their two disjoint sections have normal bundles $\CO_{\mathbb{P}^1}(-p)$ and $\CO_{\mathbb{P}^1}(p)$. Cutting along the lens space $\CN_3=L(p,1)$ which separates the two sections gives the double
\be\label{Fp double}
    \mathbb{F}_p\cong D\big(\CO(-p)\big)\cup_{L(p,1)}\overline{D\big(\CO(-p)\big)}~,\qquad p\geq1~.
\ee
The cap $\CN_4=D(\CO(-p))$ has $k=1$, $Q=(-p)$, $q=q'=1$, and $\CK\cdot D_1=p-2$, so that
\be\label{eq.Fp.vac}
    \mathfrak m_{\rm vac}=\frac{p-2}{2}~,\qquad\quad \frac14\CK^2=-\frac1p\,\mathfrak m_{\rm vac}^2~.
\ee
Here the flux labels of section~\ref{sec:VOA corner} are scalars: $\hat\lambda=2\mathfrak m/p$, $\kappa=-(p-2)/p$ and $\hat\lambda=\lambda-\kappa$, as in~\eqref{lambda hat def} and~\eqref{m of lambda}. The corresponding non-compact model is the blow-up of $\C^2$ at the origin for $p=1$, and the minimal resolution of $\C^2/\Z_2$ for $p=2$. In the notation of~\eqref{CFT:H2 hom}, $D_1=C_0$ is the section with $C_0^2=-p$, the sphere $\Sigma_1=F$ is the fibre, and $\varphi(D_1)=C_\infty=C_0+pF$. 

\begin{figure}[t]
\centering
\colorlet{plusc}{blue!70!black}
\colorlet{minusc}{red!70!black}
\begin{tikzpicture}[
  every node/.style={font=\small},
  vplus/.style={circle,fill=plusc,inner sep=1.9pt},
  vminus/.style={circle,fill=minusc,inner sep=1.9pt}]
  \coordinate (P1) at (0,2.24);
  \coordinate (P2) at (2.24,0);
  \coordinate (L)  at (0,4.64);
  \coordinate (R)  at (4.64,0);
  \coordinate (Q1) at (0,7.04);
  \coordinate (Q2) at (7.04,0);
  \fill[plusc!10] (P1) -- (P2) -- (R) -- (L) -- cycle;
  \fill[minusc!10] (L) -- (R) -- (Q2) -- (Q1) -- cycle;
  \draw[thick,dashed] (L) -- (R)
    node[midway,sloped,fill=white,inner sep=2pt] {$L(p,1)_b$};
  \node[plusc] at (1.72,1.72) {$\CN_4$};
  \node[minusc] at (2.92,2.92) {$\overline{\CN_4}$};
  \draw[very thick,plusc] (P1) -- (P2)
    node[midway,sloped,below=2pt] {$C_0\,(-p)$};
  \draw[very thick,minusc] (Q1) -- (Q2)
    node[midway,sloped,above=2pt] {$C_\infty\,(p)$};
  \draw[thick] (P1) -- (L) node[midway,left=3pt,plusc] {$D_0\colon\,\epsilon_1$};
  \draw[thick] (P2) -- (R) node[midway,below=3pt,plusc] {$D_2\colon\,\epsilon_2$};
  \draw[thick] (L) -- (Q1) node[midway,left=3pt] {$F\,(0)$};
  \draw[thick] (R) -- (Q2) node[midway,below=3pt] {$F\,(0)$};
  \node[vplus] at (P1) {};
  \node[vplus] at (P2) {};
  \node[vminus] at (Q1) {};
  \node[vminus] at (Q2) {};
  \node[plusc,left=3pt,align=right] at (P1)
    {$p_v^{(1)}$\\[2pt]$(\epsilon_1-\epsilon_2,\,p\epsilon_2)$};
  \node[plusc,below=3pt,align=center] at (P2)
    {$p_v^{(2)}$\\[2pt]$(p\epsilon_1,\,\epsilon_2-\epsilon_1)$};
  \node[minusc,left=3pt] at (Q1) {$\varphi(p_v^{(1)})$};
  \node[minusc,below=3pt] at (Q2) {$\varphi(p_v^{(2)})$};
\end{tikzpicture}
\caption{\label{fig.Fp}The orbit polygon of $\mathbb F_p$ in the $++--$ background of figure~\ref{fig:Kirby examples}(c). The dashed cut $L(p,1)_b$ separates $\CN_4=D(\CO(-p))$, containing $C_0$, from its mirror, containing $C_\infty$. The numbers in parentheses are the self-intersections of the invariant spheres. The vertical edge $D_0$ and the horizontal edge $D_2$ of the cap define the boundary frame $v=\epsilon_1 v_{\mathbf u_0}+\epsilon_2 v_{\mathbf u_2}$. This is a schematic orbit diagram. The end generators span a sublattice of index $p$, so the slopes do not encode primitive normals in an integral torus basis. The pairs at the two $+$ fixed points give the local weights of table~\ref{tab.Fp.equivpar}. The mirror fixed points have the same weights in the holomorphic charts of $\overline{\C^2}$.}
\end{figure}
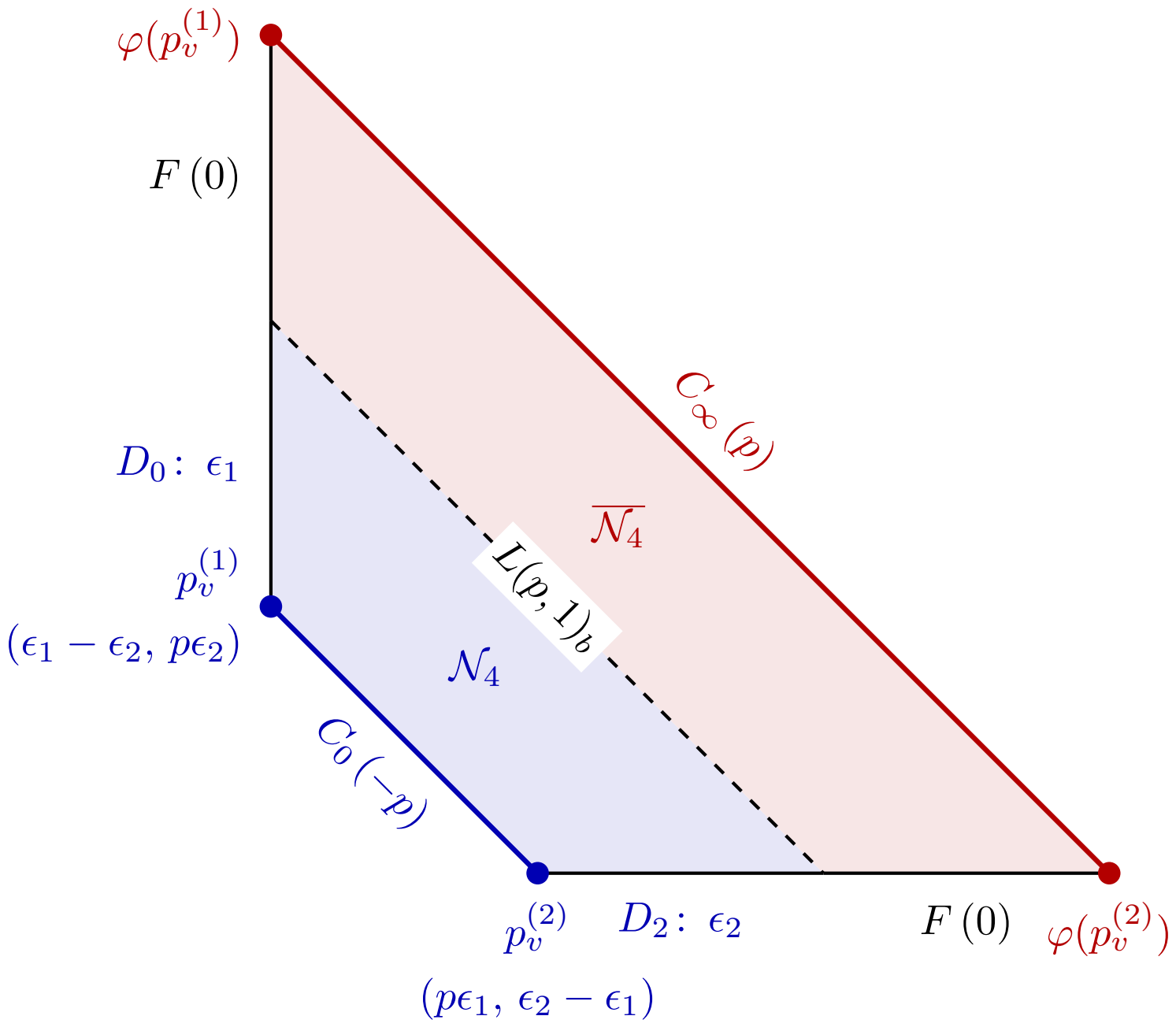

We choose the $++--$ background, with two instanton fixed points in $\CN_4$ and two anti-instanton fixed points in $\overline{\CN_4}$, as shown in figure~\ref{fig.Fp}, and whose Kirby diagram is shown in figure~\ref{fig:Kirby examples}(c). The local parameters~\eqref{eps Op} and the local Coulomb parameters~\eqref{bdy frame} are given in table~\ref{tab.Fp.equivpar}. In the boundary frame, the coefficient of the compact divisor on the holomorphic cap is $-\mathfrak{m}/p$, since its intersection form is $(-p)$, and multiplying by the normal weights $p\epsilon_2$ and $p\epsilon_1$ gives the shifts. The mirror half uses the flux $\mathfrak m'$, with the same local parameters, in the holomorphic charts of $\overline{\C^2}$.
\begin{table}[!htbp]
    \centering\small
    \begin{tabular}{c|c|c|c|c}
        & $p_v^{(1)}$ & $p_v^{(2)}$ & $\varphi(p_v^{(1)})$ & $\varphi(p_v^{(2)})$ \\ \hline
        $\boldsymbol\epsilon^{(i)}$ & $(\epsilon_1-\epsilon_2,\,p\epsilon_2)$ & $(p\epsilon_1,\,\epsilon_2-\epsilon_1)$ & $(\epsilon_1-\epsilon_2,\,p\epsilon_2)$ & $(p\epsilon_1,\,\epsilon_2-\epsilon_1)$ \\ \hline
        $a^{(i)}$ & $a-\epsilon_2\mathfrak{m}$ & $a-\epsilon_1\mathfrak{m}$ & $a-\epsilon_2\mathfrak{m}'$ & $a-\epsilon_1\mathfrak{m}'$ \\ \hline
        & $+$ & $+$ & $-$ & $-$
    \end{tabular}
    \caption{Local parameters for the $++--$ background on $\mathbb{F}_p$. The mirror fixed points are written in the holomorphic charts of $\overline{\C^2}$.}
    \label{tab.Fp.equivpar}
\end{table}

\medskip\noindent
{\bf Fluxes and boundary holonomies.} Matching the adjoint holonomy across $L(p,1)$ gives $\mathfrak{m}'-\mathfrak{m}\in\frac{p}{2}\mathbb{Z}$. As in section~\ref{sec.4}, we restrict to bundles with vanishing 't~Hooft flux through the fibre, so that $\mathfrak m'-\mathfrak m\in p\Z$. The two fluxes vary independently within a common sector. For the $SU(2)$ bundles the resulting lattice is the integral part of~\eqref{CFT:diag fluxes},
\be\label{eq.Fp.lattice}
    \rho_\nu\equiv-\nu+p\mathbb{Z}~,\qquad
    (\mathfrak{m},\mathfrak{m}')\in\bigsqcup_{\nu=0}^{p-1}\rho_\nu\times\rho_\nu~.
\ee
To see this explicitly, let $F$ be the fibre class and $C_0$ the section with $C_0^2=-p$, so that the disjoint section has class $C_\infty=C_0+pF$. Writing $c_1(L)=R\,[C_0]+S\,[F]$, with $R,S\in\mathbb Z$, and using $C_0\cdot F=1$ and $F^2=0$, we find
\be
    \mathfrak m=c_1(L)\cdot C_0=S-pR~,\qquad\mathfrak m'=c_1(L)\cdot C_\infty=S~.
\ee
Thus $\mathfrak{m}-\mathfrak{m}'=-pR$, and both degrees have the residue $-\nu=S$ mod $p$. In the convention of~\eqref{holon nu} and~\eqref{r of rho}, the fundamental holonomy is ${\rm diag}(e^{2\pi i\nu/p},e^{-2\pi i\nu/p})$, and the root holonomy is $r(\rho_\nu)=2\nu$ mod $p$. At fixed $\nu$, every pair $\mathfrak{m}=-\nu+pn$, $\mathfrak{m}'=-\nu+pn'$ occurs, with $R=n'-n$ and $S=-\nu+pn'$. More generally, the $2p$ flux sectors are $\rho=[\mathfrak m]$, with $\mathfrak m\in\frac12\Z$ mod $p$. By~\eqref{sector invariants 1}--\eqref{sector invariants 2}, $w_2(\rho)=2\mathfrak m$ mod $2$ is the 't~Hooft flux through $C_0$, and $r(\rho)=-2\mathfrak m$ mod $p$, and the $SU(2)$ sectors are those with $\mathfrak m\in\Z$. The $2p$ sectors are the anyons of $U(1)_{2p}$, with spin $\mathfrak m^2/p$ mod $1$. Indeed, $Q=(-p)$, so that the level $-2Q$ is $2p$. As explained below in~\eqref{sectors sequence CS}, these labels combine the genuine lines $\ell\in H_2(\CN_4,\Z_2)$ of ${\rm CS}[\CN_4]$ with the boundary holonomy $r$ of $\mathbf{TQFT}[\CN_3]$.

\medskip\noindent
{\bf The cap wavefunctions.} Suppressing the dependence of the wavefunctions on $\boldsymbol\epsilon$ and $\boldsymbol m$, we write the two cap sums in a sector $\rho$ in the conventions of subsection~\ref{subsec.5.1} as~\cite{Bonelli:2011jx, Bonelli:2011kv, Bonelli:2012ny}
\be\label{eq.Fp.blow-up}
    \Psi_{D(\CO(-p))}(a,\rho;\q)=\sum_{\mathfrak{m}\in\rho}\mathcal{I}_p(a,\mathfrak{m};\q)~,\qquad
    \t\Psi_{D(\CO(-p))}(a,\rho;\b\q)=\sum_{\mathfrak{m}'\in\rho}\t{\mathcal{I}}_p(a,\mathfrak{m}';\b\q)~,
\ee
with the summand
\be\label{eq.Fp.summand}
    \mathcal{I}_p(a,\mathfrak{m};\q)=\mathcal Z^{\rm D}_{\C^2}(a-\epsilon_2\mathfrak{m};\boldsymbol\epsilon^{(1)};\boldsymbol{m};\q)\;\mathcal Z^{\rm D}_{\C^2}(a-\epsilon_1\mathfrak{m};\boldsymbol\epsilon^{(2)};\boldsymbol{m};\q)~,
\ee
and $\t{\mathcal I}_p$ obtained by conjugating the hypermultiplet weights as in~\eqref{CFT:bra}. Both local factors are defined by~\eqref{eq.Zinst}. Their one-loop determinants combine according to~\eqref{app:eq:hemi} and~\eqref{app:eq:psi vec}.

For a single sphere of self-intersection $-p$, the inverse intersection form is $(-1/p)$, and the classical identity~\eqref{charges add} reads
\be\label{eq.Fp.classicalflux}
    -\frac{(a-\epsilon_2\mathfrak{m})^2}{p\epsilon_2(\epsilon_1-\epsilon_2)}-\frac{(a-\epsilon_1\mathfrak{m})^2}{p\epsilon_1(\epsilon_2-\epsilon_1)}=-\frac{a^2}{p\epsilon_1\epsilon_2}+\frac{\mathfrak{m}^2}{p}~.
\ee
Thus the flux-independent classical factor is $\q^{-a^2/(p\hbar^2)}$, and a flux $\mathfrak{m}$ contributes the additional power $\q^{\mathfrak{m}^2/p}$. We also add the counterterm \eqref{eq.KN4} at each fixed point of $\mathbb{F}_p$. Combining the two cap wavefunctions with the gluing measure, we find
\be\label{eq.Fp.Z++--}
\begin{split}
    \mathcal{Z}_{\mathbb{F}_p}&=\frac{1}{2}\sum_{\rho}\int_{i\mathbb{R}}\frac{da}{i\hbar}\;\mu_{L(p,1)_b}(a,\rho)\;\Psi_{D(\CO(-p))}(a,\rho;\q)\;\t\Psi_{D(\CO(-p))}(a,\rho;\b\q)\\
    &=\frac{1}{2}\sum_{\rho}\int_{i\mathbb{R}}\frac{da}{i\hbar}\;\mu_{L(p,1)_b}(a,\rho)
        \sum_{\mathfrak{m},\mathfrak{m}'\in\rho}
        \mathcal{I}_p(a,\mathfrak{m};\q)\;\t{\mathcal{I}}_p(a,\mathfrak{m}';\b\q)~,
\end{split}
\ee
where the sum runs over the sectors allowed by~\eqref{CFT:selection}. For the external labels~\eqref{external legs}, the $s$-channel of the sphere four-point function uses the $p$ integral sectors $\rho_\nu$. In the $t$-channel, legs $2$ and $3$ meet and the rule becomes $\mathfrak m_t+\mathfrak m_{\rm vac}\in\Z$, so for odd $p$ the fluxes are half-integral. The torus one-point function considered below uses all $2p$ sectors. The factor $\frac12$ accounts for the simultaneous Weyl reflection $(a,\rho)\sim(-a,-\rho)$. The gluing measure combines with the Dirichlet determinants into the one-loop determinant on $\mathbb F_p$, while the fluxes on the two halves are summed independently in the common sector. Since the sum over $\rho$ is Weyl-invariant, the normalised measure in~\eqref{eq.S4.coulomb-jacobian} gives the CFT momentum integral directly.

\medskip\noindent
{\bf Central charge, modules and gluing measure.} With $b^2=\epsilon_1/\epsilon_2$ as on $S^4$, the local squashing parameters $b_i^2=\epsilon_1^{(i)}/\epsilon_2^{(i)}$ satisfy
\be\label{eq.Fp.bell}
    b_1^2=\frac{b^2-1}{p}~,\qquad b_2^2=\frac{pb^2}{1-b^2}~,\qquad b_1^{-2}+b_2^2=-p~,
\ee
and we choose the square roots consistently with $\hbar_i=(\epsilon_1^{(i)}\epsilon_2^{(i)})^{\frac12}$. Here we work at generic $b>0$. At $b=1$ the vector field fixes the zero section of the cap and the isolated-fixed-point formulae cannot be evaluated patch by patch. A round limit, if it exists, must be taken on the assembled expression. The sum of the central charges of the two fixed points is
\be\label{eq.Fp.centralcharge}
    c^{(p)}=c(b_1)+c(b_2)=26-6p+\frac{6}{p}\big(b-b^{-1}\big)^2=2+\frac{6}{p}\Big[Q_b^2-(p-2)^2\Big]~,
\ee
in agreement with~\eqref{c VOAN4 0}, with $\chi(\CN_4)=2$ and $\CK^2=-(p-2)^2/p$. The mirror cap has the same central charge. By~\eqref{weight additivity}, the total highest weight in the branch labelled by $\mathfrak{m}$ is
\be\label{eq.Fp.branch-weight}
    \sum_{i=1}^{2}\Delta^{(i)}\big(a^{(i)}(a,\mathfrak m)\big)
    =\Delta_\partial(a)+\frac{\mathfrak m^2}{p}~,\qquad
    \Delta_\partial(a)=\frac1p\left(\frac{Q_b^2}{4}+\sigma^2-\frac{(p-2)^2}{4}\right)~,
\ee
so that the module $\mathcal M_{a,\rho}$ of~\eqref{Mas} has the character
\be\label{eq.Fp.character}
    \chi_{a,\rho}(\q)=\frac{\q^{\sigma^2/p}}{\eta(\q)^2}\sum_{\mathfrak m\in\rho}\q^{\mathfrak m^2/p}~,
\ee
where $\eta(\q)$ denotes $\eta(\tau)$ for $\q=e^{2\pi i\tau}$. Its conformal weights are
\be\label{Lp1 weights}
    \Delta\;\in\;\Delta_\partial(a)+\frac{\mathfrak m^2}{p}+\Z_{\geq0}~,\qquad \mathfrak m\in\rho~.
\ee
The lowest weight in the sector $\rho$ is attained by the representative $\mathfrak m_0\in\rho$ of smallest absolute value, and the weights modulo $1$, relative to the vacuum, are $\delta(\rho)\equiv\frac1p(\mathfrak m^2-\mathfrak m_{\rm vac}^2)$ mod $1$. The gluing measure~\eqref{gluing Op} is
\be\label{eq.Fp.measure}
    \mu_{L(p,1)_b}(a,\rho)=(-1)^{2\mathfrak m}\;4\,\sinh\!\Big[\frac{\pi}{p}\big(2b\sigma+2i\,\mathfrak m\big)\Big]\,
\sinh\!\Big[\frac{\pi}{p}\Big(\frac{2\sigma}{b}+2i\,\mathfrak m\Big)\Big]~.
\ee
Here $\mathfrak m$ can be any representative of $\rho$. The chiral algebra is the algebra $\CA_p=\bigoplus_{\lambda\in2\Z_{\geq0}}\CX_\lambda$ of~\eqref{Ap}, with $h(\CX_\lambda)=\frac p4\lambda(\lambda+2)-\lambda$, and its first summand beyond ${\rm Vir}_{b_1}\otimes{\rm Vir}_{b_2}$ has weight $h(\CX_2)=2p-2$.

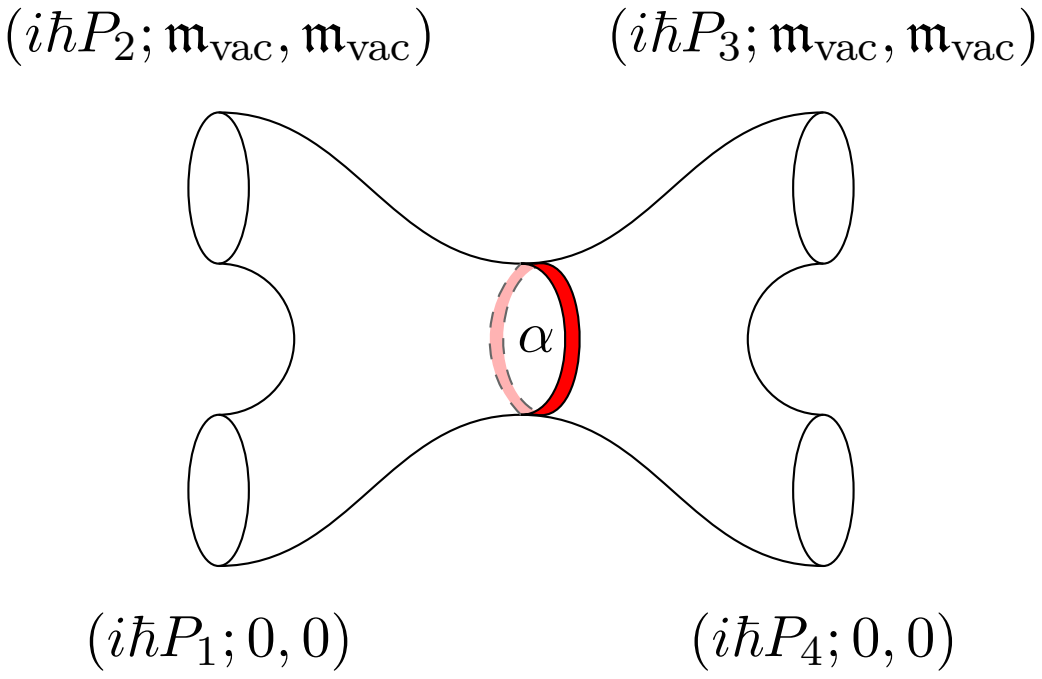
\begin{figure}[h!]
\begin{center}
\centering
\begin{tikzpicture}[scale=1]
\draw(-2,1) circle[x radius=0.2, y radius=0.5];
\draw(-2,-1) circle[x radius=0.2, y radius=0.5];
\draw(-2,0.5) to [out=0,in=90] (-1.5,0) to [out=270,in=0] (-2,-0.5);
\draw(-2,1.5) to[out=0,in=180] (0,0.5);
\draw(-2,-1.5) to[out=0,in=180] (0,-0.5);

\fill[red!30!white] (0,-0.5) to[out=135,in=225] (0,0.5)
to (0.17,0.5) to[out=190,in=170] (0.17,-0.5) --cycle;
\draw[dashed,color=black!60!white](0,-0.5) to[out=135,in=225] (0,0.5)
to (0.17,0.5) to[out=190,in=170] (0.17,-0.5) --cycle;
\fill[red](0,-0.5) to[out=0,in=0] (0,0.5)
to (0.1,0.5) to[out=10,in=-10] (0.1,-0.5 ) --cycle;
\draw(0,-0.5) to[out=0,in=0] (0,0.5)
to (0.1,0.5) to[out=10,in=-10] (0.1,-0.5) --cycle;

\draw(2,1) circle[x radius=0.2, y radius=0.5];
\draw(2,-1) circle[x radius=0.2, y radius=0.5];
\draw(2,0.5) to [out=180,in=90] (1.5,0) to [out=270,in=180] (2,-0.5);
\draw(2,1.5) to[out=180,in=0] (0,0.5);
\draw(2,-1.5) to[out=180,in=0] (0,-0.5);

\node at ($(-2,-2)$) {$(i\hbar P_1;0,0)$};
\node at ($(-2,2)$) {$(i\hbar P_2;\mathfrak m_{\rm vac},\mathfrak m_{\rm vac})$};
\node at ($(2,2)$) {$(i\hbar P_3;\mathfrak m_{\rm vac},\mathfrak m_{\rm vac})$};
\node at ($(2,-2)$) {$(i\hbar P_4;0,0)$};
\node at ($(0.1,0)$) {$\alpha$};

\end{tikzpicture}
\end{center}
\caption{\label{fig:4ptPants}The two trinions of $T[\CC_{0,4}]$ with the external backgrounds~\eqref{external legs}. The internal leg $\alpha$ is a side leg of both trinions.}
\end{figure}

\medskip\noindent
{\bf Correlators.} Write $\alpha_P(u,u')=(i\hbar P;u,u')$ and $\alpha_P(u)=\alpha_P(u,u)$. We choose the external backgrounds so that the fundamental hypermultiplets carry only the gauge flux. In the channel of~\eqref{CFT:4pt}, legs $2$ and $3$ occupy the middle positions of the two trinions. Their fluxes cancel the shift $-\CK/2$ in~\eqref{CFT:weights3}, as shown in figure~\ref{fig:4ptPants}. Thus
\be\label{external legs}
    \alpha_j=\alpha_{P_j}(\mathfrak m_j)~,\qquad(\mathfrak m_1,\mathfrak m_2,\mathfrak m_3,\mathfrak m_4)=(0,\mathfrak m_{\rm vac},\mathfrak m_{\rm vac},0)~,\qquad\mathfrak m_{\rm vac}=\tfrac{p-2}{2}~.
\ee
The labels are attached to the punctures and are carried along when the punctures are permuted. In particular, changing channel does not reassign the fluxes. For the torus the same cancellation selects $\alpha_e=\alpha_P(\mathfrak m_{\rm vac})$.

In the $s$-channel for the external fields~\eqref{external legs}, the selection rule~\eqref{CFT:selection} requires $\mathfrak m,\mathfrak m'\in\Z$ on the internal leg $\alpha=\alpha_\sigma(\mathfrak m,\mathfrak m')$. Expanding the two wavefunctions in~\eqref{eq.Fp.Z++--} gives
\be\label{eq.Fp.4pt}
\begin{aligned}
    \mathcal{Z}_{\mathbb F_p}\big[T[\CC_{0,4}]\big]&=\big\langle V_{\alpha_1}(0)V_{\alpha_2}(\q)V_{\alpha_3}(1)V_{\alpha_4}(\infty)\big\rangle\\
    &=\frac12\sum_{\nu\in\Z_p}\int_\R d\sigma\sum_{\mathfrak m,\mathfrak m'\in\rho_\nu}\varpi_{\mathbb F_p}(\alpha)\prod_{i=1}^{2}\CF^{(i)}_{\mathfrak m}(a;\q)\,\CF^{(i)}_{\mathfrak m'}(a;\b\q)~.
\end{aligned}
\ee
Here $\varpi_{\mathbb F_p}$ is the fixed-flux density of~\eqref{eq.sewing.densities}. The local momenta of all five legs follow from~\eqref{bdy frame}. By~\eqref{weight additivity} the holomorphic product starts at $\q^{\Delta_\alpha-\Delta_{\alpha_1}-\Delta_{\alpha_2}}$ with coefficient one. The relative coefficients of the different fluxes come from the edge factors in $\mathsf C$ and $1/\mathsf B$. Summing at fixed $\rho_\nu$ gives a block of $\CA_p$ and its reflection. For the torus the internal flux occurs twice in the same trinion, so that~\eqref{CFT:selection} allows all $2p$ sectors. The corresponding expansion is~\eqref{CFT:torus 1pt}.

We will now describe in detail the cases $p=1$ and $p=2$, where we can identify both the extended modules assembled by the flux sums and the structure constants.

\subsection{\texorpdfstring{$\mathbb{F}_1$}{F1}: Liouville theory and the Urod algebra}\label{sec.F1}

For $p=1$ the boundary is $S^3_b$. There are two sectors, $\mathfrak m,\mathfrak m'\in\Z$ for $SU(2)$ and
$\mathfrak m,\mathfrak m'\in\Z+\tfrac12$ for $w_2\ne0$. The vacuum lies in the latter, with $\mathfrak m_{\rm vac}=-\tfrac12$. The boundary measure~\eqref{eq.Fp.measure} is $(-1)^{2\mathfrak m}\mu_{S^3_b}(a)$, where
\be\label{eq.S3.multiplets F1}
    \mu_{S^3_b}(a)=Z^{\oneloop}_{S^3_b,\rm vec}(a)
       =4\sinh(2\pi b\sigma)\sinh(2\pi b^{-1}\sigma)~.
\ee
The two matter contents select, respectively, a sphere matrix element and a torus trace in the same Urod modules.

\medskip\noindent
{\bf Conformal blocks and cap partition functions.} In the ordering of~\eqref{eq.Fp.bell},
\be\label{eq.F1.local-data}
    b_1=\sqrt{b^2-1}~,\qquad b_2=\frac{b}{\sqrt{1-b^2}}~,\qquad
    \hbar_1=\frac{\hbar}{b}\sqrt{b^2-1}~,\qquad\hbar_2=\hbar\sqrt{1-b^2}~.
\ee
For generic $b$, the two Virasoro algebras of the fixed points embed as~\cite{Bershtein:2013oka}
\be\label{eq.F1.VOA}
    \mathrm{Vir}_{b_1}\otimes\mathrm{Vir}_{b_2}\subset\CA_1\cong\CU\otimes\mathrm{Vir}_b~,\qquad c_{\CU}=-5~,\qquad c_{\CA_1}=-5+(1+6Q_b^2)~.
\ee
The Urod algebra $\CU$ is the lattice vertex algebra $V_{\sqrt2\mathbb{Z}}$ with a modified stress tensor. A useful realisation is
\be\label{eq.F1.urod-stress}
    \varphi(z)\varphi(w)\sim\log(z-w)~,\qquad E_+(z)={:}e^{\sqrt2\varphi(z)}{:}~,\qquad T_{\CU}=\frac{1}{2}{:}(\partial\varphi)^2{:}+\frac{1}{\sqrt2}\partial^2\varphi+\partial^2E_+~.
\ee
Writing $\mathscr F_\xi$ for the Heisenberg Fock module of momentum $\xi$, the two Urod modules and the weights of their Fock highest-weight vectors are
\be\label{eq.F1.urod-modules}
    \CU_0=\bigoplus_{n\in\mathbb{Z}}\mathscr F_{\sqrt2n}~,\qquad\CU_1=\bigoplus_{n\in\mathbb{Z}+\frac12}\mathscr F_{\sqrt2n}~,\qquad h(v_{\sqrt2n})=n(n-1)~.
\ee
The lowest state of $\CU_1$ is $w\equiv v_{1/\sqrt2}$, of weight $-\frac14$, and the lowest subspace of $\CU_0$ is spanned by $v_0$ and $v_{\sqrt2}$, of weight $0$.

The embedding~\eqref{eq.F1.VOA} was found by Bershtein, Feigin and Litvinov as the representation-theoretic content of the blow-up equations of Nakajima and Yoshioka~\cite{Nakajima:2003pg, Nakajima:2005fg, Bershtein:2013oka}. The two Virasoro algebras at the parameters~\eqref{eq.F1.local-data}, with $b_1^{-2}+b_2^2=-1$, are coupled into the product of a single Virasoro algebra at the global parameter $b$ and of the auxiliary algebra $\CU$, which does not depend on $b$. In~\eqref{eq.F1.urod-stress}, the first two terms of $T_\CU$ are the stress tensor of a free boson with background charge $\frac1{\sqrt2}$, of central charge $1-12\cdot\frac12=-5$, for which the exponential $E_+$ has weight $\frac12\cdot2-\sqrt2\cdot\frac1{\sqrt2}=0$. The last term, $\partial^2E_+$, is a weight-two field which does not change the central charge, but which makes the stress tensor non-diagonal on the Fock modules. The modules $\CU_0$ and $\CU_1$ then correspond to the two blow-up equations, for even and odd values of $c_1(E)\cdot E$ on the exceptional curve, and their characters are the theta functions of~\eqref{eq.F1.urod-character} below. The Urod algebras were later generalised to the $W$-algebras of any simply-laced type by Arakawa, Creutzig and Feigin~\cite{ArakawaCreutzigFeigin:2020}, who used them to construct the translation functors relating $W$-algebras at shifted levels. The blow-up relations of conformal blocks also give the bilinear equations on Painlev\'e $\tau$-functions~\cite{Bershtein:2014qma}.

Let $\mathcal V_P^{(b_i)}$ denote the Virasoro module of weight $\frac14(b_i+b_i^{-1})^2+P^2$. The integral-flux module has two descriptions, one as a module of $\CU\otimes{\rm Vir}_b$ and the other as a sum of modules of $\mathrm{Vir}_{b_1}\otimes{\rm Vir}_{b_2}$:%
\footnote{The half-integral fluxes give $\mathcal M_{a,[\frac12]}=\CU_0\otimes\mathcal V_\sigma$, as discussed in example~(a) of subsection~\ref{subsec:corner-examples}.}
\be\label{eq.F1.moduledecomp}
\begin{split}
    \mathcal M_{a,[0]}&=\CU_1\otimes\mathcal{V}_\sigma
        =\bigoplus_{\mathfrak{m}\in\mathbb{Z}}\mathcal W_{\mathfrak m}(a)~,\qquad\mathcal W_{\mathfrak m}(a)\equiv
        \mathcal{V}^{(b_1)}_{\sigma^{(1)}_{\mathfrak m}}\otimes
        \mathcal{V}^{(b_2)}_{\sigma^{(2)}_{\mathfrak m}}~,\qquad \sigma^{(i)}=\frac{\hbar}{\hbar_i}\,\sigma~,\\
    \sigma^{(1)}_{\mathfrak m}&=\sigma^{(1)}+i\mathfrak{m}/b_1~,\qquad \sigma^{(2)}_{\mathfrak m}=\sigma^{(2)}+i\mathfrak{m}b_2~.
\end{split}
\ee
Indeed, $a^{(1)}=i\hbar_1(\sigma^{(1)}+i\mathfrak{m}/b_1)=a-\epsilon_2\mathfrak{m}$ and $a^{(2)}=i\hbar_2(\sigma^{(2)}+i\mathfrak{m}b_2)=a-\epsilon_1\mathfrak{m}$, as in table~\ref{tab.Fp.equivpar}. The branching relation~\eqref{eq.F1.moduledecomp}, together with its counterpart for $\CM_{a,[\frac12]}$, is the representation-theoretic version of the blow-up formulas of~\cite{Nakajima:2003pg}.
Specialising~\eqref{eq.Fp.branch-weight} gives
\be\label{eq.F1.branch-weight}
    \sum_{i=1}^{2}\Delta^{(i)}\big(a^{(i)}(a,\mathfrak m)\big)=\Delta_\sigma-\frac14+\mathfrak{m}^2~.
\ee
The constant $-\frac14$ is the lowest Urod weight in $\CU_1$, and the remaining shift reproduces the classical flux power $\q^{\mathfrak{m}^2}$. 

For the $N_f=4$ sphere four-point function, the hypermultiplet masses also specify which components of the external modules of $\CA_1$ appear. We obtain their momenta in each Virasoro factor from the mass dictionary at the fixed point $p_v^{(i)}$,
\be\label{eq.F1.local-mass-dictionary}
\begin{split}
        m_{1,2}&=\frac{\epsilon_+^{(i)}}{2}+i\hbar_i\big(P_2^{(i)}\pm P_1^{(i)}\big)~,\qquad m_{3,4}=\frac{\epsilon_+^{(i)}}{2}+i\hbar_i\big(P_3^{(i)}\pm P_4^{(i)}\big)~.
\end{split}
\ee
The masses $m_f$ are the same at every fixed point, while the external Virasoro momenta $P_j^{(i)}$ depend on the local equivariant parameters. Comparing with~\eqref{eq.mass dictionary} gives
\be\label{eq.F1.external-patches}
    P_j^{(1)}=\frac{bP_j}{\sqrt{b^2-1}}-\frac{is_j}{b_1}~,\qquad P_j^{(2)}=\frac{P_j}{\sqrt{1-b^2}}-is_j b_2~,\qquad    s_j=-\mathfrak m_j~.
\ee
Here $s_j$ denotes the negative of the external flux in~\eqref{external legs}. The shifts occur only for $P_2$ and $P_3$, which involve sums of masses with the local rotational shift subtracted. By~\eqref{external legs}, the legs $\alpha_{1,4}$ lie in the $SU(2)$ sector, on the lowest state $w$ of $\CU_1$ at $0$ and the dual ground-state functional $w^\vee$ at $\infty$, normalised by $\langle w^\vee|w\rangle=1$, while the legs $\alpha_{2,3}$ lie in the sector of the vacuum. Their Urod components are
\be\label{eq.F1.external-primaries}
    u_P^+=v_0+\Big(1+\frac{2iP}{Q_b}\Big)v_{\sqrt2}~,\qquad Y(u_P^+,z)=1+\Big(1+\frac{2iP}{Q_b}\Big)E_+(z)~,
\ee
and $u_P^+\otimes |P\rangle$ is a simultaneous highest-weight vector of $\mathrm{Vir}_{b_1}$ and $\mathrm{Vir}_{b_2}$ with momenta~\eqref{eq.F1.external-patches}. Here $|P\rangle$ is the highest-weight vector of $\mathcal V_P$. By the first equality in~\eqref{eq.F1.moduledecomp} the chiral four-point block factorises,
\be\label{eq.F1.block-factorization}
    \CF_{\CA_1,[0]}(\sigma;\q)=\langle w^\vee|Y(u_{P_3}^+,1)\,Y(u_{P_2}^+,\q)|w\rangle\;\CF(\sigma;\q).
\ee
Moreover, since every term which contains $E_+$ raises the bosonic momentum, and has a vanishing matrix element between $w$ and $w^\vee$, the Urod matrix element is equal to one, and
\begin{equation}
    \CF_{\CA_1,[0]}(\sigma;\q)=\CF(\sigma;\q).
\end{equation}

On the other hand, the second equality of~\eqref{eq.F1.moduledecomp} gives
\be\label{eq.F1.branch-block}
    \begin{aligned}
    \CF_{\CA_1,[0]}(\sigma;\q)
    &=\q^{\Delta_\sigma-\Delta_{P_1}-\Delta_{P_2}}\\
      &\quad\times\sum_{\mathfrak{m}\in\mathbb{Z}}\Gamma_{\mathfrak{m}}(\sigma;\boldsymbol{P})\,
      \q^{\mathfrak{m}^2}\,\widehat{\CF}^{(1)}_{\mathfrak{m}}(a;\q)\,\widehat{\CF}^{(2)}_{\mathfrak{m}}(a;\q)~,
      \qquad\Gamma_0=1~,
    \end{aligned}
\ee
where $\widehat{\CF}^{(i)}_{\mathfrak{m}}(a;\q)=1+\mathcal{O}(\q)$ are the Virasoro series at the fixed points (the blocks $\CF^{(i)}_{\mathfrak m}$ of~\eqref{CFT:4pt} with their leading powers of $\q$ removed), with the external momenta~\eqref{eq.F1.external-patches}. The coefficients $\Gamma_{\mathfrak m}$ are products of three-point matrix elements of the decomposition, divided by the norms of the internal states. In the gauge theory, they are the ratios of the edge factors~\eqref{oneloop orbifold}. In this form, the four-flavour blow-up formula reads~\cite{Nakajima:2003pg, Bershtein:2013oka, Jeong:2020uxz}
\be\label{eq.F1.unity-blow-up}
    \Psi_{D(\CO(-1))}(a,[0];\q)=\sum_{\mathfrak{m}\in\mathbb{Z}}\mathcal{I}_1(a,\mathfrak{m};\q)=\Psi_{\C^2}(a;\q)~.
\ee
The same identity holds for the reflected wavefunction. In the integral sector the zero-flux term has the Dirichlet determinant of $\C^2$, since $p=1$ and $E_0=E_1=1$. The other fluxes enter through the coefficients $\Gamma_{\mathfrak m}$ in \eqref{eq.F1.branch-block}. Thus~\eqref{eq.S4.capblocks} gives
\be\label{eq.F1.capblocks}
\begin{aligned}
    \Psi_{D(\CO(-1))}(a,[0];\q)&= Z^{\oneloop}_{\C^2}(a;\boldsymbol m)\,\CF(\sigma;\q)~,\\
    \t\Psi_{D(\CO(-1))}(a,[0];\b\q)&= \t Z^{\oneloop}_{\C^2}(a;\boldsymbol m)\,\CF(\sigma;\b\q)~.
\end{aligned}
\ee

\medskip\noindent
{\bf Compact partition function, Liouville correlator and spectrum.} The boundary pairing identifies $\sigma$ on the two caps. Restricting to $\sigma\geq0$ implements the Weyl reflection, and the channel space of the $SU(2)$ sector is diagonal,
\be\label{eq.F1.channel-spectrum}
    \mathscr H^{(1)}_{\rm channel}=\int^\oplus_{\R_{\geq 0}}d\sigma\;\;\mathcal M_{a,[0]}\otimes\overline{\mathcal M_{a,[0]}}~.
\ee
In the branching decomposition,
\be\label{eq.F1.independent-fluxes}
    \mathcal M_{a,[0]}\otimes\overline{\mathcal M_{a,[0]}}=\bigoplus_{\mathfrak{m},\mathfrak{m}'\in\mathbb{Z}}\mathcal W_{\mathfrak m}(a)\otimes\overline{\mathcal W}_{\mathfrak m'}(a)~.
\ee
The two fluxes are independent even though the extended modules are paired diagonally. To fix the overall coefficient of the
extended block we can use its $\mathfrak m=\mathfrak m'=0$ term. For $u,u'\in\{-\tfrac12,\tfrac12\}$,
\be\label{eq.F1.trinion}
\begin{aligned}
    \mathsf C_{\mathbb F_1}\big(\alpha_{P_1}(0),\alpha_{P_2}(u,u'),\alpha_{P_3}(0)\big)&=\mathsf C_{S^4}(P_1,P_2,P_3)~,\\
    \mathsf B_{\mathbb F_1}\big(\alpha_P(0)\big)&=\mathsf B_{S^4}(P)~.
\end{aligned}
\ee
Indeed, the hypermultiplet flux on the first cap is $u+\tfrac12$, and its conjugate on the second cap is $\tfrac12-u'$. Both are either $0$ or $1$, so all four edge factors on each cap are trivial.

The middle leg itself has a different two-point coefficient. In units of $\hbar$, $E_{-1}(x)=1/x$ and $E_2(x)=1/(x-Q_b)$ by~\eqref{app:eq:recursion}. Substitution in~\eqref{app:eq:Zvec} gives
\be\label{eq.F1.urod-norm}
    \frac{\mathsf B_{S^4}(P)}{\mathsf B_{\mathbb F_1}\big(\alpha_P(u,u')\big)}=-\frac{uu'}{(iP)^2}~.
\ee
This dependence on $P$ has a simple Urod interpretation. With $\langle v_0,v_0\rangle=1$, invariance of the bilinear form for~\eqref{eq.F1.urod-stress} gives $\langle v_0,v_{\sqrt2}\rangle=-\tfrac12$ and $\langle v_{\sqrt2},v_{\sqrt2}\rangle=0$. For $u=u'=-\tfrac12$, the vectors $u_P^+$ and $u_{-P}^+$ have norms $-2iP/Q_b$ and $+2iP/Q_b$, respectively. Thus~\eqref{eq.F1.urod-norm} gives
\begin{equation}
    \frac{\mathsf B_{\mathbb F_1}(\alpha_P(-\tfrac12))}{\mathsf B_{S^4}(P)}=4P^2=Q_b^2\,\langle u_P^+,u_P^+\rangle\langle u_{-P}^+,u_{-P}^+\rangle~.
\end{equation}
Equivalently, for $u=u'=-\tfrac12$ the negative root in~\eqref{app:eq:Zvec} contributes $-\Upsilon_b(Q_b+2iP)/(2iP)$. The extra rational factor relative to the DOZZ leg on $S^4$ accounts for the Urod norm.

For the legs~\eqref{external legs} we obtain
\be\label{eq.F1.pert-density}
    \varpi_{\mathbb F_1}\big(\alpha_\sigma(0)\big)=\frac{\mathsf C_{S^4}(P_1,P_2,\sigma)\,\mathsf C_{S^4}(\sigma,P_3,P_4)}{\mathsf B_{S^4}(\sigma)}=\varpi_{S^4}(\sigma)~.
\ee
Together with~\eqref{eq.F1.capblocks}, this gives
\be\label{eq.F1.full-sewing}
    \mathcal{Z}_{\mathbb F_1}\big[T[\CC_{0,4}]\big]=\int_0^\infty d\sigma\;\varpi_{S^4}(\sigma)\,\CF(\sigma;\q)\,\CF(\sigma;\b\q)=\mathcal{Z}_{S^4}\big[T[\CC_{0,4}]\big]~.
\ee
The equality holds for these components because the Urod matrix element in~\eqref{eq.F1.block-factorization} is one. The Urod module is still present in the intermediate channel.

\medskip\noindent
{\bf The torus one-point function.} For $m=\epsilon_+/2+i\hbar P$ the external field is $V_{\alpha_P(-1/2)}$. Its local momenta are 
\be\label{eq.F1.torus-local-momenta}
    P^{(1)}=\frac{bP}{\sqrt{b^2-1}}-\frac{i}{2b_1}~,\qquad P^{(2)}=\frac{P}{\sqrt{1-b^2}}-\frac{ib_2}{2}~,
\ee
and likewise at the mirror fixed points. The Urod component is $u_P^+$. For each internal module $\mathcal V_\sigma$, let $\mathcal Y_P$ denote the Virasoro chiral vertex operator from this module to itself, normalised by $\langle\sigma|\mathcal Y_P(1)|\sigma\rangle=1$. This fixes the leading coefficient of the block. The full three-point coefficient is supplied by the trinion. In the notation of~\eqref{eq.S4.block},
\be\label{eq.F1.torus-block}
    \CB(\sigma;\q)={\rm Tr}_{\mathcal V_\sigma}\!\left(\q^{L_0-c(b)/24}\mathcal Y_P(1)\right)~.
\ee
In a torus trace, the Urod modules propagate around the cycle. Since $E_+$ changes the bosonic momentum, its trace vanishes, and
\be\label{eq.F1.urod-character}
    {\rm Tr}_{\CU_j}\big(\q^{L_0-c_\CU/24}\,Y(u_P^+,1)\big)=\chi_{\CU_j}(\q)~,\qquad\quad \chi_{\CU_1}(\q)=\frac{\vartheta_3(2\tau)}{\eta(\tau)}~,\qquad \chi_{\CU_0}(\q)=\frac{\vartheta_2(2\tau)}{\eta(\tau)}~.
\ee
For instance, $\chi_{\CU_1}(\q)=\q^{-1/24}(\q;\q)_\infty^{-1}\sum_{\mathfrak m\in\Z}\q^{\mathfrak m^2}$, in agreement with~\eqref{eq.Fp.character}. It follows that the torus blocks of $\CA_1$ factorise as
\be\label{eq.F1.torus-factorization}
    \CB_{\CA_1,\rho}(\sigma;\q)=\chi_{\CU_{j(\rho)}}(\q)\,\CB(\sigma;\q)~,\qquad j([0])=1~,\quad j([\tfrac12])=0~.
\ee
On the sphere, the Urod matrix element~\eqref{eq.F1.block-factorization} is equal to one, while on the torus the same insertion gives the full character of the Urod module.

The common coefficient of the two products of traces is fixed by the integral sector at zero flux. With $M=m/\hbar$,
\be\label{eq.F1.torus-density}
    \varpi_{\mathbb F_1,{\rm tor}}\big(\alpha_\sigma(0)\big)=\frac{\mathsf C_{S^4}(\sigma,P,\sigma)}{\mathsf B_{S^4}(\sigma)}=\varpi_{S^4,{\rm tor}}(\sigma)~.
\ee
One can check the relative sign directly in the half-integral sector. For its two lowest fluxes $u,u'=\pm\tfrac12$,
\eqref{CFT:C3} and~\eqref{eq.F1.urod-norm} give
\be\label{eq.F1.torus-lowest}
    \frac{\varpi_{\mathbb F_1,{\rm tor}}\big(\alpha_\sigma(u,u')\big)}{\varpi_{S^4,{\rm tor}}(\sigma)}=\left(1-\frac{uM}{i\sigma}\right)\left(1-\frac{u'M}{i\sigma}\right)~.
\ee
The minus sign in the vector determinant cancels against the sign of the conjugate hypermultiplet edge factor. Summing over $u,u'$ gives $4$, the square of the ground-state multiplicity of $\CU_0$. With the traces~\eqref{eq.F1.torus-factorization} this yields
\be\label{eq.F1.torus-correlator}
    \mathcal{Z}_{\mathbb F_1}\big[T[\CC_{1,1}]\big]=\Big(\big|\chi_{\CU_1}(\q)\big|^2+\big|\chi_{\CU_0}(\q)\big|^2\Big)\langle V_P\rangle_{{\rm L},T^2}~,
\ee
where the Liouville one-point function is~\eqref{eq.S4.torus}. The first and second terms come from the integral and half-integral sectors, respectively. We thus recover
\be\label{eq.F1.CFT}
{\rm CFT}[\mathbb F_1]\simeq {\rm Liouville}_b\otimes{\rm Urod}_{\rm diag}~,\qquad \mathscr H_{{\rm Urod}_{\rm diag}}=\bigoplus_{j=0,1}\CU_j\otimes\overline{\CU_j}~,
\ee
the product of Liouville theory and of the diagonal rational theory of the two Urod modules, whose torus partition function $\big(|\vartheta_3(2\tau)|^2+|\vartheta_2(2\tau)|^2\big)/|\eta(\tau)|^2$ is modular invariant. The $SU(2)$ partition function alone, $|\chi_{\CU_1}|^2\langle V_P\rangle_{{\rm L},T^2}$, does not transform covariantly by itself under $S$, since it is one component of the partition vector of $\mathbf{CFT}[\mathbb F_1]$, as we explain in subsection~\ref{CFT:subsec forms}.

\subsection{\texorpdfstring{$\mathbb{F}_2$}{F2}: super-Liouville theory and a free fermion}\label{sec.F2}

For $p=2$, $\CN_4=D(\CO(-2))$ is a truncation of the resolved $A_1$ singularity, and its boundary is $L(2,1)=\mathbb{RP}^3$. Since $\CK=0$, $\CN_4$ is spin and $\mathfrak m_{\rm vac}=0$. The four flux sectors are $\mathfrak m\in\{0,\frac12,1,\frac32\}$ mod $2$, which form the group $\Z_4$, with spins $\frac12\mathfrak m^2$ mod $1$.
\begin{itemize}
    \item $\mathfrak m=0$ and $\mathfrak m=1$ are the $SU(2)$ bundles, with the central holonomies $(-1)^\nu\mathbf{1}$, $\nu=0,1$, on $\mathbb{RP}^3$. The fluxes lie in $\rho_\nu=[\nu]=2\Z+\nu$;
    \item $\mathfrak m=\pm\frac12$ are the $SO(3)$ bundles with $w_2\neq0$, of spin $\frac18$.
\end{itemize}
Both $SU(2)$ holonomies have $r=2\nu=0$ mod $2$, so that~\eqref{eq.Fp.measure} gives the same measure for both of them, while the sectors with $w_2\neq0$ have $r=1$,
\be\label{eq.F2.boundary-density}
\begin{split}
    \mu_{L(2,1)_b}(a,\rho)&=4\sinh(\pi b\sigma)\sinh(\pi b^{-1}\sigma)\quad\text{for}~\mathfrak m\in\Z~,\\
    \mu_{L(2,1)_b}(a,\rho)&=4\cosh(\pi b\sigma)\cosh(\pi b^{-1}\sigma)\quad\text{for}~\mathfrak m\in\Z+\tfrac12~.
\end{split}
\ee
These are the boundary measures in the Neveu--Schwarz (NS) and Ramond sectors, respectively. Together with the two Dirichlet vector determinants they give $1/\mathsf B_{\mathbb F_2}$ by~\eqref{CFT:B2}. In the two NS sectors the central holonomy acts trivially on the adjoint, whereas a fundamental hypermultiplet acquires the sign $(-1)^\nu$. This distinguishes the two four-flavour determinants.

\medskip\noindent
{\bf Conformal blocks and cap partition functions.} In the ordering of~\eqref{eq.Fp.bell}, the two fixed points have the parameters
\be\label{eq.F2.local-data}
    b_1=\sqrt{\frac{b^2-1}{2}}~,\qquad b_2=\sqrt{\frac{2b^2}{1-b^2}}~,\qquad\hbar_1=\frac{\hbar}{b}\sqrt{2b^2-2}~,\qquad\hbar_2=\hbar\sqrt{2-2b^2}~.
\ee
For generic parameters, the two Virasoro algebras embed into the graded tensor product~\cite{Lashkevich:1993fz, Belavin:2011pp, Bonelli:2011jx, Bonelli:2011kv, Ito:2011mw}
\be\label{eq.F2.VOA}
    \mathrm{Vir}_{b_1}\otimes\mathrm{Vir}_{b_2}\subset\mathsf{F}\otimes\mathrm{SVir}_b~,\qquad T^{(1)}+T^{(2)}=T_\chi+T_\mathrm{SL}~.
\ee
Here $\mathsf{F}$ is a free Majorana fermion, with $\chi(z)\chi(w)\sim(z-w)^{-1}$ and $c_\chi=\frac12$, which is independent of the super-Liouville supercurrent and its descendants. The central charges are
\be\label{eq.F2.centralcharge}
    c_\mathrm{SL}=\frac32+3Q_b^2~,\qquad c^{(2)}=c_\chi+c_\mathrm{SL}=2+3Q_b^2=c(b_1)+c(b_2)~.
\ee
Here ${\rm SVir}_b$ is the $\CN=1$ super-Virasoro algebra, generated by the stress tensor $T$ and by a weight-$\frac32$ supercurrent $G$, with the modes $G_r$, $r\in\Z+\frac12$ in the NS sector and $r\in\Z$ in the Ramond sector, and $\{G_r,G_s\}=2L_{r+s}+\frac{c_{\rm SL}}{3}(r^2-\frac14)\delta_{r+s,0}$. It is the chiral algebra of $\CN=1$ super-Liouville theory, the supersymmetric extension of Liouville theory with a Majorana fermion and the interaction $\mu\,\psi\b\psi\,e^{b\phi}$, which has the continuous spectrum of NS primaries of weights~\eqref{eq.F2.dictionary} below, with $P\in\R$, and of Ramond primaries of weights $\frac18Q_b^2+\frac12P^2+\frac1{16}$. Its structure constants were found in~\cite{Poghossian:1996agj} for the NS sector and in~\cite{Fukuda:2002bv} for the Ramond sector, and the crossing symmetry of its four-point functions was established in~\cite{Belavin:2007gz, Belavin:2007eq}, with the NS blocks computed by the recursion of~\cite{Hadasz:2006sb}. The embedding~\eqref{eq.F2.VOA} is a coset construction of the type found by Lashkevich for the superconformal minimal models~\cite{Lashkevich:1993fz}, and its decomposition into highest-weight vectors is studied in~\cite{Belavin:2011pp, Bershtein:2025gko}. In the AGT correspondence, it relates instantons on the resolved $A_1$ singularity to super-Liouville theory~\cite{Belavin:2011pp, Bonelli:2011jx, Bonelli:2011kv}, in the NS sector, and~\cite{Ito:2011mw} in the Ramond sector.

The algebra $\CA_2$ is the bosonic subalgebra of $\mathsf F\otimes{\rm SVir}_b$, whose summands have $h(\CX_\lambda)=\frac12\lambda^2$. The odd summands $\CX_\lambda$, of half-integer weights, contain the free fermion and the supercurrent. In this subsection, we focus on the bosonic CFT associated with $\mathcal{A}_2$. We will explain in section~\ref{sec.global} how the full fermionic CFT, with chiral algebra $\mathsf F\otimes\mathrm{SVir}_b$, is recovered by a different choice of global structure in four dimensions. In the NS sector, the weights are
\be\label{eq.F2.dictionary}
    \Delta_\sigma^\mathrm{NS}=\frac{Q_b^2}{8}+\frac{\sigma^2}{2}~,\qquad\Delta_{P}^\mathrm{NS}=\frac{Q_b^2}{8}+\frac{P^2}{2}~.
\ee
As we will also see in example~(b) of subsection~\ref{subsec:corner-examples}, the two $SU(2)$ holonomies are the two parity components of the NS module. The extended NS module branches over all the integral fluxes,
\be\label{eq.F2.moduledecomp}
\begin{split}
    \mathsf{F}_\mathrm{NS}\otimes\mathcal{V}_\sigma^\mathrm{NS}
          &=\bigoplus_{\mathfrak{m}\in\mathbb{Z}}\mathcal W_{\mathfrak m}(a)~,\qquad\mathcal W_{\mathfrak m}(a)\equiv\mathcal{V}^{(b_1)}_{\sigma^{(1)}_{\mathfrak m}}\otimes\mathcal{V}^{(b_2)}_{\sigma^{(2)}_{\mathfrak m}}~,\qquad \sigma^{(i)}=\frac{\hbar}{\hbar_i}\,\sigma~,\\
    \sigma^{(1)}_{\mathfrak m}&=\sigma^{(1)}+i\mathfrak{m}/(2b_1)~,\qquad \sigma^{(2)}_{\mathfrak m}=\sigma^{(2)}+i\mathfrak{m}b_2/2~.
\end{split}
\ee
The factors of $\frac12$ in the momentum shifts come from the coefficient $-\mathfrak{m}/2$ of the compact divisor in~\eqref{bdy frame}. Equation~\eqref{eq.Fp.branch-weight} now gives
\be\label{eq.F2.branch-weight}
    \sum_{i=1}^{2}\Delta^{(i)}\big(a^{(i)}(a,\mathfrak m)\big)
      =\Delta_\sigma^\mathrm{NS}+\frac{\mathfrak{m}^2}{2}~.
\ee
Resolving the module at fixed holonomy gives its two subspaces of total fermion parity $(-1)^\nu$,
\be\label{eq.F2.parity-modules}
    \mathcal M_{a,[\nu]}=\big(\mathsf{F}_\mathrm{NS}\otimes\mathcal{V}_\sigma^\mathrm{NS}\big)^{(\nu)}
    =\bigoplus_{\mathfrak{m}\in 2\mathbb{Z}+\nu}\mathcal W_{\mathfrak m}(a)~,\qquad \nu=0,1~.
\ee
Each of them is a module of $\CA_2$, and their sum is the NS module of $\mathsf{F}\otimes\mathrm{SVir}_b$ at fixed $a$, whose odd generators exchange the two subspaces. This is the module~\eqref{VOA modules} of the extension of $\CA_2$ by $\mathsf L={\rm rad}$, where ${\rm rad}\equiv\ker(Q~{\rm mod}~2)$ denotes the radical of the mod-$2$ intersection pairing, which in this case coincides with $H_2(\CN_4,\Z_2)=\Z_2$. We discuss these extensions in detail in section~\ref{sec.global}. The lowest flux powers are $1$ at $\mathfrak{m}=0$, and $\q^{1/2}$ at $\mathfrak{m}=\pm1$.

Since $\epsilon_+^{(i)}=\epsilon_+$ at both fixed points, comparing the local mass dictionary~\eqref{eq.F1.local-mass-dictionary} with~\eqref{eq.mass dictionary} gives
\be\label{eq.F2.external-patches}
    P_j^{(1)}=\frac{bP_j}{\sqrt{2b^2-2}}~,\qquad P_j^{(2)}=\frac{P_j}{\sqrt{2-2b^2}}~,
\ee
in agreement with~\eqref{external legs}, since $\mathfrak m_{\rm vac}=0$. All four external legs are NS fields without flux, with the free fermion in its vacuum, and the auxiliary sphere matrix element of $\mathsf F$ is equal to one, as for the Urod components in the $\mathbb{F}_1$ four-point function. The internal leg runs over the two NS sectors $\nu=0,1$, and the flux sums over $\mathfrak m\in2\Z+\nu$ give the two NS blocks, which propagate the integer (even) and the half-integer (odd) levels of the NS module~\cite{Bonelli:2011kv},
\be\label{eq.F2.NS-blocks}
\begin{split}
    \CF_{\rm e}(\sigma;\q)&=\q^{\Delta_\sigma^\mathrm{NS}-\Delta_{P_1}^\mathrm{NS}-\Delta_{P_2}^\mathrm{NS}}\big(1+\mathcal{O}(\q)\big)~,\\
    \CF_{\rm o}(\sigma;\q)&=\q^{\Delta_\sigma^\mathrm{NS}-\Delta_{P_1}^\mathrm{NS}-\Delta_{P_2}^\mathrm{NS}}\Big(\frac{\q^{1/2}}{2\Delta_\sigma^\mathrm{NS}}+\mathcal{O}(\q^{3/2})\Big)~.
\end{split}
\ee
Writing $\varsigma(0)={\rm e}$ and $\varsigma(1)={\rm o}$, in the basis of the fixed points the blocks read
\be\label{eq.F2.branch-blocks}
    \begin{aligned}
        \CF_{\varsigma(\nu)}(\sigma;\q)&=\q^{\Delta_\sigma^\mathrm{NS}-\Delta_{P_1}^\mathrm{NS}-\Delta_{P_2}^\mathrm{NS}}\\
        &\quad\times\sum_{\mathfrak{m}\in 2\mathbb{Z}+\nu}\Gamma_{\mathfrak{m}}^{(\nu)}(\sigma;\boldsymbol{P})\,\q^{\mathfrak{m}^2/2}\,\widehat{\CF}^{(1)}_{\mathfrak{m}}(a;\q)\,\widehat{\CF}^{(2)}_{\mathfrak{m}}(a;\q)~,
    \end{aligned}
\ee
where the hatted blocks have leading coefficient one and external momenta~\eqref{eq.F2.external-patches}. To fix the relative normalisation of the two sums, write the Dirichlet one-loop determinant at $\mathfrak m\in2\Z+\nu$ as $D^{\rm cone}_\nu(a)\,\mathcal R_{\mathfrak m}$, where $D^{\rm cone}_\nu$ contains the cone factors only and $\mathcal R_{\mathfrak m}$ contains all the edge factors of~\eqref{app:eq:hemi} and~\eqref{app:eq:psi vec}. In particular, $D^{\rm cone}_1$ is common to the two lowest odd fluxes. It excludes their vector edge factors.

In units of $2\hbar$ we have $a/(2\hbar)=i\sigma/2$ and $\epsilon_+/(2\hbar)=Q_b/2$. In these units the relevant edge functions are $E_0=E_{\pm1}=1$, $E_{-2}(x)=1/x$ and $E_2(x)=1/(x-Q_b/2)$. Thus $\mathcal R_0=1$, and only the vector multiplet contributes to the edge factors at $\mathfrak m=\pm1$. For $s=\pm1$ we find
\be\label{eq.F2.edge-sum}
    \mathcal R_s=\frac{4}{(2is\sigma)(Q_b-2is\sigma)}~,\qquad\mathcal R_{+1}+\mathcal R_{-1}=\frac{8}{Q_b^2+4\sigma^2}=\frac{1}{\Delta_\sigma^{\rm NS}}~.
\ee
The odd block in~\eqref{eq.F2.NS-blocks} starts with $1/(2\Delta_\sigma^{\rm NS})$ times its leading monomial. Using the identification of the parity sums with the two blocks in~\eqref{eq.F2.branch-blocks}, we can fix the remaining constant from the leading term. Equation~\eqref{eq.F2.edge-sum} gives twice the leading coefficient of $\CF_{\rm o}$, so each cap supplies a factor of two in the odd channel of the ALE blow-up formula~\cite{Bonelli:2011kv},
\be\label{eq.F2.capblocks}
\begin{aligned}
        \Psi_{D(\CO(-2))}(a,[\nu];\q)&=D^{\rm cone}_\nu(a)\,N_\nu\,\CF_{\varsigma(\nu)}(\sigma;\q)~,\\
    \t\Psi_{D(\CO(-2))}(a,[\nu];\b\q)&=\t D^{\rm cone}_\nu(a)\,N_\nu\,\CF_{\varsigma(\nu)}(\sigma;\b\q)~,\qquad (N_0,N_1)=(1,2)~.
\end{aligned}
\ee
Equivalently, $\mathcal R_{\mathfrak m}=N_\nu\Gamma_{\mathfrak m}^{(\nu)}$ in~\eqref{eq.F2.branch-blocks}. The factor $N_\nu$ converts between two conventions for the chiral blocks and leaves the fields unchanged.

\medskip\noindent
{\bf Structure constants.} The two functions~\eqref{CFT:Upsilon} are related to the functions
\be\label{eq.F2.upsilon-functions}
    \Upsilon_\mathrm{NS}(x)\equiv\Upsilon_b\big(\tfrac x2\big)\,\Upsilon_b\big(\tfrac{x+Q_b}2\big)~,\qquad\Upsilon_\mathrm{R}(x)\equiv\Upsilon_b\big(\tfrac{x+b}2\big)\,\Upsilon_b\big(\tfrac{x+b^{-1}}2\big)~,
\ee
of $\CN=1$ super-Liouville theory. For $x$ measured in units of $2\hbar$, \eqref{CFT:Upsilon} gives $\Upsilon^{[0]}(x)=\Upsilon_{\rm NS}(2x)$ and $\Upsilon^{[1]}(x)=\Upsilon_{\rm R}(2x)$. The class of a weight is the parity of $\mathfrak m_2+s\mathfrak m_1+s'\mathfrak m_3$. For integral fluxes all four classes coincide. The two trinion coefficients needed at the bottom of the even and odd channels are therefore, with $X_0={\rm NS}$ and $X_1={\rm R}$,
\be\label{eq.F2.structure-constants}
\begin{aligned}
    \mathsf C_{\mathbb F_2,\nu}(P_1,P_2,P_3)&\equiv\mathsf C_{\mathbb F_2}\big(\alpha_{P_1}(0),\alpha_{P_2}(0),\alpha_{P_3}(\nu)\big)\\
    &=\prod_{s,s'=\pm1}\frac{1}{\Upsilon_{X_\nu}\big(\tfrac{Q_b}{2}+i(P_2+sP_1+s'P_3)\big)}~.
\end{aligned}
\ee
The same value is obtained with the nonzero flux on the other side leg, or with either of the lowest odd fluxes $\pm1$ on each cap, since the matter edge factors are trivial. The subscript $\mathrm R$ on the functions in $\mathsf C_{\mathbb F_2,1}$ records the class of the hypermultiplet weights. The exchanged module is still NS.

For the lowest NS and Ramond fields,~\eqref{CFT:B2} gives
\be\label{eq.F2.propagators}
    \frac{1}{\mathsf B_{\mathbb F_2}(\alpha_\sigma(u))}=\Upsilon_X(2i\sigma)\,\Upsilon_X(-2i\sigma)~,\qquad
    X=\begin{cases}
    {\rm NS}& u=0~,\\
    {\rm R}& u=\pm\tfrac12~.
   \end{cases}
\ee
For $u,u'=\pm1$ the inverse two-point coefficient is its zero-flux value times $\mathcal R_u\mathcal R_{u'}$. In particular, the vector edge factors in~\eqref{eq.F2.edge-sum} are required by the norms of the two level-$\tfrac12$ primaries of $\mathrm{Vir}_{b_1}\otimes\mathrm{Vir}_{b_2}$.

To pass to the conventional super-Liouville constants, we multiply each lowest field of type $X$ by the contribution of one root, $\Upsilon_X(Q_b+2iP)$, up to the cosmological-constant dependence and a common normalisation~\cite{Poghossian:1996agj,Fukuda:2002bv}. For three NS bottom components this gives the usual even constant from $\mathsf C_{\mathbb F_2,0}$. At flux $\pm1$ the chiral states are linear combinations of $\chi_{-1/2}V$ and $G_{-1/2}V$. In a three-point function with two NS bottom components, only the $G_{-1/2}\b G_{-1/2}V$ component survives, since a single free fermion has vanishing vacuum expectation value. The conventional odd constant has the denominator of $\mathsf C_{\mathbb F_2,1}$, the same three NS leg factors and a coefficient $\pm2i$ in the graded convention. The sign depends on the definition of the superpartner. For two Ramond ground states and one NS field, two weights have each class. Reversing one Ramond flux exchanges the two mixed denominators of~\cite{Fukuda:2002bv}. The fields of definite flux diagonalise $\chi_0G_0$ on the chiral ground states, where $(\chi_0G_0)^2=-P^2/4$. The conventional Ramond fields dressed by the free-fermion spin fields are linear combinations of these two components.

\medskip\noindent
{\bf Compact partition function, super-Liouville correlator and spectrum.} The resolution of the identity~\eqref{resolution identity rho} identifies $\sigma$ and the full sector $\rho=[\nu]$, including the lift $\nu$ of the central holonomy, so that the two parity components are paired at fixed $\nu$, before the sum over $\nu$. The channel space probed by these external fields is
\be\label{eq.F2.channel-pairing}
    \mathscr H_{\mathrm{channel}}^{(2)}=\bigoplus_{\nu=0}^1\;\int^\oplus_{\R_{\geq 0}}d\sigma\;\;\mathcal M_{a,[\nu]}\otimes\overline{\mathcal M_{a,[\nu]}}~,
\ee
and in the decomposition of the fixed points,
\be\label{eq.F2.independent-fluxes}
    \mathcal M_{a,[\nu]}\otimes\overline{\mathcal M_{a,[\nu]}}=\bigoplus_{\mathfrak{m},\mathfrak{m}'\in 2\mathbb{Z}+\nu}\mathcal W_{\mathfrak m}(a)\otimes\overline{\mathcal W}_{\mathfrak m'}(a)~.
\ee
The two fluxes vary independently at fixed parity. Since the free fermion is in its vacuum on all four external legs, the two sectors pair the even blocks with one another and the odd blocks with one another. The measure and the cone factors in~\eqref{eq.F2.capblocks} give
\be\label{eq.F2.pert-density}
\begin{aligned}
    \mu_{L(2,1)_b}(a,[\nu])\,D^{\rm cone}_\nu(a)\,\t D^{\rm cone}_\nu(a)&=\frac{\mathsf C_{\mathbb F_2,\nu}(P_1,P_2,\sigma)\,\mathsf C_{\mathbb F_2,\nu}(\sigma,P_3,P_4)}{\mathsf B_{\mathbb F_2}(\alpha_\sigma(0))}\\
    &=\frac{\Upsilon_{\rm NS}(2i\sigma)\Upsilon_{\rm NS}(-2i\sigma)}{\displaystyle\prod_{f=1}^4\prod_{s=\pm1}\Upsilon_{X_\nu}(m_f/\hbar+is\sigma)}~.
\end{aligned}
\ee
The same zero-flux vector factor occurs for both parities because the roots see trivial holonomy in either sector. Its flux-dependent edge factors have already been included in the two cap sums. The sewing density~\eqref{eq.sewing.densities} is defined at fixed fluxes. After summing the edge factors into the blocks~\eqref{eq.F2.NS-blocks}, we denote the coefficients of the even and odd channels by
\be\label{eq.F2.sewing-kernel}
    \varpi_{\mathbb F_2,\varsigma(\nu)}(\sigma)= N_\nu^2\,\frac{\mathsf C_{\mathbb F_2,\nu}(P_1,P_2,\sigma)\,\mathsf C_{\mathbb F_2,\nu}(\sigma,P_3,P_4)}{\mathsf B_{\mathbb F_2}(\alpha_\sigma(0))}~.
\ee
The two cap factors give $N_1^2=4$ in the odd channel. No further multiplicity is inserted in the propagator. In the conventional graded description this same factor comes from the two odd structure constants and the fermionic sewing sign, $-(\pm2i)^2=4$~\cite{Belavin:2007gz,Belavin:2007eq}. Gluing the two caps, we obtain
\be\label{eq.F2.full-sewing}
\begin{aligned}
    \mathcal{Z}_{\mathbb F_2}\big[T[\CC_{0,4}]\big]&=\int_0^\infty d\sigma\sum_{s\in\{{\rm e},{\rm o}\}}\varpi_{\mathbb F_2,s}(\sigma)\,\CF_s(\sigma;\q)\,\CF_s(\sigma;\b\q)\\
    &=\big\langle V^{\rm NS}_{P_1}(0)V^{\rm NS}_{P_2}(\q)V^{\rm NS}_{P_3}(1)V^{\rm NS}_{P_4}(\infty)\big\rangle_{\rm SL}~,
\end{aligned}
\ee
where $\mathbf 1_{\mathsf F}\otimes V_P^{\rm NS}$ denotes the field $V_{\alpha_P(0)}$ in the normalisation of~\eqref{eq.F2.structure-constants} and~\eqref{eq.F2.propagators}.

\medskip\noindent
{\bf The torus one-point function.}
The insertion with $m=\epsilon_+/2+i\hbar P$ is $V_{\alpha_P(0)}=\mathbf 1_{\mathsf F}\otimes V_P^{\rm NS}$. Its local momenta are given by~\eqref{eq.F2.external-patches}. The free fermion now contributes to the trace. Write $F_\chi$ and $F_{\rm SL}$ for the two fermion numbers modulo two. For the even chiral vertex operator $\mathcal Y_P^{\rm NS}$ we fix the highest-weight matrix element to one, as in~\eqref{eq.F1.torus-block}. Its ordinary and graded traces are
\be\label{eq.F2.torus-SL-blocks}
    \CB_{\rm SL}^{\pm}(\sigma;\q)\equiv{\rm Tr}_{\mathcal V_\sigma^{\rm NS}}\!\left((\pm1)^{F_{\rm SL}}\q^{L_0-c_{\rm SL}/24}\mathcal Y_P^{\rm NS}(1)\right)~.
\ee
The corresponding Majorana characters are
\be\label{eq.F2.fermion-characters}
    \chi_{\mathsf F}^{\pm}(\q)\equiv{\rm Tr}_{\mathsf{F}_\mathrm{NS}}\!\left((\pm1)^{F_\chi}\,\q^{L_0-\frac1{48}}\right)=\q^{-\frac1{48}}\prod_{r=0}^\infty\big(1\pm \q^{r+\frac12}\big)~.
\ee
The sector $\nu$ fixes the eigenvalue $(-1)^\nu$ of the chiral fermion parity $(-1)^F$, with $F=F_\chi+F_\mathrm{SL}$. With the projector $\Pi_\nu\equiv\frac{1}{2}\big[1+(-1)^\nu(-1)^{F_\chi+F_\mathrm{SL}}\big]$, the torus block in the sector $\nu$ is
\be\label{eq.F2.torus-projected-blocks}
\begin{aligned}
    \CB_{\CA_2,[\nu]}(\sigma;\q)&\equiv{\rm Tr}_{\mathsf F_{\rm NS}\otimes\mathcal V_\sigma^{\rm NS}}\left(\Pi_\nu\,\q^{L_0-c^{(2)}/24}\big(\mathbf 1_{\mathsf F}\otimes\mathcal Y_P^{\rm NS}(1)\big)\right)\\
    &=\tfrac12\Big[\chi_{\mathsf F}^+(\q)\,\CB_{\rm SL}^+(\sigma;\q)+(-1)^\nu\chi_{\mathsf F}^-(\q)\,\CB_{\rm SL}^-(\sigma;\q)\Big]~.
\end{aligned}
\ee
These are the traces over the two modules~\eqref{eq.F2.parity-modules}. Their leading terms are
\be\label{eq.F2.torus-leading}
\begin{aligned}
    \CB_{\CA_2,[0]}(\sigma;\q)&=\q^{\sigma^2/2-1/12}\big(1+\mathcal O(\q)\big)~,\\
    \CB_{\CA_2,[1]}(\sigma;\q)&=\q^{\sigma^2/2-1/12}\left[\left(2-\frac{\Delta_P^{\rm NS}}{2\Delta_\sigma^{\rm NS}}\right)\q^{1/2}+\mathcal O(\q^{3/2})\right]~.
\end{aligned}
\ee
At level $\tfrac12$ the free fermion contributes $1$ and the super-Virasoro descendant contributes $1-\Delta_P^{\rm NS}/(2\Delta_\sigma^{\rm NS})$. The same result follows directly from the two charged weights of the trinion. With $M=m/\hbar$ and $\mathcal R_s$ as in~\eqref{eq.F2.edge-sum},
\begin{equation}
    \sum_{s=\pm1}\mathcal R_s\,\frac{(2is\sigma-M)(Q_b-2is\sigma-M)}{4}=2-\frac{\Delta_P^{\rm NS}}{2\Delta_\sigma^{\rm NS}}~,
 \qquad M(Q_b-M)=2\Delta_P^{\rm NS}~.
\end{equation}
The denominator $4$ converts the two linear factors to units of $2\hbar$.

The roots and the adjoint weights see the same holonomy in both NS sectors. Once the edge factors are included in the traces, the common coefficient is the zero-flux density
\be\label{eq.F2.torus-density}
\begin{aligned}
    \varpi_{\mathbb F_2,{\rm tor}}^{\rm NS}(\sigma)&\equiv\frac{\mathsf C_{\mathbb F_2}\big(\alpha_\sigma(0),\alpha_P(0),\alpha_\sigma(0)\big)}{\mathsf B_{\mathbb F_2}(\alpha_\sigma(0))}\\
    &=\frac{\Upsilon_{\rm NS}(2i\sigma)\Upsilon_{\rm NS}(-2i\sigma)}{\Upsilon_{\rm NS}(M)^2\prod_{s=\pm1}\Upsilon_{\rm NS}(M+2is\sigma)}~.
\end{aligned}
\ee
As in~\eqref{eq.S4.torus}, both neutral weights are present. The NS part of~\eqref{CFT:torus 1pt} is therefore
\be\label{eq.F2.torus-correlator}
    \mathcal{Z}_{\mathbb F_2}^{\rm NS}\big[T[\CC_{1,1}]\big]=\int_0^\infty d\sigma\;\varpi_{\mathbb F_2,{\rm tor}}^{\rm NS}(\sigma)\sum_{\nu=0}^1\CB_{\CA_2,[\nu]}(\sigma;\q)\,\CB_{\CA_2,[\nu]}(\sigma;\b\q)~.
\ee
Define the super-Liouville one-point functions by
\be\label{eq.F2.torus-spin-amplitudes}
    \big\langle V_P^{\rm NS}\big\rangle_{{\rm SL},T^2}^{\pm}=\int_0^\infty d\sigma\;\varpi_{\mathbb F_2,{\rm tor}}^{\rm NS}(\sigma)\,\CB_{\rm SL}^{\pm}(\sigma;\q)\,\CB_{\rm SL}^{\pm}(\sigma;\b\q)~.
\ee
On substituting~\eqref{eq.F2.torus-projected-blocks} into~\eqref{eq.F2.torus-correlator}, the cross terms cancel in the sum over $\nu$ and we obtain
\be\label{eq.F2.torus-Majorana-factor}
    \mathcal{Z}_{\mathbb F_2}^{\rm NS}\big[T[\CC_{1,1}]\big]=\frac12\sum_{\eta=\pm}\big|\chi_{\mathsf F}^{\eta}(\q)\big|^2\big\langle V_P^{\rm NS}\big\rangle_{{\rm SL},T^2}^{\eta}~.
\ee
Both traces have NS boundary conditions along the space circle. The $+$ trace is the ordinary trace and the $-$ term in~\eqref{eq.F2.torus-Majorana-factor} includes $(-1)^{F+\b F}$ in the product theory, with the two factors contributing their respective parities, as in~\eqref{F2 spin structures}.

\medskip\noindent
{\bf The Ramond sectors and the bosonic projection.} The theory ${\rm CFT}[\mathbb F_2]$ also contains the two sectors $\mathfrak m\in\pm\frac12+2\Z$, with the Ramond measure of~\eqref{eq.F2.boundary-density}. They are the two components of the Ramond module of $\mathsf F\otimes{\rm SVir}_b$ of definite total parity, whose ground states have weight $\Delta^{\rm NS}_\sigma+\frac18$, that is $\frac1{16}$ from the Ramond ground state of the fermion and $\Delta^{\rm NS}_\sigma+\frac1{16}$ from that of super-Liouville theory. Indeed, by~\eqref{eq.Fp.character},
\be\label{eq.F2.characters}
    \chi_{a,[0]}\pm\chi_{a,[1]}=\frac{\q^{\sigma^2/2}}{\eta(\q)^2}\,\vartheta_{3,4}(\tau)~,\qquad\quad
    \chi_{a,[\frac12]}=\chi_{a,[-\frac12]}=\frac{\q^{\sigma^2/2}}{\eta(\q)^2}\,\frac{\vartheta_2(\tau)}2~,
\ee
with $\vartheta_j$ the Jacobi theta functions. The Ramond ground states of the two modules have $u=\pm\tfrac12$. For $(\alpha_\sigma(u),\alpha_P(0),\alpha_\sigma(u))$ the charged weights $m\pm2a$ have fluxes $\pm2u$, while both neutral weights have flux zero. The edge factors are trivial, and either ground state gives
\be\label{eq.F2.torus-R-density}
    \frac{\mathsf C_{\mathbb F_2}\big(\alpha_\sigma(u),\alpha_P(0),\alpha_\sigma(u)\big)}{\mathsf B_{\mathbb F_2}(\alpha_\sigma(u))}=\frac{\Upsilon_{\rm R}(2i\sigma)\Upsilon_{\rm R}(-2i\sigma)}{\Upsilon_{\rm NS}(M)^2\prod_{s=\pm1}\Upsilon_{\rm R}(M+2is\sigma)}~.
\ee
The mixed denominator is the one appropriate to two Ramond fields and one NS insertion~\cite{Fukuda:2002bv}. With the identity insertion, summing the characters of all four sectors as in~\eqref{CFT:torus} gives
\be\label{eq.F2.torus-pf}
    Z_{T^2}(\tau)=\frac{1}{2\sqrt{2\tau_2}\,|\eta(\tau)|^{4}}\cdot\frac12\Big(\big|\vartheta_3(\tau)\big|^2+\big|\vartheta_4(\tau)\big|^2+\big|\vartheta_2(\tau)\big|^2\Big)~,
\ee
the sum over the even spin structures with the normalisation of~\eqref{CFT:torus}. For the one-point function the two NS modules give~\eqref{eq.F2.torus-Majorana-factor}. For the Ramond contribution, let $\varpi_{\mathbb F_2,{\rm tor}}^{\rm R}(\sigma)$ denote~\eqref{eq.F2.torus-R-density} and let $\CB_{{\rm R},u}$ denote the chiral block in $\mathcal M_{a,[u]}$ with its ground-state three-point coefficient divided out. The two sector contributions in~\eqref{CFT:torus 1pt} then take the form 
\begin{equation}
    \mathcal Z_{\mathbb F_2}^{\rm R}  =\int_0^\infty d\sigma\,\varpi_{\mathbb F_2,{\rm tor}}^{\rm R}(\sigma)  \sum_{u=\pm1/2}\CB_{{\rm R},u}(\sigma;\q)\,\t{\CB}_{{\rm R},u}(\sigma;\b\q)~.
\end{equation}
In the proposed product theory the Majorana zero mode $\chi_0$ is invertible, since $\chi_0^2=1/2$. It exchanges the two Ramond parities, commutes with $L_0$ and commutes with the even insertion $\mathbf1_{\mathsf F}\otimes\mathcal Y_P^{\rm R}$ acting on Ramond states. Here $\mathcal Y_P^{\rm R}$ denotes the even chiral vertex operator for the NS insertion in a Ramond module. The two projected traces are therefore equal and the graded Ramond trace vanishes. The diagonal sum of the two parity products is one half of the ordinary unprojected Ramond trace paired with its mirror. With this identification of the full blocks we obtain
\be\label{eq.F2.GSO}
    \mathcal{Z}_{\mathbb F_2}\big[T[\CC_{1,1}]\big]=\frac12\sum_{\mathsf s\in\{{\rm NS},{\rm R}\}^2}\big\langle\mathbf 1_{\mathsf F}\otimes V_P^{\rm NS}\big\rangle_{\mathsf F\otimes{\rm SL},T^2}^{(\mathsf s)}~.
\ee
This is the spin sum for the proposed bosonic projection of $\mathsf F\otimes{\rm SL}$. For this insertion the $({\rm R},{\rm R})$ term vanishes, so this test alone is insensitive to its sign. The NS sectors alone are not modular covariant, since the $S$-transformation exchanges the spin structures $({\rm NS},{\rm R})$ and $({\rm R},{\rm NS})$. In our numerical tests the Ramond contributions restore modular covariance of the full one-point function. Their relative size depends on $b$, $P$ and $\tau$. In the gauge theory, the NS sectors are the $SU(2)$ bundles, and the Ramond sectors the $SO(3)$ bundles with $w_2\neq0$ through $C_0$, which $S$-duality mixes with them. The $SU(2)$ partition function alone is thus a component of the partition vector of $\mathbf{CFT}[\mathbb F_2]$, as for $\mathbb F_1$. In the notation of~\eqref{F2 spin structures}, \eqref{eq.F2.GSO} is $Z^{(0,0)}+Z^{(1,0)}$, and we return to the global structure, and to the other two absolute theories, in subsection~\ref{subsec:F2-global}.

\subsection{Hirzebruch surfaces with \texorpdfstring{$p\geq3$}{p at least 3}}\label{sec.Fp.generalizations}

\medskip\noindent
{\bf The vacuum algebra.} For $\CN_4=D(\CO(-p))$, the summand $\CX_\lambda$ of~\eqref{Ap} pairs the degenerate Virasoro modules with Kac labels $\langle1,1+\lambda\rangle$ and $\langle1+\lambda,1\rangle$ of the two fixed points. The even-label algebra and the maximal extension at a corner are related by
\be\label{eq.Fp.generalized-VOA}
    \CA_p=\bigoplus_{j\geq0}\CX_{2j}
    \ \subseteq\ \CA_p^{\rm max}=\bigoplus_{\lambda\in R_p}\CX_\lambda~.
\ee
For odd $p$, only $\mathsf L=0$ is allowed, so that $R_p=2\mathbb Z_{\geq0}$ and the two algebras coincide. For even $p$, the maximal choice $\mathsf L=\mathrm{rad}$ gives $R_p=\mathbb Z_{\geq0}$. We will get back to this point in example~(c) of subsection~\ref{subsec:corner-examples}. For $p\geq3$, the algebra $\CA_p$ is, to our knowledge, new as the chiral algebra of a CFT, although Arakawa, Creutzig and Feigin construct a simple vertex algebra on the same sum of modules~\cite[Theorem~9.1]{ArakawaCreutzigFeigin:2020}. The even Dynkin labels are precisely the dominant weights in the root lattice of $\mathfrak{sl}_2$, and the theorem applies at irrational affine levels $k_1,k_2$, related to the parameters~\eqref{t1 t2} by
\be\label{eq.Fp.generalized-levels}
    \frac{1}{k_1+2}=t_1=-b_1^{-2}~,\qquad
    \frac{1}{k_2+2}=t_2=-b_2^2~,\qquad t_1+t_2=p~.
\ee
Both extensions in~\eqref{eq.Fp.generalized-VOA} have the stress tensor of the two fixed points, and hence the central charge $c^{(p)}$ of~\eqref{eq.Fp.centralcharge}. Adding the two degenerate weights as in~\eqref{cap twists} gives
\be\label{eq.Fp.degenerate-weights}
    h(\CX_\lambda)
    =h_{\langle1,1+\lambda\rangle}(b_1)+h_{\langle1+\lambda,1\rangle}(b_2)
    =\frac p4\lambda(\lambda+2)-\lambda~.
\ee
At $a=a_{\rm vac}$, the flux formula~\eqref{m of lambda} and the branch weights~\eqref{eq.Fp.branch-weight} give
\be\label{eq.Fp.generalized-grading}
    \mathfrak m=\mathfrak m_{\rm vac}+\frac p2\lambda~,\qquad
    h(\CX_\lambda)=\frac{\mathfrak m^2-\mathfrak m_{\rm vac}^2}{p}~,
\ee
with $\mathfrak m_{\rm vac}$ as in~\eqref{eq.Fp.vac}. The first summand beyond $\CX_0$ in $\CA_p$ is $\CX_2$, at weight $2p-2$. In particular, $\CA_3$ has central charge $c^{(3)}=2Q_b^2$, and its first primary outside $\CX_0$ has weight four. For even $p$, the additional summand $\CX_1$ has weight $\frac34p-1$, so that the maximal extension is bosonic for $p\equiv0$ mod $4$ and fermionic for $p\equiv2$ mod $4$.\footnote{Feigin and Gukov conjectured a relation between the $\CO(-p)$ geometry and the shifted affine Yangian of $\mathfrak{gl}_2$~\cite{Feigin:2018bkf}. Its precise relation to $\CA_p$ is open.}

\medskip\noindent
{\bf Flux sectors.} For $p$ odd, the sequence~\eqref{sectors sequence} splits, and we can write
\be\label{Lp1 s w}
    \mathfrak m \equiv -\nu+ w_2\,\frac p2\;\;{\rm mod}\; p~,\qquad \nu\in\Z_p~,\quad w_2\in\{0,1\}~,
\ee
with $w_2$ the 't~Hooft flux through $C_0$, which is invisible on the boundary since $H^2(L(p,1),\Z_2)=0$, and $\nu\in\Z_p$ the label defined by $r=2\nu$ mod $p$ (for $w_2=0$, the fundamental holonomy of~\eqref{holon nu}), with $\nu\to-\nu$ the Weyl reflection. The vacuum is the sector $(\nu,w_2)=(1,1)$, since $\CN_4$ is not spin, and the weights~\eqref{Lp1 weights} relative to the vacuum are
\be\label{Lp1 delta}
    \delta(\nu,w_2)\equiv \frac{\nu^2-1}{p}-(1-w_2)\,\frac p4\;\;{\rm mod}\; 1~.
\ee
The $p$ sectors at $w_2=0$ form the holonomy subgroup of $U(1)_{2p}$, with mutual braiding $e^{4\pi i\nu\nu'/p}$. These are the $SU(2)$ sectors entering the four-point function~\eqref{eq.Fp.4pt}. The $p$ sectors at $w_2=1$ form its other coset. For odd $p$, the shift $\mathfrak m\mapsto\mathfrak m+p/2$ from $w_2=1$ to $w_2=0$ at fixed $\nu$ changes the relative weight by $-p/4$ mod $1$, in agreement with the semion sector of ${\rm CS}[\CN_4]$ in~\eqref{sectors sequence CS}. For instance, for $p=3$,
\be\label{L31 table}
\begin{array}{c|cccccc}
    \mathfrak m & 0 & \frac12 & 1 & \frac32 & 2 & \frac52\\ \hline
    (\nu,w_2) & (0,0) & (1,1) & (-1,0) & (0,1) & (1,0) & (-1,1)\\
    r(\rho) & 0 & 2 & 1 & 0 & 2 & 1\\
    \delta(\rho) & -\frac1{12} & 0 & \frac14 & -\frac13 & \frac14 & 0
\end{array}
\ee
Here $\mathfrak m=\frac12$ is the vacuum sector and $\mathfrak m=\frac52$ its Weyl image, $\mathfrak m=\frac32$ is the sector of trivial holonomy, and the three sectors with $\mathfrak m\in\Z$ are the $SU(2)$ sectors. For even $p$, the sequence~\eqref{sectors sequence} does not split, and~\eqref{VOA modules} combines the modules at $\rho$ and $\rho+\frac p2$ into a module of the maximal extension, as in~\eqref{eq.F2.parity-modules} for $p=2$. We discuss these extensions in section~\ref{sec.global}.

\medskip\noindent
{\bf Internal channels and external insertions.} At generic $a=i\hbar\sigma$, the $SU(2)$ cap sums over the integral fluxes in $\rho_\nu=-\nu+p\mathbb Z$, and the module $\mathcal M_{a,\rho_\nu}$ has the character~\eqref{eq.Fp.character}. The two Verma modules in $\mathcal W_{\mathfrak m}(a)$ supply the factor $\eta(\q)^{-2}$, and the power $\q^{\mathfrak m^2/p}$ is the classical flux contribution~\eqref{eq.Fp.classicalflux}. For $p=3$, the lowest states of the three channels $\nu=0,1,2$ come from $\mathfrak m=0,-1,1$, respectively, so that, at fixed $\sigma$, the channels $\nu=1,2$ begin $\frac13$ above the channel $\nu=0$, in agreement with~\eqref{L31 table}. The masses also determine which Virasoro components occur at the punctures. The $j$-th puncture selects the branch $\mathcal W_{\mathfrak m_j}(i\hbar P_j)$ of~\eqref{Mas}, with $(\mathfrak m_1,\mathfrak m_2,\mathfrak m_3,\mathfrak m_4)=(0,\mathfrak m_{\rm vac},\mathfrak m_{\rm vac},0)$, while the adjoint mass selects $\mathcal W_{\mathfrak m_{\rm vac}}(i\hbar P)$ for the torus insertion. Setting $p=1,2$ recovers~\eqref{eq.F1.external-patches} and~\eqref{eq.F2.external-patches}.

The three-point functions~\eqref{CFT:C3} involve the $p$ cone functions $\Upsilon^{[c]}$ of $L(p,1)$, paired by the reflection $c\mapsto-c-2$, and the edge factors for the chosen fluxes. With the vector multiplet~\eqref{CFT:B2} on each internal leg, $\mathcal{Z}_{\mathbb F_p}[T[\CC_{0,4}]]$ and $\mathcal{Z}_{\mathbb F_p}[T[\CC_{1,1}]]$ give~\eqref{eq.Fp.4pt} and~\eqref{CFT:torus 1pt}, respectively. Crossing symmetry and modular covariance are predictions for these irrational CFTs with chiral algebra $\CA_p$. In testing crossing one must permute the full labels~\eqref{external legs}, since the fields at flux $0$ and $\mathfrak m_{\rm vac}$ have different conformal weights for $p\geq3$.

\section{Global structures: absolute theories, flux sectors and $S$-duality}\label{sec.global}

The 6d SCFT is a relative theory, as emphasised in subsection~\ref{subsec:6d}, and so far we have dealt with this by making the simplest consistent choices, somewhat implicitly. For instance, the chiral algebra ${\rm VOA}[\CN_4]$ of section~\ref{sec:VOA corner} is not extended by any of the summands $\CX_\lambda$ with $\lambda$ odd, and ${\rm CFT}[\CM_4]$ of section~\ref{sec.4} is the diagonal theory, with the same flux sector on the two halves of $\CM_4$. In this section, we explain these canonical choices, and we determine all the other choices that make ${\rm CFT}[\CM_4]$ well defined, {\it i.e.}~consistent under sewing.

These global aspects are more than technical curiosities. The other global forms of the CFT allow us to probe fermionic 2d CFTs as well as bosonic ones. For our central example ${\rm CFT}[\mathbb F_2]$, which we identified with $\CN=1$ super-Liouville theory tensored with a free fermion, the diagonal theory is a bosonic projection, and the fermionic theory itself only appears as one of the other global forms, as we will explain. The global forms of the CFT are also tied to those of $T[\CC]$, and understanding them allows us to perform refined checks of the $S$-duality of class-$\CS$ theories on $\CM_4$.

\begin{figure}[t]
\centering
\colorlet{plusc}{blue!70!black}
\colorlet{minusc}{red!70!black}
\colorlet{topc}{green!45!black}
\colorlet{slabc}{orange!85!black}
\tikzset{
  slabedge/.style={line width=1.8pt, slabc},
  plusedge/.style={line width=1.3pt, plusc},
  minusedge/.style={line width=1.3pt, minusc},
  topedge/.style={line width=1.1pt, topc, dash pattern=on 3pt off 2pt},
  corner/.style={circle, inner sep=1.8pt},
  frame/.style={draw=black!35, rounded corners=3pt},
  collapse/.style={->, thick, black!60, dash pattern=on 3pt off 2pt},
}
\begin{tikzpicture}[every node/.style={font=\scriptsize}]
  \draw[frame] (0,0) rectangle (5.0,3.2);
  \node[anchor=north west, font=\footnotesize] at (0.1,3.1) {(a)};
  \fill[gray!8] (1.0,0.9) rectangle (4.0,2.4);
  \node[black!70] at (2.5,1.65) {${\rm CS}[\CN_3]$};
  \draw[slabedge] (1.0,0.9) -- (4.0,0.9);
  \draw[plusedge] (1.0,0.9) -- (1.0,2.4);
  \draw[minusedge] (4.0,0.9) -- (4.0,2.4);
  \draw[topedge] (1.0,2.4) -- (4.0,2.4);
  \node[corner, fill=plusc] at (1.0,0.9) {};
  \node[corner, fill=minusc] at (4.0,0.9) {};
  \node[corner, fill=topc] at (1.0,2.4) {};
  \node[corner, fill=topc] at (4.0,2.4) {};
  \node[slabc!80!black] at (2.5,0.6) {$\mathbf{TQFT}[\CN_3]$};
  \node[plusc] at (1.0,0.6) {$\mathbf{VOA}[\CN_4]$};
  \node[minusc] at (4.05,0.6) {$\overline{\mathbf{VOA}[\CN_4]}$};
  \node[topc] at (2.5,2.65) {$B_\Lambda$};
  \node[topc] at (1.0,2.65) {$B_{\mathsf L}$};
  \node[topc] at (4.0,2.65) {$\overline{B_{\mathsf L}}$};
  \draw[frame] (7.4,0) rectangle (12.2,3.2);
  \node[anchor=north west, font=\footnotesize] at (7.5,3.1) {(b)};
  \draw[slabedge] (8.5,1.6) -- (11.1,1.6);
  \node[corner, fill=plusc] at (8.5,1.6) {};
  \node[corner, fill=minusc] at (11.1,1.6) {};
  \node[slabc!80!black, above] at (9.8,1.7) {${\rm TQFT}[\CN_3]_\Lambda$};
  \node[plusc, below] at (8.5,1.45) {${\rm VOA}[\CN_4,\mathsf L]$};
  \node[minusc, below] at (11.1,1.45) {$\overline{{\rm VOA}[\CN_4,\mathsf L]}$};
  \draw[frame] (0,-4.6) rectangle (5.0,-1.4);
  \node[anchor=north west, font=\footnotesize] at (0.1,-1.5) {(c)};
  \draw[line width=1.3pt, black!75] (3.5,-3.8) -- (3.5,-2.2);
  \node[corner, fill=violet!70!black] at (3.5,-3.8) {};
  \node[corner, fill=topc] at (3.5,-2.2) {};
  \node[violet!70!black, below] at (3.5,-3.9) {$\mathbf{CFT}[\CM_4]$};
  \node[topc, right] at (3.6,-2.2) {$B_{\mathbb L}$};
  \node[black!75, left, align=right] at (3.35,-3.0) {${\rm CS}[\CM_4]$\\ anyons $w\in H^2(\CM_4,\Z_2)$};
  \draw[frame] (7.4,-4.6) rectangle (12.2,-1.4);
  \node[anchor=north west, font=\footnotesize] at (7.5,-1.5) {(d)};
  \node[corner, fill=violet!70!black] at (9.8,-3.0) {};
  \node[violet!70!black, below] at (9.8,-3.1) {${\rm CFT}[\CM_4,\mathbb L]$};
  \draw[collapse] (5.2,1.6) -- (7.2,1.6) node[midway, above] {collapse $y$};
  \draw[collapse] (2.5,-0.2) -- (2.5,-1.2) node[midway, right] {collapse $x$};
  \draw[collapse] (9.8,-0.2) -- (9.8,-1.2) node[midway, right] {squeeze the slab};
  \draw[collapse] (5.2,-3.0) -- (7.2,-3.0) node[midway, above] {collapse $y$};
\end{tikzpicture}
\caption{\label{fig:slab collapses} The two ways of collapsing the slab and corner picture (a), described in subsection~\ref{subsec:slab-corner} and figure~\ref{fig:slab corner}. The $x$ direction is the slab, and $y$ is the seventh direction. (b)~Collapsing $y$ first gives the chiral boundaries ${\rm VOA}[\CN_4,\mathsf L]$ of the absolute theory ${\rm TQFT}[\CN_3]_\Lambda$. (c)~Collapsing $x$ first gives ${\rm CS}[\CM_4]$ between $\mathbf{CFT}[\CM_4]$ and the topological boundary $B_{\mathbb L}$. (d)~Either way, we obtain an absolute theory ${\rm CFT}[\CM_4,\mathbb L]$. Relative theories are in bold.}
\end{figure}
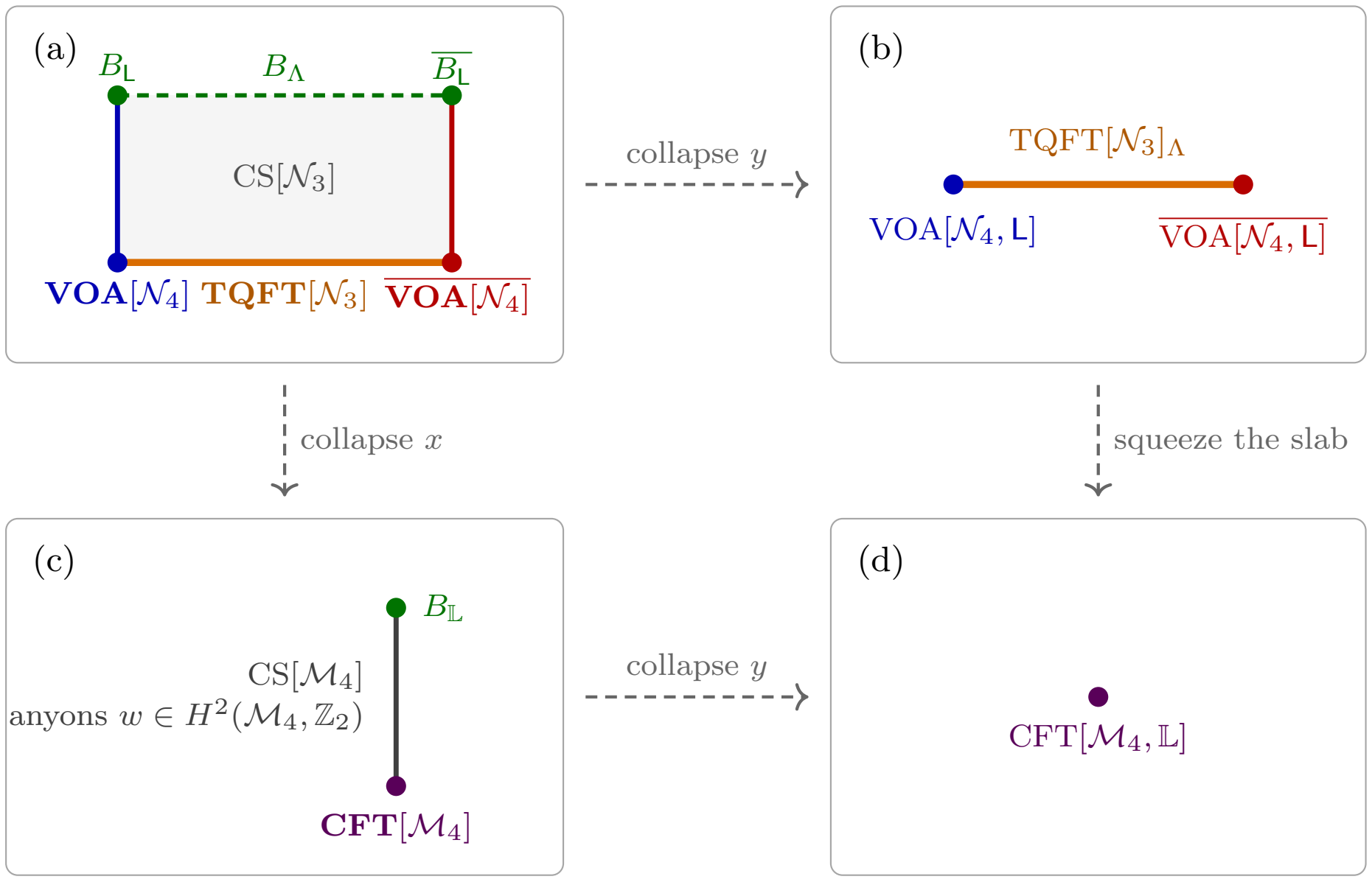

\medskip
\noindent
{\bf Enter the seventh dimension.} This whole section can be understood from the picture of figure~\ref{fig:slab collapses}. First, reducing the 7d theory on the pieces of the doubled four-manifold --- the cut $\CN_3$ and its two fillings --- gives us a slab of topological Chern--Simons theories, which we describe in subsection~\ref{subsec:CS slab}. The relative 6d $\CN=(2,0)$ SCFT and the choice of global structure are boundary conditions at the bottom and at the top of this Chern--Simons slab, as in the quiche and sandwich constructions~\cite{Freed:2022qnc, Apruzzi:2021nmk, Bhardwaj:2023wzd, Bhardwaj:2023ayw}. This gives us the slab and corner picture of subsection~\ref{subsec:slab-corner}, in which the bottom corners of figure~\ref{fig:slab collapses}(a) are `relative VOAs'. There are two ways of collapsing this picture down to two dimensions. Collapsing the seventh direction first gives us the extended chiral algebras ${\rm VOA}[\CN_4,\mathsf L]$, with a corner polarisation~\cite{Gukov:2025dol}, at the boundary of an absolute theory ${\rm TQFT}[\CN_3]_\Lambda$ (subsection~\ref{subsec:corner-global}). Collapsing the slab first gives us a relative 2d CFT, with a partition vector labelled by the 't~Hooft fluxes on $\CM_4$. Pairing it with a topological boundary condition then gives us a consistent absolute theory ${\rm CFT}[\CM_4,\mathbb L]$, bosonic or fermionic, for any $\Z_2$ polarisation of $\CM_4$, that is, for any Lagrangian subgroup $\mathbb L\subset H^2(\CM_4,\Z_2)$ (subsection~\ref{CFT:subsec global}). The two routes give the same absolute theories, once we allow the two top corners to differ by a gluing map, as we show at the end of that subsection. In subsection~\ref{subsec:corner-examples}, we then work out the global structures for the examples of section~\ref{sec.5}, in particular $\CM_4=\mathbb F_2$. Finally,  we discuss the four-dimensional reading of these results, in terms of the global forms of $T[\CC]$ and of $S$-duality, in subsection~\ref{CFT:subsec forms}.

Throughout this section, we write relative field theories in bold. $\mathbf{TQFT}[\CN_3]$ is a relative 3d theory, the chiral algebra $\mathbf{VOA}[\CN_4]$ provides its boundary condition, and the two-dimensional relative theory $\mathbf{CFT}[\CM_4]$ is obtained from those two in the slab picture --- see subsections~\ref{subsec:slab-corner} and~\ref{CFT:subsec global}. Absolute field theories are written in plain font, and the undecorated symbols ${\rm TQFT}[\CN_3]$, ${\rm VOA}[\CN_4]$ and ${\rm CFT}[\CM_4]$ of the previous sections denote the default choices~\eqref{default global}.

\subsection{Warm-up: a Chern--Simons slab}\label{subsec:CS slab}

The 6d theory lives at the boundary of the 7d Chern--Simons theory~\eqref{7d TQFT Lag}, which we denote by ${\rm CS}_7$. For a manifold $X$ of dimension $d$, we denote by ${\rm CS}[X]$ the $(7-d)$-dimensional TQFT obtained by reducing ${\rm CS}_7$ on $X$, as in~\cite{Gukov:2025dol}. Its topological operators come from the 7d operators $e^{i\oint C}$ on three-cycles that wrap cycles of $X$, with charges in the defect group $D=\Z_2$ of the $A_1$ theory~\cite{DelZotto:2015isa}. This subsection parallels the discussion of 't~Hooft fluxes in subsection~\ref{subsec:wavefunction}, in the 7d language. The 7d theory sees the 't~Hooft flux and the centre of the $SU(2)$ gauge groups, but not the abelian holonomies on $\CN_3$.

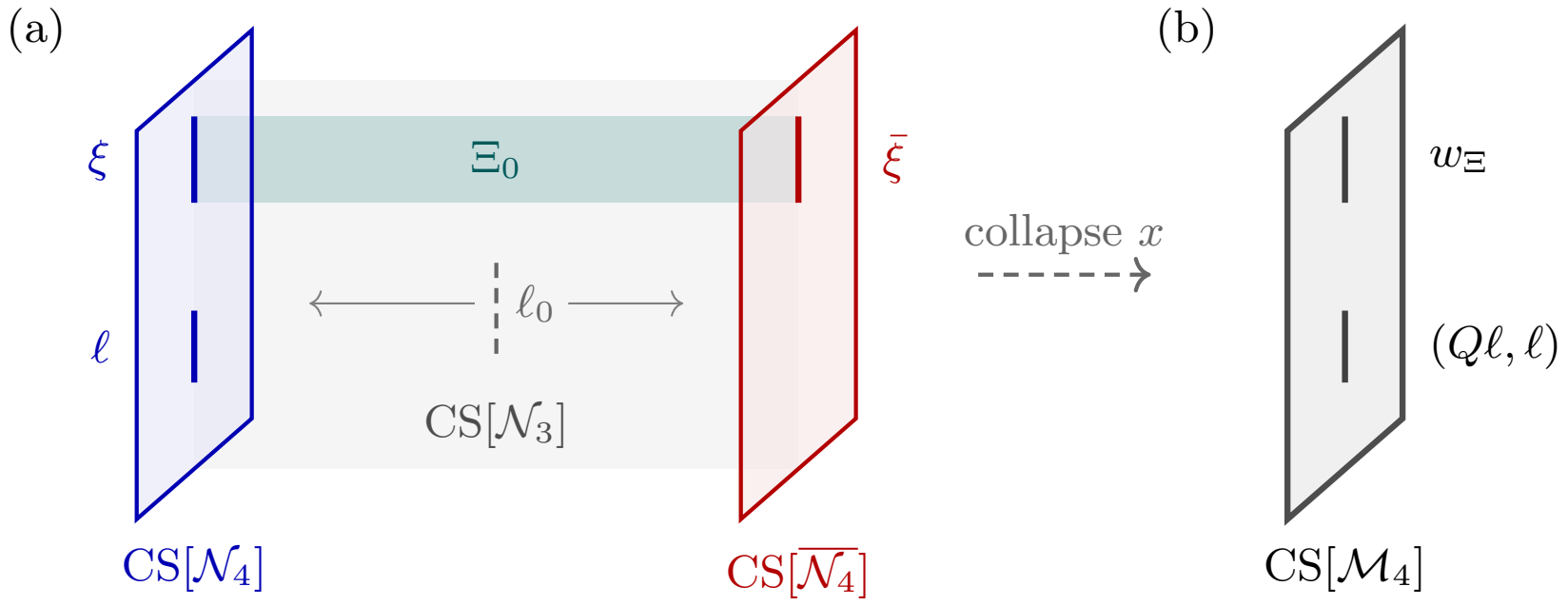
\begin{figure}[t]
\centering
\colorlet{plusc}{blue!70!black}
\colorlet{minusc}{red!70!black}
\colorlet{surfc}{teal!70!black}
\tikzset{
  sheetp/.style={fill=plusc!10, draw=plusc, thick},
  sheetm/.style={fill=minusc!10, draw=minusc, thick},
  sheetb/.style={fill=black!6, draw=black!70, very thick},
  anyon/.style={very thick},
  collapse/.style={->, thick, black!60, dash pattern=on 3pt off 2pt},
}
\begin{tikzpicture}[every node/.style={font=\footnotesize}]
  \fill[gray!8] (0.4,0.35) rectangle (4.6,3.05);
  \node[black!70] at (2.5,0.65) {${\rm CS}[\CN_3]$};
  \fill[surfc!22] (0.4,2.2) rectangle (4.6,2.8);
  \node[surfc] at (2.5,2.5) {$\Xi_0$};
  \draw[sheetp, fill opacity=0.6] (0,0) -- (0.8,0.7) -- (0.8,3.4) -- (0,2.7) -- cycle;
  \draw[sheetm, fill opacity=0.6] (4.2,0) -- (5.0,0.7) -- (5.0,3.4) -- (4.2,2.7) -- cycle;
  \node[plusc, below] at (0.4,-0.05) {${\rm CS}[\CN_4]$};
  \node[minusc, below] at (4.6,-0.05) {${\rm CS}[\overline{\CN_4}]$};
  \draw[anyon, plusc] (0.4,2.2) -- (0.4,2.8);
  \draw[anyon, minusc] (4.6,2.2) -- (4.6,2.8);
  \node[plusc, left] at (-0.05,2.5) {$\xi$};
  \node[minusc, right] at (5.05,2.5) {$\bar\xi$};
  \draw[thick, black!60, densely dashed] (2.5,1.15) -- (2.5,1.85);
  \node[black!60, right] at (2.5,1.5) {$\ell_0$};
  \draw[->, gray, thin] (2.35,1.5) -- (1.2,1.5);
  \draw[->, gray, thin] (3.0,1.5) -- (3.8,1.5);
  \draw[anyon, plusc] (0.4,0.95) -- (0.4,1.45);
  \node[plusc, left] at (-0.05,1.2) {$\ell$};
  \node at (-0.7,3.4) {(a)};
  \begin{scope}[xshift=8.0cm]
    \draw[sheetb] (0,0) -- (0.8,0.7) -- (0.8,3.4) -- (0,2.7) -- cycle;
    \node[below] at (0.4,-0.05) {${\rm CS}[\CM_4]$};
    \draw[anyon, black!75] (0.4,2.2) -- (0.4,2.8);
    \node[right] at (0.85,2.5) {$w_{\Xi}$};
    \draw[anyon, black!75] (0.4,0.95) -- (0.4,1.45);
    \node[right] at (0.85,1.2) {$(Q\ell,\ell)$};
    \node at (-0.7,3.4) {(b)};
  \end{scope}
  \draw[collapse] (5.85,1.7) -- (7.05,1.7) node[midway, above] {collapse $x$};
\end{tikzpicture}
\caption{\label{fig:CS slab} The Chern--Simons slab, with each sheet a copy of $\CC\times\R_y$. (a)~The 4d theory ${\rm CS}[\CN_3]$ on $[0,1]_x$, between its boundaries ${\rm CS}[\CN_4]$ and ${\rm CS}[\overline{\CN_4}]$. The anyons $\ell$ of the interior 't~Hooft fluxes are confined to a boundary. For $p$ even, the line $\ell_0$ of ${\rm CS}[\CN_3]$ can be pushed onto either boundary, and the surface $\Xi_0$ ends on the lines $\xi$ and $\bar\xi$ with $w_2(E)\neq0$ on $\CN_3$. No topological boundary condition $B_\Lambda$ is involved at this stage. (b)~Collapsing the slab gives ${\rm CS}[\CM_4]$, whose anyons are the 't~Hooft fluxes $w$ on $\CM_4$. A confined anyon $\ell$ becomes $w=(Q\ell,\ell)$, and the stretched surface becomes an anyon $w=w_\Xi$ with a non-trivial image in $H_1(\CN_3,\Z_2)$. For $p$ even, the image of $\ell_0$ in ${\rm CS}[\CM_4]$ is $w=(0,\ell_0)$.}
\end{figure}

For the doubled four-manifold $\CM_4$ cut along $\CN_3=L(p,q)$, there are three TQFTs to consider. The 3d theory ${\rm CS}[\CM_4]$ is obtained from a slab of the 4d theory ${\rm CS}[\CN_3]$, with the 3d theories ${\rm CS}[\CN_4]$ and ${\rm CS}[\overline{\CN_4}]=\overline{{\rm CS}[\CN_4]}$ on its two boundaries, as shown in figure~\ref{fig:CS slab}(a). We describe the three theories in turn, and we then compare them with the flux sectors of section~\ref{sec:VOA corner}.

\medskip\noindent
{\bf The 4d theory ${\rm CS}[\CN_3]$.} The 7d operators wrapped on $H_2(\CN_3,\Z_2)$ and on $H_1(\CN_3,\Z_2)$ give lines and surfaces in 4d, respectively. By Poincar\'e duality, these groups are $H^1(\CN_3,\Z_2)$ and $H^2(\CN_3,\Z_2)$, and both are isomorphic to $\Z_2$ if $p$ is even and vanish if $p$ is odd. For $p$ odd, ${\rm CS}[\CN_3]$ therefore has no non-trivial operators, and it is an invertible field theory~\cite{Gukov:2025dol}.\footnote{There is also a universal sector from $H^0(\CN_3)\oplus H^3(\CN_3)$, which is present for any $\CN_3$, including $S^3$. It records the flux of the 6d three-form through $\CN_3$ mod $2$, which vanishes for the states prepared by $\CN_4$, and it does not contribute to the polarisation of $\CM_4\times\CC$ for $\CM_4$ simply connected. We ignore it in the following.} For $p$ even, it is a $\Z_2$ gauge theory on its four-dimensional spacetime $Y_4$, with action%
\footnote{Writing ${\rm CS}_7$ as $2\pi i\int\breve C\star\breve C$ in differential cohomology~\cite{Hopkins:2002rd, Freed:2006yc}, the only fields on $\CN_3\times Y_4$ besides the universal sector are $\breve C=\breve t\star\breve B$, with $\breve t$ the flat character of the generator $t$ of $H^2(\CN_3,\Z)\cong\Z_p$. They reduce to a class $\beta\in H^2(Y_4,\Z_p)$ with action $2\pi i\,{\rm lk}(t,t)\int\mathcal P(\beta)$, with ${\rm lk}$ the linking form and $\mathcal P$ the Pontryagin square. For $p$ even, the radical of this $\Z_p$ two-form theory~\cite{Hsin:2018vcg} consists of the classes $\beta=\frac p2\,c$, $c\in H^2(Y_4,\Z_2)$, on which the action is $i\pi\,\frac p2\int w_2\cup c$ by the Wu formula. This gives~\eqref{CS N3 BF} up to an invertible factor.}
\be\label{CS N3 BF}
    S_{{\rm CS}[\CN_3]}=i\pi\int_{Y_4} \mathsf b\cup\big(\delta\mathsf a+\eta\,w_2(Y_4)\big)~,\qquad\quad \eta\equiv\tfrac p2\ \ {\rm mod}\ 2~,
\ee
with $\mathsf a\in C^1(Y_4,\Z_2)$ and $\mathsf b\in C^2(Y_4,\Z_2)$. For $\eta=0$, this is the BF theory $\frac{2i}{2\pi}\int\mathsf b\wedge d\mathsf a$ with $U(1)$-valued $\mathsf a$ and $\mathsf b$~\cite{Kapustin:2014gua, Gaiotto:2014kfa}. Its non-trivial line and surface operators are
\be\label{CS N3 ops}
    \ell_0(\gamma)=\exp\Big(i\pi\oint_\gamma \mathsf a\Big)~,\qquad \Xi_0(\Sigma)=\exp\Big(i\pi\oint_\Sigma \mathsf b\Big)~,\qquad \big\langle \ell_0(\gamma)\,\Xi_0(\Sigma)\big\rangle=(-1)^{{\rm Lk}(\gamma,\Sigma)}~,
\ee
for a closed curve $\gamma$ and a closed surface $\Sigma$ in $Y_4$. In terms of the gauge bundle $E$ on $\CN_3$, the surface $\Xi_0$ carries the 't~Hooft flux $w_2(E)|_{\CN_3}\in H^2(\CN_3,\Z_2)$, which the line $\ell_0$ detects by linking, while $\ell_0$ itself shifts the holonomy of the fundamental representation by the centre of $SU(2)$. The sum over $\mathsf b$ imposes $\delta\mathsf a=\eta\,w_2(Y_4)$, so that $\ell_0$ is a fermion for $p\in4\Z+2$~\cite{Thorngren:2014pza}, in agreement with its spin given in~\eqref{CS N4 data} below.

The theory has two topological boundary conditions, on which either the line or the surface can end,
\be\label{Lambda choices}
    B_{\Lambda_{\rm hol}}~:\ \ \Lambda_{\rm hol}=H^1(\CN_3,\Z_2)~,\qquad\qquad B_{\Lambda_{\rm flux}}~:\ \ \Lambda_{\rm flux}=H^2(\CN_3,\Z_2)~.
\ee
On $B_{\Lambda_{\rm hol}}$, we impose $\mathsf a|_\partial=0$, so that the line $\ell_0$ can end. The central holonomies are then summed over, and the gauge bundles on $\CN_3$ are $SU(2)$ bundles. For $p\in4\Z+2$, this boundary condition requires a trivialisation of $w_2$ on the boundary, that is, a spin structure, and $B_{\Lambda_{\rm hol}}$ is a fermionic boundary condition. On $B_{\Lambda_{\rm flux}}$, we impose $\mathsf b|_\partial=0$, so that the surface $\Xi_0$ can end, and the $SO(3)$ bundles with $w_2(E)\neq0$ on $\CN_3$ are included instead. For $p$ odd there is no choice to make.

In terms of the boundary data of subsection~\ref{subsec:wavefunction}, the line $\ell_0$ shifts the $SU(2)$ holonomy~\eqref{holon nu} by $\nu\rightarrow\nu+\frac p2$, which leaves $r=2\nu$ (mod $p$) invariant, and the surface $\Xi_0$ carries $r$ mod $2$. On $B_{\Lambda_{\rm hol}}$, the boundary data are thus the $SU(2)$ holonomies up to the centre, with $r$ even, while on $B_{\Lambda_{\rm flux}}$ all $r\in\Z_p$ appear. This is the analogue on $\CN_3$ of the choice between the $SU(2)$ and $SO(3)$ gauge groups in four dimensions~\cite{Aharony:2013hda}.

\medskip\noindent
{\bf The boundary ${\rm CS}[\CN_4]$.} Since $\CN_4$ has a boundary, reducing ${\rm CS}_7$ on it gives us a 3d theory at the boundary of ${\rm CS}[\CN_3]$~\cite{Gukov:2025dol}. The 7d operators wrapped on the closed two-cycles of $\CN_4$ are its genuine lines, labelled by $\ell\in H_2(\CN_4,\Z_2)\cong\Z_2^k$. For any integral lift $\lambda$ of $\ell$, their spins and braiding phases are
\be\label{CS N4 data}
    h(\ell)=-\tfrac14\,Q(\lambda,\lambda)\ \ {\rm mod}\ 1~,\qquad\quad e^{2\pi iB(\ell,\ell')}=(-1)^{Q(\lambda,\lambda')}~,
\ee
which do not depend on the lifts. The 7d operators wrapped on a relative two-cycle $D$, with $\partial D\neq0$ in $H_1(\CN_3,\Z_2)$, give lines $\xi$ of ${\rm CS}[\CN_4]$ along which the bulk surface $\Xi_0$ ends. These lines are not genuine, since they only exist as the edge of a surface $\Xi_0$ that extends into the bulk. This only happens for $p$ even, for instance for the disc $D^\vee_j$ of~\eqref{CFT:Sigma} when the $j$-th component of $\ell_0$ is odd. When $\partial D$ vanishes in $H_1(\CN_3,\Z_2)$, $D$ is equivalent to a closed two-cycle, and it gives a genuine line. The different kinds of lines are organised by the long exact sequence of the pair $(\CN_4,\CN_3)$ with $\Z_2$ coefficients,
\be\label{mod 2 sequence}
    0\rightarrow H_2(\CN_3,\Z_2)\longrightarrow H_2(\CN_4,\Z_2)\xrightarrow{\;Q\;{\rm mod}\;2\;}H_2(\CN_4,\CN_3,\Z_2)\xrightarrow{\;\;\partial\;\;}H_1(\CN_3,\Z_2)\rightarrow0~,
\ee
which is the sequence of~\cite{Gukov:2025dol} in our setting. There are three kinds of lines.
\begin{itemize}
    \item {\it The bulk line.} The radical ${\rm rad}\equiv\ker(Q~{\rm mod}~2)$ is the image of $H_2(\CN_3,\Z_2)$, which is trivial for $p$ odd. For $p$ even, it is generated by $\ell_0$ pushed onto the boundary, giving us a non-trivial line of ${\rm CS}[\CN_4]$ with spin $\frac p4$ mod $1$. It braids trivially with all the genuine lines, since $Q\lambda_0$ is even for any integral lift $\lambda_0$ of $\ell_0$.
    \item {\it Confined lines.} All the other genuine lines, labelled by $H_2(\CN_4,\Z_2)/{\rm rad}$, are 't~Hooft fluxes through the interior spheres. They cannot leave the boundary, since the bulk only contains $\ell_0$, and their braiding~\eqref{CS N4 data} is non-degenerate.
    \item {\it Lines at the end of $\Xi_0$.} The cokernel $H_1(\CN_3,\Z_2)\cong H^2(\CN_3,\Z_2)$ labels the lines $\xi$ described above. They carry the 't~Hooft flux $w_2(E)\neq0$ on $\CN_3$, and they braid with $\ell_0$ by a sign.
\end{itemize}

\medskip\noindent
{\bf The collapsed slab ${\rm CS}[\CM_4]$.} Collapsing the slab gives the reduction of ${\rm CS}_7$ on the closed four-manifold~\cite{Gadde:2013sca, Gukov:2025dol}. We use the coordinates
\be\label{CFT:w coords}
    w=\big(w_D,\,w_\Sigma\big)\,\in\, H^2(\CN_4,\Z_2)\oplus H_2(\CN_4,\Z_2)
\ee
on $H^2(\CM_4,\Z_2)$, given by the values of $w$ on the spheres $D_j$ and $\Sigma_j$ of~\eqref{CFT:H2 hom}. The intersection pairing is then given by the inverse of $Q_{\CM_4}$,
\be\label{CFT:w pairing}
    w\cdot w'=\langle w_D,w'_\Sigma\rangle+\langle w'_D,w_\Sigma\rangle-Q(w_\Sigma,w'_\Sigma)~,
\ee
which holds over $\Z$ for integral lifts, and mod $2$ for the braiding. 
Expanding $C=A_D^j\wedge\omega_{D_j}+A_\Sigma^j\wedge\omega_{\Sigma_j}$, with $\omega_{D_j}$ and $\omega_{\Sigma_j}$ Poincar\'e dual to $D_j$ and $\Sigma_j$, the action~\eqref{7d TQFT Lag} reduces to
\be\label{CS M4 action}
    S_{{\rm CS}[\CM_4]}=\frac{2i}{4\pi}\,Q_{jl}\int A_D^j\wedge dA_D^l+\frac{2i}{2\pi}\int A_D^j\wedge dA_\Sigma^j~.
\ee
This is the abelian Chern--Simons theory $U(1)^{2k}_K$, with $K$-matrix $K=-2Q_{\CM_4}$ for the weight $e^{-S}$. The first term is $U(1)^k_{-2Q}$, whose Wilson lines are the flux sectors of $\CN_4$, and the second is a level-two BF coupling, which descends from~\eqref{CS N3 BF}. Since $Q_{\CM_4}$ is unimodular, the Wilson lines of charge $n=(n_D,n_\Sigma)\in\Z^{2k}/K\Z^{2k}$ are the 't~Hooft fluxes $w=n$ mod $2$ on $\CM_4$,
\be\label{CFT:Tbulk M4}
    {\rm CS}[\CM_4]\;:\quad\ w\in H^2(\CM_4,\Z_2)~,\;\, \text{spin}\ \ h(w)=-\tfrac14\,w\cdot w\ \ {\rm mod}\ 1~,\quad \text{braiding}\ \ (-1)^{w\cdot w'}~.
\ee
They are assembled from the objects of the slab by the Mayer--Vietoris sequence with $\Z_2$ coefficients,
\be\label{MV slab}
    0\rightarrow H_2(\CN_3,\Z_2)\longrightarrow H_2(\CN_4,\Z_2)\oplus H_2(\overline{\CN_4},\Z_2)\longrightarrow H_2(\CM_4,\Z_2)\longrightarrow H_1(\CN_3,\Z_2)\rightarrow0~,
\ee
as in the gluing of polarisations of~\cite{Gukov:2025dol}. Explicitly, the objects of figure~\ref{fig:CS slab}(a) become anyons of ${\rm CS}[\CM_4]$ as follows.
\begin{itemize}
    \item A pair of genuine lines $(\ell,\ell')$ on the two boundaries becomes the class of $\ell\cdot D+\ell'\cdot\varphi(D)$, that is, $w=(Q\ell,\ell+\ell')$ mod $2$, with spin $-\frac14Q(\ell,\ell)+\frac14Q(\ell',\ell')$.
    \item For $p$ even, the bulk line $\ell_0$ becomes $w=(0,\ell_0)$, the Wilson line of $A_\Sigma$ with charge $\ell_0$, whichever boundary it is pushed onto.
    \item For $p$ even, the surface $\Xi_0$ stretched across the slab closes the 7d operator on $D^\vee_j\times\gamma$ into the one on $\Sigma_j\times\gamma$, for any $j$ with $(\ell_0)_j$ odd. It becomes the anyon $w_\Xi=[\Sigma_j]=(\mathfrak e_j,0)$, the Wilson line of $A_D^j$, which accounts for the last term in~\eqref{MV slab}. It braids with $(0,\ell_0)$ by $-1$, as in~\eqref{CS N3 ops}.
\end{itemize}
Since $\CM_4$ is simply connected, the first map in~\eqref{MV slab} is injective, and its image is generated by $(\ell_0,\ell_0)$ for $p$ even. This pair is trivial in ${\rm CS}[\CM_4]$, since the two copies of $\ell_0$ can be brought together through the bulk. The pairs of boundary lines $(\ell,\ell')$ therefore give $2^{2k}/2=2^{2k-1}$ anyons, and the anyons with a non-trivial image in $H_1(\CN_3,\Z_2)$, such as $w_\Xi$, give as many again. For $p$ odd, the outer terms of~\eqref{MV slab} vanish, and ${\rm CS}[\CM_4]={\rm CS}[\CN_4]\times{\rm CS}[\overline{\CN_4}]$. Either way, we recover the $2^{2k}$ anyons of~\eqref{CFT:Tbulk M4}.

No choice of global structure enters the CS slab and its collapse to ${\rm CS}[\CM_4]$ --- the sectors with $w_2(E)\neq0$ on $\CN_3$ simply become some of the classes $w$, and the global structure only enters through a topological boundary condition of ${\rm CS}[\CM_4]$, as we discuss in subsection~\ref{CFT:subsec global}.

\medskip\noindent
{\bf Comparison with the flux sectors.} The first term in~\eqref{CS M4 action} is $U(1)^k_{-2Q}$, whose anyons are the $2^kp$ flux sectors~\eqref{sectors}, with the spins $-\frac14Q(\hat\lambda,\hat\lambda)$ of~\eqref{Mas}. It is not ${\rm CS}[\CN_4]$. A class $\ell\in H_2(\CN_4,\Z_2)$ with an integral lift $\lambda$ acts on the flux sectors by
\be\label{rho plus ell}
    \rho+\ell\equiv\big[\mathfrak m-\tfrac12Q\lambda\big]~,\qquad \rho=[\mathfrak m]~,
\ee
and the genuine lines of ${\rm CS}[\CN_4]$ are the sectors $0+\ell$, which have $\hat\lambda=\lambda$, hence $r=0$, and the spins~\eqref{CS N4 data}. This gives us the short exact sequence
\be\label{sectors sequence CS}
0\;\longrightarrow\;H_2(\CN_4,\Z_2)\;\longrightarrow\;\tfrac12\Z^k/Q\Z^k
\;\xrightarrow{\;\;r\;\;}\;H^2(\CN_3,\Z)\cong\Z_p\;\longrightarrow\;0~,
\ee
which is the Pontryagin dual of~\eqref{sectors sequence} with respect to the braiding $b(\rho,\rho')=-2Q^{-1}(\mathfrak m,\mathfrak m')$ mod $1$ of the flux sectors. In other words, the genuine lines of ${\rm CS}[\CN_4]$ are the flux sectors that braid trivially with all the $SU(2)$ sectors.
Beyond its parity, the boundary holonomy $r$ is invisible to ${\rm CS}_7$, and it is only a label of the lines $(a,r)$ of the relative 3d theory $\mathbf{TQFT}[\CN_3]$.%
\footnote{This is the analogue of an observation of~\cite{Gukov:2025dol} for the 3d theories $T[M_3]$. Their line operators come from defects wrapped on torsion one-cycles of $M_3$, with labels in ${\rm Tor}\,H_1(M_3,\Z)$, while the 4d TQFT ${\rm CS}[M_3]$ only sees these labels with $\Z_2$ coefficients. The rest of the torsion labels therefore belongs to the dynamical theory, not to the bulk TQFT. Here, these labels are the boundary holonomies $r\in H^2(\CN_3,\Z)\cong{\rm Tor}\,H_1(\CN_3,\Z)\cong\Z_p$.}

For $p$ odd, \eqref{sectors sequence CS} splits, and $U(1)^k_{-2Q}$ is ${\rm CS}[\CN_4]$ times the minimal abelian TQFT $\mathcal A^{p,2s}$~\cite{Hsin:2018vcg} of the $SU(2)$ sectors $\mathfrak m\in\Z^k/Q\Z^k\cong\Z_p$ of~\eqref{sectors sequence}, with $s=-p\,(Q^{-1})_{11}$. For $k=1$, this is ${\rm CS}[\CN_4]\times\mathcal A^{p,2}$, with ${\rm CS}[\CN_4]=U(1)_{\pm2}$ for $p\equiv\pm1$ mod $4$.
For $p$ even, $U(1)^k_{-2Q}$ does not factorise. The line $\ell_0$ is both a genuine line of ${\rm CS}[\CN_4]$ and the $SU(2)$ sector $\nu=\frac p2$, and the sectors with $r$ odd, which are genuine anyons of $U(1)^k_{-2Q}$, are the lines $\xi$ of ${\rm CS}[\CN_4]$ on which $\Xi_0$ ends.

\subsection{Adding boundaries: quiche, sandwich and corners}\label{subsec:slab-corner}

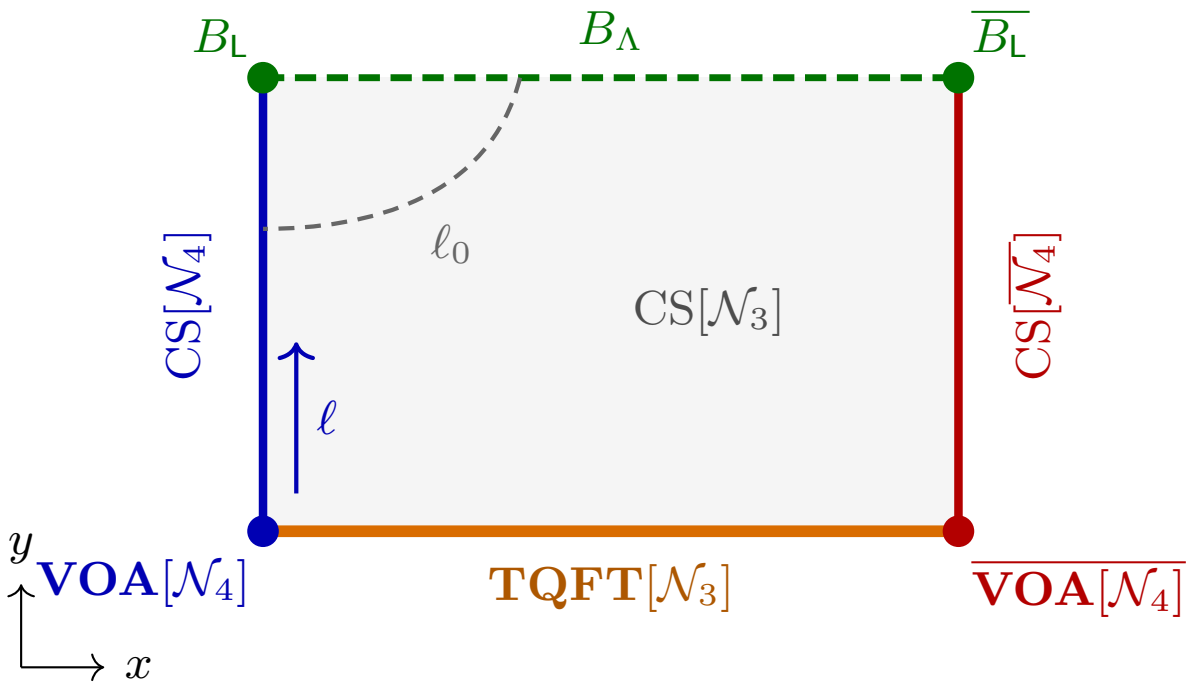
\begin{figure}[t]
\centering
\colorlet{plusc}{blue!70!black}
\colorlet{minusc}{red!70!black}
\colorlet{topc}{green!45!black}
\colorlet{slabc}{orange!85!black}
\tikzset{
  slabedge/.style={line width=2.2pt, slabc},
  plusedge/.style={line width=1.6pt, plusc},
  minusedge/.style={line width=1.6pt, minusc},
  topedge/.style={line width=1.3pt, topc, dash pattern=on 4pt off 2pt},
  corner/.style={circle, inner sep=2.1pt},
}
\begin{tikzpicture}[every node/.style={font=\footnotesize}]
  \fill[gray!8] (0,0) rectangle (4.6,3.0);
  \node[black!70] at (2.95,1.45) {${\rm CS}[\CN_3]$};
  \draw[slabedge] (0,0) -- (4.6,0);
  \draw[plusedge] (0,0) -- (0,3.0);
  \draw[minusedge] (4.6,0) -- (4.6,3.0);
  \draw[topedge] (0,3.0) -- (4.6,3.0);
  \node[corner, fill=plusc] at (0,0) {};
  \node[corner, fill=minusc] at (4.6,0) {};
  \node[corner, fill=topc] at (0,3.0) {};
  \node[corner, fill=topc] at (4.6,3.0) {};
  \node[slabc!80!black, below] at (2.3,-0.08) {$\mathbf{TQFT}[\CN_3]$};
  \node[plusc, below left] at (0.05,-0.05) {$\mathbf{VOA}[\CN_4]$};
  \node[minusc, below right] at (4.55,-0.05) {$\overline{\mathbf{VOA}[\CN_4]}$};
  \node[topc, above] at (2.3,3.05) {$B_\Lambda$};
  \node[topc, above left] at (0.05,3.0) {$B_{\mathsf L}$};
  \node[topc, above right] at (4.55,3.0) {$\overline{B_{\mathsf L}}$};
  \node[plusc, rotate=90] at (-0.5,1.5) {${\rm CS}[\CN_4]$};
  \node[minusc, rotate=90] at (5.1,1.5) {${\rm CS}[\overline{\CN_4}]$};
  \draw[->, thick, plusc] (0.22,0.25) -- (0.22,1.25);
  \node[plusc, right] at (0.22,0.75) {$\ell$};
  \draw[thick, black!60, densely dashed] (1.7,3.0) .. controls (1.5,2.2) and (0.7,2.0) .. (0,2.0);
  \node[black!60] at (1.25,1.9) {$\ell_0$};
  \draw[->] (-1.6,-0.9) -- (-1.05,-0.9) node[right] {$x$};
  \draw[->] (-1.6,-0.9) -- (-1.6,-0.35) node[above] {$y$};
\end{tikzpicture}
\caption{\label{fig:slab corner} The slab and corner picture, where every point is a copy of $\CC$. The slab $\mathbf{TQFT}[\CN_3]$ (orange) bounds the 4d theory ${\rm CS}[\CN_3]$ (grey), and it meets ${\rm CS}[\CN_4]$ (blue) and ${\rm CS}[\overline{\CN_4}]$ (red) at the two chiral corners, which support $\mathbf{VOA}[\CN_4]$ and its mirror image. The topological boundary $B_\Lambda$ and the topological corners $B_{\mathsf L}$ (green) encode the global structure. A line $\ell$ of ${\rm CS}[\CN_4]$ ends at the corner on a summand $\CX_\lambda$ with $\lambda=\ell$ mod $2$, and the line $\ell_0$ of ${\rm CS}[\CN_3]$ is drawn ending on $B_\Lambda$, which requires $\Lambda=\Lambda_{\rm hol}$. In general, the two top corners need not be mirror images of each other, see subsection~\ref{subsec:square}.}
\end{figure}

Subsection~\ref{subsec:CS slab} was only concerned with the 7d TQFT and the corresponding Chern--Simons slab. In the symmetry TFT (SymTFT) framework~\cite{Gaiotto:2020iye, Apruzzi:2021nmk, Freed:2022qnc, Bhardwaj:2023ayw, Schafer-Nameki:2023jdn}, a relative field theory is obtained as a `quiche'~\cite{Freed:2022qnc} by adding a physical boundary condition --- here, the 6d SCFT itself, which gives the bottom edge of figure~\ref{fig:slab corner}. An absolute physical theory is then obtained by adding a topological boundary condition on the other side, shown at the top of figure~\ref{fig:slab corner}, which turns the `quiche' into a `sandwich'~\cite{Gaiotto:2020iye, Freed:2022qnc}.%
\footnote{We claim no responsibility for the culinary mess. The slab picture of the earlier sections is also a sandwich of sorts, but in this paper we reserve that term for the SymTFT sandwich.}
When the physical theory lives on a manifold with boundary, as it does here, we must consider the 7d theory on manifolds with corners~\cite{Bhardwaj:2024igy, Gukov:2025dol}.

\medskip\noindent
Concretely, the 6d theory is a physical boundary condition of ${\rm CS}_7$, which we place at $y=0$, with $y\geq0$ the seventh direction. This quiche describes the relative theory. The sandwich then cuts off the seventh direction at $y=1$ with a topological boundary condition. Reducing on the four-manifold, we obtain a configuration of theories on $\CC\times R$, where $R=[0,1]_x\times[0,1]_y$ is the rectangle of figure~\ref{fig:slab corner}. This is the Chern--Simons slab of figure~\ref{fig:CS slab}, now with boundaries at the bottom and at the top. Such configurations were studied in detail in~\cite{Gukov:2025dol}, which we follow closely. The interior and the vertical edges of $R$ support ${\rm CS}[\CN_3]$ and ${\rm CS}[\CN_4]$, as above. The new strata are the bottom edge, which supports the relative TQFT, and the four corners.

\medskip\noindent
{\bf The relative TQFT on the slab.} The bottom edge of figure~\ref{fig:slab corner} supports the relative theory $\mathbf{TQFT}[\CN_3]$ on $\CC\times[0,1]_x$, at the physical boundary of ${\rm CS}[\CN_3]$. This is the slab of figure~\ref{CFT:fig slab}. Its lines carry the boundary data $(a,r)$, with $r\in H^2(\CN_3,\Z)\cong\Z_p$ the boundary holonomy~\eqref{r of rho}. For $p$ odd, ${\rm CS}[\CN_3]$ is invertible, and $\mathbf{TQFT}[\CN_3]$ is an absolute theory. For $p$ even, the lines with $r$ odd sit at the end of the bulk surface $\Xi_0$, and we need one of the two topological boundary conditions $B_\Lambda$ of~\eqref{Lambda choices} at the top of the rectangle. Collapsing $y$ then gives us the absolute theory ${\rm TQFT}[\CN_3]_\Lambda$, with $SU(2)$ boundary data for $\Lambda_{\rm hol}$ and $SO(3)$ boundary data for $\Lambda_{\rm flux}$. The two theories are related by a $\Z_2$ gauging. ${\rm TQFT}[\CN_3]_{\Lambda_{\rm hol}}$ is obtained from ${\rm TQFT}[\CN_3]_{\Lambda_{\rm flux}}$ by gauging the one-form symmetry generated by $\ell_0$, which is a fermionic gauging for $p\in4\Z+2$, and conversely by gauging the dual zero-form symmetry. The choice of $B_\Lambda$ only depends on $\CN_3$. In the previous sections,  all the boundary holonomies $r\in\Z_p$ appeared, including those of the $SO(3)$ bundles with $r$ odd, hence we implicitly chose $\Lambda_{\rm flux}$, so that ${\rm TQFT}[\CN_3]\equiv{\rm TQFT}[\CN_3]_{\Lambda_{\rm flux}}$. 

\medskip\noindent
{\bf The relative chiral algebra.} The bottom corners, where the slab meets ${\rm CS}[\CN_4]$ and its mirror image, support the relative chiral algebra $\mathbf{VOA}[\CN_4]$ and its mirror image. A module $\mathcal M_{a,\rho}$ sits at the junction of two lines that meet at the corner. One is the line $(a,r(\rho))$ of $\mathbf{TQFT}[\CN_3]$, which carries the boundary holonomy, and the other is a line of ${\rm CS}[\CN_4]$, which carries the 7d data of $\rho$ in the sense of~\eqref{sectors sequence CS}. The spins $-\frac14Q(\hat\lambda,\hat\lambda)$ of the flux terms in~\eqref{Mas} are the spins of these junctions. A given line $(a,r)$ of the slab can thus end on any of the $2^k$ modules $\mathcal M_{a,\rho}$ with $r(\rho)=r$, which differ by the lines $\ell\in H_2(\CN_4,\Z_2)$ that run up the vertical edge.

In particular, by~\eqref{m of lambda}, the summand $\CX_\lambda$ of subsection~\ref{subsec:VOA def} lies in the sector $\rho_{\rm vac}+\ell(\lambda)$, in the notation~\eqref{rho plus ell}, with
\be\label{ell of lambda}
    \ell(\lambda) \equiv\lambda \mod 2\;\;\in H_2(\CN_4,\Z_2) \cong \Z_2^k~.
\ee
It sits at the end of the trivial line of $\mathbf{TQFT}[\CN_3]$ and of the line $\ell(\lambda)$ of ${\rm CS}[\CN_4]$, as in figure~\ref{fig:slab corner}. For $\lambda$ even, $\CX_\lambda$ is a chiral current of the default algebra~\eqref{VOA min}. For $\lambda$ odd, it is a current as far as the slab is concerned, but it sits at the end of a non-trivial line of ${\rm CS}[\CN_4]$. Since $\CK\cdot\lambda=Q(\lambda,\lambda)$ mod $2$ by Wu's formula, the weights~\eqref{VOA weights} and the OPE exponents only depend on the classes $\ell=\ell(\lambda)$ modulo integers,
\be\label{Z2 grading}
    h(\CX_{\lambda})=\tfrac14\,Q(\ell,\ell)~,\qquad h(\CX_{\lambda''})-h(\CX_{\lambda})-h(\CX_{\lambda'})=\tfrac12\,Q(\ell,\ell')\qquad{\rm mod}~1~,
\ee
for any $\CX_{\lambda''}$ in the fusion of $\CX_\lambda$ with $\CX_{\lambda'}$. The braiding is that of the lines $\ell$ in~\eqref{CS N4 data}, while the spins differ by $\frac12Q(\ell,\ell)$ because the vacuum sits in the sector of the characteristic class, as we discuss in subsection~\ref{subsec:corner-global}. The relative chiral algebra contains {\it all} the possible summands,
\be\label{VOA rel}
    \mathbf{VOA}[\CN_4]=\bigoplus_{\lambda\in\Z^k_{\geq0}}\CX_\lambda~,
\ee
with the OPE monodromies $(-1)^{Q(\ell,\ell')}$ that follow from~\eqref{Z2 grading}. Its modules are the same $\mathcal M_{a,\rho}$ as in~\eqref{Mas}, but the summands with $\lambda$ odd now map $\mathcal M_{a,\rho}$ to $\mathcal M_{a,\rho+\ell(\lambda)}$. These summands relate the $2^k$ distinct modules that can sit at the end of a given line $(a,r)$ of $\mathbf{TQFT}[\CN_3]$.

After gluing to the mirror image as in section~\ref{sec.4}, a field $\CX_\lambda\otimes1$ with $\lambda$ odd, inserted on one half of $\CM_4$, has the fluxes~\eqref{CFT:lambda} on the two halves. It therefore carries the 't~Hooft flux $\ell(\lambda)$ through the spheres $\Sigma_j$ that cross the cut, and it sits at the end of the anyon $w=(Q\ell,\ell)$ of ${\rm CS}[\CM_4]$. 
Which of these summands become genuine currents is decided by the top corners $B_{\mathsf L}$, where $B_\Lambda$ meets ${\rm CS}[\CN_4]$~\cite{Gukov:2025dol}. Unlike $B_\Lambda$, the corners depend on the filling $\CN_4$. We discuss them next.

\subsection{Collapsing the corner: local sectors}\label{subsec:corner-global}

Consider first collapsing the $y$ direction at each corner, as in figure~\ref{fig:slab collapses}(b). The lines of ${\rm CS}[\CN_4]$ that can end on the topological corner $B_{\mathsf L}$ become local operators, and the summands $\CX_\lambda$ at their other end become currents. For a subgroup $\mathsf L\subset H_2(\CN_4,\Z_2)$ of {\it local sectors}, we obtain the extension
\be\label{VOA main result}
    {\rm VOA}[\CN_4,\mathsf L]=\bigoplus_{\lambda\in\Z^k_{\geq0}\,:\;\ell(\lambda)\,\in\,\mathsf L}\CX_{\lambda}\;\subset\;\mathbf{VOA}[\CN_4]~,
\ee
The choice of $\mathsf L$ is the chiral analogue of a choice of global form of the gauge group in the interior of $\CN_4$.

\medskip\noindent
{\bf Conditions on the local sectors.} For a fixed boundary condition $B_\Lambda$, the subgroup $\mathsf L$ must satisfy two conditions~\cite{Gukov:2025dol}:%
\footnote{Our $\mathsf L$ plays the role of the corner datum $L_\delta$ of~\cite{Gukov:2025dol}, and our conditions~(i) and~(ii) are their conditions~(2) and~(1a)--(1b), respectively, translated to our setting.}
\begin{itemize}
    \item[(i)] \emph{$\mathsf L$ is isotropic,} namely
    \be
        Q(\ell,\ell')\in2\Z~, \qquad  \text{for all } \ell,\ell'\in\mathsf L~.
    \ee
    This is the mutual locality of the fields of the chiral algebra, since by~\eqref{Z2 grading} the monodromy of $\CX_\lambda$ around $\CX_{\lambda'}$ is $(-1)^{Q(\ell,\ell')}$. In the 3d language, lines can end on the same topological corner only if they braid trivially with each other. For $\ell'=\ell$, the condition is that $h(\CX_\lambda)\equiv\frac14Q(\ell,\ell)$ mod $1$ lies in $\{0,\frac12\}$, so that each element of $\mathsf L$ is either a boson or a fermion. Unlike for the line operators of a 4d gauge theory~\cite{Aharony:2013hda}, the pairing is symmetric, and this diagonal condition is not automatic.
    
    \item[(ii)] \emph{$\mathsf L$ is compatible with the edge,} namely
    \be\label{L edge}
        {\rm rad}\subset\mathsf L\quad\text{for}\ \ \Lambda_{\rm hol}~,\qquad\qquad \mathsf L\cap{\rm rad}=0\quad\text{for}\ \ \Lambda_{\rm flux}~.
    \ee
    For $\Lambda_{\rm hol}$, the line $\ell_0$ ends on $B_\Lambda$, hence it also ends at the top corner. For $\Lambda_{\rm flux}$, it is a genuine line of ${\rm TQFT}[\CN_3]_{\Lambda_{\rm flux}}$, which detects the sectors with $w_2(E)|_{\CN_3}\neq0$, and it cannot end on $B_\Lambda$, nor at the top corner. 
\end{itemize}
The two top corners of figure~\ref{fig:slab corner} can be chosen independently, subject to these conditions for the same $\Lambda$, as we discuss at the end of subsection~\ref{CFT:subsec global}. The lines of ${\rm CS}[\CN_4]$ in $\mathsf L$ end at the corner, and those in ${\rm rad}$ are accounted for by the choice of $\Lambda$. Any other line that braids non-trivially with $\mathsf L$ is removed by the corner, while the lines that braid trivially with it,
\be\label{L perp}
    \mathsf L^\perp \equiv \big\{\ell'\in H_2(\CN_4,\Z_2)\;\big|\; Q(\ell,\ell')\in 2\Z\;\;\text{for all}\;\ell\in\mathsf L\big\}~,
\ee
survive. Since $\mathsf L^\perp$ contains both $\mathsf L$ and ${\rm rad}$, the surviving lines that are not already accounted for form a residual finite TQFT,
\be\label{T res}
    \mathcal T_{\rm res}=\mathsf L^\perp/(\mathsf L+{\rm rad})~,
\ee
and ${\rm VOA}[\CN_4,\mathsf L]$ is a chiral boundary condition for ${\rm TQFT}[\CN_3]_\Lambda\times\mathcal T_{\rm res}$. We call $\mathsf L$ {\it Lagrangian} if
\be\label{L Lagrangian}
    \mathsf L^\perp=\mathsf L+{\rm rad}~.
\ee
Then $\mathcal T_{\rm res}$ is trivial, no further operator can be added to the algebra, and the corner is absolute. Unlike the absolute theories ${\rm CFT}[\CM_4,\mathbb L]$ to be discussed in subsection~\ref{CFT:subsec global}, which exist for every $\CM_4$, an absolute corner VOA need not exist --- we will discuss this point further below. 

\medskip
\noindent
{\bf Modules.} Given $\mathsf L$, the modules of ${\rm VOA}[\CN_4,\mathsf L]$ are built from the $\mathcal M_{a,\rho}$ of~\eqref{Mas} in two steps. First, by~\eqref{weight additivity}, the monodromy of $\CX_\lambda$ around $\mathcal M_{a,\rho}$ is
\be\label{monodromy module}
    e^{2\pi i(\mathfrak m-\mathfrak m_{\rm vac})\cdot\lambda}=(-1)^{\langle\widetilde w(\rho),\,\ell(\lambda)\rangle}~,\qquad\quad\widetilde w(\rho)\equiv w_2(E)-w_2(\CN_4)\in H^2(\CN_4,\Z_2)~,
\ee
which only depends on the 't~Hooft flux of the sector relative to that of the vacuum. Hence $\mathcal M_{a,\rho}$ is local with respect to the algebra if and only if $\langle\widetilde w(\rho),\ell\rangle=0$ for all $\ell\in\mathsf L$, which selects $2^kp/|\mathsf L|$ of the $2^kp$ flux sectors. The remaining sectors give twisted modules, around which some of the $\CX_\lambda$ pick up a sign. Secondly, the currents $\CX_\lambda$ map the sector $\rho$ to $\rho+\ell(\lambda)$, by~\eqref{rho plus ell}, so that the modules of ${\rm VOA}[\CN_4,\mathsf L]$ are the sums
\be\label{VOA modules}
    \bigoplus_{\ell\in\mathsf L}\mathcal M_{a,\rho+\ell}~.
\ee
Since $\mathsf L$ acts freely on the flux sectors, we are left with $2^kp/|\mathsf L|^2$ families of modules, each depending on the continuous parameter $a$. For an absolute corner with $p$ odd, there are exactly $p$ of them, labelled by the boundary holonomy $r(\rho)\in\Z_p$. For an absolute corner with $p$ even, there are $\frac p2$ families for $\Lambda_{\rm hol}$ and $2p$ families for $\Lambda_{\rm flux}$. Since $\ell_0$ is a fermion for $p\in4\Z+2$, ${\rm VOA}[\CN_4,\mathsf L]$ is then a vertex superalgebra for $\Lambda_{\rm hol}$. Fermions can also appear in $\mathsf L$ outside the radical for either boundary condition $\Lambda$, as we will see in the examples.

\medskip
\noindent
{\bf The vacuum sector.} All the summands $\CX_\lambda$ have the boundary holonomy~\eqref{r of rho} of the vacuum,
\be\label{r vac}
    r(\rho_{\rm vac}+\ell)=r(\rho_{\rm vac})=1+q \mod p~,
\ee
since the shift~\eqref{rho plus ell} changes $2p\,(Q^{-1}\mathfrak m)_1$ by a multiple of $p$. This is the class of $\CK|_{\CN_3}$ in $H^2(\CN_3,\Z)$, which is trivial only for $\CN_3=L(p,p-1)$. Moreover, by~\eqref{vacuum sector}, the vacuum has 't~Hooft flux $w_2(E)=w_2(\CN_4)$, not $w_2(E)=0$, and $\CX_\lambda$ has $w_2(E)=w_2(\CN_4)+Q\lambda$ mod $2$. On a non-spin $\CN_4$, the $SU(2)$ bundles therefore sit in the sectors $\rho_{\rm vac}+\ell_{SU(2)}$, up to the boundary holonomy, where $\ell_{SU(2)}$ is defined by $Q\,\ell_{SU(2)}=w_2(\CN_4)$ mod $2$. This class always exists, and it is defined modulo ${\rm rad}$. The $SU(2)$ theory thus computes conformal blocks in the sectors of the vacuum module if and only if $\ell_{SU(2)}\in\mathsf L$.

\medskip
\noindent
{\bf Existence of an absolute corner.} The choice of $\mathsf L=0$ gives us the default algebra~\eqref{VOA min}, where every flux sector gives an ordinary module, and the corner is as far from absolute as possible, with $\mathcal T_{\rm res}=H_2(\CN_4,\Z_2)/{\rm rad}$. By condition~(ii), this choice requires $\Lambda_{\rm flux}$ for $p$ even, while the minimal choice for $\Lambda_{\rm hol}$ is $\mathsf L={\rm rad}$. For $\mathsf L\neq0$, the conformal blocks are the sums $\sum_{\ell\in\mathsf L}\Psi_{\CN_4}(a,\rho+\ell;\q)$, with unit coefficients. For the characters, this is required by the modular transformation~\eqref{CFT:cardy}. By~\eqref{monodromy module}, the non-local sectors cancel in the $S$-transform of $\sum_{\ell\in\mathsf L}\chi_{\rho_{\rm vac}+\ell}$. The density of the remaining ones is the gluing measure~\eqref{gluing N3}, which satisfies
\be\label{mu shift ell}
\mu_{\CN_3}(a,\rho+\ell)=(-1)^{Q(\ell,\ell)}\,\mu_{\CN_3}(a,\rho)~,
\ee
so that it takes the same value on all the flux sectors that make up a module of ${\rm VOA}[\CN_4,\mathsf L]$, since $\mathsf L$ is isotropic. The result is therefore a combination of the characters of the extended modules. For $\CN_4=D(\CO(-2))$ and $\mathsf L={\rm rad}$, the sum gives the Neveu--Schwarz character~\eqref{eq.F2.characters}. With insertions, it reproduces the relative weight of the even and odd channels of super-Liouville theory~\eqref{eq.F2.capblocks}, which the superconformal Ward identities do not fix. For fields in sectors with $w_\Sigma\neq0$, the two-dimensional amplitudes also carry the cocycle factors of subsection~\ref{CFT:subsec global}, which only depend on the sectors.
An isotropic $\mathsf L$ compatible with $\Lambda$ always exists, and ${\rm VOA}[\CN_4,\mathsf L]$ is then a genuine, local vertex algebra. A Lagrangian $\mathsf L$, however, need not exist. The form $Q$ mod $2$ is non-degenerate on $H_2(\CN_4,\Z_2)/{\rm rad}$, of dimension $d\equiv{\rm rank}(Q\;{\rm mod}\;2)$, and its maximal isotropic subspaces have dimension $\lfloor d/2\rfloor$. Since ${\rm rad}$ is $\Z_2$ for $p$ even and trivial for $p$ odd, we have $d=k-1$ or $d=k$, respectively, and therefore
\be\label{abs criterion}
    \text{a Lagrangian $\mathsf L$ exists}\quad\Longleftrightarrow\quad{\rm rank}(Q\;{\rm mod}\;2)\in 2\Z\quad\Longleftrightarrow\quad k+p\in 2\Z+1~.
\ee
When this fails, a maximal $\mathsf L$ leaves a single semion in $\mathcal T_{\rm res}$, a line $s$ with $s\times s=1$ and spin $\pm\frac14$, which can neither end at the corner nor be removed. The corner is then unavoidably relative. On a Riemann surface of genus $g$, it gives a vector with $2^g$ components rather than a number, which must be retained when gluing. As we explain at the end of subsection~\ref{CFT:subsec global}, it pairs off with the mirror corner, so that a relative corner does not obstruct an absolute 2d CFT on the closed four-manifold. Note that~\eqref{abs criterion} is a property of the filling, not of $\CN_3$. The blow-up $\widetilde\CN_4$ of $\CN_4$ at a fixed point is another filling of the same $\CN_3$, with $k+1$ compact spheres, so that exactly one of $\CN_4$ and $\widetilde\CN_4$ admits an absolute corner. Similarly, the $A_{p-1}$ resolution, with $k=p-1$, always does, while $D(\CO(-p))$ does if and only if $p$ is even. When a Lagrangian $\mathsf L$ exists, it may be bosonic or fermionic. In the latter case, ${\rm VOA}[\CN_4,\mathsf L]$ is a vertex superalgebra, whose conformal blocks depend on a choice of spin structure on $\CC$.

\subsection{Collapsing the slab: from partition vector to absolute CFT}\label{CFT:subsec global}

Consider now collapsing the $x$ direction first, as in figure~\ref{fig:slab collapses}(c). The slab and its two chiral corners give us a relative 2d theory $\mathbf{CFT}[\CM_4]$, at the bottom boundary of ${\rm CS}[\CM_4]$. An absolute CFT is then obtained by choosing a topological boundary condition $B_{\mathbb L}$ of ${\rm CS}[\CM_4]$ at the top, that is, a consistent set $\mathbb L$ of anyons that can end on it. Since these anyons are the 't~Hooft fluxes on $\CM_4$, this is a choice of the 't~Hooft fluxes that are summed over in 4d.

\medskip\noindent
{\bf The partition vector.} In section~\ref{sec.4}, we restricted to the bundles on $\CM_4$ with $\rho'=\rho$, see~\eqref{CFT:diag fluxes}. In general, by~\eqref{CFT:lambda}, the allowed pairs of flux sectors~\eqref{sectors} on the two halves are
\be\label{CFT:pairs}
    (\rho,\rho')=(\rho,\rho+\ell)~,\qquad\quad \rho\in\Gamma^*/\Gamma~,\quad \ell\in H_2(\CN_4,\Z_2)~,
\ee
with $\rho+\ell$ as in~\eqref{rho plus ell}. The two sectors have the same boundary holonomy, so that the two bundles glue along $\CN_3$, but they may differ by a 't~Hooft flux. Pairs that differ by a common holonomy $\nu\in\Z_p$ are identified, since the diagonal $SU(2)$ sectors are condensed by the slab $\mathbf{TQFT}[\CN_3]$ and, for $p$ even, by the bulk ${\rm CS}[\CN_3]$. The classes of pairs are the 't~Hooft fluxes of the bundle on $\CM_4$,
\be\label{CFT:w}
    w\equiv(2\mathfrak m,2\mathfrak m')\ \ {\rm mod}\ 2H^2(\CM_4,\Z)\quad\in\; H^2(\CM_4,\Z_2)\cong\Z_2^{2k}~,
\ee
which are the anyons~\eqref{CFT:Tbulk M4} of ${\rm CS}[\CM_4]$. In the coordinates~\eqref{CFT:w coords}, $w_D=2\mathfrak m$ mod $2$ is the 't~Hooft flux through the spheres $D_j$, and $w_\Sigma=\ell$ is the 't~Hooft flux through the spheres $\Sigma_j$. Each class $w$ contains exactly $p$ pairs~\eqref{CFT:pairs}, and we write $(\rho,\rho')\in w$. The partition function of $T[\CC]$ on $\CM_4$ at a fixed 't~Hooft flux is the corresponding part of the slab~\eqref{CFT:slab}. For a single gauge group,
\be\label{CFT:sandwich w}
    \mathcal{Z}^{(w)}_{\CM_4}\big[T[\CC]\big]=\frac12\sum_{(\rho,\rho')\in w}\int_{\R}d\sigma\;\mu_{\CN_3}(a,\rho)\;\Psi_{\CN_4}(a,\rho;\q)\;\t\Psi_{\CN_4}(a,\rho';\b\q)~,
\ee
and~\eqref{CFT:slab} is the sum of the $2^k$ components with $w_\Sigma=0$. By~\eqref{CFT:weights}, the fields $V_\alpha$, $\alpha=(a;\mathfrak m,\mathfrak m')$, of the component $w$ have spin $-\frac14w\cdot w$ mod $1$, which is minus the instanton number of the bundle modulo one. The half-hypermultiplet is a section of a bundle on $\CM_4$ if and only if
\be\label{CFT:selection w}
    w_1+w_2+w_3=w_2(\CM_4)~,\qquad\quad w_2(\CM_4)=(\CK\ {\rm mod}\ 2\,,\,0)~,
\ee
so that the 't~Hooft flux measured from that of the vacuum, $\t w\equiv w-w_2(\CM_4)$, is conserved. On the torus,
\be\label{CFT:torus w}
    Z^{(w)}_{T^2}(\tau)=\frac12\sum_{(\rho,\rho')\in w}\int_\R d\sigma\;\chi_{a,\rho}(\q)\,\chi_{a,\rho'}(\b\q)
    =\frac14\sqrt{\frac{p}{\tau_2}}\;\frac{1}{|\eta(\tau)|^{2(k+1)}}\sum_{(\rho,\rho')\in w}\Theta_\rho(\tau)\,\overline{\Theta_{\rho'}(\tau)}~,
\ee
and a standard computation with theta functions gives~\cite{Vafa:1994tf}
\be\label{CFT:VW}
\begin{aligned}
    Z^{(w)}\big(-\tfrac1\tau\big) &=|\tau|^{2\Delta_e}\;2^{-k}\!\!\sum_{w'\in H^2(\CM_4,\Z_2)}\!\!(-1)^{w\cdot w'}\,Z^{(w')}(\tau)~,\\
    Z^{(w)}(\tau+1) & =e^{-\frac{i\pi}2w\cdot w}\,Z^{(w)}(\tau)~,
\end{aligned}
\ee
with $\Delta_e=0$. This is the modular representation of~\eqref{CFT:Tbulk M4}. As discussed in subsection~\ref{CFT:subsec evidence}, the same appears to hold for the one-point functions, with $\Delta_e=\b\Delta_e$ the weight of the insertion, which we denote by $\langle V_{\alpha_e}\rangle^{(w)}_{T^2}$. 
The functions $Z^{(w)}$ are the components of the {\it partition vector} of the relative theory $\mathbf{CFT}[\CM_4]$ on $\CC$, and they mix under the mapping class group of $\CC$. With insertions or at higher genus, however, our formulas only define their sums over isotropic subgroups, for which the cocycle factors of appendix~\ref{app.oneloop} exist.

\medskip\noindent
{\bf Absolute theories.} Two fields of the components $w$ and $w'$ have the mutual monodromy $(-1)^{w\cdot w'}$. A consistent set of local fields therefore corresponds to a subgroup
\be\label{CFT:L}
    \mathbb L\subset H^2(\CM_4,\Z_2)~,\qquad w\cdot w'\in2\Z\quad\text{for all}\ \ w,w'\in\mathbb L~,\qquad\quad |\mathbb L|=2^k~.
\ee
That is, $\mathbb L$ is Lagrangian --- isotropic, including for $w'=w$, and maximal. Maximality is needed for the theory to be absolute; for a non-maximal isotropic $I$, the sectors in $I^\perp/I$ remain as a residual TQFT, and by~\eqref{CFT:VW} the $S$-transform of $\sum_{w\in I}Z^{(w)}$ is proportional to $\sum_{w\in I^\perp}Z^{(w)}$. 
The Lagrangian subgroup $\mathbb L$ defines the topological boundary condition $B_{\mathbb L}$, and therefore the absolute 2d field theory:
\be\label{CFT:spectrum L}
    {\rm CFT}[\CM_4,\mathbb L]~:\qquad\quad \mathscr H_{\mathbb L}=\bigoplus_{w\in\mathbb L}\;\bigoplus_{(\rho,\rho')\in w}\;\int^\oplus_{\R}d\sigma\;\;\mathcal M_{a,\rho}\otimes\overline{\mathcal M_{a,\rho'}}~,
\ee
where the spectrum is given modulo the Weyl reflection. By~\eqref{CFT:VW}, its torus partition function $\sum_{w\in\mathbb L}Z^{(w)}$ is invariant under $S$, and under $T$ up to the signs $e^{-\frac{i\pi}2w\cdot w}=\pm1$. The theory is bosonic if $w\cdot w\in4\Z$ on $\mathbb L$, and it is a spin theory otherwise.
For spin theories, $\frac12 w\cdot w$ mod $2$, which is linear on $\mathbb L$, is the fermion parity. 
Note that $w_2(\CM_4)$ is characteristic hence it belongs to every Lagrangian subgroup, so that $\mathbb L$ is compatible with the selection rule~\eqref{CFT:selection w}.

The diagonal theory of sections~\ref{sec.4} and~\ref{sec.5} is
\be\label{CFT L0}
    {\rm CFT}[\CM_4]\equiv{\rm CFT}[\CM_4,\mathbb L_0]~,\qquad\quad \mathbb L_0=\big\{(w_D,0)\big\}~,
\ee
which consists of the 't~Hooft fluxes that vanish on the spheres $\Sigma_j$ that cross the cut. 
It exists for every $\CN_4$, it is bosonic, and it contains the sectors with $w_2\neq0$ on an equal footing with the $SU(2)$ sectors. More generally, we conjecture that each ${\rm CFT}[\CM_4,\mathbb L]$ is a consistent CFT, exactly as in Conjecture~\ref{CFT:conj CFT}.

The fields with $w_\Sigma\neq0$ sit at the end of a line of ${\rm CS}[\CM_4]$. As for the vertex operators of a lattice, they commute only up to phases beyond those of their spins, which is repaired by cocycle (Klein) factors. We give them in appendix~\ref{app.oneloop}, where we show that they exist for every Lagrangian subgroup, uniquely up to normalisations of the fields within our ansatz. They only matter for trinions with three summed legs, and with them the tests of subsection~\ref{CFT:subsec evidence} pass for every Lagrangian subgroup that we tested, bosonic or fermionic.

\medskip\noindent
{\bf From corners to Lagrangian subgroups.}\label{subsec:square} The corners of subsection~\ref{subsec:corner-global} give some of these theories. Gluing ${\rm VOA}[\CN_4,\mathsf L]$ diagonally to its mirror image, which is its full centre~\cite{Kong:2008ci}, gives the theory~\eqref{CFT:spectrum L} with
\be\label{CFT:L from corner}
    \mathbb L_{\mathsf L}\equiv\big\{(w_D,w_\Sigma)\;\big|\;w_\Sigma\in\mathsf L~,\ \ \langle w_D-w_2(\CN_4),\ell'\rangle=0\ \ \text{for all}\ \ell'\in\mathsf L\big\}~,
\ee
which is Lagrangian for any isotropic $\mathsf L$, by Wu's formula. By~\eqref{mu shift ell}, the pairing of the blocks with the measure $\mu_{\CN_3}$ is the sum of the components~\eqref{CFT:sandwich w} over $\mathbb L_{\mathsf L}$, with unit coefficients. The default corners, with $\mathsf L=0$ and $\Lambda_{\rm flux}$, give $\mathbb L_0$, so that the theories of sections~\ref{sec:VOA corner}--\ref{sec.5} are the choices
\be\label{default global}
    {\rm TQFT}[\CN_3]\equiv{\rm TQFT}[\CN_3]_{\Lambda_{\rm flux}}~,\;
    {\rm VOA}[\CN_4]\equiv{\rm VOA}[\CN_4,0]~,\;
    {\rm CFT}[\CM_4]\equiv{\rm CFT}[\CM_4,\mathbb L_0]~.
\ee
For $p$ even, $\mathsf L={\rm rad}$, with $\Lambda_{\rm hol}$, gives another Lagrangian subgroup,
\be\label{L rad}
    \mathbb L_{\rm rad}=\big\{(w_D,w_\Sigma)\;\big|\;w_\Sigma\in\{0,\ell_0\}~,\ \ \langle w_D,\ell_0\rangle=0\big\}~.
\ee
It contains the bundles whose restriction to $\CN_3$ is an $SU(2)$ bundle, summed over the 't~Hooft flux $\ell_0$ through the spheres $\Sigma_j$. Its sectors have spin $\frac14Q(\ell_0,\ell_0)=\frac p4$ mod $1$, so that it is fermionic for $p\in4\Z+2$ and bosonic for $p\in4\Z$. 

Not every Lagrangian subgroup is of the form~\eqref{CFT:L from corner}. In general, the two top corners need not be mirror images of each other. They are given by two isotropic subgroups $\mathsf L_1$ and $\mathsf L_2$, compatible with the same $\Lambda$, together with a bijection $\mathsf g$ between the local modules of ${\rm VOA}[\CN_4,\mathsf L_1]$ and those of ${\rm VOA}[\CN_4,\mathsf L_2]$, which fixes the vacuum and preserves the fusion, the braiding and the boundary holonomy. Every Lagrangian subgroup arises from exactly one such triple. Indeed, $\mathsf L_1$ and $\mathsf L_2$ are read off from the purely holomorphic and purely anti-holomorphic currents of ${\rm CFT}[\CM_4,\mathbb L]$, which are the classes $w_2(\CM_4)+(Q\ell,\ell)$ and $w_2(\CM_4)+(0,\ell)$ in $\mathbb L$, and $\mathsf g$ is the pairing of the left and right local modules in the spectrum, as for any modular invariant of a maximally extended chiral algebra~\cite{Moore1989}. When the corners are relative, $\mathsf g$ also identifies their residual theories $\mathcal T_{\rm res}$, so that the glued theory is absolute. In the picture, $\mathsf g\neq1$ is a topological defect on one of the vertical edges. It preserves the braiding and shifts the spins by $\frac12\chi$, with $\chi$ a $\Z_2$-valued character, and it is a fermionic symmetry, which requires a spin structure, when $\chi\neq0$. Hence the square of figure~\ref{fig:slab collapses} commutes. For any choice of the topological data $(B_\Lambda,B_{\mathsf L_1},\overline{B_{\mathsf L_2}},\mathsf g)$ at the top of the rectangle, both routes give the same absolute theory, and every theory ${\rm CFT}[\CM_4,\mathbb L]$ arises in this way.

\subsection{Examples: blow-ups and Hirzebruch surfaces}\label{subsec:corner-examples}\label{subsec:F2-global}

We now illustrate the constructions of this section with the examples of section~\ref{sec.5}. They show how the interior and the boundary of $\CN_4$ constrain the global structure of the chiral algebra, and which absolute theories the doubles admit.

\medskip
\noindent
{\bf Blow-ups of $\C^2$.} Let $\CN_4$ be a $k$-fold blow-up of $\C^2$, as in subsection~\ref{sec.F1} for $k=1$. Its intersection form is diagonal in a basis of exceptional classes, $\mathsf E_i\cdot\mathsf E_j=-\delta_{ij}$, which is related to the toric spheres $D_j$ by a unimodular change of basis, and $\CN_3=S^3_b$. The $2^k$ flux sectors are the 't~Hooft fluxes $w_2(E)\in H^2(\CN_4,\Z_2)$. Since $\CN_4$ is not spin, the vacuum sits at $w_2(E)=\sum_i\mathsf E_i$, and the $SU(2)$ sector is the class $\ell_{SU(2)}=\sum_i\mathsf E_i$ relative to the vacuum. There is no radical and no choice of $\Lambda$, and ${\rm CS}[\CN_4]=U(1)_2^{\,k}$ consists of $k$ semions. By iterating~\eqref{eq.F1.VOA}, the default algebra is ${\rm VOA}[\CN_4]\cong\CU^{\otimes k}\otimes{\rm Vir}_b$, and the flux sector $\ell=\sum_i\ell_i\mathsf E_i$, measured from the vacuum, is the module $\CU_{\ell_1}\otimes\cdots\otimes\CU_{\ell_k}\otimes\mathcal V_\sigma$, with $\CU_0$ the vacuum module of $\CU$. By~\eqref{Z2 grading}, writing $|\ell|$ for the number of non-zero entries of $\ell$,
\be\label{blowup grading}
    h(\CX_\lambda)\equiv-\tfrac14|\ell|~,\qquad (-1)^{Q(\ell,\ell')}=(-1)^{\ell\cdot\ell'}~,
\ee
so that $\mathsf L$ is a self-orthogonal binary code of length $k$, whose words are bosons for $|\ell|=0$ mod $4$ and fermions for $|\ell|=2$ mod $4$. By~\eqref{eq.F1.urod-modules}, the extension by $\mathsf L$ is then
\be\label{blowup lattice}
    {\rm VOA}[\CN_4,\mathsf L]\cong V^{\CU}_{\Lambda_{\mathsf L}}\otimes{\rm Vir}_b~,\qquad \Lambda_{\mathsf L}=\tfrac1{\sqrt2}\big\{x\in\Z^k\;\big|\;x\ {\rm mod}\ 2\in\mathsf L\big\}~,
\ee
the lattice $\Lambda_{\mathsf L}$ obtained from the code $\mathsf L$ by Construction~A~\cite{Conway:1999sphere}, with the stress tensor of $k$ Urod algebras. The lattice $\Lambda_{\mathsf L}$ is integral because $\mathsf L$ is self-orthogonal. By~\eqref{abs criterion}, an absolute corner exists if and only if $k$ is even, in which case $\mathsf L$ is a self-dual code, $\Lambda_{\mathsf L}$ is unimodular, and $\mathsf L$ contains $\ell_{SU(2)}$. A purely bosonic absolute corner requires a doubly-even self-dual code, which exists only for $k\in8\Z$.

The double is $\CM_4\cong\#^k\,\overline{\mathbb{CP}}{}^2\,\#^k\,\mathbb{CP}^2$, with intersection form $\langle-1\rangle^k\oplus\langle+1\rangle^k$ in the basis $(\mathsf E_i,\mathsf E'_i)$ of the exceptional spheres of $\CN_4$ and of its mirror image. Modulo $2$, this is the standard inner product on $\Z_2^{2k}$, so that the Lagrangian subgroups~\eqref{CFT:L} are the self-dual binary codes $\mathbb L\subset\Z_2^{2k}$. Since $w_2(\CM_4)$ is the all-ones word, which belongs to every $\mathbb L$, the theory ${\rm CFT}[\CM_4,\mathbb L]$ is Liouville theory times the theory of $k$ chiral and $k$ anti-chiral Urod algebras with spectrum $\bigoplus_{(c,c')\in\mathbb L}\bigotimes_i\CU_{c_i}\otimes\overline{\CU_{c'_i}}$. A word $w$ with weights $|w|_{\mathsf E}$ and $|w|_{\mathsf E'}$ on the two halves has $w\cdot w=|w|_{\mathsf E'}-|w|_{\mathsf E}$ mod $4$, so that ${\rm CFT}[\CM_4,\mathbb L]$ is bosonic if and only if $|w|_{\mathsf E'}-|w|_{\mathsf E}\in4\Z$ for all $w\in\mathbb L$. In terms of the corners, $\mathsf L_1$ and $\mathsf L_2$ are the words of $\mathbb L$ supported on the $\mathsf E_i$ and on the $\mathsf E'_i$ alone. For $\mathsf L_1=\mathsf L_2=0$, $\mathbb L$ is the graph $\{(x,\mathsf gx)\}$ of an orthogonal matrix $\mathsf g\in O_k(\Z_2)$, and $\mathsf g=1$ gives the diagonal theory $\mathbb L_0$.
\begin{itemize}
    \item $k=1$. The only Lagrangian subgroup is $\mathbb L_0$. The corner is not absolute, with $\mathcal T_{\rm res}$ a semion, and the double $\mathbb F_1$ gives Liouville theory times the diagonal theory $\CU_0\overline{\CU_0}\oplus\CU_1\overline{\CU_1}$ of the two Urod modules, in which the semion and its mirror image are paired diagonally.
    \item $k=2$. There are three Lagrangian subgroups. The default corners, glued diagonally or by the map $\mathsf g$ that exchanges the two exceptional spheres, give two bosonic theories. The absolute corners $\mathsf L=\{0,\ell_{SU(2)}\}$ on both sides give a fermionic theory. Its chiral algebra is the vertex superalgebra $(\CU_0\otimes\CU_0\oplus\CU_1\otimes\CU_1)\otimes{\rm Vir}_b$, in which the $SU(2)$ sector is the fermionic half, while the two sectors with a flux through a single exceptional sphere give twisted modules.
    \item $k=3$. There are fifteen Lagrangian subgroups. The six bosonic ones are the graphs of the permutations of the exceptional spheres, which make up $O_3(\Z_2)$. In the nine fermionic ones, $\mathsf L_1$ and $\mathsf L_2$ are each generated by one of the three words of weight $2$, and the residual semions of the two corners are identified by a unique $\mathsf g$.
    \item $k\geq4$. The group $O_k(\Z_2)$ is larger than the group of permutations. For instance, for $k=4$, the matrix $J-\mathbf 1$, with $J$ the matrix with all entries equal to one, exchanges the words of weight one and three, and it gives a fermionic twisted gluing. Corners with doubly-even words, such as $\mathsf L=\{0,\ell_{SU(2)}\}$ for $k=4$, are bosonic.
\end{itemize}

\medskip
\noindent
{\bf Minimal fillings of $L(p,1)$ and doubled four-manifolds $\mathbb F_p$.} For $\CN_4=D(\CO(-p))$, $H_2(\CN_4,\Z_2)=\Z_2$ is generated by the zero section, $\ell=1$, with $Q=(-p)$, and the summands $\CX_\lambda$ with $\lambda$ odd have weights $h(\CX_\lambda)\in-\frac p4+\Z$. For $p$ odd, these weights are $\pm\frac14$ mod $1$, so that $\ell=1$ is not isotropic. Hence $\mathsf L=0$, and the corner is relative, with $\mathcal T_{\rm res}$ the semion theory generated by $\ell=1$. For $p$ even, $Q$ vanishes mod $2$, and ${\rm rad}=H_2(\CN_4,\Z_2)$ is generated by $\ell_0=1$, of spin $\frac p4$, which acts on the flux sectors as $\mathfrak m\to\mathfrak m+\frac p2$. Both choices of corner are then absolute, in agreement with~\eqref{abs criterion}. The default corner $\mathsf L=0$, with $\Lambda_{\rm flux}$, has the $2p$ flux sectors as its modules. The corner $\mathsf L={\rm rad}$, with $\Lambda_{\rm hol}$, gives the algebra $\bigoplus_{\lambda\geq0}\CX_\lambda$, which is bosonic for $p\in4\Z$ and a vertex superalgebra for $p\in4\Z+2$. Its untwisted modules are the $\frac p2$ classes of sectors $\mathfrak m\in\Z$ modulo $\frac p2$, while the sectors $\mathfrak m\in\Z+\frac12$ give twisted modules. For $p=2$, this is $\mathsf F\otimes{\rm SVir}_b$, and the extension for any even $p$ follows from it by the transport of structure of subsection~\ref{subsec:VOA fusion}, since the shift $t\rightarrow t+2$ exchanges commutative and supercommutative algebras on the odd labels.

For the double $\mathbb F_p$, the partition vector has the four components of table~\ref{CFT:tab Fp}, labelled by the 't~Hooft fluxes $(w(C_0),w(F))$ through the section $C_0$ and through the fibre $F=\Sigma_1$. For $p$ odd, the only Lagrangian subgroup is $\mathbb L_0=\{(0,0),(1,0)\}$, obtained from the relative corners $\mathsf L=0$, whose residual semions are paired diagonally. For $p$ even, there are three,
\be\label{Fp Lagrangians}
    \mathbb L_0=\{(0,0),(1,0)\}~,\qquad \mathbb L_{\rm rad}=\{(0,0),(0,1)\}~,\qquad \mathbb L_{\mathsf g}=\{(0,0),(1,1)\}~,
\ee
which come from the default corners, from the corners $\mathsf L={\rm rad}$, as in~\eqref{L rad}, and from the default corners glued by the map $\mathsf g$ that shifts the sectors $\mathfrak m\in\Z+\frac12$ by $\ell_0$, respectively. By table~\ref{CFT:tab Fp}, $\mathbb L_0$ is bosonic, and exactly one of the other two is fermionic, namely $\mathbb L_{\rm rad}$ for $p\in4\Z+2$ and $\mathbb L_{\mathsf g}$ for $p\in4\Z$. Since the absolute theories only depend on the intersection form modulo $4$, which is odd for $p$ odd and even for $p$ even, there is a single absolute theory on $\mathbb F_p$ with $p$ odd, and there are three for $p$ even, two bosonic and one fermionic.

\begin{table}[t]
\centering\small
\def\arraystretch{1.3}
\begin{tabular}{cclcll}
\hline
$w(C_0)$ & $w(F)$ & pairs $(\mathfrak m,\mathfrak m')$ mod $p$ & spin & $\mathbb F_1$ & $\mathbb F_2$\\
\hline
$0$ & $0$ & $\mathfrak m\in\Z$,\ \ $\mathfrak m'=\mathfrak m$ & $0$ & $\CU_1\,\overline{\CU_1}$ & NS, integer spin\\
$1$ & $0$ & $\mathfrak m\in\Z+\frac12$,\ \ $\mathfrak m'=\mathfrak m$ & $0$ & $\CU_0\,\overline{\CU_0}$ & R, $(-1)^{F+\b F}=1$\\
$0$ & $1$ & $\mathfrak m\in\Z$,\ \ $\mathfrak m'=\mathfrak m+\frac p2$ & $-\frac p4$ & $\CU_1\,\overline{\CU_0}$ & NS, half-integer spin\\
$1$ & $1$ & $\mathfrak m\in\Z+\frac12$,\ \ $\mathfrak m'=\mathfrak m+\frac p2$ & $-\frac{p+2}4$ & $\CU_0\,\overline{\CU_1}$ & R, $(-1)^{F+\b F}=-1$\\
\hline
\end{tabular}
\caption{\label{CFT:tab Fp} The four components of the partition vector of $\mathbf{CFT}[\mathbb F_p]$, labelled by the 't~Hooft fluxes through the section $C_0$ and through the fibre $F=\Sigma_1$, with their spin modulo one, and their content for $p=1$ (times Liouville theory, see section~\ref{sec.F1}) and for $p=2$ (in terms of $\mathsf F\otimes{\rm SVir}$, see section~\ref{sec.F2}, with $(-1)^{F+\b F}$ the total fermion parity). The first line is the $SU(2)$ theory. For $p$ odd, the only Lagrangian subgroup is the diagonal theory $\mathbb L_0$, spanned by the first two lines. For $p$ even, there are three Lagrangian subgroups, each spanned by the first line and one of the others. These are the diagonal theory $\mathbb L_0$ (second line), the theory $\mathbb L_{\rm rad}$ (third line), which is fermionic for $p\in4\Z+2$, and a third one (fourth line), which is fermionic for $p\in4\Z$.}
\end{table}

\medskip
\noindent
{\bf The double $\mathbb F_2$: Neveu--Schwarz and Ramond sectors.} The double $\mathbb F_2$ has a familiar two-dimensional CFT interpretation in terms of spin structures. By table~\ref{CFT:tab Fp}, the four 't~Hooft fluxes have spins $0$, $0$, $\frac12$ and $0$ modulo one, so that ${\rm CS}[\mathbb F_2]$ is the $\Z_2$ gauge theory, with the fermion $\psi=(0,1)$ and the two bosons $e=(1,0)$ and $m=(1,1)$. This is the symmetry TFT of a two-dimensional theory with a $\Z_2$ symmetry, and its three topological boundary conditions~\eqref{Fp Lagrangians} are the standard ones~\cite{Gaiotto:2020iye}. Condensing $\psi$ gives a spin CFT, whose correlators depend on a choice of spin structure on $\CC$. On the torus, there are four of them, with Neveu--Schwarz (NS) or Ramond (R) boundary conditions along each cycle. Condensing $e$ or $m$ gives the two bosonic theories that are obtained from it by summing over the spin structures, the two GSO projections, which differ by stacking with the Arf invariant of the spin structure.

For $\CN_4=D(\CO(-2))$, all the global structure comes from the boundary. Indeed, ${\rm rad}=H_2(\CN_4,\Z_2)=\Z_2$ is generated by the class $\ell_0$ that relates the two $SU(2)$ sectors, and all four flux sectors, the anyons of $U(1)_4$, are 7d data. Condition~(ii) then fixes $\mathsf L$ in terms of $\Lambda$, and $\mathsf L$ is Lagrangian either way, in agreement with~\eqref{abs criterion} since $k+p=3$.
\begin{itemize}
    \item For $\Lambda_{\rm flux}$, we have $\mathsf L=0$, and we recover the algebra ${\rm VOA}[D(\CO(-2))]$ of subsection~\ref{sec.F2}, the bosonic subalgebra of $\mathsf F\otimes{\rm SVir}_b$. Its four modules are the two halves ${\rm NS}^\pm$ of the Neveu--Schwarz sector, with $\mathfrak m=0$ and $\mathfrak m=1$, and the two Ramond sectors ${\rm R}_{\pm}$, with $\mathfrak m=\pm\frac12$. The fermion $\ell_0$ is a genuine line of ${\rm TQFT}[\CN_3]_{\Lambda_{\rm flux}}$, and condensing it gives back $\Lambda_{\rm hol}$.
    \item For $\Lambda_{\rm hol}$, we have $\mathsf L={\rm rad}$, and ${\rm VOA}[\CN_4,{\rm rad}]=\mathsf F\otimes{\rm SVir}_b$, with $\lambda$ even and odd its bosonic and fermionic parts~\cite{Bonelli:2011jx, Bonelli:2011kv, Ito:2011mw, Belavin:2011pp}. Its untwisted module is the Neveu--Schwarz sector ${\rm NS}^+\oplus{\rm NS}^-$, the Ramond sectors are twisted modules, and ${\rm TQFT}[\CN_3]_{\Lambda_{\rm hol}}$ is a spin TQFT.
\end{itemize}
The three Lagrangian subgroups~\eqref{Fp Lagrangians} give three absolute theories. Each contains the $SU(2)$ sector $w=0$, the first line of table~\ref{CFT:tab Fp}, together with one of the three other lines.
\begin{itemize}
    \item $\mathbb L_0$ (lines 1 and 2) is the diagonal theory of sections~\ref{sec.4} and~\ref{sec.5}. It is bosonic, and its spectrum is ${\rm NS}^+\overline{{\rm NS}^+}\oplus{\rm NS}^-\overline{{\rm NS}^-}\oplus{\rm R}_+\overline{{\rm R}_+}\oplus{\rm R}_-\overline{{\rm R}_-}$. This is a GSO projection of $\mathsf F\otimes{\rm SL}$, which contains both NS and R fields, all of integer spin. It comes from the default corners, $\mathsf L=0$ with $\Lambda_{\rm flux}$.
    \item $\mathbb L_{\rm rad}$ (lines 1 and 3) comes from the corners $\mathsf L={\rm rad}$, with $\Lambda_{\rm hol}$. Its chiral algebra is the full $\mathsf F\otimes{\rm SVir}_b$, with the free fermion and the supercurrent as local fields, and its local fields are the NS fields of all spins. This is super-Liouville theory times a free fermion, as a spin CFT. Its Ramond fields, lines 2 and 4, sit at the end of the $(-1)^{F+\b F}$ line.
    \item The third Lagrangian subgroup (lines 1 and 4) gives the other GSO projection. It comes from the default corners $\mathsf L=0$, with $\Lambda_{\rm flux}$, glued by the charge conjugation $\mathsf g:\rho\rightarrow-\rho$. This map fixes ${\rm NS}^\pm$ and exchanges ${\rm R}_+$ and ${\rm R}_-$, which flips the fermion parity in the Ramond sector.
\end{itemize}
The three absolute theories are thus the fermionic theory and its two bosonisations. Correspondingly, the four components of the partition vector are linear combinations of the partition functions of the fermionic theory in the four spin structures on the torus. The flux $w(C_0)=0,1$ selects the spatial NS and R sectors, respectively, and within either sector, $w(F)=0,1$ selects the even and odd fermion-parity projections. Explicitly,
\be\label{F2 spin structures}
\begin{split}
    &Z^{(0,0)}=\tfrac12\big(Z_{\rm NS,NS}+Z_{\rm NS,R}\big)~,\qquad Z^{(0,1)}=\tfrac12\big(Z_{\rm NS,NS}-Z_{\rm NS,R}\big)~,\\
    &Z^{(1,0)}=\tfrac12\big(Z_{\rm R,NS}+Z_{\rm R,R}\big)~,\qquad\;\; Z^{(1,1)}=\tfrac12\big(Z_{\rm R,NS}-Z_{\rm R,R}\big)~,
\end{split}
\ee
with $Z^{(w(C_0),w(F))}$ in the notation of table~\ref{CFT:tab Fp}, and with $Z_{\rm X,Y}$ the partition function with spin structure X along the space circle and Y along the time circle, so that $(-1)^{F+\b F}$ is inserted for Y $=$ R. We discuss the four-dimensional global forms on $\mathbb F_2$ at the end of subsection~\ref{CFT:subsec forms}.

\subsection{Global forms of \texorpdfstring{$T[\CC]$}{T[C]} and \texorpdfstring{$S$}{S}-duality}\label{CFT:subsec forms}

The AGT correspondence~\eqref{CFT:AGT} extends to all the absolute theories of subsection~\ref{CFT:subsec global}. For each Lagrangian subgroup $\mathbb L\subset H^2(\CM_4,\Z_2)$, and for any pants decomposition of $\CC=\CC_{g,n}$,
\be\label{CFT:AGT L}
    \Big\langle\prod_{i=1}^nV_{\alpha_i}\Big\rangle^{{\rm CFT}[\CM_4,\mathbb L]}_{\CC_{g,n}}=\;\mathcal{Z}_{\CM_4}\Big[T[\CC_{g,n}]_{\mathbb L}\Big]~,
\ee
where the right-hand side is the partition function of the class $\mathcal S$ theory on $\CM_4$ in which \emph{for every $SU(2)$ gauge group, one sums over all the $SO(3)$ bundles whose 't~Hooft flux lies in $\mathbb L$},
\be\label{CFT:T L}
    \mathcal{Z}_{\CM_4}\Big[T[\CC]_{\mathbb L}\Big]\equiv\sum_{\{w_e\}\,\subset\,\mathbb L}\mathcal{Z}^{(\{w_e\})}_{\CM_4}\big[T[\CC]\big]~,
\ee
with $w_e$ the 't~Hooft flux of the gauge group of the edge $e$ of the pants decomposition, and $\mathcal{Z}^{(\{w_e\})}$ the localisation formula at fixed 't~Hooft fluxes, given by~\eqref{CFT:sandwich w} for each gauge group. As for~\eqref{CFT:AGT}, the trifundamental hypermultiplets only exist if the fluxes obey~\eqref{CFT:selection w} at each trinion, so that $g$ of the sums in~\eqref{CFT:T L} are independent. The content of~\eqref{CFT:AGT L} is twofold. Its left-hand side is a CFT correlator, as conjectured in subsection~\ref{CFT:subsec global}, and its right-hand side is the partition function of the 6d theory on $\CM_4\times\CC$ in a definite polarisation, as we now explain. For $\mathbb L=\mathbb L_0$, this is~\eqref{CFT:AGT}.

\medskip\noindent
{\bf Two more readings of $T[\CC]_{\mathbb L}$.} Besides the geometric description of subsection~\ref{CFT:subsec AGT}, the global structure~\eqref{CFT:T L} can be described in two equivalent ways.
\begin{itemize}
    \item[(1)] \emph{Gauging a one-form symmetry.} The theory $T[\CC]$ with gauge group $SU(2)^{3g-3+n}$ has a $\Z_2^{\,g}$ one-form symmetry, the part of the centre that acts trivially on the matter fields~\cite{Gaiotto:2014kfa}, and $\mathcal{Z}^{(\{w_e\})}$ is its partition function in the presence of the background two-form gauge fields $w_e\in H^2(\CM_4,\Z_2)$. Not gauging this symmetry gives the $SU(2)$ theory, $w_e=0$. Gauging it gives the $SO(3)$ theories, in which all the $w_e$ are summed over. The theory $T[\CC]_{\mathbb L}$ lies in between, with the one-form symmetry gauged but its gauge field restricted to $\mathbb L$. Equivalently, it is a weighted sum over insertions of the topological surface operators that generate the $\Z_2^{\, g}$ one-form symmetry of the $SU(2)$ quiver, wrapped on the two-cycles Poincaré dual to the elements of $\mathbb L$. 
    
    \item[(2)] \emph{Duality invariance.} The 6d theory on $\CM_4\times\CC$ has a partition vector indexed by $H^3(\CM_4\times\CC,\Z_2)\cong H^2(\CM_4,\Z_2)\otimes H^1(\CC,\Z_2)$, and an absolute partition function for each choice of a Lagrangian subgroup of this group~\cite{Witten:1998wy, Tachikawa:2013hya}. The sum~\eqref{CFT:T L} is the choice $\mathbb L\otimes H^1(\CC,\Z_2)$. Since $H^1(\CC,\Z_2)$ is an irreducible representation of the mapping class group of $\CC$, which acts on it through $Sp(2g,\Z_2)$, these are the \emph{only} Lagrangian subgroups that are invariant under the mapping class group. Hence $T[\CC]_{\mathbb L}$ are the only global structures on $\CM_4$ that are invariant under all the $S$-dualities of $T[\CC]$. For $\mathbb L$ bosonic, their partition functions are invariant. For $\mathbb L$ fermionic, they depend on a spin structure on $\CC$, as for the spin CFT ${\rm CFT}[\CM_4,\mathbb L]$, and the duality group permutes them. Only the subgroup that preserves the spin structure leaves them invariant, as in~\eqref{F2 spin structures} for $\mathbb F_2$.
\end{itemize}
We stress that $T[\CC]_{\mathbb L}$ gives a legitimate partition function on the given $\CM_4$, but that it is not a choice of gauge group that makes sense on every four-manifold, since $\mathbb L$ is data of $\CM_4$.

\begin{table}[t]
\centering\small
\def\arraystretch{1.3}
\begin{tabular}{llll}
\hline
theory on $\CM_4\times\CC$ & polarisation & sum over $w_e$ & absolute as a theory on\\
\hline
$T[\CC]$ with gauge group $SU(2)$ & $H^2(\CM_4,\Z_2)\otimes L_\CC$ & $w_e=0$ & any four-manifold\\
$T[\CC]$ with gauge group $SO(3)_+$ & $H^2(\CM_4,\Z_2)\otimes L_\CC'$ & all $w_e$ & any four-manifold\\
$T[\CC]_{\mathbb L}$, i.e.~${\rm CFT}[\CM_4,\mathbb L]$ & $\mathbb L\otimes H^1(\CC,\Z_2)$ & $w_e\in\mathbb L$ & any Riemann surface\\
\hline
\end{tabular}
\caption{\label{CFT:tab polarisations} Three absolute theories obtained from the 6d theory on $\CM_4\times\CC$, for $g\geq1$. Here $L_\CC\subset H^1(\CC,\Z_2)$ is the Lagrangian subgroup spanned by the cycles around the tubes of the pants decomposition, and $L_\CC'$ is a complementary one. The first two are four-dimensional theories, which depend on the choice of $L_\CC$ and are mapped to each other by $S$-duality, as in~\eqref{CFT:S duality}. The third is a two-dimensional theory, which depends on the choice of $\mathbb L$.}
\end{table}

\medskip\noindent
{\bf The $SU(2)$ theory and $S$-duality.} The class-$\mathcal S$ theory with gauge group $SU(2)$ in a given duality frame is a different absolute theory, whose polarisation is of the form $H^2(\CM_4,\Z_2)\otimes L_\CC$, see table~\ref{CFT:tab polarisations}. Let us spell out how $S$-duality acts on it, since this is what distinguishes it from the two-dimensional theory. A class $\mathcal S$ theory with a global structure is labelled by the pair $(\CC,L_\CC)$, and the mapping class group acts on both labels at once~\cite{Tachikawa:2013hya, Aharony:2013hda}. For the $\CN=2^*$ theory, $\CC=\CC_{1,1}$, there are three choices of $L_\CC\subset H^1(\CC,\Z_2)$, which correspond to the gauge groups $SU(2)$, $SO(3)_+$ and $SO(3)_-$. In terms of the partition vector, their partition functions are
\be\label{CFT:global forms}
    \mathcal{Z}_{SU(2)}=Z^{(0)}~,\qquad\quad \mathcal{Z}_{SO(3)_n}=2^{-k}\sum_{w\in H^2(\CM_4,\Z_2)}e^{-\frac{i\pi}2\,n\,w\cdot w}\,Z^{(w)}~,
\ee
with $n$ the discrete theta-angle, $SO(3)_+=SO(3)_0$ and $SO(3)_-=SO(3)_1$, and the transformation~\eqref{CFT:VW} of the partition vector reads
\be\label{CFT:S duality}
\begin{split}
    &\mathcal{Z}_{SU(2)}\big(-\tfrac1\tau\big)=|\tau|^{2\Delta_e}\,\mathcal{Z}_{SO(3)_0}(\tau)~,\\
    &\mathcal{Z}_{SU(2)}(\tau+1)=\mathcal{Z}_{SU(2)}(\tau)~,\qquad\quad \mathcal{Z}_{SO(3)_n}(\tau+1)=\mathcal{Z}_{SO(3)_{n+1}}(\tau)~.
\end{split}
\ee
This is the $S$-duality of the $\CN=2^*$ theory~\cite{Vafa:1994tf}, which states that the partition functions of the different global forms agree at dual values of the coupling. It does \emph{not} say that they are the same function of $\tau$, and as soon as $H^2(\CM_4,\Z_2)$ is non-trivial they are not, because the $SO(3)$ theories include the bundles with $w\neq0$. Hence $\mathcal{Z}_{SU(2)}(\tau)$ is only invariant under the subgroup of the duality group that preserves its global form: it is one component of a vector-valued modular object, whose components the duality group permutes, and $\sum_{w\in\mathbb L}Z^{(w)}$ is a combination which it leaves fixed.

How many global forms there are depends on whether $\CM_4$ is spin~\cite{Vafa:1994tf, Aharony:2013hda}, and both cases occur among our examples:
\begin{itemize}
    \item \emph{$\CM_4$ spin}, that is all the $n_j$ even. Then $w\cdot w$ is even, $n$ is defined modulo $2$, and the orbit of $\mathcal{Z}_{SU(2)}$ under the duality group consists of the three functions $\mathcal{Z}_{SU(2)}$, $\mathcal{Z}_{SO(3)_+}$ and $\mathcal{Z}_{SO(3)_-}$, one for each choice of $L_\CC$. The stabiliser of $\mathcal{Z}_{SU(2)}$ is $\Gamma_0(2)$.
    \item \emph{$\CM_4$ not spin.} Then $w\cdot w$ is only defined modulo $4$, so that $n$ is defined modulo $4$, and the theta-angle of the $SO(3)$ theory has periodicity $8\pi$ instead of $4\pi$. Moreover, there is a second theory of $SU(2)$ type, which sums over the bundles with $w_2(E)=w_2(\CM_4)$ instead of $w_2(E)=0$; in the two-dimensional language, this is the sector that contains the vacuum module, see~\eqref{CFT:selection w}. The orbit of $\mathcal{Z}_{SU(2)}$ then consists of \emph{six} functions, on which the duality group acts as
    \be\label{CFT:six forms}
    \begin{split}
        &\mathcal{Z}_{SU(2)'}\equiv Z^{(w_2(\CM_4))}~,\qquad\quad T\;:\ \ SO(3)_n\rightarrow SO(3)_{n+1}~,\ \ n\in\Z_4~,\\
        &S\;:\ \ SU(2)\leftrightarrow SO(3)_0~,\quad\ SU(2)'\leftrightarrow SO(3)_2~,\quad\ SO(3)_1\leftrightarrow SO(3)_3~,
    \end{split}
    \ee
    with $SU(2)$ and $SU(2)'$ invariant under $T$. The stabiliser of $\mathcal{Z}_{SU(2)}$ is $\Gamma_0(4)$, which has index six in the modular group.
\end{itemize}
In both cases these are different functions of $\tau$, none of which is modular invariant. Since $w_2(\CM_4)$ belongs to every Lagrangian subgroup, on a non-spin $\CM_4$ the correlator of an absolute two-dimensional theory always contains the sum of $\mathcal{Z}_{SU(2)}$ and $\mathcal{Z}_{SU(2)'}$.

\medskip\noindent
{\it The six global forms on $\mathbb F_1$.} The simplest non-spin double is $\mathbb F_1$, with $k=1$. At the mass for which~\eqref{CFT:torus w} applies, set
\[
  \mathcal D(\tau)\equiv\frac{1}{4\sqrt{\tau_2}\,|\eta(\tau)|^4}~,\qquad
  \chi_{\CU_1}(\tau)=\frac{\vartheta_3(2\tau)}{\eta(\tau)}~,\qquad
  \chi_{\CU_0}(\tau)=\frac{\vartheta_2(2\tau)}{\eta(\tau)}~.
\]
In the order of table~\ref{CFT:tab Fp}, the four components of the partition vector are
\[
  \mathcal D(\tau)\Big(
    |\vartheta_3(2\tau)|^2,\,
    |\vartheta_2(2\tau)|^2,\,
    \vartheta_3(2\tau)\,\overline{\vartheta_2(2\tau)},\,
    \vartheta_2(2\tau)\,\overline{\vartheta_3(2\tau)}
  \Big)~.
\]
The six global forms are then
\be\label{CFT:F1 example}
    \begin{aligned}
    \mathcal{Z}_{SU(2)}&=\mathcal D(\tau)\,\big|\vartheta_3(2\tau)\big|^2~,\qquad
    \mathcal{Z}_{SU(2)'}=\mathcal D(\tau)\,\big|\vartheta_2(2\tau)\big|^2~,\\
    \mathcal{Z}_{SO(3)_n}&=\tfrac12\mathcal D(\tau)\,
         \big|\vartheta_3(2\tau)+i^{\,n}\,\vartheta_2(2\tau)\big|^2~,\qquad n\in\Z_4~.
    \end{aligned}
\ee
They are permuted as in~\eqref{CFT:six forms}. Indeed, $\vartheta_2(2\tau+2)=i\,\vartheta_2(2\tau)$, $\vartheta_3(2\tau+2)=\vartheta_3(2\tau)$ and
\[
  \begin{pmatrix}\vartheta_3(-2/\tau)\\ \vartheta_2(-2/\tau)\end{pmatrix}
  =\sqrt{-i\tau/2}\begin{pmatrix}1&1\\1&-1\end{pmatrix}
   \begin{pmatrix}\vartheta_3(2\tau)\\ \vartheta_2(2\tau)\end{pmatrix}~,\qquad
  \mathcal D(-1/\tau)=\frac{\mathcal D(\tau)}{|\tau|}~.
\]
The partition function of the unique absolute two-dimensional theory, Liouville theory times the diagonal theory of the two Urod modules, is
\be\label{CFT:F1 invariant}
    \begin{aligned}
    \mathcal{Z}_{T[\CC]_{\mathbb L}}&=\mathcal D(\tau)\left(|\vartheta_3(2\tau)|^2+|\vartheta_2(2\tau)|^2\right)\\
    &=\mathcal{Z}_{SU(2)}+\mathcal{Z}_{SU(2)'}=\mathcal{Z}_{SO(3)_0}+\mathcal{Z}_{SO(3)_2}=\mathcal{Z}_{SO(3)_1}+\mathcal{Z}_{SO(3)_3}~,
    \end{aligned}
\ee
which is modular invariant. At a generic mass the blow-up formula pairs the same Urod characters with the Liouville one-point function. In particular, $\mathcal{Z}_{SU(2)}=|\chi_{\CU_1}|^2\langle V_P\rangle_{{\rm L},T^2}$, which is the first term of~\eqref{eq.F1.torus-correlator}, $\mathcal{Z}_{SU(2)'}=|\chi_{\CU_0}|^2\langle V_P\rangle_{{\rm L},T^2}$ and $\mathcal{Z}_{SO(3)_n}=\frac12|\chi_{\CU_1}+i^{\,n}\chi_{\CU_0}|^2\langle V_P\rangle_{{\rm L},T^2}$, up to the normalisations of subsection~\ref{sec.F1}. 
At generic mass, we have tested each arrow of~\eqref{CFT:six forms} numerically, and their analogues on spin doubles, separately on a number of $\CM_4$ doubles including $\mathbb{F}_p$ for $p\leq 5$.

\medskip\noindent
{\it The three global forms on $\mathbb F_2$.} For the spin double $\mathbb F_2$, $\mathcal{Z}_{SU(2)}$ is the first line of table~\ref{CFT:tab Fp}, and $\mathcal{Z}_{SO(3)_\pm}$ are half the sum of the four lines, with a minus sign in $SO(3)_-$ for the third line, which has half-integer spin.

\medskip\noindent
{\bf Two-dimensional interpretation.} In the picture of figure~\ref{fig:slab collapses}(c), the polarisation $\mathbb L\otimes H^1(\CC,\Z_2)$ is a topological boundary condition $B_{\mathbb L}$ of ${\rm CS}[\CM_4]$, which is the same everywhere on $\CC$. The $SU(2)$ polarisation $H^2(\CM_4,\Z_2)\otimes L_\CC$, on the other hand, depends on a choice of cycles on $\CC$, and it is not of this form. Concretely, the torus one-point function of an absolute bosonic CFT is a single function of $\tau$, covariant under the full modular group, and similarly at higher genus. For a spin CFT, there is one such function for each spin structure, and the modular group permutes them. The correlators of ${\rm CFT}[\CM_4,\mathbb L]$ are sums over all the components $w\in\mathbb L$, with signs that depend on the spin structure in the fermionic case. Therefore, for $g\geq1$, \emph{the partition function of the $SU(2)$ theory on $\CM_4$, which is the single component $w_e=0$, is not a correlation function of any of the absolute theories ${\rm CFT}[\CM_4,\mathbb L]$ on $\CC$, in any spin structure}, except when $H^2(\CM_4,\Z_2)$ is trivial, as for $\CM_4=S^4$, where all the functions~\eqref{CFT:global forms} coincide. The two notions of absolute theory, in four and in two dimensions, are complementary. Nevertheless, $\mathcal{Z}_{SU(2)}$ has a precise two-dimensional meaning. It is the component $w_e=0$ of the partition vector, which in terms of ${\rm CFT}[\CM_4,\mathbb L]$ is the correlator with a projector onto the sector $w=0$ inserted in each handle,
\be\label{CFT:SU2}
    \mathcal{Z}_{\CM_4}\Big[T[\CC_{g,n}]_{SU(2)}\Big]=\frac{1}{2^{kg}}\sum_{\eta_1,\cdots,\eta_g\,\in\,\widehat{\mathbb L}}\;\Big\langle\prod_{i=1}^nV_{\alpha_i}\;\prod_{a=1}^g\mathcal U_{\eta_a}(A_a)\Big\rangle^{{\rm CFT}[\CM_4,\mathbb L]}_{\CC_{g,n}}~,
\ee
where $\mathcal U_\eta$ are the topological lines of the $\Z_2^k$ symmetry of ${\rm CFT}[\CM_4,\mathbb L]$ that grades the spectrum~\eqref{CFT:spectrum L} by $w\in\mathbb L$, and $A_a$ are the cycles of $L_\CC$. This depends on $L_\CC$, which is the same datum that defines the $SU(2)$ form of $T[\CC]$ in the first place. For $g=0$ there is no distinction: the 't~Hooft fluxes of all the gauge groups are fixed by the external legs and by~\eqref{CFT:selection w}, and for the flavour backgrounds~\eqref{external legs} of section~\ref{sec.5} they vanish, so that $T[\CC_{0,n}]_{\mathbb L}$ is the $SU(2)$ theory. This is the case of the four-point functions of section~\ref{sec.5}. For the torus one-point functions computed there on $\mathbb F_p$, the $SU(2)$ theory gives the first line of table~\ref{CFT:tab Fp}, and the correlators of the diagonal theory are obtained by adding the second line.

\paragraph*{Acknowledgments} We would like to thank G.~Bonelli, D.~Brennan, A.~Cabo-Bizet, R.~Santachiara, P.~Gavrylenko and A.~Tanzini for discussions and useful comments. LR acknowledges partial support by the INFN. In this work, we used Claude and ChatGPT to help refine our constructions and ideas. We take full responsibility for the contents of this paper.

\appendix

\section{Conventions and one-loop determinants}\label{app.special}\label{app.oneloop}

Here we fix our conventions, derive the one-loop determinants on $\CN_4$ and its double, and explain how cocycle factors turn the ordered trinion~\eqref{CFT:C3} into a local three-point coefficient.

\subsection{Special functions, instantons and Liouville theory}\label{app:subsec conventions}

\noindent{\bf  Special functions.}
The Barnes double gamma function is defined by zeta regularisation~\cite{Alday:2009aq}:
\begin{equation}\begin{aligned}\label{eq.blocks.double-gamma}
    \Gamma_2(x|\epsilon_1,\epsilon_2)&:=\exp\left[\left.\frac{\partial}{\partial s}\zeta_2(s,x|\epsilon_1,\epsilon_2)\right|_{s=0}\right]~,\quad
    \zeta_2(s,x|\epsilon_1,\epsilon_2):=\sum_{r,t\geq0}(x+r\epsilon_1+t\epsilon_2)^{-s}~.
\end{aligned}\end{equation}
For $\epsilon_1,\epsilon_2>0$ and ${\rm Re}\,x>0$ the series converges for ${\rm Re}\,s>2$, and the derivative at $s=0$ is evaluated after analytic continuation in $s$. The resulting function is meromorphic in $x$, and it represents the regularised product $\prod_{r,t\geq0}(x+r\epsilon_1+t\epsilon_2)^{-1}$. The continuation to fixed points with $\epsilon_1\epsilon_2<0$ is discussed in subsection~\ref{app:subsec modes}, see~\eqref{app:eq:local Barnes}. Write $\epsilon_+=\epsilon_1+\epsilon_2$, $\hbar=\sqrt{\epsilon_1\epsilon_2}$, $b^2=\epsilon_1/\epsilon_2$ and $Q_b=b+b^{-1}$. In Liouville units we use $\Gamma_b(x)\equiv\Gamma_2(x\,|\,b,b^{-1})$ and
\begin{equation}\label{eq.blocks.Upsilon}
    \Upsilon_b(x)\equiv\frac{1}{\Gamma_b(x)\,\Gamma_b(Q_b-x)}=\Upsilon_b(Q_b-x)~.
\end{equation}
This fixes the $x$-independent normalisation of $\Gamma_b$ in \eqref{TP:psi S4}. Under a common rescaling by $\lambda>0$,
\begin{equation}
    \Gamma_2(\lambda x\,|\,\lambda b,\lambda b^{-1})=\lambda^{-\zeta_2(0,x\,|\,b,b^{-1})}\Gamma_b(x)~,\qquad\zeta_2(0,x\,|\,b,b^{-1})=\tfrac12 x(x-Q_b)+\tfrac1{12}(Q_b^2+1)~.
\end{equation}
We use the same unit $p\hbar$ for all weights and periods in \eqref{CFT:Upsilon} and for the linear factors in~\eqref{app:eq:GE}. The cone periods $p\epsilon_1,p\epsilon_2$ then become $b,b^{-1}$. For $\C^2$ this amounts to setting $p=1$. In the conformal theories of section~\ref{sec.5} the Coulomb-dependent powers of the scale cancel between the vector and matter determinants. The remaining scale dependence can involve the background masses and geometry. Our choice of units fixes it throughout.

\medskip
\noindent{\bf  One-loop factors.}
In the Dirichlet polarisation of~\eqref{cap state}, a hypermultiplet weight $x$ contributes $\Gamma_2^{\rm loc}(x\,|\,\boldsymbol\epsilon)$. The vector multiplet contributes the inverse factors for the conjugates of the roots, as in~\eqref{app:eq:psi vec}. On $\C^2$ with positive periods, $\Gamma_2^{\rm loc}=\Gamma_2$. For $\mathfrak{su}(2)$ with $\boldsymbol a=(a,-a)$ this gives
\be\label{eq.blocks.one-loop.explicit}
\begin{split}
    Z^{\oneloop}_{\C^2,\rm vec}(a;\boldsymbol\epsilon)&=\prod_{s=\pm}\frac{1}{\Gamma_2(\epsilon_++2sa|\boldsymbol\epsilon)}~,\\
    Z^{\oneloop}_{\C^2,\rm adj}(a;\boldsymbol\epsilon;m)&=\Gamma_2(m|\boldsymbol\epsilon)\prod_{s=\pm}\Gamma_2(m+2sa|\boldsymbol\epsilon)~,\\
    Z^{\oneloop}_{\C^2,\rm fund}(a;\boldsymbol\epsilon;m_f)&=\prod_{s=\pm}\Gamma_2(m_f+sa|\boldsymbol\epsilon)~,\\
    Z^{\oneloop}_{\C^2,\text{anti-fund}}(a;\boldsymbol\epsilon;m_f)&=\prod_{s=\pm}\Gamma_2(m_f-sa|\boldsymbol\epsilon)~.
\end{split}
\ee
The fundamental and anti-fundamental determinants coincide. Sewing the side legs gives $\mathbf 2\otimes\mathbf 2 =\mathbf 3\oplus\mathbf 1$. Each summand contributes one neutral weight, explaining the square of $\Upsilon_b(m/\hbar)$ in~\eqref{eq.S4.torus}. 
On the mirror cap  $\overline{\CN_4}$ we conjugate the hypermultiplet weights as in~\eqref{CFT:conj weight}, which shares the boundary determinants equally between the two caps, independently of the field rescaling~\eqref{CFT:renormalisation}.

\medskip\noindent{\bf  Instantons.}
For the $U(2)$ theory with two anti-fundamental and two fundamental hypermultiplets, the instanton series is
\begin{equation}\label{eq.blocks.Nekrasov}
    Z^{\rm inst,U(2)}_{\C^2,N_f=4}(\boldsymbol a;\boldsymbol\epsilon;\boldsymbol m;\q)=\sum_{\boldsymbol{Y}}\q^{|\boldsymbol{Y}|}\prod_{\alpha=1}^{2}\prod_{s\in Y_\alpha}\frac{\displaystyle\prod_{f=1}^{2}\bigl(\phi_\alpha(s)+m_f\bigr)\prod_{f=3}^{4}\bigl(\phi_\alpha(s)+\epsilon_+-m_f\bigr)}{\displaystyle\prod_{\beta=1}^{2}E_{\alpha\beta}(s)\bigl(\epsilon_+-E_{\alpha\beta}(s)\bigr)}~,
\end{equation}
where the sum runs over all pairs $\boldsymbol{Y}=(Y_1,Y_2)$ of Young diagrams, with $|\boldsymbol Y|=|Y_1|+|Y_2|$, and $\boldsymbol a=(a,-a)$. For a box $s=(i,j)$,
\begin{equation}\label{eq.blocks.weights}
    \phi_\alpha(s)=a_\alpha+(i-1)\epsilon_1+(j-1)\epsilon_2~,\qquad
    E_{\alpha\beta}(s)=a_\alpha-a_\beta-\epsilon_1L_{Y_\beta}(s)+\epsilon_2\bigl(A_{Y_\alpha}(s)+1\bigr)~,
\end{equation}
with the arm and leg lengths $A_Y(s)=Y_i-j$ and $L_Y(s)=Y_j^{\mathrm T}-i$. For the $\CN=2^*$ theory, with an adjoint hypermultiplet of mass $m$,
\begin{equation}\label{eq.blocks.Nekrasov.adj}
    Z^{\rm inst,U(2)}_{\C^2,\CN=2^*}(\boldsymbol a;\boldsymbol\epsilon;m;\q)=\sum_{\boldsymbol{Y}}\q^{|\boldsymbol{Y}|}\prod_{\alpha,\beta=1}^{2}\prod_{s\in Y_\alpha}\frac{\bigl(E_{\alpha\beta}(s)-m\bigr)\bigl(\epsilon_+-E_{\alpha\beta}(s)-m\bigr)}{E_{\alpha\beta}(s)\bigl(\epsilon_+-E_{\alpha\beta}(s)\bigr)}~.
\end{equation}
At $\boldsymbol a=(a,-a)$, dividing these $U(2)$ series by the Heisenberg factor~\eqref{eq.S4.instblocks} gives the Virasoro blocks without their leading powers. We use~\eqref{eq.mass dictionary} on the sphere and $m=\epsilon_+/2+i\hbar P$ on the torus. The full local factor is given in~\eqref{eq.Zinst}.

For example, at $m=0$ the product over boxes in~\eqref{eq.blocks.Nekrasov.adj} is one for each pair of diagrams. Writing $(\q;\q)_\infty=\prod_{n\geq1}(1-\q^n)$, we obtain
\begin{equation}
    Z^{\rm inst}_{\C^2}\big|_{m=0}=\frac{(\q;\q)_\infty^{-2}}{(\q;\q)_\infty^{-1}}=\frac{1}{(\q;\q)_\infty}~,\qquad\CB(\sigma,iQ_b/2;\q)=\frac{\q^{\sigma^2-1/24}}{(\q;\q)_\infty}~.
\end{equation}
This is the Virasoro character. The identity limit of the full one-point function also involves the neutral one-loop factors, as discussed below~\eqref{eq.blocks.one-loop}.

\medskip\noindent{\bf  Liouville theory.}
We reserve $V_P$ for the Weyl-invariant field of~\eqref{eq.S4.CB}. For comparison with the DOZZ convention \cite{Dorn:1994xn,Zamolodchikov:1995aa,Ribault2015}, we suppress the cosmological-constant dependence and an overall constant, and set
\begin{equation}
    V_P^{\rm DOZZ}\equiv N_b(P)\,V_P~,\qquad N_b(P)\equiv\Upsilon_b(Q_b+2iP)=\Upsilon_b(-2iP)~.
\end{equation}
The field rescaling~\eqref{CFT:renormalisation} gives
\begin{equation}\label{eq:DOZZ}
\begin{aligned}
    C_b(P_1,P_2,P_3)&=\Big(\prod_{j=1}^3 N_b(P_j)\Big)\,\mathsf C_{S^4}(P_1,P_2,P_3)\\
    &=\frac{\displaystyle\prod_{j=1}^3\Upsilon_b(Q_b+2iP_j)}{\displaystyle\prod_{s,s'=\pm1}\Upsilon_b\big(\tfrac{Q_b}{2}+i(P_2+sP_1+s'P_3)\big)}~.
\end{aligned}
\end{equation}
Since $V_{-P}=V_P$, the reflected field is $V^{\rm DOZZ}_{-P}=[N_b(-P)/N_b(P)]V^{\rm DOZZ}_P$. Pairing $\sigma$ with $-\sigma$ on a sewn leg supplies precisely the inverse two-point coefficient of the original field,
\begin{equation}
    N_b(\sigma)N_b(-\sigma)=\Upsilon_b(2i\sigma)\,\Upsilon_b(-2i\sigma)=\frac{1}{\mathsf B_{S^4}(\sigma)}~.
\end{equation}
Using~\eqref{eq.S4.one-loop} and~\eqref{eq.S4.torus}, we find
\begin{equation}\label{eq:Liouville4pt}
\begin{aligned}
    C_b(P_1,P_2,\sigma)\,C_b(-\sigma,P_3,P_4)&=\Big(\prod_{j=1}^4 N_b(P_j)\Big)\,\varpi_{S^4}(\sigma)~,\\
    C_b(\sigma,P,-\sigma)&=N_b(P)\,\varpi_{S^4,{\rm tor}}(\sigma)~.
\end{aligned}
\end{equation}
Thus the blocks $\CF$ and $\CB$ are unchanged and each external puncture contributes one factor $N_b(P)$. For the fixed-point factorisation on a general double with equal fluxes on the two caps, including the $c\leq1$ factors, see~\eqref{TP:local product} and the discussion below it.

\subsection{Modes on \texorpdfstring{$\CN_4$}{N4}}\label{app:subsec modes}

In the rest of this appendix, $\Gamma_2$ is the Barnes function~\eqref{eq.blocks.double-gamma}. Every one-loop factor is attached to a \emph{weight}, a pair $(x,v)$ of a linear function $x$ of the Coulomb and mass parameters and of an integral flux $v\in\Z^k$, namely to a $T^2$-equivariant line bundle on $\CN_4$. Its local values at the fixed points, its class and its conjugate are:
\be\label{app:eq:local}
\begin{split}
    &x^{(i)}=x+(Q^{-1}v)_{i-1}\,\epsilon_1^{(i)}+(Q^{-1}v)_i\,\epsilon_2^{(i)}~,\\
    &c(v)\equiv p\,(Q^{-1}v)_1\ \ {\rm mod}\ p~,\qquad\quad (\b x,\b v)\equiv\big(\epsilon_+-x\,,\,-v-\CK\big)~,
\end{split}
\ee
with $(Q^{-1}v)_0=(Q^{-1}v)_{k+1}=0$, as in~\eqref{bdy frame}. The class of the conjugate weight is $\b c=-c-1-q$. The weights that we need are the roots, $(\pm2a,\pm2\mathfrak m)$, of class $\pm r(\rho)$; their conjugates $(\epsilon_+\pm2a,\pm2\mathfrak m-\CK)$; the weights $(m\pm2a,\pm2\mathfrak m)$ and $(m,0)$ of an adjoint hypermultiplet of mass $m$; and the four weights~\eqref{CFT:weights3} of a trinion. The equivariant character of the holomorphic sections is a sum over the fixed points, and it equals the character of the orbifold $\C^2/\Z_p$ in the class $c$ up to a Laurent polynomial:
\be\label{app:eq:char}
    \sum_{i=1}^{k+1}\frac{T^{x^{(i)}}}{\big(1-T^{\epsilon_1^{(i)}}\big)\big(1-T^{\epsilon_2^{(i)}}\big)}=T^x\Big(\sum_{n\in\Lambda_c}T^{n\cdot\boldsymbol\epsilon}+\sum_{n\in\Z^2}{\rm c}_n(v)\,T^{n\cdot\boldsymbol\epsilon}\Big)~,
\ee
with $\Lambda_c\equiv\{n\in\Z^2_{\geq0}\,:\, q\,n_1+n_2= c\ {\rm mod}\ p\}$ and with finitely many non-zero integers ${\rm c}_n(v)$. Thus the modes of $(x,v)$ on $\CN_4$ are those of the cone, $x+n\cdot\boldsymbol\epsilon$ with $n\in\Lambda_c$, together with finitely many \emph{edge modes} with multiplicities ${\rm c}_n(v)$, which are supported on the compact spheres. We set:
\be\label{app:eq:GE}
\begin{split}
    &E_v(x)\equiv\prod_n\big(x+n\cdot\boldsymbol\epsilon\big)^{{\rm c}_n(v)}~,\qquad\quad \mathsf d(v)\equiv\sum_n{\rm c}_n(v)~,
\end{split}
\ee
with $G_c$ the determinant of the cone defined in~\eqref{CFT:cone G}. The \emph{edge factor} $E_v$ is a rational function of $x$, with $E_0=1$, and within a class it is determined by the recursion
\be\label{app:eq:recursion}
    \frac{E_{v+Q\mathfrak e_j}(x)}{E_v(x)}=u^{v_j-1}\,\frac{\Gamma(y)}{\Gamma(y+1-v_j)}~,\qquad u=\epsilon_1^{(j)}~,\quad y=\frac{x^{(j)}}{u}~,
\ee
with $x^{(j)}$ the local value for the flux $v$ and $\mathfrak e_j$ the $j$-th unit vector. Its degree is the Riemann--Roch number minus the regularised count of the modes of the cone,
\be\label{app:eq:RR}
    \mathsf d(v)=\tfrac12Q^{-1}(v,v+\CK)-\theta_{c(v)}~,\qquad\quad \theta_c\equiv\frac1{p^2}\sum_{t=0}^{p-1}t\,\Big(\widehat{(c-qt)}-\widehat{(-qt)}\Big)~,
\ee
with $\theta_{\b c}=\theta_c$. For instance, on $D(\CO(-3))$ one has $\CK=1$ and $E_2(x)=1/(x-\epsilon_+)$.

\medskip\noindent
{\bf The hemisphere determinant.} For a negative period $\epsilon$, re-expand the corresponding factor in~\eqref{app:eq:char} as $(1-T^\epsilon)^{-1}=-T^{-\epsilon}/(1-T^{-\epsilon})$. The shift changes the argument and the minus sign inverts the Barnes factor, giving 
\be\label{app:eq:local Barnes}
    \Gamma_2^{\rm loc}(y\,|\,\epsilon_1,\epsilon_2)\equiv\begin{cases}\Gamma_2(y\,|\,\epsilon_1,\epsilon_2)&\epsilon_1,\epsilon_2>0~,\\[2pt] 1/\Gamma_2(y-\epsilon_2\,|\,\epsilon_1,-\epsilon_2)&\epsilon_1>0>\epsilon_2~,\\[2pt] 1/\Gamma_2(y-\epsilon_1\,|\,-\epsilon_1,\epsilon_2)&\epsilon_2>0>\epsilon_1~,\end{cases}
\ee
with a single prescription for all the fixed points. For real $b$, one fixed point is of the first kind and $k$ are of the other two. The identity~\eqref{app:eq:char} then implies that for a hypermultiplet weight the product of the local factors is the cone determinant divided by the edge factor,
\be\label{app:eq:hemi}
    \psi^{\rm hyp}_{\CN_4}(x,v)\equiv\prod_{i=1}^{k+1}\Gamma_2^{\rm loc}\big(x^{(i)}\,\big|\,\boldsymbol\epsilon^{(i)}\big)=\frac{G_{c(v)}(x)}{E_v(x)}~,
\ee
up to a constant that does not depend on $x$, on the flux or on its class. This is the precise form of the statement made below~\eqref{weight additivity}: the perturbative part of the wavefunction~\eqref{cap state} is the product of the Nekrasov factors of the fixed points, with no additional phase. Similarly, the Dirichlet determinant of the vector multiplet is the product over the modes of the conjugates of the roots,
\be\label{app:eq:psi vec}
    \psi^{\rm vec}_{\CN_4}(a,\mathfrak m)\equiv\prod_{i=1}^{k+1}\prod_{\pm}\frac{1}{\Gamma_2^{\rm loc}\big(\epsilon_1^{(i)}{+}\epsilon_2^{(i)}{\pm}2a^{(i)}\big|\boldsymbol\epsilon^{(i)}\big)}=\frac{E_{2\mathfrak m-\CK}(\epsilon_+{+}2a)\,E_{-2\mathfrak m-\CK}(\epsilon_+{-}2a)}{G_{r-1-q}(\epsilon_+{+}2a)\,G_{-r-1-q}(\epsilon_+{-}2a)}~.
\ee

\medskip\noindent
{\bf Reflection.} The character of the conjugate weight is that of the weight at $T^{-1}$, so that an edge mode $x+n\cdot\boldsymbol\epsilon$ of $(x,v)$ corresponds to the edge mode $-(x+n\cdot\boldsymbol\epsilon)$ of $(\b x,\b v)$, with the same multiplicity. Hence
\be\label{app:eq:conj}
    E_{\b v}(\b x)=(-1)^{\mathsf d(v)}\,E_v(x)~.
\ee
These signs depend on the flux and not only on its class, and they are essential for the consistency of the gluing.

\subsection{One-loop determinants on the double and gluing measure}\label{app:subsec double}

On $\overline{\CN_4}$, in the coordinates in which the local models are $\overline{\C^2}$ with the same parameters $\boldsymbol\epsilon^{(i)}$, the modes of a weight are those of its conjugate. For a hypermultiplet weight and for the vector multiplet, with fluxes $(\mathfrak m,\mathfrak m')$ on the two halves, we therefore have:
\begin{align}
    Z^{\rm hyp}_{\CM_4}(x;v,v')&=\psi^{\rm hyp}_{\CN_4}(x,v)\;\psi^{\rm hyp}_{\CN_4}(\b x,\b v')=\frac{1}{\Upsilon^{[c(v)]}(x)\;E_v(x)\;E_{\b v'}(\b x)}~,\label{app:eq:Zhyp}\\
    Z^{\rm vec}_{\CM_4}(a;\mathfrak m,\mathfrak m')&=\Upsilon^{[r]}(2a)\,\Upsilon^{[-r]}(-2a)\;E_{2\mathfrak m}(2a)\,E_{-2\mathfrak m}(-2a)\nonumber\\
    &\qquad\times E_{2\mathfrak m'-\CK}(\epsilon_++2a)\,E_{-2\mathfrak m'-\CK}(\epsilon_+-2a)~,\label{app:eq:Zvec}
\end{align}
with $\Upsilon^{[c]}(x)=1/\big(G_c(x)G_{\b c}(\b x)\big)$ as in~\eqref{CFT:Upsilon}, which satisfies $\Upsilon^{[\b c]}(\b x)=\Upsilon^{[c]}(x)$. 
Equation~\eqref{app:eq:Zvec} uses roots on one cap and conjugate roots on the other. 
We fix this choice by requiring the charged weights of a massless adjoint hypermultiplet to cancel the vector determinant in the $\CN=4$ theory,
\be\label{app:eq:N=4}
    Z^{\rm vec}_{\CM_4}(a;\mathfrak m,\mathfrak m')\;Z^{\rm hyp}_{\CM_4}(2a;2\mathfrak m,2\mathfrak m')\;Z^{\rm hyp}_{\CM_4}(-2a;-2\mathfrak m,-2\mathfrak m')=1~.
\ee
The other orientation of the modes of the vector multiplet would give $(-1)^{w\cdot w}Z^{\rm vec}_{\CM_4}$, which on a non-spin $\CM_4$ is a different theory: it differs by the action of $T^2$ on the partition vector~\eqref{CFT:VW} of $\mathbf{CFT}[\CM_4]$.

\medskip\noindent
{\bf The measure.} Both Dirichlet determinants~\eqref{app:eq:psi vec} use conjugate roots. Thus the ratio of root to conjugate-root determinants on a single cap gives $\mu_{\CN_3}$ in~\eqref{CFT:B2}. For two positive periods only modes with $n_1n_2=0$ survive, giving $\mu_{S^3}$. For one negative period $\epsilon_-$,~\eqref{app:eq:local Barnes} divides this expression by $4\sin^2(2\pi a/\epsilon_-)$. The tangent weights at the two poles of each compact sphere are opposite, so each sphere contributes one denominator. Hence
\be\label{gluing local}
\mu_{\CN_3}(a,\rho)=\frac{\prod_{i=1}^{k+1}\mu_{S^3}\big(a^{(i)};\boldsymbol\epsilon^{(i)}\big)}{\prod_{j=1}^{k}4\sin^2\!\big(2\pi a^{(j)}/\epsilon_1^{(j)}\big)}~,\qquad\quad \mu_{S^3}(a;\boldsymbol\epsilon)\equiv-4\,\sin\frac{2\pi a}{\epsilon_1}\,\sin\frac{2\pi a}{\epsilon_2}~,
\ee
with $a^{(i)}=a^{(i)}(a,\mathfrak m)$, and $\epsilon_1^{(j)}$ the weight of the tangent space of $D_j$ at $p_v^{(j)}$. This is the gluing rule anticipated in subsection~\ref{subsec: functorial AGT}: each $\C^2$ patch comes with the measure of its boundary $S^3_{b_i}$, which for $\epsilon_1,\epsilon_2>0$ is the Liouville measure~\eqref{gluing measure S3b intro}, and each compact sphere along which two patches are glued removes a factor $(2\sin)^2$, the vector-multiplet measure on $S^2\times S^1$. 
Furthermore, since $\epsilon_2^{(j+1)}=-\epsilon_1^{(j)}$ and $a^{(j+1)}-a^{(j)}=-\mathfrak m_j\,\epsilon_1^{(j)}$, the $2k$ sines along the compact spheres cancel against the denominator of~\eqref{gluing local} up to the sign $(-1)^k\prod_j(-1)^{2\mathfrak m_j}$, and the two sines along the non-compact curves remain:
\be\label{app:eq:M ends}
    \mu_{\CN_3}(a,\rho)=-(-1)^{\sum_j2\mathfrak m_j}\;4\,\sin\frac{2\pi a^{(1)}}{\epsilon_2^{(1)}}\;\sin\frac{2\pi a^{(k+1)}}{\epsilon_1^{(k+1)}}~,
\ee
which is~\eqref{gluing N3}.

\subsection{Signs of the trinion and cocycle factors}\label{app:subsec signs}

Consider three fields $V_{\alpha_i}$, with $\alpha_i=(a_i;\mathfrak m_i,\mathfrak m_i')$ and $\mathfrak m_i'=\mathfrak m_i-\frac12Q\lambda_i$, which satisfy the selection rule~\eqref{CFT:selection w}. Here $\lambda_i$ abbreviates $\lambda_{\Sigma,i}$ of~\eqref{CFT:lambda} for leg $i$. With $\mathsf x_i=2\mathfrak m_i$, let
\be\label{app:eq:pairings}
    w_i\cdot w_j\equiv\langle\lambda_i,\mathsf x_j\rangle+\langle\mathsf x_i,\lambda_j\rangle-Q(\lambda_i,\lambda_j)~,\qquad B_{ij}\equiv\tfrac12\,w_i\cdot w_j~,\qquad S_i\equiv-\tfrac14\,w_i\cdot w_i=\Delta_{\alpha_i}-\b\Delta_{\alpha_i}~,
\ee
which is the pairing~\eqref{CFT:w pairing}. The three-point function~\eqref{CFT:C3}, with the second field in the middle position, has the following properties. It is invariant under the reflection $\alpha\rightarrow\b\alpha\equiv(-a;-\mathfrak m,-\mathfrak m')$ of the first or of the third field, and
\be\label{app:eq:T and P}
\begin{split}
    \mathsf C_{\CM_4}(\alpha_1,\b\alpha_2,\alpha_3)&=(-1)^{w_1\cdot w_3}\;\mathsf C_{\CM_4}(\alpha_1,\alpha_2,\alpha_3)~,\\
    \mathsf C_{\CM_4}(\alpha_2,\alpha_1,\alpha_3)&=(-1)^{S_1+S_2+S_3+B_{12}}\;\mathsf C_{\CM_4}(\alpha_1,\alpha_2,\alpha_3)~,
\end{split}
\ee
with $\mathsf C_{\CM_4}(\alpha_3,\alpha_2,\alpha_1)=\mathsf C_{\CM_4}(\alpha_1,\alpha_2,\alpha_3)$. Here $w_1\cdot w_3=w_1\cdot w_2=w_2\cdot w_3$ mod $2$, and $S_1+S_2+S_3+B_{12}$ is an integer. 
Both signs arise from the edge factors by \eqref{app:eq:conj} and~\eqref{app:eq:RR}, and are trivial when $\mathfrak m'_j=\mathfrak m_j$ for all $j$. Dividing the exchange phase in~\eqref{app:eq:T and P} by the kinematic phase $e^{i\pi(S_3-S_1-S_2)}$ leaves $e^{i\pi(B_{12}+2S_1+2S_2)}$. The cocycle must turn this phase into the statistics factor in (i) below. In gauge theory the signs reflect the Pfaffian ambiguity, since no polarisation of the trifundamental weights is invariant under all three Weyl groups.

On a Lagrangian subgroup $\mathbb L$ all pairings are even, so the reflection sign is trivial. Let $V$ be the image of $\mathbb L$ under $w\mapsto\ell=w_\Sigma$. Choose a basis $v_1,\ldots,v_d$ of $V$ with lifts $\hat v_a\in\{0,1\}^k$. For $\ell=\sum_a c_av_a$, $c_a\in\{0,1\}$, set $\hat\ell=\sum_a c_a\hat v_a$, $\lambda=\hat\ell+2\mathsf n$, $\mu=\mathfrak m-\tfrac12\CK$ and $\b{\mathsf x}=2\mathfrak m'$. We define
\be\label{app:eq:beta}
    \beta(\alpha,\alpha')\equiv\langle\mathsf n,\b{\mathsf x}{}'\rangle+\langle\hat\ell',\mu\rangle+\kappa(\ell,\ell')~,
\ee
where the first term is the compact-boson cocycle and $\kappa$ is a bilinear form on $V$ with values in $\frac12\Z$ mod $2$, to be fixed below. The dressed matrix element of the middle field is
\be\label{app:eq:Cloc}
    \mathsf C^{\rm loc}_{\CM_4}(\alpha_1,\alpha_2,\alpha_3)=e^{i\pi[\beta(\alpha_2,\alpha_1)+t(\ell_2)]}\mathsf C_{\CM_4}(\alpha_1,\alpha_2,\alpha_3)~,
\ee
with $t$ a linear form on $V$ to be determined. 
We evaluate $\kappa(\ell,\ell')=c^T\kappa c'$ and $t(\ell)=\sum_at_ac_a$ on the binary coordinates before reducing modulo two, since $\kappa$ may have half-integral entries. By linearity, $t(\ell_2)=t(\ell_1)+t(\ell_3)$ modulo two. We impose two conditions.

\begin{itemize}
\item[(i)] \emph{Locality.} For fermion parity $F_w=2S\bmod 2$, we require
\begin{equation}
    \mathsf C^{\rm loc}_{\CM_4}(\alpha_2,\alpha_1,\alpha_3)=e^{i\pi(S_3-S_1-S_2)}c(w_1,w_2)\,\mathsf C^{\rm loc}_{\CM_4}(\alpha_1,\alpha_2,\alpha_3)~,
\end{equation}
where $c(w,w')=(-1)^{F_wF_{w'}}$ is trivial in a bosonic theory.

\item[(ii)] \emph{Spin.} Consider a handle sewn from a single leg $\alpha$ that sits in the middle position of two trinions, such as the leg $\texttt{C}$ of the genus-two channel in figure~\ref{fig:num genus two}(a). The two dressings of $\alpha$ must then combine into $e^{i\pi S_\alpha}\eta(\alpha)$, for the handle sewn by plumbing to agree with the trace over its states. In a spin theory, the two ends of the handle are paired by the super-dual basis, which contributes the sign
\be\label{app:eq:eta}
    \eta(\alpha)=(-1)^{\varepsilon(\alpha)}~,\qquad\varepsilon(\alpha)\equiv\tfrac12 N(N-1)\bmod 2~,\qquad N=\sum_a F_a c_a~,
\ee
where $F_a\in\{0,1\}$ is the parity of the generator $v_a$. This is the sign of reversing the order of the $N$ fermionic generators. For $k=1$, $\eta=1$. \end{itemize}

\noindent 
For each $\ell\in V$, let $w_2(\ell)$ be an integral lift of any $w_D$ with $(w_D,\ell)\in\mathbb L$ in the coordinates of~\eqref{CFT:w coords}. By isotropy, any two choices differ modulo two by an element of $V^\perp$. Conditions (i) and (ii) give
\be\label{app:eq:kappa t}
\begin{aligned}
    &\kappa_{aa}=\tfrac14Q(\hat v_a,\hat v_a)+\big\langle\hat v_a,\tfrac12\CK-w_2(v_a)\big\rangle~,\qquad
    t_a=\kappa_{aa}+\tfrac14Q(\hat v_a,\hat v_a)~,\\
    &\kappa_{ab}=\tfrac12\big\langle\hat v_b,w_2(v_a)-\CK\big\rangle~,\qquad
    \kappa_{ba}=-\tfrac12Q(\hat v_a,\hat v_b)-\kappa_{ab}+F_aF_b\qquad(a<b)~,
\end{aligned}\qquad({\rm mod}~2)~,
\ee
where $F_aF_b$ accounts for the Koszul sign. A change of basis amounts to a rephasing of the fields, as shown in~\eqref{app:eq:basis change}. The lift $\hat\ell$ need not be binary. For the chain $[-2,-2,-2]$ and basis $\{110,011\}$, the class $\ell=101$ lifts to $\hat\ell=121$. For $[-p]$ with $p$ even and $\mathbb L$ generated by $(w_2,1)$ as in table~\ref{CFT:tab Fp},~\eqref{app:eq:kappa t} reduces to
\be\label{app:eq:kappa t Fp}
    \kappa(\ell,\ell')=\big(\tfrac p4-1-w_2\big)\,\ell\ell'~,\qquad\quad t(\ell)=(1-w_2)\,\ell \qquad ({\rm mod}~2)~.
\ee
We prove below that~\eqref{app:eq:kappa t} satisfies (i) and (ii) for every isotropic $\mathbb L$, and that within the ansatz~\eqref{app:eq:beta} it is their only solution up to normalisations of the fields. For the diagonal theory $\mathbb L_0$, where $\ell=0$ and $\mathfrak m'=\mathfrak m+Q\boldsymbol c$ with $\boldsymbol c=-\mathsf n$, the dressing reduces to $(-1)^{\langle\boldsymbol c_2,\mathsf x_1\rangle}$, the cocycle of the compact boson. A naive extension of the latter to $\ell\neq0$, such as $e^{i\pi\langle\lambda_2,\mathfrak m_1\rangle}$, satisfies $\beta+\beta^T=B$ but not (ii), and we checked numerically that the two channels of the genus-two partition function of appendix~\ref{app:num three legs} then disagree.

\noindent
\emph{External insertions.} The two undressed four-point channels differ by the external sign $(-1)^{B_{13}}$ discussed below~\eqref{CFT:crossing}. For a spinning torus insertion, dressing each component gives~\eqref{CFT:VW} with $|\tau|^{2\Delta_e}$ replaced by $\tau^{\Delta_e}\b\tau^{\b\Delta_e}$.

\emph{Internal legs.} In the diagonal theory the central trinion $(\alpha_A,\alpha_B,\alpha_C)$ of the snowflake channel contributes $(-1)^{\langle\boldsymbol c_B,\mathsf x_A\rangle}$, with $\mathsf x_A=\CK$ mod $2$ for external fields in the vacuum sector. In the torus OPE channel the trinion $(\alpha_A,\alpha_C,\alpha_A)$ has $\ell_C=0$, so its phase is $e^{i\pi(\langle\mathsf n_C,\b{\mathsf x}_A\rangle+ \langle\hat\ell_A,\mu_C\rangle)}$. For two handles written as traces and joined by a tube $B$ in the vacuum sector, the two phases multiply, with $B$ in the middle position of both trinions.

\emph{Sewing a handle.}
The plumbing $(z-z_1)(z'-z_2)=\q$ corresponds to $-\q$ in the trace frame, up to a conformal factor. This accounts for $e^{i\pi S_C}$ in (ii) when $C$ is the common middle leg in the sunset channel. For numerical checks see subsections~\ref{app:num torus} and~\ref{app:num three legs}.

\medskip\noindent
{\bf Proof of (i) and (ii).} The argument only uses that $Q$ is a symmetric integer matrix, that $\CK$ is a characteristic vector, $\CK_i=Q_{ii}$ mod $2$ (for the chains $\CK_i=-2-Q_{ii}$), and that $\mathbb L$ is isotropic. Fix the basis $v_a$ of $V$ and the lifts $\hat v_a$, and for each $a$ an integer representative $w_2(v_a)\in\Z^k$. Let
\be\label{app:eq:WQK}
    W_{ab}\equiv\langle\hat v_a,w_2(v_b)\rangle~,\qquad Q^V_{ab}\equiv Q(\hat v_a,\hat v_b)~,\qquad \CK^V_a\equiv\langle\hat v_a,\CK\rangle~.
\ee
A field in $\mathbb L$ with $\ell=\sum_ac_av_a$ has $\mathsf x\in\sum_ac_a\,w_2(v_a)+V^\perp+2\Z^k$, where $V^\perp$ is the set of vectors orthogonal to $V$ mod $2$, so that $\langle\hat\ell',\mathsf x\rangle=c'^{\,T}Wc$ mod $2$ for any lift $\hat\ell'$ of an element of $V$. The isotropy of the elements with $\ell=v_a$ and $\ell=v_b$ reads
\be\label{app:eq:iso}
    W_{ab}+W_{ba}+Q^V_{ab}=0\quad({\rm mod}~2)~.
\ee
For $a=b$, it states that $Q^V_{aa}$ is even, and then so is $\CK^V_a$, since $\CK$ is characteristic.

\emph{The fermion parity is linear.} From $2S=-\langle\lambda,\mathsf x\rangle+\frac12Q(\lambda,\lambda)$ and $\lambda=\hat\ell+2\mathsf n$, we find $F=\langle\hat\ell,\mathsf x\rangle+\frac12Q(\hat\ell,\hat\ell)$ mod $2$. With $\hat\ell=\sum_ac_a\hat v_a$ and~\eqref{app:eq:iso}, the cross terms cancel in pairs, and
\be\label{app:eq:F linear}
    F=\sum_aF_ac_a\quad({\rm mod}~2)~,\qquad F_a=W_{aa}+\tfrac12Q^V_{aa}~.
\ee
So $F$ is a character of $\mathbb L$, as it must be for a quadratic refinement of a pairing which vanishes on $\mathbb L$.

\emph{Exchange.} Write $\Delta(\alpha,\alpha')\equiv\beta(\alpha,\alpha')-\beta(\alpha',\alpha)-B(\alpha,\alpha')$. Within $\mathbb L$, $2B=w\cdot w'$ is even and $2S$ is an integer, so that the signs in front of $B$ and $2S$ are immaterial mod $2$. In~\eqref{app:eq:beta} and in $B$, the terms with $\mathsf n$ cancel mod $2$. With $\mu=\frac12(\mathsf x-\CK)$, what remains is
\be\label{app:eq:Delta}
    \Delta(\alpha,\alpha')=c^T\big(W+\tfrac12Q^V+\kappa-\kappa^T\big)c'+\tfrac12\,\CK^V\!\cdot(c-c')\quad({\rm mod}~2)~.
\ee
By~\eqref{app:eq:T and P}, condition (i) is $\Delta(\alpha,\alpha')+t\cdot(c-c')+2S+2S'=FF'$ mod $2$. By~\eqref{app:eq:F linear}, $2S+2S'+FF'=F\cdot(c+c')+c^TFF^Tc'$. Taking $c'=0$ or $c=0$, and then $c=e_a$, $c'=e_b$, we find that (i) is equivalent to
\be\label{app:eq:i solved}
    t_a=F_a+\tfrac12\CK^V_a~,\qquad \kappa_{ab}-\kappa_{ba}=F_aF_b-W_{ab}-\tfrac12Q^V_{ab}\quad(a\neq b)~,\qquad({\rm mod}~2)~.
\ee
The diagonal of the bilinear part vanishes by~\eqref{app:eq:F linear}, and the two equations for $(a,b)$ and $(b,a)$ are compatible by~\eqref{app:eq:iso}.

\emph{Sunset.} Let $\alpha_A,\alpha_C,\alpha_D$ obey the selection rule, $\mathfrak m_A+\mathfrak m_C+\mathfrak m_D\in\frac12\CK+\Z^k$ and $\lambda_A+\lambda_C+\lambda_D\in2\Z^k$. Then $c_D=c_A+c_C-2e$ with $e_a=c_{A,a}c_{C,a}$, and $\hat\ell_D=\hat\ell_A+\hat\ell_C-2\hat e$. In $\beta(\alpha_C,\alpha_A)+\beta(\alpha_C,\alpha_D)$ only $\mathsf n_C$ appears, and $\mathsf x_A+\mathsf x_D=\CK-\mathsf x_C$ mod $2$. Using $\langle\mathsf n,\CK\rangle=Q(\mathsf n,\mathsf n)$ mod $2$, which is where $\CK$ must be characteristic, the terms with $\mathsf n_C$ combine with those of $S_C$. With $c=c_C$, we find
\be\label{app:eq:sunset id}
\begin{split}
    \beta(\alpha_C,\alpha_A)+\beta(\alpha_C,\alpha_D)-S_C={}&(c_A-e)^T\big(W+2\kappa^T\big)c
    +\sum_ac_a\Big(\kappa_{aa}+W_{aa}-\tfrac12\CK^V_a-\tfrac14Q^V_{aa}\Big)\\
    &+\sum_{a<b}c_ac_b\Big(\kappa_{ab}+\kappa_{ba}+\tfrac12Q^V_{ab}\Big)\qquad({\rm mod}~2)~.
\end{split}
\ee
The vector $c_A-e$ is an arbitrary vector supported outside the support of $c$, so that the first term vanishes for all $A$ if and only if $W_{ab}+2\kappa_{ba}=0$ mod $2$ for $a\neq b$. Since $c_ac_b=c_a$ for $a=b$, and $\sum_{a<b}c_ac_bF_aF_b=\frac12N(N-1)$ with $N=\sum_aF_ac_a$, condition (ii) with~\eqref{app:eq:eta} is equivalent to
\be\label{app:eq:ii solved}
    \kappa_{aa}=\tfrac14Q^V_{aa}+\tfrac12\CK^V_a-W_{aa}~,\qquad \kappa_{ab}+\kappa_{ba}=F_aF_b-\tfrac12Q^V_{ab}\quad(a\neq b)~,\qquad({\rm mod}~2)~,
\ee
together with $W_{ab}+2\kappa_{ba}=0$. The last condition follows from~\eqref{app:eq:i solved} and~\eqref{app:eq:ii solved} by subtraction.

\emph{Conclusion.} The form~\eqref{app:eq:kappa t} solves~\eqref{app:eq:i solved} and~\eqref{app:eq:ii solved}. For the diagonal this is immediate. With $2\kappa_{ab}=W_{ba}-\CK^V_b$, it gives $\kappa_{ab}-\kappa_{ba}=2\kappa_{ab}+\frac12Q^V_{ab}-F_aF_b$, which is equal to the right-hand side of~\eqref{app:eq:i solved} by~\eqref{app:eq:iso}. Finally, $t_a=\kappa_{aa}+\frac14Q^V_{aa}=\frac12Q^V_{aa}+\frac12\CK^V_a-W_{aa}$, which is $F_a+\frac12\CK^V_a$ mod $2$. Conversely,~\eqref{app:eq:i solved} and~\eqref{app:eq:ii solved} determine $t$, the diagonal of $\kappa$, and $\kappa_{ab}$ mod $1$ together with $\kappa_{ab}+\kappa_{ba}$ mod $2$. So, within the ansatz~\eqref{app:eq:beta}, the solution is unique up to $\kappa_{ab}\to\kappa_{ab}+n$, $\kappa_{ba}\to\kappa_{ba}-n$ with $n\in\Z$. This shift multiplies the dressing of the trinion $(\alpha_1,\alpha_2,\alpha_3)$ by $(-1)^{n(q(c_1)+q(c_2)+q(c_3))}$, with $q(c)=c_ac_b$, so that it is the renormalisation $V_\alpha\to(-1)^{nq(c)}V_\alpha$ of the fields, and it cancels on every internal leg. It also absorbs the choice of the representatives $w_2(v_a)$, which changes $\kappa_{ab}$ by integers and the diagonal by even integers.

Two corollaries follow. First, $t_a=F_a+\frac12\langle\hat v_a,\CK\rangle$ mod $2$, so that $t=F$ exactly when $\frac12\CK^V$ is even, for instance on the chains $[-2,\cdots,-2]$ where $\CK=0$, while for $[-4]$ one has $t=F+1$. Secondly, the term $F_aF_b$ in $\kappa_{ab}+\kappa_{ba}$ is what produces $\eta$ in (ii). Dropping it gives a dressing with $\eta=1$, and then by~\eqref{app:eq:i solved} the exchange relation holds with $c(w,w')=(-1)^{FF'}\prod_{a<b}(-1)^{F_aF_b(c_ac'_b+c_bc'_a)}$, in which distinct fermionic generators commute. This is the Klein-transformed basis.

\medskip\noindent
{\bf Independence of the basis.} Write the dressing in~\eqref{app:eq:Cloc} as $e^{i\pi\Phi}$, with $\Phi=\beta(\alpha_2,\alpha_1)+t(\ell_2)$ mod $2$. Let $\Phi$ and $\Phi'$ be the exponents obtained from~\eqref{app:eq:kappa t} in two bases of $V$ with arbitrary integer lifts. We write $\eta=(-1)^{\varepsilon}$ and $\eta'=(-1)^{\varepsilon'}$ for the signs~\eqref{app:eq:eta} in the two bases. Label the sectors relative to the vacuum, by $(\mathsf y\ {\rm mod}~2\,|\,\ell)$ with $\mathsf y=\mathsf x-\CK=2\mu$, so that the selection rule of a trinion reads $w_3=w_1+w_2$ in $\mathbb L$. We show that there is a function $\varphi:\mathbb L\to\frac12\Z/2\Z$ with $\varphi(0)=0$ such that
\be\label{app:eq:basis change}
    \begin{aligned}
    \Phi'(\alpha_1,\alpha_2,\alpha_3)&=\Phi(\alpha_1,\alpha_2,\alpha_3)+\varphi(w_1)+\varphi(w_2)-\varphi(w_3)~,\\
    2\varphi(w)&=\varepsilon'(w)-\varepsilon(w)\qquad({\rm mod}~2)~.
    \end{aligned}
\ee
The rephasing $V_\alpha\to e^{i\pi\varphi(w)}V_\alpha$ cancels on a leg sewn as an in-state and an out-state. A leg that occurs twice in the middle position contributes $e^{2i\pi\varphi(w)}=\eta'/\eta$, precisely compensating the change in (ii). The handle trace is therefore basis-independent. Write $\delta(\alpha_1,\alpha_2)=\Phi'-\Phi$.

\emph{(a) $\delta$ only depends on the sectors.} The two lifts of a field differ by $\hat\ell'-\hat\ell=2u$, with $u\in\Z^k$ a function of $\ell$, and $\mathsf n'=\mathsf n-u$. From~\eqref{app:eq:beta} and the corollary $t(\ell)=F(\ell)+\frac12\langle\hat\ell,\CK\rangle$, which gives $t'(\ell)-t(\ell)=\langle u,\CK\rangle$, we find
\be
    \delta(\alpha_1,\alpha_2)=\langle u_1,\mathsf y_2\rangle+\langle u_2,\mathsf y_1\rangle+Q(u_2,\hat\ell_1)+\kappa'(c'_2,c'_1)-\kappa(c_2,c_1)\qquad({\rm mod}~2)~,
\ee
which only involves $\mathsf y$ mod $2$ and $\ell$.

\emph{(b) $\delta$ is symmetric.} Both dressings obey (i) with the same $c(w,w')=(-1)^{F_wF_{w'}}$, so that $\delta(\alpha_2,\alpha_1)=\delta(\alpha_1,\alpha_2)$.

\emph{(c) $\delta$ is a 2-cocycle on $\mathbb L$.} Consider the group of fields $(\mathsf y,\lambda)$ with exact addition, and let $\Phi(\alpha_s,\alpha_o)\equiv\beta(\alpha_o,\alpha_s)+t(\ell_o)$, with $\alpha_s$ the state and $\alpha_o$ the operator. Under addition, $\hat\ell_{a+b}=\hat\ell_a+\hat\ell_b-2\hat e_{ab}$ and $\mathsf n_{a+b}=\mathsf n_a+\mathsf n_b+\hat e_{ab}$, with $\hat e_{ab}=\sum_i c_{a,i}c_{b,i}\hat v_i$, whose class mod $2$ lies in $V$. A direct computation gives
\be\label{app:eq:dPhi}
    \Phi(\alpha_b,\alpha_c)-\Phi(\alpha_a+\alpha_b,\alpha_c)+\Phi(\alpha_a,\alpha_b+\alpha_c)-\Phi(\alpha_a,\alpha_b)=\tfrac12\langle\lambda_c,\CK\rangle+F_c+X(a,b,c)\qquad({\rm mod}~2)~,
\ee
where $X$ collects the terms with $\hat e$. To evaluate them, write $\omega(\ell,v)\equiv\langle v,w_2(\ell)\rangle$ for $\ell,v\in V$, which is bilinear and satisfies $\omega(\ell,v)+\omega(v,\ell)=Q(\ell,v)$ by isotropy. The closed form gives $2\kappa_{ab}=W_{ba}+\delta_{ab}F_a$ mod $2$. Then $X$ becomes a sum of terms $\omega(\ell_c,e_{ab})$, $\omega(\ell_a,e_{bc})+\omega(e_{bc},\ell_a)+Q(e_{bc},\ell_a)$ and $\sum_iF_ic_{a,i}c_{b,i}c_{c,i}$. The first and the last appear twice, and the middle combination vanishes by isotropy. So $X=0$ mod $2$, and the right-hand side of~\eqref{app:eq:dPhi} does not depend on the basis. Hence the coboundary of $\delta$ vanishes. Since $\delta$ is a function of the sectors, it is a 2-cocycle on $\mathbb L$.

\emph{(d) $\delta$ is a coboundary.} A symmetric 2-cocycle of a finite abelian group with values in the divisible group $\R/2\Z$ is a coboundary, so that $\delta(w_1,w_2)=\varphi(w_1)+\varphi(w_2)-\varphi(w_1+w_2)$ for some $\varphi$, with $\varphi(0)=0$ since $\delta(0,0)=0$. Finally, (ii) for the two dressings gives $\delta(w_A,w_C)+\delta(w_A+w_C,w_C)=\varepsilon'(w_C)-\varepsilon(w_C)$, and the left-hand side is $2\varphi(w_C)$. This proves~\eqref{app:eq:basis change}, and $\varphi$ takes values in $\frac12\Z/2\Z$.

We also checked the argument for random symmetric $Q$ with $k\leq4$, characteristic $\CK$, isotropic $\mathbb L$ and pairs of bases with integer lifts.

\section{Three-point functions, modular data and unitarity}\label{TP:sec}

For the three-punctured sphere,~\eqref{CFT:AGT} identifies the three-point function with the one-loop determinant of a trifundamental half-hypermultiplet. We explain its normalisation and ask how far crossing with degenerate fields fixes it. We then derive the modular data of the degenerate modules and use the vacuum row of the $\mathsf S$-matrix to test unitarity.

\subsection{The trinion on \texorpdfstring{$\CN_4$}{N4} and on its double}\label{TP:subsec chiral}

For three generic modules $\mathcal M_{a_j,\rho_j}$ satisfying \eqref{CFT:selection}, we expect a one-dimensional space of three-point blocks. Choosing $\mathfrak m_j\in\rho_j$ selects the three $V$-primaries on which the block is evaluated. The currents $\CX_\lambda$ fix the ratios of these evaluations in terms of edge factors, as we show in subsection~\ref{TP:subsec bootstrap}. We use the normalisation of~\eqref{TP:psi}. On the double, imposing also $\ell_1+\ell_2+\ell_3=0$ for the pairs~\eqref{CFT:pairs} gives~\eqref{CFT:selection w}.

\medskip\noindent
{\bf A product of Liouville structure constants.} For fields with $\mathfrak m_j'=\mathfrak m_j$, the two factors of~\eqref{TP:glue} can be combined fixed point by fixed point. For real $b$, exactly one fixed point $p_v^{(i_0)}$ has $\epsilon_1^{(i_0)}\epsilon_2^{(i_0)}>0$, and the other $k$ have one negative weight $\epsilon^{(i)}_-$. By~\eqref{app:eq:local Barnes}, up to a constant,
\be\label{TP:local product}
    Z^{\rm hyp}_{\CM_4}(x;v,v)=\frac{1}{\Upsilon_{(i_0)}\big(x^{(i_0)}\big)}\;\prod_{i\neq i_0}\wh\Upsilon_{(i)}\big(x^{(i)}-\epsilon^{(i)}_-\big)~,
\ee
where $\Upsilon_{(i)}$ is the function $\Upsilon$ with the two periods $\boldsymbol\epsilon^{(i)}$, and $\wh\Upsilon_{(i)}$ the one with the absolute values of these periods. Thus $\mathsf C_{\CM_4}$ is the product of a DOZZ structure constant at $p_v^{(i_0)}$, which has the functions $\Upsilon$ in the denominator, and of $k$ structure constants of timelike Liouville theory at the other fixed points, which have them in the numerator~\cite{Zamolodchikov:2005fy, Kostov:2005kk}, all evaluated at the local momenta~\eqref{bdy frame} and with their leg factors stripped. This is the three-point version of the statement that all but one of the Virasoro algebras ${\rm Vir}_{b_i}$ have $c_{(i)}\leq1$. For $\mathfrak m_j'\neq\mathfrak m_j$ the two halves have different local momenta at each fixed point, and the same product holds up to a rational function.

\medskip\noindent
{\bf Normalisations.} The three-point function~\eqref{TP:glue} comes with a definite normalisation of the fields, in which they are invariant under the Weyl reflections, as befits flavour backgrounds. In this normalisation the two-point function is not one: its inverse is the one-loop determinant of the vector multiplet~\eqref{CFT:B2}, which is what the sewing in~\eqref{CFT:4pt} requires. The relation to the normalisation of the Virasoro TQFT is then as follows. Rescaling the fields by the square roots of the Dirichlet determinants, so that their two-point function is $1/\mu_{\CN_3}$, the three-point function becomes
\be\label{TP:C0}
    \mathsf C^{(0)}_{\CM_4}(\alpha_1,\alpha_2,\alpha_3)\equiv\mathsf C_{\CM_4}(\alpha_1,\alpha_2,\alpha_3)\;\prod_{j=1}^3\Big[\psi^{\rm vec}_{\CN_4}(a_j,\mathfrak m_j)\,\psi^{\rm vec}_{\CN_4}(a_j,\mathfrak m'_j)\Big]^{\frac12}~,
\ee
which for $S^4$ is the function $C_0$ of~\cite{Collier:2023fwi} up to a constant, namely the ratio of $\prod\Gamma_b(\frac{Q_b}2\pm iP_1\pm iP_2\pm iP_3)$ and $\prod_j\Gamma_b(Q_b\pm2iP_j)$. In general the square roots in~\eqref{TP:C0} are defined up to signs, since the Dirichlet determinants are not positive, and we prefer the normalisation~\eqref{TP:glue}.

\subsection{How the three-point functions are determined}\label{TP:subsec bootstrap}

\begin{figure}[t]
\centering
\colorlet{plusc}{blue!70!black}
\begin{tikzpicture}[scale=1.0, every node/.style={font=\footnotesize}]
  \coordinate (L) at (-1.6,0);
  \coordinate (p1) at (0,0);
  \coordinate (pj) at (3.2,0);
  \coordinate (pj1) at (5.6,0);
  \coordinate (pk1) at (8.8,0);
  \coordinate (R) at (10.4,0);
  \draw[very thick] (L) -- (p1) node[midway, above] {$D_0$};
  \draw[very thick, dotted] (p1) -- (pj);
  \draw[very thick, red!70!black] (pj) -- (pj1) node[midway, above] {$D_j$};
  \draw[very thick, dotted] (pj1) -- (pk1);
  \draw[very thick] (pk1) -- (R) node[midway, above] {$D_{k+1}$};
  \draw[thick, dashed] (L) -- (-2.2,0);
  \draw[thick, dashed] (R) -- (11.0,0);
  \foreach \P in {p1,pj,pj1,pk1}{ \fill[plusc] (\P) circle (2.4pt); }
  \node[plusc, below=3pt] at (p1) {$p_v^{(1)}$};
  \node[plusc, below=3pt] at (pj) {$p_v^{(j)}$};
  \node[plusc, below=3pt] at (pj1) {$p_v^{(j+1)}$};
  \node[plusc, below=3pt] at (pk1) {$p_v^{(k+1)}$};
  \draw[decorate, decoration={brace, amplitude=5pt}] (-1.6,0.55) -- (0,0.55) node[midway, above=6pt, align=center] {$(x,v)\to(x+\epsilon_1,\,v+\mathfrak e_1)$\\ one tower of modes: $\Gamma(y)$};
  \draw[decorate, decoration={brace, amplitude=5pt}] (8.8,0.55) -- (10.4,0.55) node[midway, above=6pt, align=center] {$(x,v)\to(x+\epsilon_2,\,v+\mathfrak e_k)$\\ one tower of modes: $\Gamma(y)$};
  \draw[decorate, decoration={brace, amplitude=5pt}, red!70!black] (3.2,0.55) -- (5.6,0.55) node[midway, above=6pt, align=center] {$(x,v)\to(x,\,v+Q\mathfrak e_j)$\\ finitely many modes: $(y)_n$};
  \node[below, align=center] at (-0.8,-0.75) {degenerate field\\ of ${\rm Vir}_{b_1}$};
  \node[below, align=center] at (9.6,-0.75) {degenerate field\\ of ${\rm Vir}_{b_{k+1}}$};
  \node[below, align=center, red!70!black] at (4.4,-0.75) {simple current $\CX_{\mathfrak e_j}$};
\end{tikzpicture}
\caption{\label{TP:fig moves} A move at either end of the chain changes one tower of modes. A move on $D_j$ changes finitely many modes at fixed $x$.} 
\end{figure}
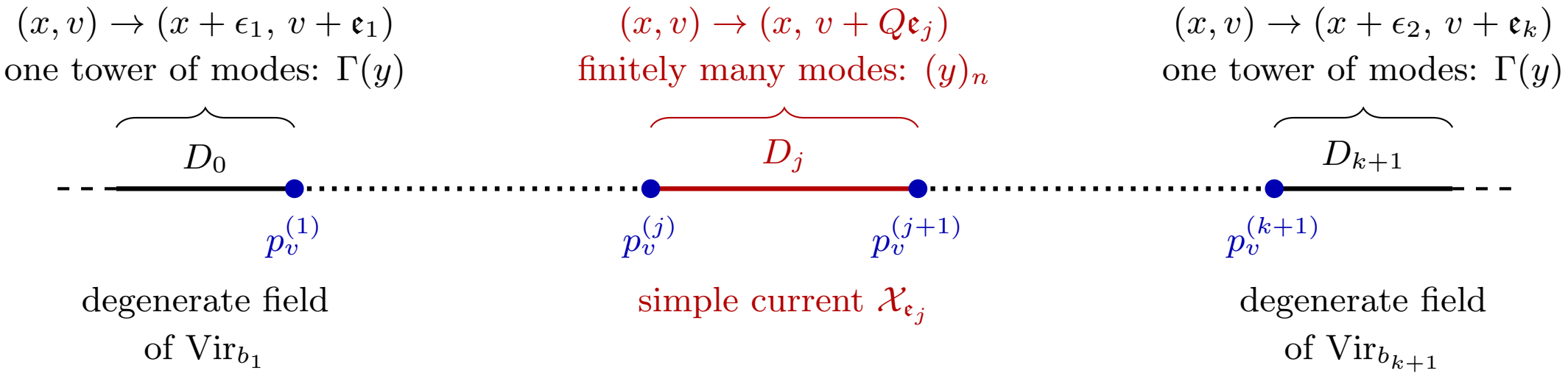

In Liouville theory, the level-two null-vector equation of~\cite{Belavin:1984vu} reduces crossing with a degenerate field to a hypergeometric connection problem. The fields $V_{\langle2,1\rangle}$ and $V_{\langle1,2\rangle}$ thus give Teschner's shifts by $b$ and $b^{-1}$~\cite{Teschner:1995yf}. For a general chain, the moves in figure~\ref{TP:fig moves} act on $\psi^{\rm hyp}_{\CN_4}(x,v)=G_{c(v)}(x)/E_v(x)$ as follows.
\begin{align}
    &\frac{\psi^{\rm hyp}_{\CN_4}\big(x+\epsilon_2,\,v+\mathfrak e_k\big)}{\psi^{\rm hyp}_{\CN_4}(x,v)}=\frac{\sqrt{2\pi}\;\varepsilon_R^{\,\frac12-y}}{\Gamma(y)}~,&& y=\frac{x^{(k+1)}}{\varepsilon_R}~,\quad \varepsilon_R\equiv\epsilon_1^{(k+1)}=p\,\epsilon_1~,\label{TP:end shift}\\
    &\frac{\psi^{\rm hyp}_{\CN_4}\big(x+\epsilon_1,\,v+\mathfrak e_1\big)}{\psi^{\rm hyp}_{\CN_4}(x,v)}=\frac{\sqrt{2\pi}\;\varepsilon_L^{\,\frac12-y}}{\Gamma(y)}~,&& y=\frac{x^{(1)}}{\varepsilon_L}~,\quad\ \ \varepsilon_L\equiv\epsilon_2^{(1)}=p\,\epsilon_2~,\label{TP:end shift L}\\
    &\frac{\psi^{\rm hyp}_{\CN_4}\big(x,\,v+Q\mathfrak e_j\big)}{\psi^{\rm hyp}_{\CN_4}(x,v)}=u_j^{\,1-v_j}\;(y)_{1-v_j}~,&& y=\frac{x^{(j)}}{u_j}~,\quad\ \ u_j\equiv\epsilon_1^{(j)}~,\label{TP:sphere shift}
\end{align}
with $x^{(i)}$ the local values~\eqref{app:eq:local} of the weight before the move, $\mathfrak e_j$ the unit vectors of $\Z^k$, and $(y)_n\equiv\Gamma(y+n)/\Gamma(y)$. 
The first two relations follow from the double gamma function at the last and first fixed points, respectively. For $k=0$ they reduce to the shifts of $\Gamma_b$. The third follows from tensoring by $\CO(D_j)$, as in~\eqref{app:eq:recursion}. For $k\geq1$, the moves and their inverses connect all integral fluxes, since $\mathfrak e_1$ and $\mathfrak e_k$ generate $\Z^k/Q\Z^k\cong\Z_p$. At fixed flux they translate $x$ by $n_1\epsilon_2+n_2\epsilon_1$ with $n_1,n_2\in\Z$ and $n_1+q\,n_2\in p\Z$. These translations are dense in the real direction for irrational $b^2$.

\medskip\noindent
{\bf (i) The spheres and the selection rule.} The currents $\CX_\lambda$ of~\eqref{VOA main result} exist for all $\lambda\in\Z^k_{\geq0}$ as fields with a line attached, and those with $\lambda=\mathfrak e_j$, with degenerate fields $\langle1,2\rangle$ and $\langle2,1\rangle$ at the two poles of the sphere $D_j$ and the identity elsewhere, are simple currents: their operator product with a chiral field $V_\beta$ with $\beta=(a,\mathfrak m)$ contains the two fluxes $\mathfrak m\pm\frac12Q\mathfrak e_j$ at the same momentum. By~\eqref{monodromy module}, their monodromy around $V_\beta$ is $(-1)^{\t w_j(\rho)}$, so that a correlator into which they can be inserted must have vanishing total charge. For three fields this is~\eqref{CFT:selection}: the selection rule is the conservation of the charges of the simple currents, which in the gauge theory is the existence of the bundle of the half-hypermultiplet.

Next, consider the chiral four-point function $\langle V_{\beta_1}(0)\,\CX_{\mathfrak e_j}(x)\,V_{\beta_3}(1)\,V_{\beta_4}(\infty)\rangle$. It is a sum of two terms, one for each flux in the operator product, and each term is the product of two hypergeometric functions, which are the conformal blocks of ${\rm Vir}_{b_j}$ and of ${\rm Vir}_{b_{j+1}}$ with a degenerate field of level two; the other fixed points are spectators. Under $x\to1-x$ the two factors transform with their own connection matrices, and requiring that the result be of the same form gives \emph{two} equations for the single ratio of the two coefficients. They are compatible if and only if the two connection matrices have the same cross-ratio, which holds because the parameters of the two hypergeometric functions add up to integers; this requires $n_j\in\Z$ and the selection rule. The solution is a ratio of Pochhammer symbols, and it coincides with the ratio of the chiral three-point functions~\eqref{TP:psi} of the two fluxes computed from~\eqref{TP:sphere shift}, including the vector-multiplet factor of the internal leg. This is a statement about ${\rm VOA}[\CN_4]$ alone, and it is the precise sense in which the edge factors are the structure constants of the extension $V\subset{\rm VOA}[\CN_4]$: the simple currents determine the relative normalisation of the $V$-primaries of a module in every three-point block. It is also the algebraic reason why the Liouville theories at the two poles of a sphere can be coupled, generalising the relation $b_1^{-2}+b_2^2=-1$ of~\cite{Bershtein:2013oka}.

\medskip\noindent
{\bf (ii) The ends and the functions $\Upsilon^{[c]}$.} The algebra ${\rm VOA}[\CN_4]$ has degenerate modules, in which the Virasoro algebras of the two ends of the chain have null vectors. They sit at the momenta and in the sectors
\be\label{TP:kac}
    a_{r,s}=-\tfrac12\big(r\,\epsilon_1+s\,\epsilon_2\big)~,\qquad 2\mathfrak m=\CK-(r-1)\,\mathfrak e_1-(s-1)\,\mathfrak e_k\ \ {\rm mod}\ Q\Z^k~,\qquad r,s\in\Z_{\geq1}~,
\ee
which leaves $2^k$ sectors for each $(r,s)$ (these are the modules~\eqref{deg modules}), related by the shifts~\eqref{rho plus ell}: a Kac table for the lens space, times $H_2(\CN_4,\Z_2)$, of which~\eqref{vacuum sector} is the entry $r=s=1$. These are exactly the legs for which the vector-multiplet determinant~\eqref{CFT:B2} has a double zero, so that the two-point function diverges, and for which the three-point function has double poles in the momentum of another leg, where two poles pinch the contour of~\eqref{CFT:4pt}. The integral then reduces to a finite sum of residues: the operator product of a degenerate field with a generic one has $rs$ terms. The two generators are the fields $V_R$, with $(r,s)=(1,2)$, and $V_L$, with $(r,s)=(2,1)$, which have a level-two null vector at $p_v^{(k+1)}$, respectively at $p_v^{(1)}$, and are the identity at all the other fixed points. Their chiral operator products with $V_\beta$, $\beta=(a,\mathfrak m)$, are
\be\label{TP:fusion}
    \begin{aligned}
    V_R\times V_\beta&=V_{\beta_R^+}+V_{\beta_R^-}~,\qquad
      \beta_R^\pm=\big(a\pm\tfrac12\epsilon_2,\,\mathfrak m\pm\tfrac12\mathfrak e_k\big)~,\\
    V_L\times V_\beta&=V_{\beta_L^+}+V_{\beta_L^-}~,\qquad
      \beta_L^\pm=\big(a\pm\tfrac12\epsilon_1,\,\mathfrak m\pm\tfrac12\mathfrak e_1\big)~,
    \end{aligned}
\ee
so that they shift the momentum and the boundary holonomy at the same time. In the four-point function $\langle V_{\alpha_1}(0)\,V_R(x)\,V_{\alpha_3}(1)\,V_{\alpha_4}(\infty)\rangle$, the two pinching points of~\eqref{CFT:4pt} give residues $\CA_\pm$. The corresponding expansion is
\[
  \CA_- f_-(x)\,\t f_-(\bar x)+\CA_+ f_+(x)\,\t f_+(\bar x)~.
\]
Here $f_\pm$ are the two hypergeometric blocks of ${\rm Vir}_{b_{k+1}}$ at the last fixed point, and $\t f_\pm$ use the local momenta of the mirror half. This pairing reduces to modulus squares when the mirror blocks are complex conjugates. Write $f_i^{(s)}=\sum_j M_{ij} f_j^{(t)}$ and similarly for $\t f_i$ with connection matrix $\t M$. Vanishing of the coefficient of $f_+^{(t)}\t f_-^{(t)}$ gives
\be\label{TP:teschner}
    \frac{\CA_+}{\CA_-}=-\frac{M_{-+}\,\t M_{--}}{M_{++}\,\t M_{+-}}~,
\ee
with the second off-diagonal condition obtained by interchanging $+$ and $-$ in the column indices on the right. When the local weights on the two halves coincide and the blocks have the same normalisation, $\t M=M$. Both conditions then reduce to the Liouville relation $\CA_+/\CA_-=-M_{-+}M_{--}/(M_{++}M_{+-})$. In this case one checks~\eqref{TP:teschner} using~\eqref{TP:glue} and~\eqref{CFT:B2}. The calculation uses the shifts~\eqref{TP:end shift}: between the two channels the internal leg moves by $(\epsilon_2,\mathfrak e_k)$, each of the eight weights of the two trinions and each of the two roots moves by one or two steps, and the resulting $\Gamma$-functions assemble into the right-hand side of~\eqref{TP:teschner}. The overall sign of~\eqref{TP:teschner} comes out of the two roots, and it is here that the signs of the edge factors of the mirror half in~\eqref{TP:glue} are needed. The part of this statement that does not refer to the degenerate field is a difference equation for the generic three-point functions. For fields with $\mathfrak m'_j=\mathfrak m_j$, and with $\alpha_1^R\equiv(a_1+\epsilon_2;\mathfrak m_1+\mathfrak e_k,\mathfrak m_1+\mathfrak e_k)$, it reads:
\be\label{TP:shift C}
    \frac{\mathsf C_{\CM_4}\big(\alpha_1^R,\alpha_2,\alpha_3\big)}{\mathsf C_{\CM_4}\big(\alpha_1,\alpha_2,\alpha_3\big)}=\prod_{s'=\pm}\;\varepsilon_R^{\,2(y_{-s'}-y_{+s'}-h_R)}\;\frac{\gamma\big(y_{-s'}-h_R\big)}{\gamma\big(y_{+s'}\big)}\quad\ y_{ss'}\equiv\frac{x^{(k+1)}_{ss'}}{\varepsilon_R}~,\ \ h_R\equiv\frac{\epsilon_2^{(k+1)}}{\epsilon_1^{(k+1)}}~,
\ee
with $\gamma(y)\equiv\Gamma(y)/\Gamma(1-y)$, and similarly at the other end of the chain. For $\CN_4=\C^2$ these are the two shift equations of the DOZZ formula, in the normalisation~\eqref{TP:glue}. For $\CN_3=L(2,1)$ they are the relations between the functions $\Upsilon_{\rm NS}$ and $\Upsilon_{\rm R}$ which determine the structure constants of super-Liouville theory, since the move changes the class of the weight. In general, the move at this end lowers the class of a weight by one, so that one step of~\eqref{TP:shift C} relates the functions $\Upsilon^{[c]}$ and $\Upsilon^{[c-1]}$, while the move at the other end relates $\Upsilon^{[c]}$ and $\Upsilon^{[c-q]}$; $p$ steps give a shift relation for each function, with shifts $p\,\epsilon_2$ and $p\,\epsilon_1$.

\medskip\noindent
{\bf (iii) The shift equations.} 
Consider a crossing-symmetric theory with the spectrum~\eqref{CFT:spectrum L}, containing the simple currents of (i) and the fields $V_L$, $V_R$ of (ii) with the couplings~\eqref{TP:glue}. Let $R$ be the ratio of its three-point function to~\eqref{TP:glue}, and assume that $R$ is meromorphic in the momenta. Crossing then gives the same relations~\eqref{TP:sphere shift} and~\eqref{TP:shift C} for both theories, so that $R$ is invariant under the full moves of figure~\ref{TP:fig moves}. Combining $p$ moves at one end with sphere moves gives $R$ the periods $p\epsilon_1$ and $p\epsilon_2$. For irrational $b^2$, $R$ is therefore independent of the momenta. Since the full moves never change the 't~Hooft flux, one constant remains for each allowed triple $(w_1,w_2,w_3)$, as in Teschner's argument~\cite{Teschner:1995yf}. These constants are not all field normalisations. For the $A_2$ resolution, rescaling the triple $(u,v,u+v)$ by $t$ changes the invariant ratio $\mathsf C_{u,v,u+v}^2\mathsf C_{0,0,0}/(\mathsf C_{0,u,u}\mathsf C_{0,v,v}\mathsf C_{0,u+v,u+v})$ by $t^2$. Crossing with non-trivial 't~Hooft fluxes on the external legs constrains these constants, and conditions (i) and (ii) of appendix~\ref{app:subsec signs} fix the phases within our cocycle ansatz, but whether crossing fixes all of them is open in general. Existence is the content of Conjecture~\ref{CFT:conj CFT}. We infer the degenerate modules from the one-loop singularities and the examples $p=1,2$. We have yet to construct their null vectors in terms of the generators of ${\rm VOA}[\CN_4]$.

\subsection{Degenerate characters, the modular \texorpdfstring{$S$}{S}-matrix and fusion}\label{TP:subsec modular}

In this subsection we derive the results~\eqref{deg character}, \eqref{CFT:S deg}, \eqref{CFT:fusion} and~\eqref{CFT:WT}.

\medskip\noindent
{\bf The characters.} Let $V(x,y)$ denote the Verma character of the patch $i$ at the labels $\langle x,y\rangle$, that is at the local momentum $-\frac12(x\epsilon^{(i)}_1+y\epsilon^{(i)}_2)$, so that $V(x,y)=V(-x,-y)$ and $\chi_{\mathcal L\langle x,y\rangle}=V(x,y)-V(-x,y)$ for generic $b$. Write each factor of~\eqref{deg modules} as $\sum_{t_i=\pm}t_i\,V(t_in_{i-1},n_i)$. Using $V(x,y)=V(-x,-y)$ at each fixed point, the term with signs $(t_i)$ is the generic term $\prod_iV(m_{i-1},m_i)$, with $m_0=r$, $m_j=T_jn_j$, $m_{k+1}=T_{k+1}s$, $T_j\equiv\prod_{l\leq j}t_l$, and with the sign $T_{k+1}$. At fixed $T_{k+1}$, the interior labels $m_j$ run once over $(\Z\setminus\{0\})^k$, in the class $\mathbf 1+\ell$ mod $2$. The terms with some $m_j=0$ cancel between the two values of $T_{k+1}$, by reflecting all the labels after the zero. What remains is the complete flux sum at $a_{r,s}$ minus the one at $a_{r,-s}$, which is~\eqref{deg character} after a Weyl reflection, using $\CK+\mathfrak e_1+\mathfrak e_k=-Q\mathbf 1$ (adjunction). At fixed interior labels, changing $r$ to $-r$ shifts the first local conformal weight by $r n_1\in\Z$ (by $rs$ for $k=0$). Hence both terms of~\eqref{deg character} have the same $\mathsf T$ phase, given by~\eqref{CFT:T}.

\medskip\noindent
{\bf The ${\mathsf S}$-matrix.} Apply~\eqref{CFT:S kernel} to the two terms of~\eqref{deg character}, at the imaginary momenta $\sigma_{\pm r,s}=\frac i2(\pm rb+sb^{-1})$, by analytic continuation of the Gaussian integral, and symmetrise under the Weyl reflection. All the exponents are linear in $(\sigma,\mathfrak m)$, and the two terms combine into a product of two hyperbolic sines. The phase left over is $e^{2\pi i[(n-\mathbf 1)\cdot\mathfrak m-Q^{-1}(\CK+\mathfrak e_1+\mathfrak e_k,\mathfrak m)]}=e^{2\pi in\cdot\mathfrak m}=(-1)^{2n\cdot\mathfrak m}$, again by adjunction. This gives~\eqref{CFT:S deg}, which does not depend on the representatives $n$ and $\mathfrak m$.

\medskip\noindent
{\bf Fusion.} By~\eqref{CFT:verlinde}, the ratio $\mathsf S_{\CD x}/\mathsf S_{\mathbf 1x}$ is $(-1)^{\ell\cdot w_2}\sum_{n_1,n_2}x_1^{n_1}x_2^{n_2}$. Since $x_1=e^{2\pi b\sigma/p-2\pi i(Q^{-1}\mathfrak m)_1}$, multiplying the kernel $e^{-4\pi i(\sigma_y\sigma/p-Q^{-1}(\mathfrak m_y,\mathfrak m))}$ by $x_1^{-n_1}$ shifts its label $y$ according to
\[
  (\sigma_y,\mathfrak m_y)\longmapsto
  \big(\sigma_y-\tfrac i2 n_1 b,\,\mathfrak m_y+\tfrac{n_1}2\mathfrak e_1\big)~.
\]
The factor $x_2^{-n_2}$ gives the analogous shift at the other end, and $(-1)^{\ell\cdot2\mathfrak m}$ shifts $\mathfrak m_y$ by $-\frac12Q\ell$, for any lift of $\ell$ to $\Z^k$. The sum is unchanged under $n_i\mapsto-n_i$ because each range is symmetric. The Verlinde formula $(\mathsf S_{\CD x}/\mathsf S_{\mathbf 1x})\,\mathsf S_{yx}=\sum_zN_{\CD y}{}^z\,\mathsf S_{zx}$ then gives~\eqref{CFT:fusion}. For the torus with a line, apply~\eqref{CFT:S kernel} to both chiral halves of~\eqref{CFT:AGT lines}, absorb the ratio into one of the kernels by~\eqref{CFT:fusion}, and use $\mathsf S^2=\mathsf C$ and the Weyl invariance of the characters; this gives~\eqref{CFT:WT}. The momentum shift and the flux shift are correlated: shifting one without the other spoils~\eqref{CFT:WT} at order one, as we checked numerically.

\subsection{Positivity of the gluing measure and unitarity}\label{app.unitarity}

Our ${\rm CFT}[\CM_4]$, conjectured to be a well-defined 2d CFT, is not unitary in general, even for real $b$ and real momenta $\sigma$. Here we ask which fillings $\CN_4$ can give a unitary theory. A necessary condition comes from the gluing measure, which is proportional to the vacuum row of the modular $\mathsf S$-matrix of the previous subsection, and which should therefore be a non-negative density of states in a unitary theory. We show that the measure is non-negative in all the flux sectors exactly when the canonical class of $\CN_4$ vanishes, that is for the $A_{p-1}$ chains of $(-2)$-spheres, including $\CN_4=\C^2$, and we discuss what this implies for unitarity.

\medskip\noindent
{\bf Positivity of the measure.} By~\eqref{CFT:cardy}, $\mu_{\CN_3}(a,\rho)/(\sqrt2\,p\,2^{k/2})$ is the density of the modules $\mathcal M_{a,\rho}$ in the dual channel of the vacuum character of ${\rm VOA}[\CN_4]$. For real $\sigma$ it is complex in general, with $\mu_{\CN_3}(a,-\rho)=\overline{\mu_{\CN_3}(a,\rho)}$, and since the sectors $\rho$ and $-\rho$ have the same character, the relevant density is ${\rm Re}\,\mu_{\CN_3}$. Writing $v\equiv2\mathfrak m\in\Z^k$, $x\equiv\frac{2\pi \sigma}{p\,b}$ and $y\equiv\frac{2\pi b \sigma}{p}$, and with $r_1$, $r_k$ as in~\eqref{r of rho}, we have
\be\label{UN:Re mu}
    {\rm Re}\,\mu_{\CN_3}(a,\rho)=2\,(-1)^{\sum_jv_j}\,\Big[\cosh(x+y)\,\cos\frac{\pi(r_1+r_k)}{p}-\cosh(x-y)\,\cos\frac{\pi(r_1-r_k)}{p}\Big]~.
\ee
For $b>0$, this is non-negative for all real $\sigma$ and in all the flux sectors if and only if all the spheres have self-intersection $n_j=-2$, that is, if and only if $\CK=0$. The case $k=0$ is trivial. For $k\geq1$, let $a_j\equiv-n_j\geq1$, and let $q_j$ and $q'_j$ be the determinants of $-Q$ restricted to the sub-chains $D_{j+1},\cdots,D_k$ and $D_1,\cdots,D_{j-1}$, respectively, with $q_k=q'_1=1$. These positive integers are the entries of the first and of the last row of $-p\,Q^{-1}$, so that
\be\label{UN:r}
    r_1=-\sum_{j=1}^kq_j\,v_j~,\qquad\quad r_k=-\sum_{j=1}^kq'_j\,v_j~.
\ee
With $q_0=q'_{k+1}=p$ and $q_{k+1}=q'_0=0$, both sequences obey the recursion $X_{j+1}+X_{j-1}=a_jX_j$ for $1\leq j\leq k$, and hence so do the positive rational numbers
\be\label{UN:c}
    c_j\equiv\frac{q_j+q'_j}{p}~,\qquad j=0,\cdots,k+1~,\qquad\quad c_0=c_{k+1}=1~.
\ee
Suppose first that the measure is non-negative in all the sectors, and consider the fluxes $v=n\,\mathfrak e_j$, with $n$ a positive integer. For $\sigma\to\infty$ the first term of~\eqref{UN:Re mu} dominates, with the coefficient $(-1)^n\cos(n\pi c_j)=\cos\big(n\pi(c_j-1)\big)$. This is non-negative for all $n$ only if $c_j-1\in2\Z$, since otherwise some multiple of $c_j-1$ lies in the interval $(\frac12,\frac32)$ modulo $2$. All the $c_j$ are therefore odd positive integers, and by the recursion $a_jc_j=c_{j+1}+c_{j-1}$ is even, so that every $a_j$ is even, and in particular $a_j\geq2$. Then $c_{j+1}-c_j=(a_j-1)\,c_j-c_{j-1}\geq c_j-c_{j-1}$, so that the sequence $c_j$ is convex. Since $c_j\geq1$ and $c_0=c_{k+1}=1$, it is constant, and $a_j=2$ for all $j$. Conversely, if $a_j=2$ for all $j$, then $q_j=p-j$ and $q'_j=j$, so that $r_1+r_k=-p\sum_jv_j$. The overall sign in~\eqref{UN:Re mu} then cancels, and
\be\label{UN:A}
    {\rm Re}\,\mu_{L(p,p-1)_b}(a,\rho)=2\,\Big[\cosh(x+y)-\cos\frac{2\pi r_k}{p}\,\cosh(x-y)\Big]\;\geq\;0~,
\ee
because $x$ and $y$ have the same sign.

The failure of positivity is easy to see in examples. For an iterated blow-up of $\C^2$, where $p=1$, the measure is $(-1)^{\sum_j v_j+r_1+r_k}\mu_{S^3_b}$ in the chain basis, which is negative in half of the sectors, in line with the negative central charge $c=-5$ of the Urod algebra. For $D(\CO(-2))$ we recover the Neveu--Schwarz and Ramond measures of~\eqref{eq.F2.boundary-density}, which are both positive. For $D(\CO(-p))$ with $p\geq3$, taking $\mathfrak m=1$ and $\sigma=0$ in~\eqref{gluing Op} gives us $\mu=-4\sin^2(2\pi/p)<0$.

\medskip\noindent
{\bf Consequence for unitarity.} The link with unitarity goes through boundary conditions. As for the ZZ boundary condition of Liouville theory~\cite{Zamolodchikov:2001ah}, consider a conformal boundary condition whose open-string spectrum is just the vacuum module. Its cylinder amplitude is then the vacuum character in one channel, and in the other channel it is a sum over the bulk states, weighted by the squares of their overlaps with the boundary state. In a unitary theory these weights are non-negative. Assuming that they are given by the densities in~\eqref{CFT:cardy}, the positivity result above implies
\be\label{UN:result}
    {\rm CFT}[\CM_4]\ \ \text{unitary}\qquad\Longrightarrow\qquad \CK=0\ \ \text{on}\ \CN_4~,
\ee
for the diagonal theory, whose spectrum contains all the sectors $(\rho,\rho)$. This rests on the standard physical positivity argument, which is not a theorem for non-rational theories. For the theories~\eqref{CFT:spectrum L} of section~\ref{sec.global}, with a larger chiral algebra ${\rm VOA}[\CN_4,\mathsf L]$, the same argument applies to the sectors that are local with respect to $\mathsf L$.

\section{Numerical checks: a tutorial}\label{app.numerics}

In this appendix, we discuss the Python code (and its Mathematica counterpart) that we release with this paper, which allows one to compute many correlators on $\CC_{g,n}$ in a reasonable time (seconds to hours) on a laptop computer for small $g$ and $n$.

The code implements sewing given a pair-of-pants decomposition of $\CC_{g,n}$. It therefore computes correlators of CFT$[\CM_4]$ by sewing the dressed trinions \eqref{app:eq:Cloc} with the propagator $1/\mathsf B_{\CM_4}$ of~\eqref{CFT:B2}. Each tube is evaluated by plumbing or, when applicable, by Zamolodchikov's elliptic recursion \cite{Zamolodchikov:1984eqp,Zamolodchikov:1987avt}. At matched settings the Python and notebook calculations agree to about $10^{-13}$ in the tests performed so far. Since the two codes implement the same algorithms, this agreement tests their implementation rather than the formulas, so we also checked the two basic ingredients independently. The function $\Gamma_b$ agrees with the Barnes $G$-function at $b=1$, and it satisfies both shift relations, by $b$ and by $b^{-1}$, to $10^{-13}$, although the code only uses the shift by $\min(b,b^{-1})$. The edge factors, which both codes compute from the character~\eqref{app:eq:char}, satisfy the recursion~\eqref{app:eq:recursion}, the degree formula~\eqref{app:eq:RR} and the reflection~\eqref{app:eq:conj} to machine precision on all the chains that we tried.

\subsection{Running the codes}\label{app:num organisation}

The Mathematica examples are in \texttt{SurfaceCorrelator\_N4.nb}. To load only the definitions, use \texttt{Get["SurfaceCorrelator\_N4.wl"]}. The Python script requires \texttt{numpy}, \texttt{scipy}, \texttt{mpmath} and \texttt{sympy}. The main commands are\par
\begingroup\small
\begin{verbatim}
python3 surface_N4.py                # all the checks below, about 40 minutes on two cores
python3 surface_N4.py --only REG     # regression tests, about 20 seconds
python3 surface_N4.py --only C04     # sphere: plumbing and elliptic tubes, crossing
python3 surface_N4.py --only C11     # torus one-point function: modular S
python3 surface_N4.py --only C12     # torus two-point function: modular S, two channels
python3 surface_N4.py --only C12x    # necklace against OPE channel at the same point
python3 surface_N4.py --only FIG --out data --tikz fig.tex   # figure fig:num C04 real
\end{verbatim}
\endgroup
\noindent
and the output of a full run is released as \texttt{surface\_N4\_checks.txt}. The options \texttt{--p} and \texttt{--b} restrict \texttt{--only FIG} to some of the panels, \texttt{--check-integration} also varies the $\sigma$-integrals, \texttt{--compare folder} compares with earlier data files, and \texttt{--tikz} writes the figure in the format of this paper. As a module, the script is used as follows:\par
\begingroup\small
\begin{verbatim}
from surface_N4 import *
geo = Chain([-2], 0.63)            # F_2 at b = 0.63; Chain([], b) is S^4
geo.central_charge(), geo.fixed_points, geo.K
corr = Correlator(geo, [('V1', 'V2', 'A'), ('A', 'V3', 'V4')],
                  {'V1': 0.31, 'V2': 0.27, 'V3': 0.43, 'V4': 0.19},
                  N=0, elliptic={'A': 12}, flux_cut=14, n_sigma=200, sigma_max=3.8*2**0.5)
Z, bound = corr.value_and_bound({'A': 0.3})      # plumbing frame, q_A = 0.3
\end{verbatim}
\endgroup
\noindent
The correspondence between the two codes is:
\begin{center}\footnotesize
\begin{tabular}{ll}
\hline
notebook & \texttt{surface\_N4.py}\\
\hline
\texttt{SurfaceSetup[chain, b, pants, mom, opts]} & \texttt{Correlator(Chain(chain, b), pants, mom, **opts)}\\
\texttt{SurfaceAmplitude[corr, \{"A" -> q\}]} & \texttt{corr.value\_and\_bound(\{'A': q\})}\\
\texttt{SphereFourPoint}, \texttt{TorusOnePoint} & \texttt{sphere\_four\_point}, \texttt{torus\_one\_point}\\
\texttt{TorusTwoPoint} & \texttt{torus\_two\_point}\\
\texttt{FourPointFunction}, \texttt{CrossingFigure} & \texttt{crossing\_curve}, \texttt{figure\_data}, \texttt{write\_tikz}\\
\texttt{LagrangianSubgroups}, \texttt{SFGlobalForm} & \texttt{lagrangian\_subgroups}, \texttt{GlobalForm}\\
\texttt{"Level"}, \texttt{"FluxCut"} & \texttt{N}, \texttt{flux\_cut}\\
\texttt{"SigmaNodes"}, \texttt{"SigmaMax"} & \texttt{n\_sigma}, \texttt{sigma\_max}\\
\texttt{"Elliptic"}, \texttt{"Labels"}, \texttt{"GlobalForm"} & \texttt{elliptic}, \texttt{labels}, \texttt{L}\\
\texttt{"Cocycle"}, \texttt{"WeylHalf"} & \texttt{cocycle}, \texttt{weyl\_half}\\
\texttt{"IllConditioned"}, \texttt{"HighPrecisionGram"} & \texttt{ill\_cond}, \texttt{gram\_hp}\\
\hline
\end{tabular}
\end{center}
In Python, an option given per tube is a dictionary, such as \texttt{N=\{'A': 4, 'C': 8\}}, and a flux label is a pair of tuples of fractions, such as \texttt{labels=\{'V1': ((Fraction(1, 2),), (Fraction(3, 2),))\}}. The function \texttt{integration\_check(geo, pants, momenta, q, **settings)} returns the relative changes of a value with $\frac32$ of the $\sigma$-nodes and with $\frac54$ of their range.

To translate the examples below into Python, pass the same ordered triples to \texttt{Correlator} and the plumbing parameters to \texttt{corr.value\_and\_bound} as a dictionary. Setting \texttt{corr.cocycle = False} switches off the dressing. For the two-point function on the torus, \texttt{--only C12} tests modular covariance and \texttt{--only C12x} compares the two channels at fixed moduli.

\subsection{Conventions of the codes}\label{app:num conventions}

\noindent{\bf  Input.} A filling is given by its chain $\{n_1,\cdots,n_k\}$ of self-intersections, so that \texttt{Fp[p]}$\,=\{-p\}$ gives $\CM_4=\mathbb F_p$, and the empty chain \texttt{S4}$\,=\{\}$ gives $\CN_4=\C^2$, $\CM_4=S^4$ and Liouville theory. An external field carries a real momentum $P$, with $a=iP/p$ in units in which $p\,\epsilon_1=b$ and $p\,\epsilon_2=b^{-1}$, as in appendix~\ref{app:subsec conventions}. By default it carries the flux label $\mathfrak m=\mathfrak m'=\mathfrak m_{\rm vac}=\frac12\CK$ of the vacuum sector in every position of a trinion, so that its conformal weight is $\Delta=\b\Delta=\frac1p(\frac14Q_b^2+P^2)$. For the four-point examples on $\mathbb F_p$ in section~\ref{sec.5}, the assignment~\eqref{external legs} instead sets the fluxes of legs $1$ and $4$ to zero. It agrees with the default when $p=2$. Other labels $(\mathfrak m,\mathfrak m')\in(\frac12\Z)^k\times(\frac12\Z)^k$ are given with the option \texttt{"Labels"}, as explained in subsection~\ref{app:num global forms}.

\medskip\noindent{\bf  Normalisation.} Both codes compute the correlators of the fields $V_\alpha$ of~\eqref{CFT:C3}, whose two-point function~\eqref{TP:two point} has coefficient $\mathsf B_{\CM_4}$ fixed by~\eqref{CFT:B2}, and include the factor $\frac12$ of the Weyl group in~\eqref{CFT:4pt} for every internal leg. The option \texttt{"WeylHalf" -> False} drops this factor. For the four-point function, \texttt{"Normalisation" -> "Unit"} gives instead the correlators of the unit-normalised fields $V^{\rm unit}_\alpha\equiv|Z^{\rm vec}_{\CM_4}(a;\mathfrak m,\mathfrak m')|^{1/2}\,V_\alpha$, whose two-point function on the positive momentum half-line is $\delta(P-P')$ up to a phase for fixed matching fluxes. This normalisation is convenient on $\mathbb F_p$, but on a generic $\CM_4$ the factor $|Z^{\rm vec}|^{1/2}$ hides the structure of~\eqref{CFT:C3}, which is why it is not the default.

\medskip\noindent{\bf  Truncations.}
For each tube, \texttt{"FluxCut"} bounds $-Q^{-1}(\mathfrak m,\mathfrak m)$. We truncate the plumbing expansion at \texttt{"Level"} or the elliptic recursion at the order specified by \texttt{"Elliptic"}. The Gauss--Legendre rule uses \texttt{"SigmaNodes"} nodes on $[-\texttt{SigmaMax},\texttt{SigmaMax}]$. The reported \texttt{"TruncationBound"} is a relative error estimate. It uses the largest contribution from the outermost flux shell, the last plumbing level and the last two elliptic orders. For the latter, the general routine weights the absolute integrand by their relative size at each node. The four-point routine measures the change upon dropping both orders. We check the integration separately with \texttt{"CheckIntegration" -> True}, which increases the node count and the integration range.

\medskip\noindent{\bf  Conditioning.} At levels $8$ to $10$, the Gram matrices of the Verma modules can be badly conditioned at some values of the internal weights, even after equilibration, with condition numbers up to $10^{17}$. The codes invert them in the order $L_{-1}^n,\cdots,L_{-n}$, which keeps the blocks accurate to about $10^{-6}$ at the worst points. They recompute the points whose condition number exceeds \texttt{"IllConditioned"} (by default $10^{10}$) with a different equilibration, and add the change to the truncation bound. With \texttt{"HighPrecisionGram" -> True}, these points are recomputed in high precision instead. In all the checks below, this rounding estimate stays far below the other truncations. Elliptic tubes involve no Gram matrix of their own level, which is a further reason to use them where they apply.

\subsection{The four-punctured sphere}\label{app:num C04}

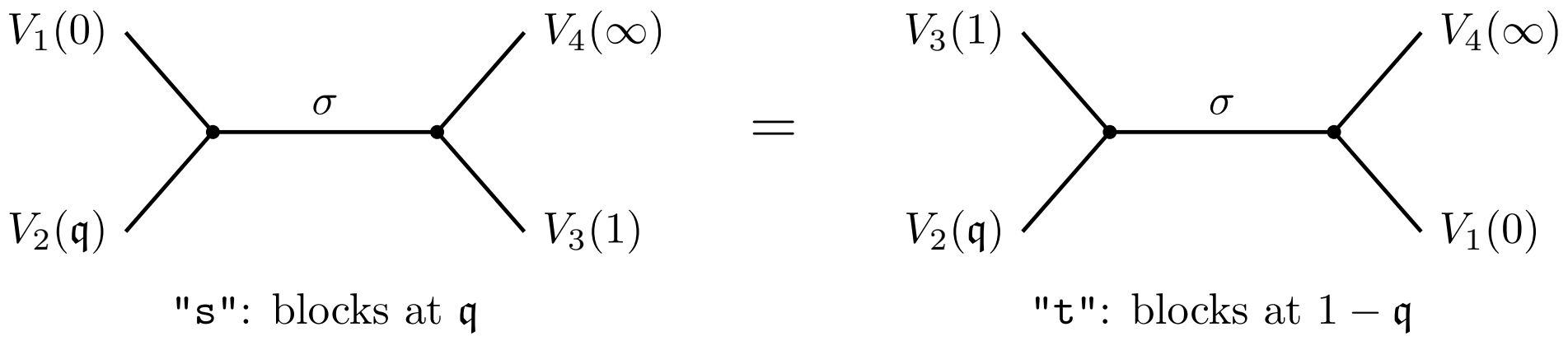
\begin{figure}[t]
\centering
\begin{tikzpicture}[every node/.style={font=\small}, line width=0.9pt]
  \begin{scope}
    \draw (-0.9,0) -- (0.9,0) node[midway, above] {$\sigma$};
    \draw (-0.9,0) -- (-1.6,0.8) node[left] {$V_1(0)$};
    \draw (-0.9,0) -- (-1.6,-0.8) node[left] {$V_2(\q)$};
    \draw (0.9,0) -- (1.6,0.8) node[right] {$V_4(\infty)$};
    \draw (0.9,0) -- (1.6,-0.8) node[right] {$V_3(1)$};
    \fill (-0.9,0) circle (1.6pt); \fill (0.9,0) circle (1.6pt);
    \node at (0,-1.45) {\texttt{"s"}: blocks at $\q$};
  \end{scope}
  \node at (3.6,0) {\Large$=$};
  \begin{scope}[xshift=7.2cm]
    \draw (-0.9,0) -- (0.9,0) node[midway, above] {$\sigma$};
    \draw (-0.9,0) -- (-1.6,0.8) node[left] {$V_3(1)$};
    \draw (-0.9,0) -- (-1.6,-0.8) node[left] {$V_2(\q)$};
    \draw (0.9,0) -- (1.6,0.8) node[right] {$V_4(\infty)$};
    \draw (0.9,0) -- (1.6,-0.8) node[right] {$V_1(0)$};
    \fill (-0.9,0) circle (1.6pt); \fill (0.9,0) circle (1.6pt);
    \node at (0,-1.45) {\texttt{"t"}: blocks at $1-\q$};
  \end{scope}
\end{tikzpicture}
\caption{\label{fig:num s t} The $s$-channel $\{\{\texttt{V1},\texttt{V2},\texttt{A}\},\{\texttt{A},\texttt{V3},\texttt{V4}\}\}$ and the $t$-channel $\{\{\texttt{V3},\texttt{V2},\texttt{A}\},\{\texttt{A},\texttt{V1},\texttt{V4}\}\}$ of the four-point function, as computed by \texttt{FourPointFunction}. Each vertex is a trinion~\eqref{CFT:C3}, and the internal edge \texttt{A} carries the sum over the fluxes and the integral over $\sigma$ of~\eqref{CFT:4pt}. It joins the \texttt{out} leg of the first trinion to the \texttt{in} leg of the second one, so that it can be summed with the elliptic recursion.}
\end{figure}

The four-point function is called by\par
\begingroup\small
\begin{verbatim}
FourPointFunction[chain, b, q, {P1, P2, P3, P4}, channel]       (* channel = "s" or "t" *)
\end{verbatim}
\endgroup
\noindent
which computes $G(\q,\b\q)=\langle V_1(0)V_2(\q)V_3(1)V_4(\infty)\rangle$ in one of the two channels of figure~\ref{fig:num s t}, for real or complex $\q$, and for a list of values of $\q$ at once. It is a thin wrapper around the sewing: it builds the pants decomposition of the channel with \texttt{SphereFourPointSetup}, with no plumbing level and the tube \texttt{A} summed by the elliptic recursion at order \texttt{"Order"}, and evaluates it with \texttt{SphereFourPoint}. Its defaults are those of figure~\ref{fig:num C04 real}, namely order $12$ (and $24$ for $p=1$), \texttt{"FluxCut" -> 14} ($30$ for $p=1$), $200$ $\sigma$-nodes and \texttt{"SigmaMax" -> 3.8 Sqrt[p]}. The two channels are computed independently, from different trinions and from blocks expanded around $\q=0$ and $\q=1$, so that crossing symmetry~\eqref{CFT:crossing} is the statement that they agree. For instance, the commands\par
\begingroup\small
\begin{verbatim}
P = {0.31, 0.27, 0.43, 0.19};
FourPointFunction[Fp[2], 0.63, {0.3, 0.5, 0.4 + 0.3 I}, P, "s"]
FourPointFunction[Fp[2], 0.63, {0.3, 0.5, 0.4 + 0.3 I}, P, "t"]
\end{verbatim}
\endgroup
\noindent
give $94.9758966$, $81.1614094$ and $60.8794565$ in both channels, which agree to $10^{-15}$, after a set-up of a few seconds per channel. For $\mathbb F_3$, the same commands give the complex values $838.906973-372.095675\,i$, $751.304599-334.615846\,i$ and $619.302175-276.204757\,i$. With \texttt{"Output" -> "Association"}, the values come with their truncation bounds, the settings and the timings. The same commands work for any chain, including \texttt{S4}, for which they reproduce Liouville theory. For longer chains, several local central charges are large and negative, and the recursion converges for moderate values of $b$, such as $b=0.95$ for $\{-2,-2\}$ and $b=0.8$ for $\{-2,-3\}$. The truncation bound shows whether a value has converged. The options \texttt{"Labels" -> \{\{m1, m1'\}, ..., \{m4, m4'\}\}} and \texttt{"GlobalForm"} give external fields with other flux labels, in any global form, as in subsection~\ref{app:num global forms}.

\medskip\noindent{\bf  The figure.} \texttt{CrossingFigure[Fp[p]]} computes and draws one panel of figure~\ref{fig:num C04 real}, in which $P_3=P_1$, so that crossing is the reflection $\q\to1-\q$ of the plotted curves. It evaluates both channels at $121$ points with $-0.47\leq\q-\frac12\leq0.47$, for $b=0.45,0.63,0.80$, and draws a value only where its truncation bound is below $10^{-10}$, which takes a few minutes per panel. Over the points where both bounds are below $10^{-10}$, the two channels agree to $5\times10^{-12}$ or better, for the four values of $p$ and the three values of $b$, and the $\sigma$-integrals change by at most $10^{-13}$ with more nodes or a larger range. The options of \texttt{FourPointFunction} can also be passed to \texttt{CrossingFigure}. For instance, on $\mathbb F_2$, crossing holds within the truncation bounds for the twisted fields $(\mathfrak m,\mathfrak m')=(\frac12,\frac32)$ in the bosonic global form, for $(0,1)$ in the fermionic one, and for $\mathfrak m=\mathfrak m'=1$ on the legs $1$ and $2$ in the diagonal theory:\par
\begingroup\small
\begin{verbatim}
CrossingFigure[Fp[2], "Labels" -> ConstantArray[{{1/2}, {3/2}}, 4],
  "GlobalForm" -> LagrangianSubgroups[Fp[2]][[3]], "Tolerance" -> 10.^-6]
\end{verbatim}
\endgroup

\medskip\noindent{\bf  Cross-checks.} Two independent computations of the same channel test the code itself. Firstly, the tube \texttt{A} can be summed by plumbing, with \texttt{SphereFourPointSetup[..., "Level" -> 12]}, which computes the blocks from the Gram matrices of the descendants and shares nothing with the elliptic recursion. At $\q=0.2$ and $\q=0.15+0.1\,i$, where the plumbing series converges, the two agree to between $10^{-9}$ and $10^{-12}$ in both channels, on the chains $\{-1\}$, $\{-2\}$ and $\{-2,-3\}$. Secondly, \texttt{FourPointFunction[..., "Engine" -> "Channel"]} uses an earlier four-point code, which shares the one-loop determinants and the formula of the recursion with the sewing, but not the bookkeeping of the fluxes, sectors and frames. The two agree to $10^{-12}$ on the curves of figure~\ref{fig:num C04 real}, and to machine precision where the truncation is negligible. In Python the two are about as fast.

\subsection{Any surface: pants decompositions and plumbing}\label{app:num pants}

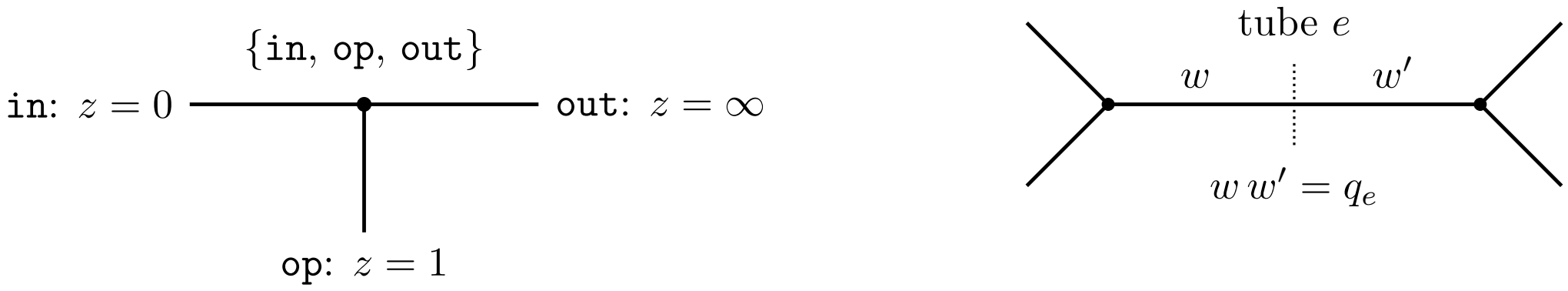
\begin{figure}[t]
\centering
\begin{tikzpicture}[every node/.style={font=\small}, line width=0.9pt]
  \begin{scope}
    \draw (0,0) -- (-1.5,0) node[left] {\texttt{in}: $z=0$};
    \draw (0,0) -- (1.5,0) node[right] {\texttt{out}: $z=\infty$};
    \draw (0,0) -- (0,-1.1) node[below] {\texttt{op}: $z=1$};
    \fill (0,0) circle (1.8pt);
    \node[above] at (0,0.15) {$\{$\texttt{in}, \texttt{op}, \texttt{out}$\}$};
  \end{scope}
  \begin{scope}[xshift=8.0cm]
    \draw (-1.6,0) -- (1.6,0);
    \draw (-1.6,0) -- (-2.3,0.7); \draw (-1.6,0) -- (-2.3,-0.7);
    \draw (1.6,0) -- (2.3,0.7); \draw (1.6,0) -- (2.3,-0.7);
    \fill (-1.6,0) circle (1.6pt); \fill (1.6,0) circle (1.6pt);
    \node[above] at (-0.85,0) {$w$}; \node[above] at (0.85,0) {$w'$};
    \draw[densely dotted, line width=0.6pt] (0,-0.35) -- (0,0.35);
    \node[below] at (0,-0.4) {$w\,w'=q_e$};
    \node[above] at (0,0.45) {tube $e$};
  \end{scope}
\end{tikzpicture}
\caption{\label{fig:num pants} Left: a trinion $\{\texttt{in},\texttt{op},\texttt{out}\}$, with its legs at $0$, $1$ and $\infty$ and the local coordinates $z$, $z-1$ and $1/z$. The \texttt{op} leg is the middle leg of~\eqref{CFT:C3}, and the dressing~\eqref{app:eq:Cloc} of the trinion is that of the \texttt{op} leg. Right: a tube $e$ identifies the local coordinates $w$, $w'$ of the two legs that it joins by $w\,w'=q_e$.}
\end{figure}

A surface is given by a pants decomposition, a list of trinions $\{\texttt{in},\texttt{op},\texttt{out}\}$ whose entries are names of legs, as in figure~\ref{fig:num pants}. A name that occurs once is an external field, and a name that occurs twice is an internal leg, or tube, which is summed over its fluxes and integrated over its momentum. Each tube $e$ comes with a plumbing parameter $q_e$, so that the code computes the amplitude in the plumbing frame defined by these coordinates. The main commands are\par
\begingroup\small
\begin{verbatim}
corr = SurfaceSetup[chain, b, pants, momenta, opts]
SurfaceAmplitude[corr, {"A" -> qA, "B" -> qB, ...}]
\end{verbatim}
\endgroup
\noindent
with \texttt{momenta} a list of rules \texttt{"V1" -> P1}, and the options of subsection~\ref{app:num conventions}. The set-up does not depend on the plumbing parameters, so that one set-up serves for all the values of the moduli. A plumbing parameter can also be given as \texttt{"A" -> \{"Log", log q\}}, which fixes the branch of $q_e^{\Delta}$.

The standard routines convert the insertion points and moduli into plumbing parameters and return the correlator in the flat frame. For example, the torus one-point function is
\begin{equation}
    |\q|^{-c/12}\,{\rm Tr}\big(\q^{L_0}\b\q^{\b L_0}V(1)\big)~,\qquad \q=e^{2\pi i\tau}~.
\end{equation}

\medskip\noindent{\bf  Elliptic tubes.} The plumbing series of a tube $e$ converges like $|q_e|^N$ at level $N$, with coefficients that grow with the internal weight, which is slow where $|q_e|$ is not small. A tube that joins the \texttt{out} leg of a trinion $(a,b,e)$ to the \texttt{in} leg of another trinion $(e,c,d)$ can instead be summed with Zamolodchikov's recursion, with the option \texttt{"Elliptic" -> \{e -> order\}}. The recursion converges like $|\mathsf q|^N$, with $\mathsf q\simeq q_e/16$ the elliptic nome, and up to $|q_e|\simeq0.95$. The four outer legs $a,b,c,d$ of such a tube may themselves be tubes, and carry descendants in any position. The code then computes the four-point function of descendants $\langle d|V_c(1)V_b(x)|a\rangle$ by reducing the descendants with Ward identities to derivatives of the primary block in $x$, which it obtains from Taylor expansions of the elliptic form of the block. On the sphere, this reproduces the direct sewing of descendants to $10^{-14}$, and the earlier four-point code to $10^{-15}$. The option does not apply to a tube that ends on an \texttt{op} leg, such as the tube \texttt{C} of the OPE channel of the torus two-point function.

\subsection{The torus: modular covariance and the cocycle factors}\label{app:num torus}

\medskip\noindent{\bf  One-point function.} We test~\eqref{CFT:modular 1pt} using the same set-up at $\tau$ and $-1/\tau$.\par
\begingroup\small
\begin{verbatim}
ch = TorusOnePointSetup[Fp[2], 0.63, 0.29, "Level" -> 10, "FluxCut" -> 8,
       "SigmaNodes" -> 200, "SigmaMax" -> 3.2 Sqrt[2]];
ModularSDefect1[ch, 1.2 I]          (* |<V>(-1/tau)/(tau^D taubar^Db <V>(tau)) - 1| *)
\end{verbatim}
\endgroup
\noindent
The relative violation is between $4\times10^{-16}$ and $2\times10^{-15}$ for the chains $\{-1\}$, $\{-2\}$, $\{-3\}$ and $\{-2,-2\}$, at $\tau=1.2\,i$ and $\tau=0.3+1.1\,i$, after a set-up of about a minute.

\paragraph{Two-point function.} The necklace and OPE channels are shown in figure~\ref{fig:torus 2pt channels}. The necklace channel is sewn at $q_{\tt A}=\q/x$ and $q_{\tt B}=x$, with $x=e^{2\pi iz}$, and the OPE channel at $q_{\tt A}=\q$ and $q_{\tt C}=x-1$, with the factor $x^{\Delta_2}(x-1)^{-\Delta_1-\Delta_2}$ times its antiholomorphic counterpart. In the necklace channel the \texttt{op} legs are the external fields, while in the OPE channel the trinion $\{\texttt{A},\texttt{C},\texttt{A}\}$ has three summed legs, so that its cocycle factor~\eqref{app:eq:Cloc} depends on the sectors of the internal legs. The commands\par
\begingroup\small
\begin{verbatim}
neck = TorusTwoPointSetup[Fp[1], 0.63, {0.27, 0.43}, "Necklace", "Level" -> 5,
         "Elliptic" -> {"B" -> 20}, "FluxCut" -> 9.5, "SigmaNodes" -> 60,
         "SigmaMax" -> 2.6];
ModularSDefect2[neck, tau, z, "Necklace"]
ope = TorusTwoPointSetup[Fp[1], 0.63, {0.27, 0.43}, "OPE", "Level" -> {"A" -> 4, "C" -> 8},
        "FluxCut" -> {"A" -> 3, "C" -> 8}, "SigmaNodes" -> {"A" -> 40, "C" -> 64},
        "SigmaMax" -> {"A" -> 2.2, "C" -> 3.6}];
{ModularSDefect2[ope, 1.2 I, 0.03 + 0.02 I, "OPE"],
 ModularSDefect2[Append[ope, "cocycle" -> False], 1.2 I, 0.03 + 0.02 I, "OPE"]}
\end{verbatim}
\endgroup
\noindent
check the modular covariance $G(-1/\tau,z/\tau)=\tau^{\Delta_1+\Delta_2}\b\tau^{\b\Delta_1+\b\Delta_2}G(\tau,z)$ in each channel. In the necklace channel, we choose $z$ such that $|q_{\tt B}|$ is moderate and $|q_{\tt A}|$ is small, both at $\tau$ and at $-1/\tau$, and we sum the tube \texttt{B} with the elliptic recursion. The violation is then $6\times10^{-11}$ for $p=1$, $3\times10^{-12}$ for $p=2$ and $2\times10^{-12}$ for $p=3$, with about $60\sqrt p$ nodes for each $\sigma$-integral. With both tubes sewn by plumbing, it is limited to between $10^{-8}$ and $10^{-7}$. In the OPE channel, the violation is between $5\times10^{-7}$ and $10^{-6}$ for $p=1$ with the cocycle factor, and of order one without it, which is the second number above. For $p=2$, the corresponding numbers are $7\times10^{-6}$ and $3\times10^{-3}$. The two channels can also be compared at the same point, with \texttt{TorusTwoPoint}. At $\tau=2i$ and $e^{2\pi iz}=\frac12$, where both plumbing series converge like $2^{-N}$, the necklace and OPE channels of ${\rm CFT}[\mathbb F_1]$ agree to $3\times10^{-4}$ at level $12$, within their truncation bounds, and differ by $5\times10^{-2}$ without the cocycle factor.

\subsection{Genus two and the six-point function}\label{app:num three legs}

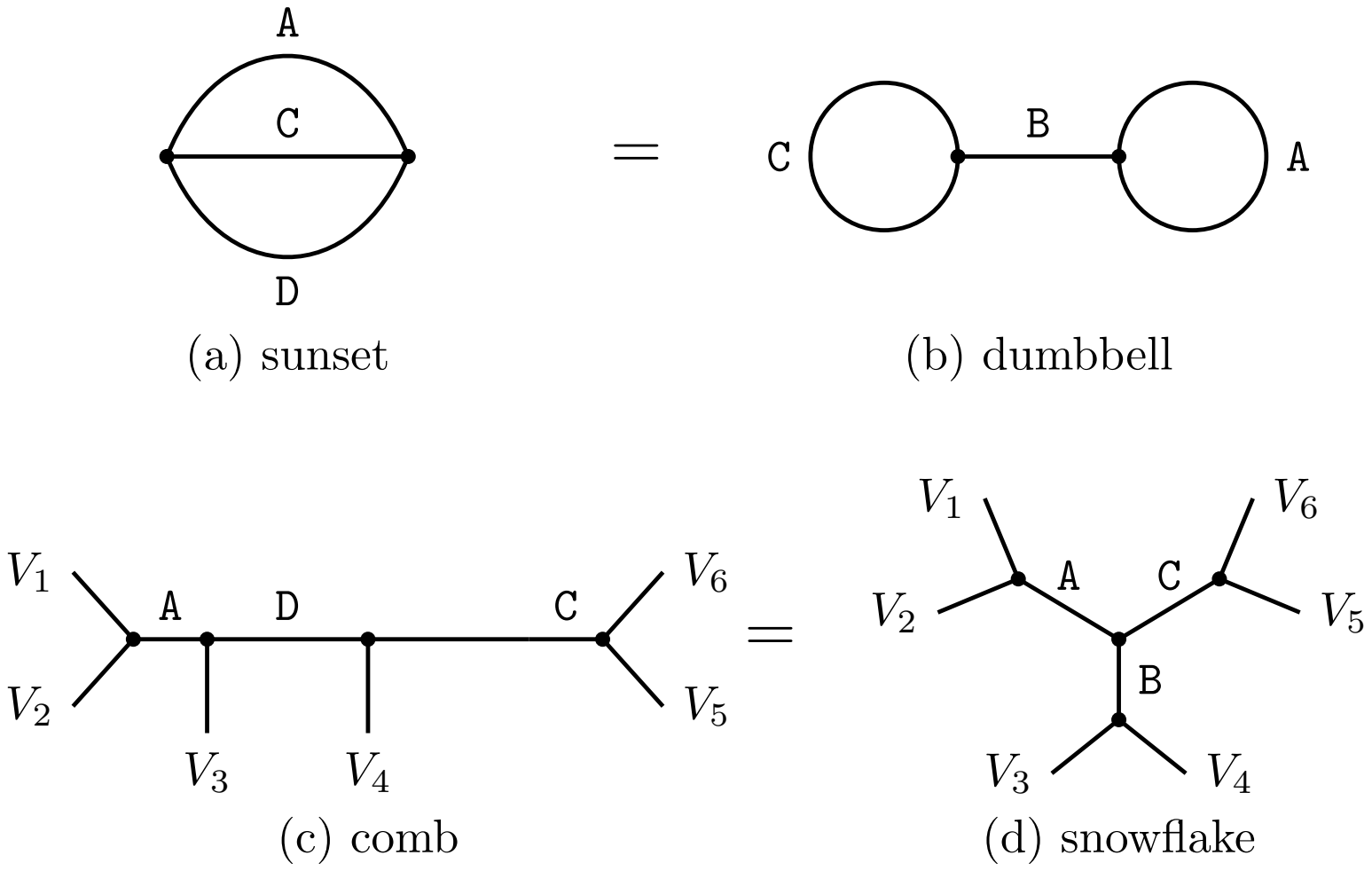
\begin{figure}[t]
\centering
\begin{tikzpicture}[every node/.style={font=\small}, line width=0.9pt]
  \begin{scope}
    \draw (-0.9,0) .. controls (-0.5,1.0) and (0.5,1.0) .. (0.9,0) node[pos=0.5, above] {\texttt{A}};
    \draw (-0.9,0) -- (0.9,0) node[midway, above] {\texttt{C}};
    \draw (-0.9,0) .. controls (-0.5,-1.0) and (0.5,-1.0) .. (0.9,0) node[pos=0.5, below] {\texttt{D}};
    \fill (-0.9,0) circle (1.6pt); \fill (0.9,0) circle (1.6pt);
    \node at (0,-1.5) {(a) sunset};
  \end{scope}
  \node at (2.6,0) {\Large$=$};
  \begin{scope}[xshift=5.6cm]
    \draw (-1.15,0) circle (0.55);
    \draw (1.15,0) circle (0.55);
    \draw (-0.6,0) -- (0.6,0) node[midway, above] {\texttt{B}};
    \node[left] at (-1.7,0) {\texttt{C}}; \node[right] at (1.7,0) {\texttt{A}};
    \fill (-0.6,0) circle (1.6pt); \fill (0.6,0) circle (1.6pt);
    \node at (0,-1.5) {(b) dumbbell};
  \end{scope}
  \begin{scope}[xshift=0.6cm, yshift=-3.6cm]
    \draw (-1.2,0) -- (1.2,0);
    \node[above] at (-0.6,0) {\texttt{D}};
    \draw (-1.2,0) -- (-1.75,0) node[midway, above] {\texttt{A}};
    \draw (1.2,0) -- (1.75,0) node[midway, above] {\texttt{C}};
    \draw (-1.75,0) -- (-2.2,0.5) node[left] {$V_1$}; \draw (-1.75,0) -- (-2.2,-0.5) node[left] {$V_2$};
    \draw (1.75,0) -- (2.2,0.5) node[right] {$V_6$}; \draw (1.75,0) -- (2.2,-0.5) node[right] {$V_5$};
    \draw (-1.2,0) -- (-1.2,-0.7) node[below] {$V_3$};
    \draw (0,0) -- (0,-0.7) node[below] {$V_4$};
    \foreach \x in {-1.75,-1.2,0,1.75} \fill (\x,0) circle (1.6pt);
    \node at (0,-1.5) {(c) comb};
  \end{scope}
  \node at (3.6,-3.6) {\Large$=$};
  \begin{scope}[xshift=6.2cm, yshift=-3.6cm]
    \draw (0,0) -- (-0.75,0.45) node[midway, above] {\texttt{A}};
    \draw (0,0) -- (0.75,0.45) node[midway, above] {\texttt{C}};
    \draw (0,0) -- (0,-0.6) node[midway, right] {\texttt{B}};
    \draw (-0.75,0.45) -- (-1.35,0.2) node[left] {$V_2$}; \draw (-0.75,0.45) -- (-1.0,1.05) node[left] {$V_1$};
    \draw (0.75,0.45) -- (1.35,0.2) node[right] {$V_5$}; \draw (0.75,0.45) -- (1.0,1.05) node[right] {$V_6$};
    \draw (0,-0.6) -- (-0.5,-1.0) node[left] {$V_3$}; \draw (0,-0.6) -- (0.5,-1.0) node[right] {$V_4$};
    \foreach \p in {(0,0),(-0.75,0.45),(0.75,0.45),(0,-0.6)} \fill \p circle (1.6pt);
    \node at (0,-1.5) {(d) snowflake};
  \end{scope}
\end{tikzpicture}
\caption{\label{fig:num genus two} (a, b)~Two pants decompositions of the genus-two surface, which share the handles \texttt{A} and \texttt{C}. In the sunset channel $\{\{\texttt{A},\texttt{C},\texttt{D}\},\{\texttt{D},\texttt{C},\texttt{A}\}\}$ and in the dumbbell channel $\{\{\texttt{C},\texttt{C},\texttt{B}\},\{\texttt{A},\texttt{B},\texttt{A}\}\}$, every trinion has three summed legs. (c, d)~The comb and snowflake channels of the six-point function, which share the legs \texttt{A} and \texttt{C}. The central trinion $\{\texttt{A},\texttt{B},\texttt{C}\}$ of the snowflake channel has three summed legs.}
\end{figure}

The simplest amplitudes in which every leg of a trinion is summed are the genus-two partition function and the six-point function on the sphere, in the channels of figure~\ref{fig:num genus two}. Their cocycle factors depend only on the sectors of the internal legs, so that these amplitudes test the dressing~\eqref{app:eq:Cloc}--\eqref{app:eq:kappa t} beyond the exchange relation (i), including the condition (ii) on the sewing of handles.

\medskip\noindent{\bf  The map between the channels.} To compare two channels, we need the relation between their plumbing parameters. In the sunset channel, the tube \texttt{D} places the two ends of the handle \texttt{C} at the points $x\equiv q_{\tt D}$ and $1$ of a plane with coordinate $Z$. The handle \texttt{C} is then sewn by $(Z-x)(Z'-1)=x\,q_{\tt C}$, and the handle \texttt{A} by $Z\to x\,q_{\tt A}Z$. In the dumbbell channel, after the dilation that moves the ends of \texttt{C} to $x$ and $1$, the same identifications hold with $x=1/(1+q_{\tt B})$. The two surfaces are therefore the same, with the same local coordinates, and since they differ by M\"obius transformations, there is no conformal anomaly:
\be\label{app:eq:num g2 map}
    Z_{\rm sunset}\big(q_{\tt A},q_{\tt C},q_{\tt D}=x\big)=Z_{\rm dumbbell}\Big(x\,q_{\tt A},\ \frac{x\,q_{\tt C}}{(1-x)^2},\ q_{\tt B}=\frac{1-x}x\Big)~.
\ee
For the six-point function, the same argument gives, with $x\equiv q_{\tt D}$ and the conformal weights $(\Delta_j,\b\Delta_j)$ of the external fields,
\be\label{app:eq:num six map}
    x^{-\Delta_3}\,\b x^{-\b\Delta_3}\;Z_{\rm comb}\big(q_{\tt A},x,q_{\tt C}\big)=(1-x)^{-\Delta_3-\Delta_4}(1-\b x)^{-\b\Delta_3-\b\Delta_4}\;Z_{\rm snowflake}\Big(q_{\tt A},\ \frac{1-x}x,\ x\,q_{\tt C}\Big)~,
\ee
where the factors are the changes of the local coordinates at $V_3$ and $V_4$. The sunset and comb channels converge like $|x|^N$ at level $N$ on \texttt{D}, and the dumbbell and snowflake channels like $|1-x|^N/|x|^N$ on \texttt{B}. Both rates are equal to $0.618$ at $x=\frac12(\sqrt5-1)$, which is the best compromise.

\medskip\noindent{\bf  Genus two.} The handles \texttt{A} and \texttt{C} enter both channels in the same way, so that it is enough to keep their primaries, at small plumbing parameters, and a few of their fluxes. The relation~\eqref{app:eq:num g2 map} then holds for each choice of the momenta and fluxes of \texttt{A} and \texttt{C} separately, and their quadratures can be coarse. The commands\par
\begingroup\small
\begin{verbatim}
x = (Sqrt[5] - 1)/2.; qA = qC = 10.^-3;
opts[T_] := Sequence["Level" -> {"A" -> 0, "C" -> 0, T -> 12},
   "FluxCut" -> {"A" -> 1, "C" -> 1, T -> 12}, "SigmaNodes" -> {"A" -> 4, "C" -> 4, T -> 30},
   "SigmaMax" -> {"A" -> 1.2, "C" -> 1.2, T -> 3.6}];
sunset = SurfaceSetup[Fp[1], 0.63, {{"A", "C", "D"}, {"D", "C", "A"}}, {}, opts["D"]];
dumbbell = SurfaceSetup[Fp[1], 0.63, {{"C", "C", "B"}, {"A", "B", "A"}}, {}, opts["B"]];
{SurfaceAmplitude[sunset, {"A" -> qA, "C" -> qC, "D" -> x}],
 SurfaceAmplitude[dumbbell, {"A" -> x qA, "C" -> x qC/(1 - x)^2, "B" -> (1 - x)/x}]}
\end{verbatim}
\endgroup
\noindent
give $-2.7\times10^{-19}$ and $-3.1\times10^{-19}$ in the sunset and dumbbell channels, respectively. With only primaries on $A,C$ and level~$12$ on the exchanged tube, the relative discrepancy is about $15\%$. Strong cancellations between flux sectors limit the precision. Omitting the cocycles increases the magnitude of the dumbbell amplitude by a factor of about $8\times10^3$, while the sunset amplitude changes by a factor of order one.

\medskip\noindent{\bf  Six points.} Similarly, the comb and snowflake channels of figure~\ref{fig:num genus two}(c, d) are\par
\begingroup\small
\begin{verbatim}
mom = Thread[{"V1", "V2", "V3", "V4", "V5", "V6"} -> {0.31, 0.27, 0.43, 0.19, 0.23, 0.35}];
comb = SurfaceSetup[Fp[1], 0.63, {{"V1", "V2", "A"}, {"A", "V3", "D"}, {"D", "V4", "C"},
         {"V5", "V6", "C"}}, mom, opts["D"]];
snow = SurfaceSetup[Fp[1], 0.63, {{"V1", "V2", "A"}, {"V3", "V4", "B"}, {"V5", "V6", "C"},
         {"A", "B", "C"}}, mom, opts["B"]];
d3 = Total[ExternalWeights[comb, "V3"]]; d4 = Total[ExternalWeights[comb, "V4"]];
{x^-d3 SurfaceAmplitude[comb, {"A" -> 10.^-3, "D" -> x, "C" -> 10.^-3}],
 (1 - x)^(-d3 - d4) SurfaceAmplitude[snow, {"A" -> 10.^-3, "B" -> (1 - x)/x, "C" -> x 10.^-3}]}
\end{verbatim}
\endgroup
\noindent
where we used that $x$ is real. For $p=1$, the two channels agree to between $3\times10^{-3}$ and $2\times10^{-2}$ at levels $9$ to $12$, which is the accuracy allowed by the plumbing series at $|q_{\tt D}|=|q_{\tt B}|=0.618$, while without the cocycle factor of the central trinion, \texttt{Append[snow, "cocycle" -> False]}, they differ at order one. For even $p$ and external fields in the sector of the vacuum, this cocycle factor is trivial.  

\subsection{Global forms}\label{app:num global forms}

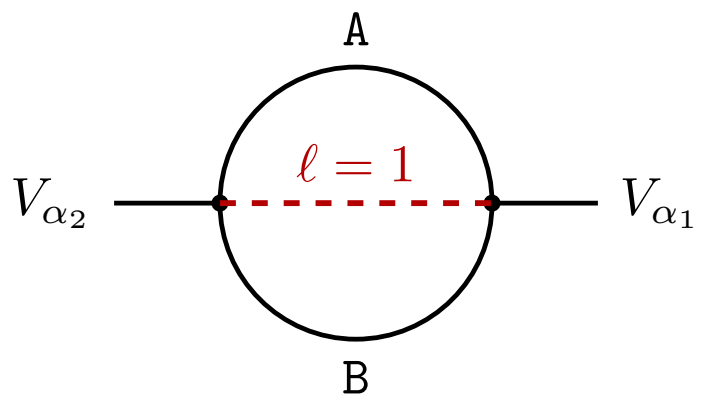
\begin{figure}[t]
\centering
\begin{tikzpicture}[every node/.style={font=\small}, line width=0.9pt]
  \draw (0,0) circle (0.9);
  \draw (-0.9,0) -- (-1.6,0) node[left] {$V_{\alpha_2}$};
  \draw (0.9,0) -- (1.6,0) node[right] {$V_{\alpha_1}$};
  \node[above] at (0,0.9) {\texttt{A}};
  \node[below] at (0,-0.9) {\texttt{B}};
  \fill (-0.9,0) circle (1.6pt); \fill (0.9,0) circle (1.6pt);
  \draw[red!70!black, dashed, line width=1.1pt] (-0.9,0) -- (0.9,0);
  \node[red!70!black, above] at (0,0) {$\ell=1$};
\end{tikzpicture}
\caption{\label{fig:num twisted} The necklace channel of the torus two-point function in ${\rm CFT}[\mathbb F_2,\mathbb L]$, with two fields of 't~Hooft flux $\ell=1$. They sit at the two ends of a line of ${\rm CS}[\CM_4]$ (dashed), and the internal legs run over the sectors of $\mathbb L$.}
\end{figure}

All the commands accept the option \texttt{"GlobalForm" -> L}, with \texttt{L} a Lagrangian subgroup of $H^2(\CM_4,\Z_2)$, in the coordinates~\eqref{CFT:w coords}. \texttt{LagrangianSubgroups[chain]} lists them all, starting with the diagonal theory $\mathbb L_0$, \texttt{SFGlobalForm[chain, generators]} defines one from its generators, and \texttt{GlobalFormInfo} displays its elements, whether it is bosonic or fermionic, and the forms $\kappa$ and $t$ of~\eqref{app:eq:kappa t}. For $\mathbb F_2$, the three global forms are $\mathbb L_0$, the fermionic $\{(0|0),(0|1)\}$ and the bosonic $\{(0|0),(1|1)\}$, and for the chain $\{-2,-2\}$ there are fifteen, of which nine are fermionic. The external fields can carry 't~Hooft flux, through the option \texttt{"Labels" -> \{"V1" -> \{m, m'\}, ...\}}, provided that the associated class $w=[(2\mathfrak m,2\mathfrak m')]$ of~\eqref{CFT:w} lies in $\mathbb L$, as in figure~\ref{fig:num twisted}. For instance,\par
\begingroup\small
\begin{verbatim}
LF2 = LagrangianSubgroups[Fp[2]];
ch = TorusTwoPointSetup[Fp[2], 0.63, {0.27, 0.43}, "Necklace", "Level" -> 5,
       "Elliptic" -> {"B" -> 20}, "FluxCut" -> 9.5, "SigmaNodes" -> 84,
       "SigmaMax" -> 2.6 Sqrt[2], "GlobalForm" -> LF2[[2]],
       "Labels" -> {"V1" -> {{0}, {1}}, "V2" -> {{0}, {1}}}];
ModularSDefect2[ch, tau, z, "Necklace"]
\end{verbatim}
\endgroup
\noindent
checks the modular covariance of the torus two-point function of two fermions of spin $-\frac12$ in the fermionic global form of ${\rm CFT}[\mathbb F_2]$. We find $3\times10^{-12}$ and $2\times10^{-11}$ at the two points of \texttt{surface\_N4\_checks.txt}. With the fields $(\mathfrak m,\mathfrak m')=(\frac12,\frac32)$ of spin $-1$ in the bosonic global form, \texttt{LF2[[3]]}, we find $3\times10^{-10}$ and $10^{-9}$. The torus one-point function of a scalar is modular covariant to $2\times10^{-15}$ in all three global forms, and in the OPE channel of the two-point function, with fields in the sector of the vacuum, the violation is about $10^{-5}$ in each global form with the cocycle factors, and between $8\times10^{-4}$ and $3\times10^{-3}$ without them. 

\medskip\noindent{\bf  In Python.} The global forms are \texttt{lagrangian\_subgroups(geo)}, in the same order as in the notebook, and \texttt{GlobalForm(geo, generators)}, with generators $(w_2,\ell)$ given as tuples of $0$ and $1$. Their attributes \texttt{name}, \texttt{fermionic}, \texttt{kappa} and \texttt{t} are those displayed by \texttt{GlobalFormInfo}. They are passed to \texttt{Correlator} with the options \texttt{L} and \texttt{labels}, for instance\par
\begingroup\small
\begin{verbatim}
from fractions import Fraction
geo = Chain([-2], 0.63); L = lagrangian_subgroups(geo)[1]      # fermionic
lab = ((0,), (1,))
corr = torus_two_point_correlator(geo, 0.27, 0.43, 'necklace', L=L,
         labels={'V1': lab, 'V2': lab}, N={'A': 5}, elliptic={'B': 20}, flux_cut=9.5,
         n_sigma={'A': 84, 'B': 84}, sigma_max={'A': 2.6*2**0.5, 'B': 3.6*2**0.5})
\end{verbatim}
\endgroup
\noindent
and the twisted fields of spin $-1$ in the bosonic global form are \texttt{lagrangian\_subgroups(geo)[2]} with \texttt{lab = ((Fraction(1, 2),), (Fraction(3, 2),))}. Labels outside $(\frac12\Z)^k$, or outside $\mathbb L$, are rejected.

\bibliography{partI} \addcontentsline{toc}{section}{References}
\bibliographystyle{JHEP}

\end{document}